\pdfoutput=1
\documentclass[preprint,12pt]{elsarticle}
\journal{Journal of Quantitative Spectroscopy and Radiative Transfer}

\usepackage{amsmath,amssymb}
\usepackage{array}
\usepackage{booktabs}
\usepackage{longtable}
\usepackage{graphicx}
\usepackage[hidelinks]{hyperref}
\newcommand{\bg}{\begin{equation}}
\newcommand{\eg}{\end{equation}}
\newcommand{\bea}{\begin{eqnarray}}
\newcommand{\eea}{\end{eqnarray}}
\newcommand{\ba}{\begin{array}}
\newcommand{\ea}{\end{array}}
\newcommand{\nn}{\nonumber}
\newcommand{\fr}{\frac}
\newcommand{\hst}{\hspace*}
\newcommand{\lb}{\label}
\newcommand{\om}{\omega}
\newcommand{\dt}{\delta}
\newcommand{\veps}{\varepsilon}
\newcommand{\vphi}{\varphi}
\newcommand{\ld}{\lambda}
\newcommand{\Gm}{\Gamma}
\newcommand{\vnab}{\mbox{\boldmath $\nabla$}}
\newcommand{\vB}{{\bf B}}
\newcommand{\vD}{{\bf D}}
\newcommand{\vE}{{\bf E}}
\newcommand{\ve}{{\bf e}}
\newcommand{\vF}{{\bf F}}
\newcommand{\vH}{{\bf H}}
\newcommand{\vK}{{\bf K}}
\newcommand{\vm}{{\bf m}}
\newcommand{\vN}{{\bf N}}
\newcommand{\vn}{{\bf n}}
\newcommand{\vP}{{\bf P}}
\newcommand{\vp}{{\bf p}}
\newcommand{\vq}{{\bf q}}
\newcommand{\vvr}{{\bf r}}
\newcommand{\vY}{{\bf Y}}
\newcommand{\I}{\mathbf{I}}
\newcommand{\GT}{\mathbf{G}_{T}}
\newcommand{\GL}{\mathbf{G}_{L}}
\newcommand{\GM}{\mathbf{G}_{\rm TME}}
\newcommand{\GG}{\mathbf{G}_0}
\newcommand{\GF}{\mathbf{G}}
\renewcommand{\Re}{\operatorname{Re}}
\renewcommand{\Im}{\operatorname{Im}}
\begin{document}

\begin{frontmatter}

\title{Numerically stable calculations for emitters interacting with a multilayered sphere}

\author[ind]{Ilia L. Rasskazov\corref{cor1}}
\ead{il.rasskazov@gmail.com}
\author[mines]{Anton Utyushev}
\author[ws]{Alexander Moroz}
\cortext[cor1]{Corresponding author}
\affiliation[ind]{Independent Researcher}
\affiliation[mines]{organization={Department of Electrical Engineering, Colorado School of Mines},
            addressline={1610 Illinois St},
            city={Golden},
            postcode={80401},
            state={CO},
            country={USA}}
\affiliation[ws]{Wave-scattering.com}

\begin{abstract}
Determination of important quantities, such as decay rates, frequency shift and energy transfer of an emitter, or of the Casimir--Polder potential of an atom, may require thousands of multipoles for distances down to a few nanometres from a metal surface. Such multipole orders are far beyond the order at which transfer-matrix expressions overflow.
In order to achieve reliable convergence, the normalization of Majic and Le Ru [Appl. Opt. \textbf{59}, 1293 (2020)] for a homogeneous sphere is not merely extended, but supplemented with five additional steps. Only then are numerically stable calculations in the multilayered case possible.
Our formulation covers electric and magnetic dipole and quadrupole sources inside and outside the sphere, absorbing, magnetic, and chiral shells, and two-dimensional sheets with Feibelman $d$-parameters at the interfaces. It also enables one to obtain the Green's dyadic
even at coinciding arguments and at an imaginary frequency.
Each term of the resulting series is factorized into an explicit factor, which is the only one that can underflow, and a remainder that neither overflows nor underflows.
Our open-source implementation, PyStratify, enables one to perform calculations with more than $2\times10^4$ multipoles in double precision. Its results have at least $13$ valid digits, as verified against extended-precision references, down to $0.05$~nm from metal surfaces, except for ill-conditioned quantities and for the absorption of the individual shells ($10$--$11$ digits).
We finally show that the dissymmetry of chiral emitters is bounded by a function of the ratio of their magnetic- and electric-dipole radiative rates.
\end{abstract}

\begin{keyword}
multilayered sphere \sep decay rates \sep spontaneous emission \sep magnetic dipole \sep chiral emitters \sep numerical stability \sep Mie theory
\end{keyword}

\end{frontmatter}

\section{Introduction}
The spontaneous decay rate of an emitter is not an intrinsic property of the emitter but depends on its electromagnetic environment~\cite{Chance1978}, and a nearby particle can enhance, quench or redirect the emission~\cite{Gersten1981,Das1985,Chew1987,Kim1988,Klimov2001,Klimov2005,Moroz2005,LeRu2009,MontanoPriede2024}.
Experiments with single emitters, placed at controlled distances from a single gold~\cite{Acuna2012} or dielectric~\cite{Siegel2025} nanoparticle by DNA origami, now resolve this dependence directly.
Electric-dipole (ED) transitions dominate the emission of most quantum emitters.
Magnetic-dipole (MD) transitions, however, are comparably strong in trivalent lanthanide ions~\cite{Dodson2012}, for instance the $^5$D$_0\to{}^7$F$_1$ line of Eu$^{3+}$ near $590$~nm~\cite{Karaveli2011,Taminiau2012,Binnemans2015} or the telecom emission of Er$^{3+}$ near $1.5~\mu$m, about half of which is of MD origin in Y$_2$O$_3$~\cite{Li2014Er}.
They also occur in transition-metal ions~\cite{Karaveli2013}, in two-dimensional perovskites~\cite{DeCrescent2020} and in molecular oxygen~\cite{Manjavacas2017}.
MD transitions give experimental access to the magnetic part of the local density of optical states (LDOS)~\cite{Taminiau2012,Aigouy2014,Rabouw2016,Chacon2022,Reynier2025}, and a variety of nanostructures has been proposed to enhance or redirect MD emission~\cite{Baranov2017a}.
Among them are high-index dielectric particles with Mie resonances~\cite{Rolly2012b,Schmidt2012a,Zambrana-Puyalto2015,Sanz-Paz2018,Sugimoto2021,Brule2022,Kasai2024,Shi2026}, dielectric metasurfaces~\cite{Vaskin2019b,Kalinic2023,Bashiri2024}, hollow or doughnut-shaped resonators and silicon spheres with an access hole, which place the emitter where the magnetic field is concentrated~\cite{Feng2016a,Li2017e,Yang2019c,Zhou2025,Matsumori2022}, and plasmonic nanocavities and nanomirrors~\cite{Reynier2023,Rab2022,Gou2026}.
The decay of MD emitters near nonmagnetic nanostructures has been modelled~\cite{Wiecha2018,Wiecha2022}. In the proximity of a metal surface the MD transitions turn out to be quenched much less than the ED transitions~\cite{Chigrin2016}, so that a plasmonic particle enhances the ED and MD lines of a given ion very differently~\cite{Cheng2021,Zhang2023Eu}.
Reliable MD decay rates are needed to predict the lifetimes, branching ratios and quantum yields of such emitters.

Chiral emitters provide a further, and perhaps less appreciated, reason why
determination of MD decay rates is relevant.
The transition of a chiral emitter carries parallel electric and magnetic moments, and the interference of its ED and MD emission gives rise to circularly polarized luminescence (CPL), whose dissymmetry grows with the magnetic moment~\cite{Riehl1986,Zinna2015}.
MD-allowed lanthanide transitions therefore show some of the largest dissymmetry factors reported, up to $1.38$~\cite{Lunkley2008}, and CPL is pursued for applications ranging from displays to security inks and bioimaging~\cite{Zinna2015,MacKenzie2021,Arrico2021,Furlan2024}.
Nanophotonic structures are increasingly used to control CPL~\cite{Yoo2015,Zambrana-Puyalto2016,Kan2021,Zhang2022Science,Liang2026,Wu2026} and, by reciprocity, to enhance the circular dichroism of chiral molecules~\cite{Tang2010,Garcia-Etxarri2013,Ho2017,Mohammadi2018,Graf2019,Feis2020,Warning2021,Both2022}.
As will be shown in Sec.~\ref{sc:chiral}, the decay rates of a chiral emitter near an achiral structure are weighted sums of its ED and MD rates, and the dissymmetry of its emission is bounded in terms of the ratio of its MD and ED radiative rates.

Concentric multilayered spheres offer many more degrees of freedom than homogeneous ones. Experimental examples of core--shell particles involve Mie-resonant silicon spheres, with shells that range from dye-doped silica to transition-metal dichalcogenides and plasmonic metals~\cite{Adachi2023,Sugimoto2024}.
In the case of ED emitters, multilayered spheres have been used, for instance, to study and optimize metal-enhanced fluorescence~\cite{Sun20JPCC,Rasskazov21JPCL,Rasskazov22Plas}, to design superdirective antennas~\cite{Gaponenko21PRB}, and to optimize hyperbolic metallodielectric cavities for the fluorescence of emitters in their cores~\cite{Abad-Arredondo2020}.
A gold core inside a spherical Bragg resonator supports a Tamm-plasmon-like resonance that modifies the radiative and nonradiative rates of nearby emitters~\cite{Garcia-Puente2024}, and a graded refractive index smooths the resonances of the Purcell factor of an emitter inside a sphere~\cite{Adibzadeh2026}.
Large fluorescence enhancements have been predicted even for lossless dielectric spherical mesocavities~\cite{Zakomirnyi24ACSNano}.
MD emission, in turn, has been analysed in and near homogeneous dielectric spheres~\cite{Zambrana-Puyalto2015,Utyushev24PRB}, in spherical Bragg resonators~\cite{Puente2023} and in the emitting shells of metal-core particles~\cite{Zhang2023Eu}.
Exact decay rates of dipoles inside and outside spheres follow from the Mie theory~\cite{Chew1976a,Ruppin1982,Chew1987,Chew1988,Kim1988}.
For any number of shells they follow from the dyadic Green's function of spherically multilayered media~\cite{Li1994}.
The same Green's function governs spontaneous decay in macroscopic quantum electrodynamics, where it was applied to an atom in a three-layered spherical cavity~\cite{Dung2000}, and to electric dipoles near concentric metamaterial spheres and active coated nanoparticles~\cite{Arslanagic2007,Arslanagic2010}.
The recursive transfer-matrix method (RTMM)~\cite{Moroz2005} obtains it from $2\times2$ transfer matrices and is implemented in the MATLAB code STRATIFY~\cite{Rasskazov20OSAC}.

Close to a metal, however, the difficulty is numerical.
For an emitter at a distance $d$ from an interface of radius $r_n$, the multipole series converge as $[r_n/(r_n+d)]^{2\ell}$, so that hundreds to thousands of multipoles $\ell$ are needed within a nanometre of a metal surface~\cite{Moroz2010,Majic2020}.
That the higher-order multipoles dominate the nonradiative rates at such distances was emphasized in Ref.~\cite{Moroz2010}.
Together they form a pseudomode that governs the quenching~\cite{Delga2014}.
In the quasi-static limit, the slowly converging part of the series can be summed in closed form and all singular terms
$\sim d^{-s}$, $s=1,2,3$, where $d$ is a distance from a metal surface, can be determined analytically~\cite{Moroz2011}. Alternatively, the expansion can be recast in spheroidal harmonics, which converge much faster~\cite{Majic2017PRE}.
For nanoparticles about $100$~nm in diameter, on the other hand, the transfer-matrix products of the RTMM overflow in double precision already after $60$--$90$ multipoles (Secs.~\ref{sc:limits} and \ref{sc:valid}).
Plane-wave scattering, whose series converge after a number of terms close to the size parameter~\cite{Wiscombe1980,Allardice2014}, has long been stabilized with logarithmic derivatives and ratios of Riccati--Bessel functions.
This has been done for coated~\cite{Toon1981,Csernyava2022} and multilayered~\cite{Mackowski1990,Wu1991,Wu1997a,Yang2003,Pena2009,Ladutenko2017,Yuan2023,Zhang2025} spheres as well as for spheres in absorbing media~\cite{Zhang2024}, and rescaled quantities have been used for multilayered spheres in shaped beams~\cite{GuoShen2020}.
Efficient recursive algorithms~\cite{Li2022spheres} and several open-source codes for multilayered spheres and their assemblies have appeared in recent years~\cite{Rasskazov20OSAC,Egel2021,Beutel2024,Jiang2025,Jackson2026}.
Yuan \textit{et al.}\ renormalized the reflection and transmission coefficients of the spherically layered media theory, which treats plane waves and point-dipole sources alike~\cite{Yuan2023}, and handled large orders and small arguments by asymptotic formulas~\cite{Yuan2024}.
The latter are approximations: at the switching threshold, the leading-order forms of the Bessel and Hankel functions err by $2$--$28\%$, depending on the criterion and the order~\cite[Table~3]{Yuan2024}.
Wang and Zhu combined the spherically layered media theory with exponentially scaled Bessel functions for strongly absorbing layers~\cite{Wang2025JEST,Wang2025TAP}.
Below a threshold of $|x|^2/\ell$, the Bessel functions are replaced by the leading terms of their power series, so that the accuracy is set by the threshold, with relative deviations from the conventional formulas between $3\times10^{-8}$ and $10^{-5}$ in the tests of Ref.~\cite{Wang2025TAP}.
In all these works, the fields of a dipole are evaluated at a distance from the source.
The decay rates of an emitter, in contrast, require the Green's dyadic to be evaluated at the emitter position, in which case  the series converge merely as $[r_n/(r_n+d)]^{2\ell}$.
For an emitter close to a homogeneous sphere, Majic and Le Ru~\cite{Majic2020} extracted the growth and decay of the spherical Bessel functions with $\ell$ analytically, using normalized Bessel functions~\cite{OBrien1980}, and obtained decay-rate series that can be summed to any order.
They also anticipated an extension to layered spheres, where the same problem arises, e.g., for emitters inside and near metallic nanoshells~\cite{Moroz2005a,Norton2011}.

The decay rates are not the only quantities that inherit this slow convergence.
The same Green's dyadic at the emitter also shifts the transition frequency~\cite{Chance1975,Chance1978,Moroz2005}, and the frequency shift is dominated by the reactive near field, so that it requires the high-order multipoles even next to a lossless surface.
Evaluated at two different points, the dyadic governs resonance energy transfer and the coherent and dissipative coupling of two emitters~\cite{Dung2002,Wubs2016}. Evaluated at an imaginary frequency, it yields the Casimir--Polder potential of an atom~\cite{Buhmann2007}.
The pseudomode of the high-order multipoles mentioned above can, moreover, couple strongly with an emitter~\cite{Delga2014}.
At nanometre and sub-nanometre distances from a metal surface, i.e.\ at the very distances at which these quantities require thousands of multipoles, an interface can no longer be treated as a sharp boundary between two local media.
Two-dimensional materials, such as graphene, support plasmons of high order~\cite{Christensen2015}.
The spill-out or spill-in of the conduction electrons modifies the response of a metal surface, as described by the Feibelman $d$-parameters~\cite{Feibelman1982,Yang2019Nature,Goncalves2020NC}.
Chiral shells, in turn, make the decay of an emitter depend on its handedness~\cite{Moroz2005,Guzatov2012a}.
All these quantities require the normalization, whereas the far-field quantities, such as the radiation pattern and the helicity of the emitted light, converge after a number of multipoles of the order of the size parameter, and do not (Sec.~\ref{sc:farfield}).

The point of crucial importance is that normalizing the Bessel functions of each interface does not suffice for a multilayer, because the transfer-matrix products contain also  the ratios of regular and singular solutions of each shell interface (Sec.~\ref{sc:limits} and \ref{app:norm}).
We give a formulation in which every term is factorized into an explicit factor, which is the only one that can underflow, and a remainder that neither overflows nor underflows.
The explicit factor turns out to be the geometric factor $(r_</r_>)^{2\ell+\mathcal{O}(1)}$ for the total decay rate and the free-space radiation amplitude for the radiative rate. For a homogeneous sphere, the formulation reduces to that of Ref.~\cite{Majic2020}.
It covers electric and magnetic dipoles in any lossless shell, inside or outside the sphere, and absorbing and magnetic shells.
It extends to the frequency shift, to quadrupole and chiral sources, to the Green's dyadic at two points and at imaginary frequency, and to sheets, $d$-parameters and chiral shells, which enter the same interface maps.
The total decay rate from the Green's function provides an independent check of energy conservation, which also fixes the normalization factors of the radiative rates (Sec.~\ref{sc:norm}).
For the ED, the factors published in Refs.~\cite{Moroz2005,Rasskazov20OSAC} interchange the labels ``shell'' and ``host''.
The formulation is implemented in the open-source Python package PyStratify~\cite{PyStratify}, with which all results of this paper were obtained.

The paper is organized as follows.
Section~\ref{sc:theory} recalls the recursive transfer-matrix method, fixes the notation, introduces the interface responses and chiral shells, and provides the Green's dyadic at coinciding and two separate points.
Section~\ref{sc:decr} summarizes the decay rates and the related observables, including the corrected normalization factors and the magnetic losses of the decay rates.
The numerical limitations of these expressions are analysed in Sec.~\ref{sc:limits}, and the numerically stable formulation is developed in Sec.~\ref{sc:stable}.
In Sec.~\ref{sc:valid} our improved code is validated against extended-precision references, and its limitations are stated.
Section~\ref{sc:apps} applies it to emitters near a gold nanoshell and a silicon nanosphere, to magnetic-dipole and chiral emitters, to emitters distributed through shells, energy transfer, the decay beyond the Markov approximation, to the interface responses, and the Casimir--Polder potential.
We then conclude with Sec.~\ref{sc:conclusions}.
\ref{app:norm} shows why normalized transfer matrices do not suffice for a multilayer, \ref{app:majic} notes two misprints in Ref.~\cite{Majic2020}, and \ref{app:ttrr} discusses the stability of the recurrences employed, including a tricky passage over real zeros of the Riccati--Bessel functions.
Appendices~D--I summarize the free-space sums, the quadrupole sources, the helicity conventions, the functions of Sec.~\ref{sc:aux} at imaginary frequency, and the interface maps of sheets, $d$-parameters and chiral shells. \ref{app:tables} lists the validation tables, \ref{app:rrprime} examines the multipole expansion of the Green's dyadic at $r=r'$, its divergence, and the transverse and longitudinal parts of the free-space dyadic, and \ref{app:nomen} lists the nomenclature.

\section{The multilayered sphere and its Green's dyadic}
\label{sc:theory}

\subsection{Recursive transfer-matrix method}
\label{sec:tmatrix}
\begin{figure}[htbp]
\centering
\includegraphics[width=3.4in]{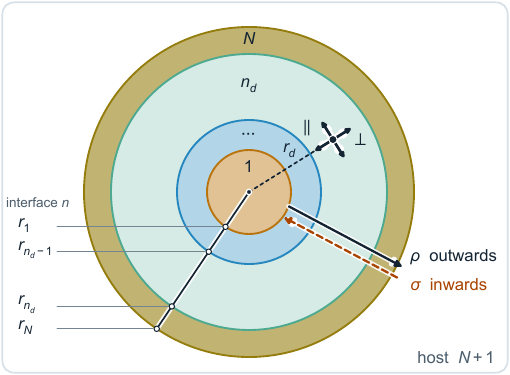}
\caption{Multilayered sphere and notation: core $n=1$, shells up to $n=N$ with outer radii $r_n$, host $n=N+1$, interface $n$ at $r=r_n$ between shells $n$ and $n+1$ (dots), and an emitter at radius $r_d$ in shell $n_d$, oriented radially ($\perp$) or tangentially ($\parallel$). The dressed reflection coefficient $\rho$ of the regular solution is swept outwards and that of the outgoing solution, $\sigma$, inwards (Sec.~\ref{sc:stable}).}
\label{fig:scheme}
\end{figure}

We consider a sphere of $N$ concentric shells (Fig.~\ref{fig:scheme}) and follow the conventions of Refs.~\cite{Moroz2005,Rasskazov20OSAC}: the core is shell $n=1$, the host medium is shell $n=N+1$, also denoted $n=h$, and shell $n$ has the outer radius $r_n$, a scalar permittivity $\veps_n$, a scalar permeability $\mu_n$ and the refractive index $\eta_n=\sqrt{\veps_n\mu_n}$.
The $n$th interface, $n=1,\dots,N$, is the boundary $r=r_n$ between the $n$th and the $(n+1)$th shell.
All symbols together with their meaning are listed in \ref{app:nomen}.

At the vacuum wavelength, $\ld$, and angular frequency, $\om$, the wavenumber in the $n$th shell  is $k_n=\eta_n\om/c=2\pi\eta_n/\ld$, where $c$ is the speed of light in vacuum.
With the time dependence $e^{-i\om t}$ suppressed throughout, the fields in each shell obey
\begin{equation}
\vE=\frac{ic}{\om\veps}\,
         \left(\mbox{\boldmath $\nabla$}\times \vH\right) \ , \qquad
\vH= -\frac{i c}{\om\mu}\,\left(\mbox{\boldmath $\nabla$}\times\vE\right) \ .
\label{mex}
\end{equation}
They are expanded in the transverse ($\mbox{\boldmath $\nabla$}\cdot\vF_{p\ell m}\equiv 0$) vector multipoles of Ref.~\cite{Moroz2005}, normalized over the full solid angle, which solve
\begin{equation}
\mbox{\boldmath $\nabla$}\times \left[\mbox{\boldmath $\nabla$} \times \vF_{p\ell m}(k,\vvr) \right] = k^2 \vF_{p\ell m}(k,\vvr)
\end{equation}
in shell $n$, $1\leq n\leq N+1$:
\begin{equation}
\begin{split}
\vF&_{M\ell m}(k_n,\vvr) = f_{M\ell} (k_n r) \vY^{(m)}_{\ell m}(\vvr) \ , \\
\vF&_{E\ell m}(k_n,\vvr) = \frac{1}{k_n r}\left\{\sqrt{\ell(\ell+1)}f_{E\ell} (k_n r)\vY^{(o)}_{\ell m}(\vvr) + \dfrac{\rm d}{{\rm d}r} \left[r f_{E\ell}(k_n r)\right]\vY^{(e)}_{\ell m}(\vvr)\right\} \ ,
\end{split}
\label{fvmultip}
\end{equation}
with
\begin{equation}
\tilde\vF_{E\ell m}(k_n,\vvr) = \frac{1}{k_n}\mbox{\boldmath $\nabla$}
     \times \vF_{M\ell m}(k_n,\vvr) \ , \quad
\tilde\vF_{M\ell m}(k_n,\vvr) = \frac{1}{k_n}\mbox{\boldmath $\nabla$}
    \times \vF_{E\ell m}(k_n,\vvr) \ ,
\label{fvmultipr}
\end{equation}
and $\tilde{f}_{E\ell}=f_{M\ell}$, $\tilde{f}_{M\ell}=f_{E\ell}$.
Here $\ell$ and $m$ are the angular-momentum indices and $f_{p\ell}$ a linear combination of spherical Bessel functions.
When the multipoles \eqref{fvmultip} represent ${\bf E}$, $p=M$ denotes the {\em magnetic}, or {\em transverse electric} (TE), and $p=E$ the {\em electric}, or {\em transverse magnetic} (TM), polarization~\cite{Jackson1999}; Ref.~\cite{Moroz2005} uses the opposite TE/TM labels for the same multipoles.
The magnetic, $\vY^{(m)}_{\ell m}$, longitudinal, $\vY^{(o)}_{\ell m}$, and electric, $\vY^{(e)}_{\ell m}$, vector spherical harmonics of degree $\ell$ and order $m$ are, in spherical coordinates $(r,\vartheta,\varphi)$~\cite[Eq.~(4)]{Moroz2005} (cf.\ Refs.~\cite{Bohren1998,Jackson1999,Mishchenko2002}),
\begin{equation}
\begin{split}
\vY^{(m)}_{\ell m} &= i \sqrt{ \frac{(\ell-m)!}{(\ell+m)!} } \sqrt{\frac{2\ell+1}{4\pi \ell(\ell+1)}} \left[
    \hat\ve_\vartheta \frac{im P_\ell^m (\cos\vartheta)}{\sin\vartheta}
    - \hat\ve_\varphi \frac{{\rm d} P_\ell^m  (\cos\vartheta)}{{\rm d}\vartheta}
    \right] \exp\left(im\varphi\right) \ ,
\\
\vY^{(o)}_{\ell m} &= i \sqrt{ \frac{(\ell-m)!}{(\ell+m)!} } \sqrt{\frac{2\ell+1}{4\pi }} P_\ell^m (\cos\vartheta) \exp\left(im\varphi\right) \hat\ve_r
= i Y_{\ell m} \hat\ve_r\ ,
\\
\vY^{(e)}_{\ell m} &= i \sqrt{ \frac{(\ell-m)!}{(\ell+m)!} } \sqrt{\frac{2\ell+1}{4\pi \ell(\ell+1)}} \left[
    \hat\ve_\vartheta \frac{{\rm d} P_\ell^m (\cos\vartheta)}{{\rm d}\vartheta}
    + \hat\ve_\varphi \frac{im P_\ell^m (\cos\vartheta)}{\sin\vartheta}
    \right] \exp\left(im\varphi\right) \ ,
\label{eq:Ymoe}
\end{split}
\end{equation}
where $\hat\ve_r$, $\hat\ve_\vartheta$ and $\hat\ve_\varphi$ are unit vectors and $P^m_\ell$ are the associated Legendre functions of the first kind~\cite{Abramowitz1973},
\begin{equation*}
P^m_\ell(\cos\vartheta)=\frac{(-1)^m}{2^\ell \ell!}\, \sin^m\vartheta\, \frac{{\rm d}^{\ell+m}}{{\rm d}(\cos\vartheta)^{\ell+m}} (\cos^2\vartheta-1)^\ell \ .
\end{equation*}
A curious point to remember here is that the harmonics $\vY^{(m)}_{\ell m}$ and $\vY^{(e)}_{\ell m}$ are defined only for $\ell\ge1$, whereas
$\vY^{(o)}_{\ell m}$ is defined also for $\ell=0$.

In shell $n$, $1\leq n\leq N+1$, the electric field is~\cite[Eq.~(8)]{Moroz2005}
\begin{equation}
\vE_p (\vvr)
= \sum_{\ell m} \vF_{p\ell m}(k_n, \vvr)
= \sum_{\ell m} \left[ A_{p\ell m} (n)\, {\bf J}_{p\ell m}(k_n, \vvr) + B_{p\ell m}(n)\, \vH_{p\ell m}(k_n, \vvr)\right] \ ,
\label{eq:Efld}
\end{equation}
where ${\bf J}_{p\ell m}$ and $\vH_{p\ell m}$ denote the multipoles with $f_{p\ell}=j_\ell$ and $f_{p\ell}=h_\ell^{(1)}$, the spherical Bessel and Hankel functions of the first kind.
$\vF_{p\ell m}$ in \eqref{eq:Efld} stands for the multipole \eqref{fvmultip} with the radial function $A_{p\ell m}(n)\,j_\ell+B_{p\ell m}(n)\,h^{(1)}_\ell$.
Maxwell's equations \eqref{mex} with relations \eqref{fvmultipr} give the magnetic field~\cite[Eqs.~(9)--(10)]{Moroz2005}
\begin{equation}
\begin{split}
\vH_E (\vvr)
& = -i \dfrac{\eta_n}{\mu_n} \sum_{\ell m} \left[ A_{E\ell m}(n)\, {\bf J}_{M\ell m}(k_n, \vvr)
 + B_{E\ell m}(n)\, \vH_{M\ell m}(k_n, \vvr)\right] \ , \\
\vH_M (\vvr)
& = -i \dfrac{\eta_n}{\mu_n} \sum_{\ell m} \left[ A_{M\ell m}(n)\, {\bf J}_{E\ell m}(k_n, \vvr)
  + B_{M\ell m}(n)\, \vH_{E\ell m}(k_n, \vvr)\right] \ ,
\end{split}
\label{eq:Hfld}
\end{equation}
with $\eta_n/\mu_n=\sqrt{\veps_n/\mu_n}$, since, by Eq.~\eqref{fvmultipr}, $\mbox{\boldmath $\nabla$}\times\vF_{E\ell m}=k_n\tilde\vF_{M\ell m}$ and $\mbox{\boldmath $\nabla$}\times\vF_{M\ell m}=k_n\tilde\vF_{E\ell m}$, and $ck_n/\om=\eta_n$.
(The multipoles $\vH_{p\ell m}$, labeled by $\ell$ and $m$, are not to be confused with the magnetic field $\vH_{p}$.)
The magnetic field of a given polarization thus has the radial dependence of the \textit{complementary} polarization, which is used for the magnetic losses in Sec.~\ref{sc:decr}.

The multipole expansion is also known as the partial-wave expansion~\cite{Newton1982}, and each order $\ell$ of a given polarization is referred to as a channel~\cite{Newton1982}.
In each channel, very much like for planar stratified media~\cite{Abeles1948,Abeles1950,Abeles1950a,Born2013},
the expansion coefficients on one side of the $n$th interface determine those on the other side:
\begin{equation}
\begin{gathered}
\begin{pmatrix} A_{p\ell m}(n+1)\\ B_{p\ell m}(n+1) \end{pmatrix} = T_{p\ell}^+(n) \begin{pmatrix} A_{p\ell m}(n)\\B_{p\ell m}(n) \end{pmatrix} \ , \\
\begin{pmatrix} A_{p\ell m}(n)\\ B_{p\ell m}(n) \end{pmatrix} = T_{p\ell}^-(n) \begin{pmatrix} A_{p\ell m}(n+1)\\B_{p\ell m}(n+1) \end{pmatrix} \ ,
\end{gathered}
\label{eq:trm}
\end{equation}
with $2\times 2$ transfer matrices $T_{p\ell}^\pm (n)$ that raise and lower the shell index and are inverse to each other,
\begin{equation}
\left[ T_{p\ell}^+(n)\right]^{-1} = T_{p\ell}^-(n) \ ,
\qquad
\left[ T_{p\ell}^-(n)\right]^{-1} = T_{p\ell}^+(n) \ .
\label{tinv}
\end{equation}
The continuity of the tangential components of $\vE$ and $\vH$ at the interface fixes them~\cite[Eqs.~(17), (22), (25) and (26)]{Moroz2005}, \cite{Rasskazov20OSAC}:
\begin{equation}
T^-_{M\ell}(n) =
- i \begin{pmatrix}
  \tilde{\eta} \zeta_\ell'(x) \psi_\ell(\tilde{x}) - \tilde{\mu} \zeta_\ell(x)\psi_\ell'(\tilde{x})
& \tilde{\eta} \zeta_\ell'(x) \zeta_\ell(\tilde{x}) - \tilde{\mu} \zeta_\ell(x) \zeta_\ell'(\tilde{x}) \\
- \tilde{\eta} \psi_\ell'(x)\psi_\ell(\tilde{x}) + \tilde{\mu} \psi_\ell(x)\psi_\ell'(\tilde{x})
& - \tilde{\eta} \psi_\ell'(x) \zeta_\ell(\tilde{x}) + \tilde{\mu} \psi_\ell(x)\zeta_\ell'(\tilde{x})
\end{pmatrix} \ ,
\label{eq:bacmtm}
\end{equation}
\begin{equation}
T^-_{E\ell}(n) =
- i \begin{pmatrix}
  \tilde{\mu} \zeta_\ell'(x)\psi_\ell(\tilde{x}) - \tilde{\eta} \zeta_\ell(x)\psi_\ell'(\tilde{x})
& \tilde{\mu} \zeta_\ell'(x) \zeta_\ell(\tilde{x}) - \tilde{\eta} \zeta_\ell(x) \zeta_\ell'(\tilde{x}) \\
- \tilde{\mu} \psi_\ell'(x)\psi_\ell(\tilde{x}) + \tilde{\eta} \psi_\ell(x)\psi_\ell'(\tilde{x})
& - \tilde{\mu} \psi_\ell'(x) \zeta_\ell(\tilde{x}) + \tilde{\eta} \psi_\ell(x)\zeta_\ell'(\tilde{x})
\end{pmatrix} \ ,
\label{eq:bacetm}
\end{equation}
\begin{equation}
T^+_{M\ell}(n) =
- i \begin{pmatrix}
  \zeta_\ell'(\tilde{x}) \psi_\ell(x)/\tilde{\eta} - \zeta_\ell(\tilde{x})\psi_\ell'(x)/\tilde{\mu}
& \zeta_\ell'(\tilde{x}) \zeta_\ell(x)/\tilde{\eta} - \zeta_\ell(\tilde{x})\zeta_\ell'(x)/\tilde{\mu} \\
- \psi_\ell'(\tilde{x})\psi_\ell(x)/\tilde{\eta} + \psi_\ell(\tilde{x})\psi_\ell'(x) /\tilde{\mu}
& - \psi_\ell'(\tilde{x}) \zeta_\ell(x)/\tilde{\eta} + \psi_\ell(\tilde{x})\zeta_\ell'(x)/\tilde{\mu}
\end{pmatrix} \ ,
\label{eq:formtm}
\end{equation}
\begin{equation}
T^+_{E\ell}(n) =
- i \begin{pmatrix}
  \zeta_\ell'(\tilde{x})\psi_\ell(x)/\tilde{\mu}  - \zeta_\ell(\tilde{x})\psi_\ell'(x) /\tilde{\eta}
& \zeta_\ell'(\tilde{x}) \zeta_\ell(x)/\tilde{\mu} - \zeta_\ell(\tilde{x}) \zeta_\ell'(x) /\tilde{\eta} \\
- \psi_\ell'(\tilde{x})\psi_\ell(x)/\tilde{\mu} + \psi_\ell(\tilde{x})\psi_\ell'(x) /\tilde{\eta}
& - \psi_\ell'(\tilde{x}) \zeta_\ell(x)/\tilde{\mu} + \psi_\ell(\tilde{x})\zeta_\ell'(x) /\tilde{\eta}
\end{pmatrix} \ ,
\label{eq:foretm}
\end{equation}
\noindent
where $\psi_\ell(x) = xj_\ell(x)$ and $\zeta_\ell(x) = x h^{(1)}_\ell(x)$ are Riccati--Bessel functions, primes denote derivatives with respect to the argument, $x=x_n=k_n r_n$ and $\tilde{x}=\tilde{x}_n=x_n / \tilde{\eta}_n=k_{n+1} r_n$ are the inner and outer size parameters of interface $n$, and $\tilde{\eta}_n=\eta_n/\eta_{n+1}$ and $\tilde{\mu}_n = \mu_n/\mu_{n+1}$ are the relative refractive indices and permeabilities (the subscript $n$ is dropped on the right-hand sides).
These matrices hold for any homogeneous isotropic media, including \textit{gain} ($\Im\veps_n<0$) and {\em magnetic} ($\mu_n \neq 1$) media.
Equivalently, the radial functions $u=A\psi_\ell(k_n r)+B\zeta_\ell(k_n r)$ on the two opposite sides of the interface satisfy
\begin{equation}
\begin{gathered}
u_n(x_n) = c^{\rm v}_{p,n}\, u_{n+1}(\tilde x_n)\ , \qquad u_n'(x_n) = c^{\rm d}_{p,n}\, u_{n+1}'(\tilde x_n)\ ,\\
(c^{\rm v}_{E,n},c^{\rm d}_{E,n})=(\tilde\mu_n,\tilde\eta_n)\ , \qquad (c^{\rm v}_{M,n},c^{\rm d}_{M,n})=(\tilde\eta_n,\tilde\mu_n)\ ,
\end{gathered}
\label{eq:match}
\end{equation}
which is the form used in Sec.~\ref{sc:stable}.

The ordered (from left to right) products of the matrices~\eqref{eq:bacmtm}--\eqref{eq:foretm}~\cite[Eq.~(30)]{Moroz2005},
\begin{equation}
{\cal T}_{p\ell}(n) = \prod_{j=n-1}^{1} T_{p\ell}^+(j) \ , \qquad
{\cal M}_{p\ell}(n) = \prod_{j=n}^N T_{p\ell}^-(j) \ ,
\label{eq:ordprod}
\end{equation}
carry the coefficients to shell $n$ from the core (${\cal T}_{p\ell}(n)$, $2 \leq n\leq N+1$) or from the host (${\cal M}_{p\ell}(n)$, $1\leq n\leq N$).
For a source in the host, for instance, and for $r_N<r<r_d$,
\begin{equation}
\begin{pmatrix} A_{p\ell m}(N+1)\\ B_{p\ell m}(N+1) \end{pmatrix} = {\cal T}_{p\ell}(N+1)
\begin{pmatrix} A_{p\ell m}(1)\\B_{p\ell m}(1) \end{pmatrix} \ ,
\label{eq:trm1toN}
\end{equation}
which reduces the multilayered sphere formally to a homogeneous one, and, as in Eq.~\eqref{tinv},
\begin{equation}
\left[{\cal T}_{p\ell}(N+1)\right]^{-1} = {\cal M}_{p\ell}(1) \ ,
\qquad
\left[{\cal M}_{p\ell}(1)\right]^{-1} = {\cal T}_{p\ell}(N+1) \ .
\label{tminv}
\end{equation}

\subsection{A multilayered sphere with a dipole source}
\label{sc:bc}
The dipole radiation field requires different expansions for $r<r_d$ and $r>r_d$, respectively~\cite{Chew1987}.
The field of an electric dipole $\vp$ at $\vvr_d$, radiating at the frequency $\om$ in the medium $\veps_d$, $\mu_d$ of its shell (the subscript $d$ refers to the emitter's shell $n_d$ throughout), is for $r>r_d$~\cite{Chew1987,Moroz2005}
\begin{equation}
\begin{split}
\vE_d(\vvr)&=\sum_{p\ell m}\mathfrak{e}^{>}_{p\ell m}\,\vH_{p\ell m}(k_d,\vvr)\ ,\\
\vH_d(\vvr)&=-i\frac{\eta_d}{\mu_d}\sum_{p\ell m}\mathfrak{e}^{>}_{p\ell m}\,\vH_{\bar p\ell m}(k_d,\vvr)\ ,
\end{split}
\label{eq:dipout}
\end{equation}
where $\bar p$ denotes the polarization complementary to $p$ and
\begin{equation}
\mathfrak{e}^{>}_{p\ell m}=4\pi i\,\frac{k_d^3}{\veps_d}\;\vp\cdot{\bf J}^*_{p\ell m}(k_d,\vvr_d)\ .
\label{eq:dipoutcoef}
\end{equation}
For $r<r_d$, the roles of $j_\ell$ and $h^{(1)}_\ell$ are interchanged,
\begin{equation}
\begin{split}
\vE_d(\vvr)&=\sum_{p\ell m}\mathfrak{e}^{<}_{p\ell m}\,{\bf J}_{p\ell m}(k_d,\vvr)\ ,\\
\vH_d(\vvr)&=-i\frac{\eta_d}{\mu_d}\sum_{p\ell m}\mathfrak{e}^{<}_{p\ell m}\,{\bf J}_{\bar p\ell m}(k_d,\vvr)\ ,
\end{split}
\label{eq:dipin}
\end{equation}
with
\begin{equation}
\mathfrak{e}^{<}_{p\ell m}=4\pi i\,\frac{k_d^3}{\veps_d}\;\vp\cdot\vH^*_{p\ell m}(k_d,\vvr_d)\ .
\label{eq:dipincoef}
\end{equation}
Equations~\eqref{eq:dipout}--\eqref{eq:dipincoef} are Eqs.~(43)--(46) of Ref.~\cite{Moroz2005}.
The star in Eqs.~\eqref{eq:dipoutcoef} and \eqref{eq:dipincoef} denotes the complex conjugation of the vector spherical harmonics \eqref{eq:Ymoe} alone, and not of the spherical Bessel functions~\cite{Chew1987,Chew1988}.

Since, for $\ell\ge1$, $j_\ell(0)=0$ and $j_\ell(z)/z\to\delta_{\ell1}/3$ for $z\to0$ [Eq.~(10.1.2) of Ref.~\cite{Abramowitz1973}], Eqs.~\eqref{fvmultip} and \eqref{eq:Ymoe} give in the limit $r_d\to0$
\begin{equation}
{\bf J}^*_{M\ell m}(k_d,\vvr_d)\to0\ ,\qquad
{\bf J}^*_{E\ell m}(k_d,\vvr_d)\to\left[\frac{\sqrt2}{3}\,\vY^{(o)*}_{1m}(\vvr_d)+\frac{2}{3}\,\vY^{(e)*}_{1m}(\vvr_d)\right]\delta_{\ell1}\ .
\label{eq:central}
\end{equation}
Here $\delta_{\ell1}$ is the familiar Kronecker delta.
The bracket does not depend on the direction of $\vvr_d$, because $\sqrt2\,\vY^{(o)}_{1m}+2\,\vY^{(e)}_{1m}=i\sqrt2\,\mbox{\boldmath $\nabla$}(rY_{1m})$ is a constant vector.
A \textit{centrally} located dipole, i.e. the dipole in the sphere origin, corresponds necessarily to the case $r>r_d$, and its field reduces to the electric dipole term, $\mathfrak{e}^{>}_{M\ell m}=0$ and $\mathfrak{e}^{>}_{E\ell m}=4\pi i(k_d^3/\veps_d)\,\vp\cdot[\sqrt2\,\vY^{(o)*}_{1m}(\vvr_d)+2\,\vY^{(e)*}_{1m}(\vvr_d)]\,\delta_{\ell1}/3$.

The problem of a radiating dipole in the presence of a sphere requires mixed boundary conditions, one at the sphere origin and the other at the spatial infinity.
A physical solution has to be regular at the sphere origin, which excludes the singular Hankel function $h_{\ell}^{(1)}$ from the core. Each channel therefore requires the boundary condition~\cite[Eq.~(29)]{Moroz2005}
\begin{equation}
B_{E\ell m}(1)=B_{M\ell m}(1)\equiv 0 \ .
\label{dipregbc}
\end{equation}
Second, the dipole is the only source, and no radiation is incident on the sphere from infinity.
For a dipole inside the sphere, $r_d\le r_N$, the field in the host is therefore purely outgoing,
\begin{equation}
A_{p\ell m}(N+1)=0\ .
\label{diprbc}
\end{equation}
For a dipole in the host, $r_d>r_N$, the boundary condition~\eqref{diprbc} can be imposed only for $r>r_d$, because for $r_N<r<r_d$ there is dipole radiation incident on the sphere [Eq.~\eqref{eq:dipin} above].

The regularity condition alone determines the $m$-independent ratios~\cite[Eq.~(32)]{Moroz2005}
\begin{equation}
{\cal T}_{21;p\ell}(N+1)/{\cal T}_{11;p\ell}(N+1) = \mathbb{T}_{p\ell},
\label{dcrat}
\end{equation}
the T-matrix of scattering theory, where ${\cal T}_{ij;p\ell}(n)$ is the $(i,j)$ element of ${\cal T}_{p\ell}(n)$, and likewise ${\cal M}_{ij;p\ell}(n)$ for ${\cal M}_{p\ell}(n)$.
Its TM and TE elements, $\mathbb{T}_{E\ell}$ and $\mathbb{T}_{M\ell}$, are the negatives of the two Mie coefficients of Bohren and Huffman~\cite[Eqs.~(4.53), (4.56) and (4.57)]{Bohren1998}.
A perfectly conducting core, of interest at microwave and radio frequencies, replaces the regularity condition \eqref{dipregbc} by the vanishing of the tangential electric field on its surface.
In the shell surrounding the core this means $u_2(\tilde x_1)=0$ for the TE and $u_2'(\tilde x_1)=0$ for the TM polarization.
Section~\ref{sc:ratios} gives its place in the stable formulation.

For $r<r_{n_d-1}$, the physical solution is proportional to the \textit{regular} solution,
\bg
u^{\rm reg}_{p\ell}(x)=\mathfrak{a}\psi_\ell(x)+\mathfrak{b}\zeta_\ell(x),
\label{eq:reg}
\eg
with $x=k_nr$,
which satisfies the regularity boundary condition \eqref{dipregbc} but not necessarily the radiation boundary condition~\eqref{diprbc}.
For $r>r_{n_d}$, the physical solution is proportional to the \textit{irregular}, or \textit{outgoing}, solution of scattering theory~\cite[Sec.~12.1.1]{Newton1982},
\bg
u^{\rm out}_{p\ell}(x)=\mathfrak{c}\psi_\ell(x)+\mathfrak{d}\zeta_\ell(x),
\label{eq:out}
\eg
which satisfies the radiation condition \eqref{diprbc}, but not necessarily the regularity boundary condition ~\eqref{dipregbc}.
The coefficients of the regular and irregular solutions in the $n$th shell are
\begin{equation}
\begin{gathered}
(\mathfrak{a},\mathfrak{b})_{p\ell}
= \begin{cases} (1,0), & n=1,\\ \big({\cal T}_{11;p\ell}(n),{\cal T}_{21;p\ell}(n)\big), & n>1,\end{cases}
\\
(\mathfrak{c},\mathfrak{d})_{p\ell}
= \begin{cases} \big({\cal M}_{12;p\ell}(n),{\cal M}_{22;p\ell}(n)\big), & n\le N,\\ (0,1), & n=N+1.
\end{cases}
\end{gathered}
\label{eq:regout}
\end{equation}
For an emitter in an internal shell, i.e.\ neither in the core nor in the host, the physical solution is recovered by matching the regular solution at $r=r_{n_d-1}$ and the outgoing solution at $r=r_{n_d}$ to the general solution in the $n_d$-th shell, which includes the dipole field.
Since the dipole field has the different expansions \eqref{eq:dipout} and \eqref{eq:dipin} for $r>r_d$ and $r<r_d$, the former is used at the outer and the latter at the inner boundary of the $n_d$-th shell.
This matching fixes the proportionality constants in each channel.

An exhaustive account of the matching is given in Ref.~\cite[Sec.~4]{Moroz2005}.
The results are recalled here in the present notation, because the decay rates of Sec.~\ref{sc:decr} rest on them. For example, the radiative decay rate relies heavily
on the knowledge of the expansion coefficient $D_{p\ell m}$ of the physical solution outside the sphere for $r>r_d$.
$D_{p\ell m}$ is the coefficient of the outgoing multipole $\vH_{p\ell m}(k_{N+1},\vvr)$ at the radii $r$ which are larger than both $r_N$ and $r_d$.
For a dipole inside the sphere, $r_d\le r_N$, $D_{p\ell m}$ coincides with the host coefficient of Eq.~\eqref{eq:Efld}, $D_{p\ell m}=B_{p\ell m}(N+1)$.
For a dipole in the host, $r_d>r_N$, the coefficient $B_{p\ell m}(N+1)=\mathbb{T}_{p\ell}\,\mathfrak{e}^{<}_{p\ell m}$ describes only the wave scattered by the sphere.
For $r>r_d$ the outgoing wave \eqref{eq:dipout} of the dipole itself has to be added to it, so that $D_{p\ell m}=\mathfrak{e}^{>}_{p\ell m}+B_{p\ell m}(N+1)$~\cite[Eqs.~(65) and (66)]{Moroz2005}.
Irrespective of the dipole position,
$D_{p\ell m}$, which itself depends on $m$, is an $m$-independent linear combination of the dipole-field expansion coefficients $\mathfrak{e}^{>}_{p\ell m}$ and $\mathfrak{e}^{<}_{p\ell m}$ of Eqs.~\eqref{eq:dipoutcoef} and \eqref{eq:dipincoef}~\cite[Eq.~(67)]{Moroz2005},
\begin{equation}
D_{p\ell m}=P_{p\ell}\,\mathfrak{e}^{>}_{p\ell m}+Q_{p\ell}\,\mathfrak{e}^{<}_{p\ell m}\ .
\label{eq:dcoeff}
\end{equation}
For the dipole within a shell different from the core and from the host, $1<n_d\le N$~\cite[Eq.~(70)]{Moroz2005},
\begin{equation}
P_{p\ell}=\frac{{\cal T}_{11;p\ell}}{{\cal M}_{22;p\ell}{\cal T}_{11;p\ell}-{\cal M}_{12;p\ell}{\cal T}_{21;p\ell}}\ ,\qquad
Q_{p\ell}=\frac{{\cal T}_{21;p\ell}}{{\cal M}_{22;p\ell}{\cal T}_{11;p\ell}-{\cal M}_{12;p\ell}{\cal T}_{21;p\ell}}\ ,
\label{eq:pqshell}
\end{equation}
where all the ordered products \eqref{eq:ordprod} are taken at $n=n_d$.
For the dipole within the sphere core~\cite[Eq.~(71)]{Moroz2005},
\begin{equation}
P_{p\ell}=\frac{1}{{\cal M}_{22;p\ell}(1)}\ ,\qquad Q_{p\ell}=0\ ,
\label{eq:pqcore}
\end{equation}
whereas for the dipole outside the sphere~\cite[Eq.~(72)]{Moroz2005},
\begin{equation}
P_{p\ell}=1\ ,\qquad Q_{p\ell}=\frac{{\cal T}_{21;p\ell}(N+1)}{{\cal T}_{11;p\ell}(N+1)}=\mathbb{T}_{p\ell}\ .
\label{eq:pqhost}
\end{equation}
That the coefficients $P_{p\ell}$ and $Q_{p\ell}$ do not depend on $m$ is a direct consequence of the spherical symmetry of the problem in the absence of the dipole, which implies that neither the forward nor the backward transfer matrices depend on $m$.
In terms of the coefficients \eqref{eq:regout} of the dipole shell, Eqs.~\eqref{eq:pqshell}--\eqref{eq:pqhost} are three special cases of
\begin{equation}
P_{p\ell}=\frac{\mathfrak{a}}{\mathfrak{a}\mathfrak{d}-\mathfrak{b}\mathfrak{c}}\ ,\qquad
Q_{p\ell}=\frac{\mathfrak{b}}{\mathfrak{a}\mathfrak{d}-\mathfrak{b}\mathfrak{c}}\ \cdot
\label{eq:pq}
\end{equation}

A look at Eqs.~\eqref{eq:dipoutcoef} and \eqref{eq:dipincoef} reveals that the dipole-field expansion coefficients $\mathfrak{e}^{>}_{p\ell m}$ and $\mathfrak{e}^{<}_{p\ell m}$ are identical up to an interchange of $j_\ell$ and $h^{(1)}_\ell$.
Consequently, in each of the above particular cases the coefficient $D_{p\ell m}$ can be written in terms of a particular vector multipole \eqref{fvmultip} evaluated at $r=r_d$~\cite[Eqs.~(68) and (69)]{Moroz2005},
\begin{equation}
D_{p\ell m}=4\pi i\,\frac{k_d^3}{\veps_d}\;\vp\cdot\vF^*_{p\ell m}(k_d,\vvr_d)\ ,\qquad
f_{p\ell}=P_{p\ell}\,j_\ell+Q_{p\ell}\,h^{(1)}_\ell\ ,
\label{eq:dcompact}
\end{equation}
where the star has the same meaning as in Eqs.~\eqref{eq:dipoutcoef} and \eqref{eq:dipincoef}.
A comparison of Eq.~\eqref{eq:pq} with Eq.~\eqref{eq:reg} shows that the radial function of this multipole is
\begin{equation}
x f_{p\ell}(x)=P_{p\ell}\,\psi_\ell(x)+Q_{p\ell}\,\zeta_\ell(x)=\frac{u^{\rm reg}_{p\ell}(x)}{\mathfrak{a}\mathfrak{d}-\mathfrak{b}\mathfrak{c}}\ ,\qquad x=k_dr\ .
\label{eq:xf}
\end{equation}
The regular solution in Eq.~\eqref{eq:xf} enters Eq.~\eqref{eq:dcompact} only through its value and its first derivative at the dipole position [cf.\ Eq.~\eqref{fvmultip}], in accordance with reciprocity.

Similarly, for a dipole in the $n_d$-th shell, $n_d>1$, the coefficient of the physical solution in the core can be compactly written as~\cite[Eqs.~(64) and (83)--(85)]{Moroz2005}
\begin{equation}
A_{p\ell m}(1)=\frac{\mathfrak{c}\,\mathfrak{e}^{>}_{p\ell m}+\mathfrak{d}\,\mathfrak{e}^{<}_{p\ell m}}{\mathfrak{a}\mathfrak{d}-\mathfrak{b}\mathfrak{c}}
=4\pi i\,\frac{k_d^3}{\veps_d}\;\vp\cdot{\bf V}^*_{p\ell m}(k_d,\vvr_d)\ ,\qquad
x v_{p\ell}(x)=\frac{u^{\rm out}_{p\ell}(x)}{\mathfrak{a}\mathfrak{d}-\mathfrak{b}\mathfrak{c}}\ ,
\label{eq:acoeff}
\end{equation}
where ${\bf V}_{p\ell m}$ is the vector multipole \eqref{fvmultip} with the radial function $v_{p\ell}$, where $\mathfrak{a},\mathfrak{b},\mathfrak{c},\mathfrak{d}$ and $u^{\rm out}_{p\ell}$ have all been determined in the dipole shell.
The denominator $\mathfrak{a}\mathfrak{d}-\mathfrak{b}\mathfrak{c}$ common to Eqs.~\eqref{eq:pq}--\eqref{eq:acoeff} is the quantity $W_{p\ell}$.
Multiplied by $i$, $W_{p\ell}$ is the Wronskian of the regular and the outgoing solutions with respect to their argument $x=k_dr$, i.e.\ $u^{\rm reg}\,{\rm d}u^{\rm out}/{\rm d}x-u^{\rm out}\,{\rm d}u^{\rm reg}/{\rm d}x=iW_{p\ell}$. The Wronskian with respect to $r$ is given by Eq.~\eqref{eq:W} below.

As it has been announced previously, any given multipole of the physical solution in any shell $n<n_d$ is thus $A_{p\ell m}(1)$ multiple of the regular solution, whereas any given multipole of the physical solution in any shell $n>n_d$ is $D_{p\ell m}$ multiple of the outgoing solution~\cite[Eqs.~(74) and (80)]{Moroz2005},
\begin{equation}
\begin{pmatrix} A_{p\ell m}(n)\\ B_{p\ell m}(n) \end{pmatrix}=
\begin{cases}
A_{p\ell m}(1)\begin{pmatrix} \mathfrak{a}\\ \mathfrak{b} \end{pmatrix}\ , & n<n_d\ ,\\[10pt]
D_{p\ell m}\begin{pmatrix} \mathfrak{c}\\ \mathfrak{d} \end{pmatrix}\ , & n>n_d\ ,
\end{cases}
\label{eq:factor}
\end{equation}
with the coefficients $\mathfrak{a},\mathfrak{b},\mathfrak{c},\mathfrak{d}$ of \eqref{eq:regout} evaluated in the $n$th shell.
Each term $\vF_{p\ell m}$ of the expansion \eqref{eq:Efld} of the physical solution is therefore the vector multipole \eqref{fvmultip} with the radial function $A_{p\ell m}(1)\,u^{\rm reg}_{p\ell}(x)/x$ for $n<n_d$, and with $D_{p\ell m}\,u^{\rm out}_{p\ell}(x)/x$ for $n>n_d$, where $x=k_nr$.
The regular and the outgoing solutions, $u^{\rm reg}_{p\ell}$ and $u^{\rm out}_{p\ell}$, depend neither on $m$ nor on the dipole.
The physical solution does depend on $m$, because a radiating dipole breaks the underlying spherical symmetry of the problem. The dependence of the physical solution
on $m$ is through the coefficients $A_{p\ell m}(1)$ and $D_{p\ell m}$, which contain the position and the orientation of the dipole.
If the polar axis is taken through the dipole and $r_d\ne 0$, a radially oriented dipole excites only the multipoles with $m=0$, and a tangentially oriented dipole only those with $m=\pm1$.

The motivation for expressing
$D_{p\ell m}$ of Eq.~\eqref{eq:dcompact} and
$A_{p\ell m}(1)$ of Eq.~\eqref{eq:acoeff} as a scalar product of
the dipole moment $\vp$ with a generalized multipole is that this enables one to perform summations over $m$ and allows one to arrive at
the Green's dyadic of Sec.~\ref{sc:greendyadic}.

\subsection{Interface responses and chiral shells}
\label{sc:responses}
The matching conditions \eqref{eq:match} express the continuity of the tangential fields at a sharp interface between two local media.
Two further kinds of interface physics act precisely at the high multipole orders that dominate the near field, and they are therefore treated on the same footing.

Consider first a two-dimensional material, such as graphene or a monolayer of a transition-metal dichalcogenide, on the $n$th interface.
Its response is described by averaged transition conditions~\cite{Kuester2003},
\begin{equation}
\hat\ve_r\times\left(\vH_{n+1}-\vH_{n}\right)=\sigma_s\,\langle\vE_t\rangle\ ,\qquad
\vE_{t,n+1}-\vE_{t,n}=-\chi_s\,\nabla_t\langle D_r\rangle\ ,
\label{eq:gstc}
\end{equation}
where the fields are taken on the two opposite sides of the sheet and $\langle\cdot\rangle$ denotes their average.
Here $\sigma_s$ is the in-plane surface conductivity in units of $c/4\pi$, so that graphene at its universal conductivity has $\sigma_s\approx\pi/137$, and the length $\chi_s$ describes the out-of-plane polarization.
A film of thickness $\Delta r$ and permittivity $\veps_f$, which replaces the medium of permittivity $\veps_b$, is to the first order in $\Delta r$ the sheet with $\sigma_s=-ik_0\Delta r\,(\veps_f-\veps_b)$ and $\chi_s=\Delta r\,(1/\veps_b-1/\veps_f)$, where $k_0=\om/c$.
For the conductivity of graphene we use the local random-phase approximation~\cite{Falkovsky2008,Hanson2008}.

At sub-nanometre distances from a metal, the local response of classical electrodynamics is modified by the spill-out (or spill-in) of the conduction electrons, by the nonlocality of its response, and by surface-enhanced Landau damping~\cite{Christensen2014,Tserkezis2016}.
The nonlocal hydrodynamic model accounts for a longitudinal mode in the metal.
Feibelman's $d$-parameters~\cite{Feibelman1982} take a different route: the three surface effects are condensed into mesoscopic boundary conditions imposed on the local, purely transverse fields on the two sides of the interface~\cite{Yang2019Nature,Goncalves2020NC}. The hydrodynamic model is recovered for $d_\parallel=0$ and $d_\perp=-\beta/(\om_{\rm pl}^2-\om^2)^{1/2}$, with $\beta^2=3v_F^2/5$, i.e.\ for a real $d_\perp$ equal to minus the penetration depth of the longitudinal wave~\cite{Christensen2017,Goncalves2020NC}.
The Feibelman conditions read
\begin{equation}
[\![\vE_t]\!]=-d_\perp\,\nabla_t[\![E_\perp]\!]\ ,\qquad
\hat\vn\times[\![\vH]\!]=ik_0\,d_\parallel\,[\![\vD_t]\!]\ ,
\label{eq:feibelman}
\end{equation}
where $\hat\vn$ is the unit normal vector pointing from the metal into the adjacent medium and $[\![\cdot]\!]$ is the value of a field in the adjacent medium minus its value in the metal.
The parameters $d_\perp$ and $d_\parallel$ are the centroids of the induced charge and of the normal derivative of the tangential current, respectively. They are positive for spill-out and negative for spill-in (e.g. gold in the red and near infrared~\cite{Yang2019Nature}).
The sign of the second condition follows from the surface current $\vK=i\om d_\parallel[\![\vP_t]\!]$ implied by the definition of $d_\parallel$~\cite{Yang2019Nature}.
Since the right-hand sides of the conditions \eqref{eq:feibelman} are already of the first order in the $d$-parameters, the fields that enter them may be taken from the local solution, i.e.\ in the zeroth order in the $d$-parameters.
We take them from the fields on the metal side, for which the local solution has $D_\perp$ and $\vE_t$ continuous.
For a homogeneous sphere, this reproduces exactly the mesoscopic Mie coefficients of Gon\c{c}alves \textit{et al.}~\cite[Eqs.~(4a) and (4b)]{Goncalves2020NC}.
With both parameters nonzero, the fields on the two sides of the interface differ already in the first order, and taking the right-hand sides from the fields on the side of the adjacent medium, or from the average of the fields on the two sides, changes the coefficients by terms of the order of $d_\perp d_\parallel\ell(\ell+1)/r_n^2$, i.e.\ in the second order in the $d$-parameters.
In the special case of $d_\parallel=0$, $\vH_t$ is continuous and the jump $[\![E_\perp]\!]$ of the exact fields follows from the tangential derivatives of $\vH_t$ and from the jump of $1/\veps$ alone. Consequently, the conditions \eqref{eq:feibelman} are satisfied exactly and not only to the first order.

For both types of interface response, the TE and TM modes remain separate, and the matching conditions \eqref{eq:match} become
\begin{equation}
\begin{split}
u_{n+1}(\tilde x_n)&=\frac{\tau}{c^{\rm v}_{p,n}}\left[u_n(x_n)+t_{\rm v}\,u_n'(x_n)\right],\\
u_{n+1}'(\tilde x_n)&=\frac{\tau}{c^{\rm d}_{p,n}}\left[u_n'(x_n)-t_{\rm d}\,u_n(x_n)\right],
\end{split}
\label{eq:matchresp}
\end{equation}
with coefficients $t_{\rm v}$, $t_{\rm d}$ and $\tau$ listed in \ref{app:sheets} depending on $p$, $\ell$ and the response.
For a sheet, for instance, the TE modes have $t_{\rm v}=0$, $\tau=1$ and $t_{\rm d}=i\sigma_s\mu_n/\eta_n$, whereas for the TM modes $t_{\rm d}$ grows as $\chi_s\ell(\ell+1)/(k_0r_n^2)$.
Similarly, for a $d$-parameter interface the TE modes can be viewed as those of a sheet with $\sigma_s=ik_0d_\parallel(\veps_{\rm adj}-\veps_{\rm met})$,
where $\veps_{\rm met}$ is the permittivity of the metal and $\veps_{\rm adj}$ is that of the adjacent medium  on the other side of the interface, as in Eq.~\eqref{eq:feibelman}. For the TM modes, $t_{\rm d}$ grows as $d_\perp\ell(\ell+1)/(r_nx_n)$.
Both responses thus become dominant for high $\ell$, i.e. in the near field.

To this end, consider a chiral (Pasteur) shell, with the constitutive relations~\cite{Lindell1994,Beutel2024}
\bg
\vD=\veps\vE+i\kappa\vH,\quad \vB=\mu\vH-i\kappa\vE.
\label{eq:chish}
\eg
Reference~\cite[Eq.~(156)]{Moroz2005} describes optically active shells by the Drude--Born--Fedorov relations instead.
In the chiral  medium the field splits into two Beltrami fields $\vE\pm iZ\vH$, with $Z=\mu/\eta$, which are eigenfunctions of the curl with the wavenumbers $k_\pm=k_0(\eta\pm\kappa)$.
Per multipole, the fields of the two helicities are $\vF_{M\ell m}\pm\vF_{E\ell m}$ of Eq.~\eqref{fvmultip} with the wavenumbers $k_\pm$. The continuity of $\vE_t$ and $\vH_t$ couples them only through the impedance contrast ${\cal Z}=Z_{n+1}/Z_n$.
With the radial functions $u_\pm$ of the two channels and $x_\pm=k_\pm r_n$, the values $u_\pm/x_\pm$ and the derivatives $u'_\pm/x_\pm$, taken as column vectors over the two channels, obey
\begin{equation}
\begin{gathered}
\frac{\tilde u_\pm}{\tilde x_\pm}={\sf C}_{\rm v}\,\frac{u_\pm}{x_\pm}\ ,\qquad \frac{\tilde u'_\pm}{\tilde x_\pm}={\sf C}_{\rm d}\,\frac{u'_\pm}{x_\pm}\ ,\\
{\sf C}_{\rm v}=\frac12\begin{pmatrix}1+{\cal Z}&1-{\cal Z}\\1-{\cal Z}&1+{\cal Z}\end{pmatrix},\qquad
{\sf C}_{\rm d}=\frac12\begin{pmatrix}1+{\cal Z}&{\cal Z}-1\\{\cal Z}-1&1+{\cal Z}\end{pmatrix},
\end{gathered}
\label{eq:matchchiral}
\end{equation}
where the tildes again refer to the outer side of the chiral shell.
Obviously, an interface without impedance contrast, ${\cal Z}=1$, conserves helicity.

\subsection{The Green's dyadic}
\label{sc:greendyadic}
Before treating the full Green's dyadic, let us recapitulate elementary facts from the theory of second-order ordinary differential equations.

\subsubsection{Green's function of a second-order ordinary differential equation}
\label{sc:greent}
Provided that one wants to determine the Green's function $G$ of
\bg
L \psi =0,  \qquad LG = \dt(r_1-r_2),
\lb{lode}
\eg
where $L$ is a second-order differential operator, one looks for $G(r_1,r_2)$ in the form of a product
\bg
G(r_1,r_2) = A\, \vphi(r_<) f(r_>),
\lb{gpf}
\eg
where both $\vphi$ and $f$ solve the first of Eqs.~\eqref{lode},
$r_<$ and $r_>$ are the smaller and the larger of $r_1$ and $r_2$, and a constant $A$ to be determined. Here $\vphi$ is taken as the regular solution and $f$ is taken as the irregular solution that is outgoing at infinity. The latter makes $G$ to satisfy
the outgoing, or radiating, boundary condition at the spatial infinity. Such a $G$ is sometimes called the scattering Green's function. Other boundary conditions on $G$ are possible and occasionally used.

Assuming that $L$ operates on the variable $r_1$ in \eqref{gpf}, one has obviously $LG=0$ whenever $r_1\ne r_2$. For $r_1= r_2$ there is a discontinuity of the first derivative, because
\bg
\fr{{\rm d}}{{\rm d}r_1} \, G(r_1,r_2) = A \times \left\{
\ba{cc}
\vphi'(r_<) f(r_>), & r_1<r_2
\\
\vphi(r_<) f'(r_>), & r_1>r_2.
\ea
\right.
\lb{gpfd}
\eg
The discontinuity is thus
\bg
\left(\lim_{r_1\downarrow r_2}-\lim_{r_1\uparrow r_2}\right) \fr{{\rm d}}{{\rm d}r_1} \, G(r_1,r_2)=A W_r(\vphi,f).
\lb{gpfj}
\eg
Here $W_r(\vphi,f)=\vphi\,{\rm d}f/{\rm d}r-f\,{\rm d}\vphi/{\rm d}r$, taken at $r_1=r_2$, is the Wronskian of $\vphi$ and $f$ with respect to $r$; the primes in Eq.~\eqref{gpfd} denote the same derivatives.
Provided that the leading term of $L$ in \eqref{lode} is $-{\rm d}^2/{\rm d}r_1^2$, one can arrange for a unit step discontinuity of $-{\rm d}G(r_1,r_2)/{\rm d}r_1$ at $r_1= r_2$ by taking $A= 1/W_r(f,\vphi)$, i.e.\ by forming the ratio
\bg
G(r_1,r_2) = \fr{\vphi(r_<) f(r_>)}{W_r(f,\vphi)}\cdot
\lb{gpff}
\eg
Note in passing $W_r(f,\vphi)$ in the denominator here and not $W_r(\vphi,f)$ of the previous Eq.~\eqref{gpfj}.
The order of the two solutions in the Wronskian matters, $W_r(f,\vphi)= - W_r(\vphi,f)$, and it is $W_r(f,\vphi)$ that defines the Jost function of potential scattering~\cite[Sec.~12.1.2, Eq.~(12.28)]{Newton1982}.

An application of $L$ on $G$ then generates the required $\dt(r_1-r_2)$ in \eqref{lode}. Provided that the sole derivative term in $L$ is $\sim {\rm d}^2/{\rm d}r_1^2$
(i.e.\ the first derivative term is absent as in the Riccati--Bessel equation, and $L=-{\rm d}^2/{\rm d}r_1^2 + V(r_1)$, where $V$ is an arbitrary ``potential'' function), $W_r(f,\vphi)$ does not depend on $r$. Indeed,
\bg
\fr{{\rm d}}{{\rm d}r} \, W_r(f,\vphi)=f\vphi''-f''\vphi\equiv 0.
\lb{Wcnst}
\eg
The above elementary construction will be employed in the following to determine the Green's dyadic.

\subsubsection{The dyadic of the multilayered sphere}
\label{sc:green}
All the quantities considered in this paper follow from the Green's dyadic of the multilayered sphere~\cite{Li1994,Dung2000,Moroz2005}.
The Green's dyadic $\GF(\vvr,\vvr')$ is defined without reference to any dipole.
It is the solution of the differential equation
in independent variable $\vvr$,
\begin{equation}
\mbox{\boldmath $\nabla$}\times\left[\mbox{\boldmath $\nabla$}\times\GF(\vvr,\vvr')\right]-k_n^2\,\GF(\vvr,\vvr')=\I\,\delta(\vvr-\vvr')\ ,
\label{eq:dyadic}
\end{equation}
where $\I$ is the unit dyadic, the derivatives act on $\vvr$, $n$ is the shell that contains $\vvr$, and $k_n$ is constant within any shell.
The Dirac delta function in Eq.~\eqref{eq:dyadic} is located at the coinciding arguments, wherever they are.
In what follows, the second argument $\vvr'$ is called the source point, and the shell that contains it is denoted by $n'$.
As a function of $\vvr$, $\GF$ is subject to the same conditions as the electric field of a physical solution.
Its tangential components and those of $\mu_n^{-1}\mbox{\boldmath $\nabla$}\times\GF$ are continuous at each interface. It is regular at the sphere origin if $r'\ne 0$, and satisfies the radiation condition at the spatial infinity.

In analogy to \eqref{gpf}, $\GF(\vvr,\vvr')$
is sought in the source-free region $\vvr\ne \vvr'$ in the form of a transverse multipole expansion
\begin{equation}
\GF(\vvr,\vvr')=\sum_{p\ell m}\frac{ik_{n'}}{W_{p\ell}}\times
\begin{cases}
{\bf U}^{\rm reg}_{p\ell m}(\vvr)\otimes {\bf U}^{{\rm out}*}_{p\ell m}(\vvr')\ , & r<r'\ ,\\[4pt]
{\bf U}^{\rm out}_{p\ell m}(\vvr)\otimes {\bf U}^{{\rm reg}*}_{p\ell m}(\vvr')\ , & r>r'\ ,
\end{cases}
\label{eq:dyadicexp}
\end{equation}
where ${\bf U}^{\rm reg}_{p\ell m}(\vvr)$ and ${\bf U}^{\rm out}_{p\ell m}(\vvr)$ denote the transverse vector multipoles \eqref{fvmultip} (in the sense $\vnab\cdot\vF\equiv 0$) with the radial functions $u^{\rm reg}_{p\ell}(x)/x$ and $u^{\rm out}_{p\ell}(x)/x$, where $x=k_nr$, of the shell $n$ that contains $\vvr$.
The product of two vectors in \eqref{eq:dyadicexp} is their dyadic, or tensor, product, the star has the same meaning as in Eqs.~\eqref{eq:dipoutcoef} and \eqref{eq:dipincoef}, and $W_{p\ell}$ is that of the shell $n'$ of the source point (Sec.~\ref{sc:bc}).

The sought $\GF(\vvr,\vvr')$ of Eq.~\eqref{eq:dyadicexp} has to generate
the physical solution of Sec.~\ref{sc:bc} for a dipole source  at $\vvr_d=\vvr'$ and $n_d=n'$ with the dipole moment $\vp$ by the  product
\begin{equation}
\vE(\vvr)=4\pi k_0^2\,\mu_{n'}\,\GF(\vvr,\vvr')\cdot\vp\, .
\label{eq:dyadicfield}
\end{equation}
The prefactors on the rhs of Eqs.~\eqref{eq:dyadicfield} and \eqref{eq:dyadicexp} combine into that of Eqs.~\eqref{eq:dipoutcoef} and \eqref{eq:dipincoef}, $4\pi k_0^2\mu_{n'}\,ik_{n'}=4\pi ik_{n'}^3/\veps_{n'}$, where $k_0=\om/c$.
For $\vvr$ in the shell $n'$ of the source point, the physical solution is the $A_{p\ell m}(1)$ multiple of the regular solution for $r<r'$, and the $D_{p\ell m}$ multiple of the outgoing solution for $r>r'$~\cite[Eqs.~(53) and (54)]{Moroz2005}. Expansion coefficients of $\vE$ in any shell can be then expressed in terms of $A_{p\ell m}(1)$ and $D_{p\ell m}$ by Eq.~\eqref{eq:factor}.
It comes in handy here that the coefficients
$A_{p\ell m}(1)$ and $D_{p\ell m}$ can be expressed by Eqs.~\eqref{eq:dcompact} and \eqref{eq:acoeff} as a scalar product of $\vp$ with a corresponding vector multipole. The latter makes it easy to identify the required multipoles of
$\GF$ on the rhs of Eq.~\eqref{eq:dyadicfield}.
The consistency between
the rhs and lhs of \eqref{eq:dyadicfield} enables one to determine  ${\bf U}^{\rm reg}_{p\ell m}(\vvr)$ and ${\bf U}^{\rm out}_{p\ell m}(\vvr)$ in \eqref{eq:dyadicexp}, and thereby to determine the transverse multipole expansion \eqref{eq:dyadicexp}.

Eq.~\eqref{eq:dyadicexp} can be expanded in terms of the vector spherical harmonics \eqref{eq:Ymoe},
\begin{equation}
\begin{split}
\GF(\vvr,\vvr')={}&\frac{k_{n'}}{k_n}\,\frac{1}{rr'}\sum_{\ell m}\bigg\{
G_{M\ell}\,\vY^{(m)}_{\ell m}\otimes\vY^{(m)*}_{\ell m}\\
&+\frac{1}{k_nk_{n'}}\bigg[\frac{\ell(\ell+1)}{rr'}\,G_{E\ell}\,\vY^{(o)}_{\ell m}\otimes\vY^{(o)*}_{\ell m}
+
\frac{\partial^2G_{E\ell}}{\partial r_<\,\partial r_>}\,\vY^{(e)}_{\ell m}\otimes \vY^{(e)*}_{\ell m}
\\
&+\sqrt{\ell(\ell+1)}\left(\frac{1}{r}\frac{\partial G_{E\ell}}{\partial r'}\,\vY^{(o)}_{\ell m}\otimes\vY^{(e)*}_{\ell m}
+\frac{1}{r'}\frac{\partial G_{E\ell}}{\partial r}\,\vY^{(e)}_{\ell m}\otimes\vY^{(o)*}_{\ell m}\right)\bigg]\bigg\}\ ,
\end{split}
\label{eq:dyadicg}
\end{equation}
where $r_<$ and $r_>$ are the smaller and the larger of $r$ and $r'$,
in each product the first vector spherical harmonic is taken in the direction of $\vvr$ and the second one in the direction of $\vvr'$, and
the respective wavenumbers $k_n$ and $k_{n'}$ correspond to the shells where $r$ and $r'$ are located. In particular, $k_{n'}/k_n$ is equal to unity for $\vvr$ in the shell of the source point.
The terms involving various $G_{p\ell}$ stand for the product of Bessel function
and their derivatives arising by rearranging different terms in expansion~\eqref{eq:dyadicexp},
\bea
G_{p\ell}(r,r') &=& \frac{u^{\rm reg}_{p\ell}(r_<)\,u^{\rm out}_{p\ell}(r_>)}{W_r(u^{\rm out}_{p\ell},u^{\rm reg}_{p\ell})}\ ,
\nn
\\
\frac{\partial^2 G_{E\ell}}{\partial r_<\,\partial r_>} &=&
\frac{1}{W_r}\,\frac{{\rm d}u^{\rm reg}_{E\ell}(r_<)}{{\rm d}r_<}\,\frac{{\rm d}u^{\rm out}_{E\ell}(r_>)}{{\rm d}r_>},
\nn\\
\frac{\partial G_{E\ell}}{\partial r'}&=&\frac{1}{W_r}\times
\begin{cases}
u^{\rm reg}_{E\ell}(r)\,{\rm d}u^{\rm out}_{E\ell}(r')/{\rm d}r'\ , & r<r'\ ,\\[4pt]
u^{\rm out}_{E\ell}(r)\,{\rm d}u^{\rm reg}_{E\ell}(r')/{\rm d}r'\ , & r>r'\ ,
\end{cases}
\label{eq:g2}
\eea
where $\partial G_{E\ell}/\partial r$ follows on the interchange of $r$ and $r'$ everywhere on the right-hand side of the last equation, the two conditions included.
Importantly, the terms on the last three lines of \eqref{eq:g2} involving derivatives were not obtained as derivatives of Greens function.
It is crucial to remember that they instead have arisen by rearranging different terms in expansion~\eqref{eq:dyadicexp}, where the regular solution $u^{\rm reg}_{E\ell}$ is taken at the smaller and the outgoing solution $u^{\rm out}_{E\ell}$ at the larger of the two radii $r$ and $r'$.
Here $u^{\rm reg}_{p\ell}(r_<)$ and $u^{\rm out}_{p\ell}(r_>)$,
determined from Eq.~\eqref{eq:dyadicfield}, stand for the regular and the outgoing solutions \eqref{eq:reg}-\eqref{eq:out} of Sec.~\ref{sc:bc} at the arguments $k_nr_<$ and $k_nr_>$, each with the wavenumber $k_n$ and the coefficients \eqref{eq:regout} of the shell that contains the respective radius.
The term $G_{p\ell}$ in \eqref{eq:g2} thus represents the channel Green function having the form fully compliant with Eq.~\eqref{gpff} with $r_1=r$, $r_2=r'$, $\vphi=u^{\rm reg}_{p\ell}$ and $f=u^{\rm out}_{p\ell}$.
The TE channels enter through $G_{M\ell}$, and the TM channels through $G_{E\ell}$'s, which give the tangential components.
The denominator of Eq.~\eqref{eq:g2} is the Wronskian of the two solutions, taken in the shell $n'$ of the source point.
The derivatives in the Wronskian are taken with respect to the radial coordinate $r$, i.e.\ with respect to the same independent variable as in the defining equation \eqref{eq:dyadic}, and not
with respect to the argument $x=k_nr$ of any given shell. This makes it straightforward to determine the required
 unit step discontinuity of the first derivatives at $r=r'$.

As a consistency check, in a homogeneous medium Eq.~\eqref{eq:g2} reduces
for the wavenumber $k$ to $G_{p\ell}(r,r')=ik\,rr'\,j_\ell(kr_<)\,h^{(1)}_\ell(kr_>)$, the familiar radial Green's function of the Helmholtz equation.

With $\psi_\ell\zeta_\ell'-\psi_\ell'\zeta_\ell=i$, where the primes denote the derivatives of the Riccati--Bessel functions with respect to their argument, one finds in the $n$th shell
\begin{equation}
W_r(u^{\rm out},u^{\rm reg})=-i\,k_n\,(\mathfrak{a}\,\mathfrak{d}-\mathfrak{b}\,\mathfrak{c})\equiv - i\,k_n\,W_{p\ell}\ .
\label{eq:W}
\end{equation}
The Wronskian does not depend on $r$ within a shell, in which the radial equation has no first-derivative term [Eq.~\eqref{Wcnst}].
Equation~\eqref{Wcnst} does not hold across an interface, because, unlike in potential scattering, $u$ and ${\rm d}u/{\rm d}r$ are not continuous there.
According to the electromagnetic matching conditions \eqref{eq:match}, the values of $u$ on the inner and the outer side of the $n$th interface differ by the factor $c^{\rm v}_{p,n}$, and those of ${\rm d}u/{\rm d}r=k_n\,{\rm d}u/{\rm d}x$ by the factor $\tilde\eta_nc^{\rm d}_{p,n}$.
Since $c^{\rm v}_{p,n}c^{\rm d}_{p,n}=\tilde\eta_n\tilde\mu_n$ for either polarization, the Wronskian \eqref{eq:W} of the $n$th shell is $\tilde\eta_n^2\tilde\mu_n$ times that of the $(n+1)$th shell.
Hence it is $W_r(u^{\rm out},u^{\rm reg})/(k_n^2\mu_n)$ and $W_{p\ell}/(k_n\mu_n)$ which are constant everywhere and not the Wronskian itself. For comparison,
the wave function and its derivative in the potential scattering are continuous, even if the potential has a jump, and the Wronskian is there constant everywhere.

According to Eq.~\eqref{eq:regout}, $W_{p\ell}={\cal M}_{22;p\ell}(1)$ for a source point in the core and $W_{p\ell}={\cal T}_{11;p\ell}(N+1)$ for a source point in the host.
The partial Green's function \eqref{eq:g2} is therefore unambiguous for any two prescribed radii $r$ and $r'$. The total decay rates \eqref{eq:total} and the frequency shifts \eqref{eq:shift} of Sec.~\ref{sc:decr} contain the ratio of the product $u^{\rm reg}_{p\ell}u^{\rm out}_{p\ell}$ to the quantity $W_{p\ell}$ of Eq.~\eqref{eq:W}.
According to Eqs.~\eqref{eq:g2} and \eqref{eq:W}, this ratio is the partial Green's function multiplied by $-ik_{n'}$,
\begin{equation}
\frac{u^{\rm reg}_{p\ell}(r_<)\,u^{\rm out}_{p\ell}(r_>)}{W_{p\ell}}=-ik_{n'}\,G_{p\ell}(r,r')\ .
\label{eq:g2x}
\end{equation}
With Eq.~\eqref{eq:g2x}, Eq.~\eqref{eq:dyadicexp} takes the form \eqref{eq:dyadicg}.

Since $W_{p\ell}/(k_n\mu_n)$ is the same constant in all the shells (see below Eq.~\eqref{eq:W}), the prefactor $ik_{n'}/W_{p\ell}$ of Eq.~\eqref{eq:dyadicexp} depends on the shell $n'$ of the source point $\vvr'$ only through the factor $1/\mu_{n'}$.
The interchange of $\vvr$ and $\vvr'$ in Eq.~\eqref{eq:dyadicexp} therefore amounts to the transposition of the dyadic and to the replacement of $1/\mu_{n'}$ by $1/\mu_n$. This is the reciprocity relation
\begin{equation}
\mu(\vvr')\,\GF(\vvr,\vvr')=\mu(\vvr)\,\GF(\vvr',\vvr)^{\rm T}\ ,
\label{eq:recip}
\end{equation}
where ${\rm T}$ denotes the transposition and $\mu(\vvr)$ the permeability of the shell that contains $\vvr$.
Alternatively, for $r$ and $r'$ in the same shell, Eq.~\eqref{eq:recip} follows from the fact that Eq.~\eqref{eq:dyadicg} does not change when $r$ and $r'$ are interchanged together with the two vector spherical harmonics of each product.

For two different points in the same shell, Eq.~\eqref{eq:g2x} contains the free-space part $\psi_\ell(kr_<)\zeta_\ell(kr_>)$, which is summed in closed form, and a scattered part.
At coinciding points, $r=r'=r_d$, and for a lossless shell of the source (real $k_{n'}$), Eq.~\eqref{eq:g2x} gives $\Im G_{p\ell}=\Re\,[u^{\rm reg}_{p\ell}u^{\rm out}_{p\ell}/W_{p\ell}]/k_{n'}$ and $\Re G_{p\ell}=-\Im\,[u^{\rm reg}_{p\ell}u^{\rm out}_{p\ell}/W_{p\ell}]/k_{n'}$.
The imaginary part of the partial Green's function \eqref{eq:g2} thus yields the total decay rate (Sec.~\ref{sc:decr}), and the real part of its scattered part the frequency shift (Sec.~\ref{sc:shiftobs}).

At imaginary frequency, $\om=i\xi$, which enters the dispersion forces of Sec.~\ref{sc:casimir}, the wavenumbers become $k_n=i\xi\eta_n(i\xi)/c$, where $\eta_n(i\xi)$ is real and positive for passive media. The regular and the outgoing solutions then grow and decay as $e^{\pm\xi\eta_nr/c}$.

Unlike the scalar case \eqref{sgfex}, the multipole expansion~\eqref{eq:dyadicexp} does not fully determine $\GF$. Indeed, applied to the transverse multipole expansion \eqref{eq:dyadicg}, the vector Helmholtz operator of Eq.~\eqref{eq:dyadic} generates the tangential TE and TM parts of the multipole expansion of
\bg
\I\,\delta(\vvr-\vvr')= \fr{\delta(r-r')}{r'^{2}}\, \sum_{\ell m} \left(\vY^{(m)}_{\ell m}\otimes\vY^{(m)*}_{\ell m}+\vY^{(e)}_{\ell m}\otimes\vY^{(e)*}_{\ell m}+\vY^{(o)}_{\ell m}\otimes\vY^{(o)*}_{\ell m}\right),
\lb{dtexp}
\eg
in Eq.~\eqref{eq:dyadic}, but not its radial part $\sim \vY^{(o)}_{\ell m}\otimes\vY^{(o)*}_{\ell m}$ (\ref{app:vHontme}).
Here, Eq.~\eqref{dtexp} is a direct consequence of the completeness of the vector spherical harmonics.
Let us denote by $\GM$ the transverse multipole expansion~\eqref{eq:dyadicexp},~\eqref{eq:dyadicg}.
In order to overcome the above deficiency, the complete dyadic $\GF$ solving Eq.~\eqref{eq:dyadic} everywhere is given as the sum of $\GM$ and an additional term
\bea
\GF &=& \GM - \fr{\delta(\vvr-\vvr')}{k_{n'}^2}\, \hat\ve_r\otimes\hat\ve_r
\nn\\
&=& \GM
- \frac{\delta(r-r')}{ (k_{n'}r')^2}\sum_{\ell=0}^{\infty}\sum_{m=-\ell}^{\ell}\vY^{(o)}_{\ell m}\otimes\vY^{(o)*}_{\ell m}\ .
\label{eq:extraterm}
\eea
The additional term is also required for $\GF$ to satisfy the divergence condition
\begin{equation}
\vnab\cdot [k_n^2 \GF(\vvr,\vvr')] = - \nabla\delta(\mathbf{r}-\mathbf{r}'),
\label{eq:divergence}
\end{equation}
which results on applying $\vnab\cdot$ to both sides of Eq.~\eqref{eq:dyadic} within any given shell (\ref{app:div}).
Identity \eqref{eq:divergence} tells us that the longitudinal response in an inhomogeneous dielectric is coupled to the spatial variation of $k_n$.

Because the additional term in~\eqref{eq:extraterm} vanishes for $\vvr\ne\vvr'$, it obviously does not enter any of the quantities considered below which involve the dyadic at two {\em different} points.
At coinciding points, $\vvr=\vvr'$, the additional term in~\eqref{eq:extraterm} is formally a part of $\GF$, yet, for a lossless shell of the source (real $k_{n'}$), the additional term is {\em real} and does not contribute to the imaginary part of $\GF$, which yields the total decay rate [Eq.~\eqref{eq:total}].
The free-space dyadic $\GG$ of Eq.~\eqref{eq:realG} with $k=k_{n'}$ contains the same term (\ref{app:delta}).
The additional term therefore cancels in the scattered part $\GF-\GG$, from which the frequency shift [Eq.~\eqref{eq:shift}] and the Casimir--Polder potential [Eq.~\eqref{eq:CP}] follow.

The multipole expansion in the special case of $r=r'$
is examined in \ref{app:rrprime}. It is shown there (\ref{app:rr}) that the individual terms of the 3rd line of Eq.~\eqref{eq:dyadicg} are discontinuous at $r=r'$, whereas the sum over $\ell$, i.e.\ the dyadic $\GF$, is nonetheless continuous at $r\to r'$ for any two different directions of $\vvr$ and $\vvr'$.

The radial part of $\I\,\delta(\vvr-\vvr')$ in Eq.~\eqref{eq:dyadic} originates when the vector Helmholtz operator of Eq.~\eqref{eq:dyadic} is applied to the additional term of \eqref{eq:extraterm} (\ref{app:delta}).
For $r\ne r'$, the longitudinal part $\GL$, and with it the $1/R^3$ singularity of the dyadic for $R=|\vvr-\vvr'|\to 0$, is contained in the TM terms of the transverse multipole expansion \eqref{eq:dyadicexp}. The additional term in \eqref{eq:extraterm} is the part of $\GL$ proportional to $\delta(\vvr-\vvr')$ (\ref{app:sing}).
An important point to remember here is that ``longitudinal" $\vY^{(o)}_{\ell m}$ in the vector multipole $\vF_{E\ell m}$ in \eqref{fvmultip} is a part of a transverse multipole of a source free region.

\section{Decay rates and related observables}
\label{sc:decr}
Let the dipole at distance $r_d$ from the centre be in the $n_d$-th shell, which is assumed to be lossless ($\Im\veps_d=\Im\mu_d=0$), and let $x_d=k_dr_d$, $k_d = 2\pi\eta_d/\ld$.
The radial (perpendicular, $\perp$) orientation couples to one polarization only, $p=E$ for an ED and $p=M$ for an MD; the tangential (parallel, $\parallel$) orientation couples to both.
We write the results for a dipole of type $p$ and denote by $\bar p$ the other polarization ($\bar E=M$, $\bar M=E$).
The magnetic moment of an MD is taken as the dual of the electric moment, i.e.\ it enters Maxwell's equations as a magnetic current, so that the MD results follow from the ED ones by duality (see Sec.~\ref{sc:norm} for a current-loop moment).
Local-field corrections for an emitter embedded in a dielectric~\cite{Rikken1995} are not included.
Primes on $u$, ${\cal F}$ and ${\cal D}$ denote derivatives with respect to $x_d$.

\subsection{Radiative and nonradiative decay rates}
The radiative rate can be determined from the power that the dipole radiates to spatial infinity~\cite{Ruppin1982,Chew1987,Chew1988}.
The nonradiative rate is determined from that part of the power radiated by the dipole which is dissipated in the lossy shells~\cite{Ruppin1982}.
The radiative and nonradiative decay rates for a multilayered sphere, normalized to the radiative decay rate in an infinite homogeneous medium, $\Gm_{\rm rad;0}$, are~\cite[Eqs.~(124), (126), (129), (132) and (133)]{Moroz2005}
\begin{equation}
\begin{split}
\dfrac{\Gm^{\perp}_{\rm rad}}{\Gm_{\rm rad;0}}
& = \dfrac{3}{2 x_d^4} {\cal N}_{\rm rad} \sum_{\ell=1}^{\infty}\ell(\ell+1)(2\ell+1) \left| {\cal F}_{p\ell}(x_d) \right|^2 \ , \\
\dfrac{\Gm^{\parallel}_{\rm rad}}{\Gm_{\rm rad;0}}
& = \dfrac{3}{4 x_d^2} {\cal N}_{\rm rad} \sum_{\ell=1}^{\infty}(2\ell+1) \left[ \left| {\cal F}_{\bar p\ell}(x_d) \right|^2 + \left| {\cal F}^{\;\prime}_{p\ell}(x_d) \right|^2 \right] \ , \\
\dfrac{\Gm^{\perp}_{\rm nrad}}{\Gm_{\rm rad;0}}
& = \dfrac{3k^3_d}{2x_d^4} {\cal N}_{\rm nrad} \sum_{a} \sum_{\ell=1}^{\infty} \ell(\ell+1)(2\ell+1)\, \Pi_{p\ell;a} \left| {\cal D}_{p\ell;a}(x_d) \right|^2 \ , \\
\dfrac{\Gm^{\parallel}_{\rm nrad}}{\Gm_{\rm rad;0}}
& = \dfrac{3k^3_d}{4x_d^2} {\cal N}_{\rm nrad} \sum_{a} \sum_{\ell=1}^{\infty} (2\ell+1) \left[ \Pi_{\bar p\ell;a} \left| {\cal D}_{\bar p\ell;a}(x_d) \right|^2 + \Pi_{p\ell;a} \left| {\cal D}^{\prime}_{p\ell;a}(x_d) \right|^2 \right] \ ,
\end{split}
\label{eq:decay}
\end{equation}
where the sums over $a$ run over all lossy shells ($\Im\veps_a>0$ or $\Im\mu_a>0$).

The power radiated to spatial infinity is carried by the outgoing waves of the physical solution in the host and is determined by the coefficients $D_{p\ell m}$ of Eq.~\eqref{eq:dcoeff}.
Upon summing $|D_{p\ell m}|^2$ over $m$, only the radial function \eqref{eq:xf} of the vector multipole of Eq.~\eqref{eq:dcompact} remains, evaluated at the dipole position,
\begin{equation}
{\cal F}_{p\ell}(x_d)=P_{p\ell}\,\psi_\ell(x_d)+Q_{p\ell}\,\zeta_\ell(x_d)=\frac{u^{\rm reg}_{p\ell}(x_d)}{W_{p\ell}}=\frac{\mathfrak{a}\psi_\ell(x_d)+\mathfrak{b}\zeta_\ell(x_d)}{\mathfrak{a}\mathfrak{d}-\mathfrak{b}\mathfrak{c}}\ ,
\label{eq:F}
\end{equation}
with $P_{p\ell}$ and $Q_{p\ell}$ of Eqs.~\eqref{eq:pqshell}--\eqref{eq:pqhost}, and with $\mathfrak{a},\mathfrak{b},\mathfrak{c},\mathfrak{d}$ of the dipole shell.
For example, ${\cal F}_{p\ell}=\psi_\ell(x_d)/{\cal M}_{22;p\ell}(1)$ for $n_d=1$ and ${\cal F}_{p\ell}=\psi_\ell(x_d)+\mathbb{T}_{p\ell}\zeta_\ell(x_d)$ for $n_d=N+1$.
In what follows, ${\cal F}_{p\ell}$ is called the radiated amplitude. ${\cal F}_{p\ell}$ is essentially the coefficient $D_{p\ell m}$ of the outgoing wave of the physical solution in the host stripped of the dipole moment and of the vector spherical harmonic.

Determining the dissipated power requires the physical solution within the lossy shells.
According to Eq.~\eqref{eq:factor}, in a lossy shell $a$ each multipole of the physical solution is the $A_{p\ell m}(1)$ multiple of the regular solution if $n_a<n_d$, and the $D_{p\ell m}$ multiple of the outgoing solution if $n_a>n_d$.
The dipole enters only through these two coefficients.
According to Eqs.~\eqref{eq:acoeff} and \eqref{eq:dcompact}, each of them is determined by the projection of the dipole moment $\vp$ on a vector multipole evaluated at the dipole position~\cite[Eqs.~(113) and (114)]{Moroz2005}.
This vector multipole is ${\bf V}_{p\ell m}$ in the former and $\vF_{p\ell m}$ in the latter case.
Upon summing $|A_{p\ell m}(1)|^2$ or $|D_{p\ell m}|^2$ over $m$, only the radial function of the respective vector multipole remains, i.e.\ $v_{p\ell}$ of Eq.~\eqref{eq:acoeff} or $f_{p\ell}$ of Eq.~\eqref{eq:dcompact}, evaluated at the dipole position~\cite[Eq.~(120)]{Moroz2005}.
In the same manner as ${\cal F}_{p\ell}$ has been defined by Eq.~\eqref{eq:F} for the radiated power, this radial function multiplied by its argument defines, for the power dissipated in the lossy shell $a$,
\begin{equation}
{\cal D}_{p\ell;a}(x_d)=\begin{cases} x_d\,v_{p\ell}(x_d)=u^{\rm out}_{p\ell}(x_d)/W_{p\ell}\ , & n_a<n_d\ ,\\ x_d\,f_{p\ell}(x_d)=u^{\rm reg}_{p\ell}(x_d)/W_{p\ell}={\cal F}_{p\ell}(x_d)\ , & n_a>n_d\ ,\end{cases}
\label{eq:D}
\end{equation}
with $u^{\rm out}_{p\ell}$, $u^{\rm reg}_{p\ell}$ and $W_{p\ell}$ of the dipole shell.
${\cal D}_{p\ell;a}$ is essentially the coefficient of the physical solution in the lossy shell $a$, i.e.\ $A_{p\ell m}(1)$ for $n_a<n_d$ and $D_{p\ell m}$ for $n_a>n_d$, stripped of the dipole moment and of the vector spherical harmonic.
The lossy shell $a$ enters Eq.~\eqref{eq:D} only through the sign of $n_a-n_d$.
The function ${\cal D}_{p\ell;a}(x_d)$ is thus one function of $x_d$ for all lossy shells closer to the centre than the dipole shell ($n_a<n_d$), and another function of $x_d$ for all lossy shells farther from the centre ($n_a>n_d$).

The radial dependence of the physical solution within the lossy shell $a$ is that of the regular ($n_a<n_d$) or of the outgoing ($n_a>n_d$) solution. The coefficients \eqref{eq:regout} of the respective solution in the shell $a$ are denoted by
\begin{equation}
\big({\cal X},{\cal Y}\big)_{p\ell;a}=\begin{cases} (1,0)\ , & n_a=1\ ,\\ \big({\cal T}_{11;p\ell}(n_a),{\cal T}_{21;p\ell}(n_a)\big)\ , & 1<n_a<n_d\ ,\\ \big({\cal M}_{12;p\ell}(n_a),{\cal M}_{22;p\ell}(n_a)\big)\ , & n_a>n_d\ ,\end{cases}
\label{eq:AB}
\end{equation}
so that each multipole of the physical solution in the shell $a$ is proportional to ${\cal X}_{p\ell;a}\psi_\ell(k_ar)+{\cal Y}_{p\ell;a}\zeta_\ell(k_ar)$~\cite[Eqs.~(76), (78) and (82)]{Moroz2005}.
The dependence of the dissipated power on the dipole position is thus contained in ${\cal D}_{p\ell;a}(x_d)$ and in its derivative.
The radial function ${\cal X}_{p\ell;a}\psi_\ell(k_ar)+{\cal Y}_{p\ell;a}\zeta_\ell(k_ar)$, in turn, does not depend on the dipole position~\cite[Eq.~(75)]{Moroz2005}.
(For a dipole in the host, $n_d=N+1$, Eqs.~\eqref{eq:D} and \eqref{eq:AB} are equivalent to ${\cal X}={\cal M}_{11}(n_a)+{\cal M}_{12}(n_a)\mathbb{T}$, ${\cal Y}={\cal M}_{21}(n_a)+{\cal M}_{22}(n_a)\mathbb{T}$, ${\cal D}=\zeta_\ell(x_d)$, which is the form of Eqs.~(79) and (120) of Ref.~\cite{Moroz2005}.)
The loss in shell $a$ is electric, $\Im(\veps_a)|\vE|^2$, and magnetic, $\Im(\mu_a)|\vH|^2$; since $\vH$ of polarization $p$ has the radial form of polarization $\bar p$ and the magnitude $|\eta_a/\mu_a|$ [Eq.~\eqref{eq:Hfld}],
\begin{equation}
\Pi_{p\ell;a}=\Im(\veps_a)\, {\cal I}_{p\ell;a}+\Im(\mu_a)\left|\frac{\veps_a}{\mu_a}\right| \tilde{\cal I}_{\bar p\ell;a}\ ,
\label{eq:Pi}
\end{equation}
with the volume integrals~\cite[Eq.~(116)]{Moroz2005}
\begin{equation}
    \begin{split}
        {\cal I}_{M\ell;a} = & \dfrac{1}{|k_a|^2} \int_a \left| {\cal X}_{M\ell;a} \psi_\ell(k_a r) + {\cal Y}_{M\ell;a} \zeta_\ell(k_a r)  \right|^2 {\rm d}r \ , \\
        {\cal I}_{E\ell;a} = & \dfrac{\ell(\ell+1)}{|k_a|^4} \int_a \left| {\cal X}_{E\ell;a} \psi_\ell(k_a r) + {\cal Y}_{E\ell;a} \zeta_\ell(k_a r)  \right|^2 \dfrac{{\rm d}r}{r^2} \\
        & + \dfrac{1}{|k_a|^2} \int_a \left| {\cal X}_{E\ell;a} \psi^{\prime}_{\ell}(k_a r) + {\cal Y}_{E\ell;a} \zeta^{\prime}_{\ell}(k_a r) \right|^2 {\rm d}r \ .
    \end{split}
    \label{eq:Iabs}
\end{equation}
Here $\tilde{\cal I}_{\bar p\ell;a}$ in the magnetic term of Eq.~\eqref{eq:Pi} denotes the integral \eqref{eq:Iabs} of the polarization $\bar p$ taken with the coefficients $({\cal X},{\cal Y})_{p\ell;a}$ of the polarization $p$.
The tilde has the same meaning as in Eq.~\eqref{fvmultipr}, where $\tilde\vF_{\bar p\ell m}$ is the multipole of the polarization $\bar p$ with the radial function of $\vF_{p\ell m}$.
The electric-loss weight is $\Im(\veps_a)$, not $\Im(\eta_a^2)=\Im(\veps_a\mu_a)$; the two differ by $\mu_a$ for a lossy shell with real $\mu_a\neq1$.
According to Eq.~\eqref{eq:AB}, the coefficients ${\cal X}_{p\ell;a}$ and ${\cal Y}_{p\ell;a}$ do not depend on the dipole radius $r_d$.
These coefficients depend only on whether the dipole shell lies closer to the centre than the lossy shell $a$ ($n_d<n_a$) or farther from the centre ($n_d>n_a$).
For any set of dipole positions on one side of the lossy shell $a$, the integrals ${\cal I}_{p\ell;a}$ of Eq.~\eqref{eq:Iabs} remain therefore the same and need to be computed only once.

\subsection{Normalization factors}
\label{sc:norm}
The normalization factors ${\cal N}$ in Eqs.~\eqref{eq:decay} depend on whether the decay rates are normalized to the radiative rate in an infinite homogeneous medium having the refractive index of (i) the \textit{shell} where the emitter is located or (ii) the \textit{host}.
Energy conservation fixes them: for a lossless sphere the total decay rate from the Green's function [Eq.~\eqref{eq:total}, which carries no free factor in the shell normalization] must equal the radiative rate, which gives ${\cal N}^{\rm shell}_{\rm rad}$ for both dipole types.
Normalization to the host multiplies all rates by $\Gm_{{\rm rad};0}^{(d)}/\Gm_{{\rm rad};0}^{(h)}$, where the free-space rate scales as $\eta\mu$ for an ED of fixed moment and, by duality, as $\eta\veps$ for an MD of fixed (dual) moment.
Therefore
\begin{equation}
\begin{array}{lll}
 & \mbox{electric dipole} & \mbox{magnetic dipole} \\[4pt]
{\cal N}^{\rm shell}_{\rm rad} & \dfrac{\eta_d\mu_d}{\eta_h\mu_h} & \dfrac{\eta_d\mu_d}{\eta_h\mu_h} \\[10pt]
{\cal N}^{\rm host}_{\rm rad} & \left(\dfrac{\eta_d\mu_d}{\eta_h\mu_h}\right)^2 & \left(\dfrac{\eta_d}{\eta_h}\right)^4 \\[10pt]
{\cal N}^{\rm shell}_{\rm nrad} & \dfrac{1}{\veps_d} & \dfrac{1}{\veps_d} \\[10pt]
{\cal N}^{\rm host}_{\rm nrad} & \dfrac{\mu_d^2}{\eta_d\eta_h\mu_h} & \dfrac{\eta_d}{\eta_h\veps_h} \\[10pt]
{\cal N}^{\rm shell}_{\rm tot} & 1 & 1\\[4pt]
{\cal N}^{\rm host}_{\rm tot} & \dfrac{\eta_d\mu_d}{\eta_h\mu_h} & \dfrac{\eta_d\veps_d}{\eta_h\veps_h}
\end{array}
\label{eq:dcynorm}
\end{equation}
The radiative factors hold with ${\cal F}_{p\ell}$ of Eq.~\eqref{eq:F}, i.e.\ with the \textit{electric}-field coefficients and the outgoing solution normalized to $B_{p\ell m}(N+1)=1$, for either dipole type.
For a magnetic moment defined by a current loop, $\vm_A$, the dual moment is $\mu\vm_A$ and the free-space rate scales as $\mu\eta^3$; the MD host factors of Eq.~\eqref{eq:dcynorm} then acquire the factor $(\mu_d/\mu_h)^2$, and the two conventions coincide when $\mu_d=\mu_h$.
The ED factors published in Eqs.~(126) and (129) of Ref.~\cite{Moroz2005} and in Eq.~(29) of Ref.~\cite{Rasskazov20OSAC} have the labels ``shell'' and ``host'' of ${\cal N}_{\rm rad}$ interchanged: for the emitter inside the lossless $(\veps,\mu)=(2,2)$ core of Sec.~\ref{sc:accuracy}, the total decay rate equals the radiative rate only with ${\cal N}^{\rm shell}_{\rm rad}=\eta_d\mu_d/(\eta_h\mu_h)\approx3.01$, as in Eq.~\eqref{eq:dcynorm}, whereas the published shell factor would give $9.05$.
The MD factors differ from the ED ones in the host normalization only.

The shell factors of Eq.~\eqref{eq:dcynorm} are confirmed numerically in Sec.~\ref{sc:valid}.
The set-up considered there is that of a dipole inside the lossless core of a core-shell, $0.5$~nm  from the core surface.
The core has $(\veps,\mu)=(2,2)$ and a radius of $50$~nm, is coated by a $5$-nm silica shell, and is immersed in water (Table~\ref{tab:s1}).
For that emitter $\Gm_{\rm tot}=\Gm_{\rm rad}$ with $14$ valid digits.
Furthermore, $\Gm_{\rm nrad}$ from Eqs.~\eqref{eq:decay} equals $\Gm_{\rm tot}-\Gm_{\rm rad}$ with up to $11$ valid digits for emitters inside and outside absorbing, magnetic and magnetically lossy multilayers for both dipole types.
The host factors then follow from the free-space rates.
Here and below, a result is said to have $n$ valid digits if its relative error is smaller than $10^{-n}$; the relative errors themselves are listed in \ref{app:tables}.

\subsection{Total decay rate}
Alternatively to Eqs.~\eqref{eq:decay}~\cite[Eqs.~(135), (142) and (146)]{Moroz2005},
the total decay rate can also be determined from the imaginary part of the Green's dyadic \eqref{eq:dyadicg} at the coinciding arguments $\vvr=\vvr'=\vvr_d$, i.e.\ from the imaginary part of the partial Green's functions \eqref{eq:g2}, which is the real part of Eq.~\eqref{eq:g2x} divided by $k_d$:
\begin{equation}
\begin{split}
\dfrac{\Gm^{\perp}_{\rm tot}}{\Gm_{\rm rad;0}}
& = \dfrac{3}{2 x_d^4} {\cal N}_{\rm tot} \sum_{\ell=1}^{\infty}\ell(\ell+1)(2\ell+1)\, \Re \left[\frac{u^{\rm reg}_{p\ell}(x_d)\,u^{\rm out}_{p\ell}(x_d)}{W_{p\ell}}\right] \ , \\
\dfrac{\Gm^{\parallel}_{\rm tot}}{\Gm_{\rm rad;0}}
& = \dfrac{3}{4 x_d^2} {\cal N}_{\rm tot} \sum_{\ell=1}^{\infty}(2\ell+1) \Re\left[\frac{u^{\rm reg}_{\bar p\ell}(x_d)\,u^{\rm out}_{\bar p\ell}(x_d)}{W_{\bar p\ell}}+\frac{u^{\rm reg\,\prime}_{p\ell}(x_d)\,u^{\rm out\,\prime}_{p\ell}(x_d)}{W_{p\ell}}\right] \ .
\end{split}
\label{eq:total}
\end{equation}
Without the sphere, $u^{\rm reg}u^{\rm out}/W=\psi_\ell\zeta_\ell$ and the sums equal exactly $1$, because $\Re\,\psi_\ell\zeta_\ell=\psi_\ell^2$, $\sum_{\ell\ge1}\ell(\ell+1)(2\ell+1)\psi_\ell^2(x)=2x^4/3$ and $\sum_{\ell\ge1}(2\ell+1)(\psi_\ell^2+\psi_\ell'^2)=4x^2/3$ for real $x$.
Since the host and the emitter's shell are lossless,
\begin{equation}
\Gm_{\rm tot}=\Gm_{\rm rad}+\Gm_{\rm nrad}\ ,
\label{eq:balance}
\end{equation}
which is a stringent check of any implementation, since Eqs.~\eqref{eq:decay} and \eqref{eq:total} share no terms.
Conversely, Eq.~\eqref{eq:balance} yields $\Gm_{\rm nrad}=\Gm_{\rm tot}-\Gm_{\rm rad}$ without the volume integrals~\eqref{eq:Iabs}; this is accurate whenever $\Gm_{\rm nrad}$ is not much smaller than $\Gm_{\rm rad}$ (relative error $\sim\epsilon\,\Gm_{\rm rad}/\Gm_{\rm nrad}$, with $\epsilon$ the machine precision), in particular close to metal surfaces, where the series converge slowly.

\subsection{Frequency shift}
\label{sc:shiftobs}
The interaction with the sphere also shifts the transition frequency.
In the weak-coupling regime the frequency shift $\delta\om=\om-\om_0$ follows from the real part of the scattered field at the emitter, just as the decay rate follows from its imaginary part~\cite{Chance1975,Chance1978,Wylie1984}, \cite[Eq.~(137)]{Moroz2005}.
In units of the free-space rate in the emitter's shell, and with all functions at $x_d$,
\begin{equation}
\begin{split}
\frac{\delta\om^{\perp}}{\Gm_{\rm rad;0}}
& = \frac{3}{4 x_d^4} \sum_{\ell=1}^{\infty}\ell(\ell+1)(2\ell+1)\, \Im\left[\frac{u^{\rm reg}_{p\ell}u^{\rm out}_{p\ell}}{W_{p\ell}}-\psi_\ell\zeta_\ell\right] \ , \\
\frac{\delta\om^{\parallel}}{\Gm_{\rm rad;0}}
& = \frac{3}{8 x_d^2} \sum_{\ell=1}^{\infty}(2\ell+1)\, \Im\left[\frac{u^{\rm reg}_{\bar p\ell}u^{\rm out}_{\bar p\ell}}{W_{\bar p\ell}}-\psi_\ell\zeta_\ell+\frac{u^{\rm reg\,\prime}_{p\ell}u^{\rm out\,\prime}_{p\ell}}{W_{p\ell}}-\psi'_\ell\zeta'_\ell\right] \ .
\end{split}
\label{eq:shift}
\end{equation}
The free-space part is subtracted, because the interaction of the emitter with its own field in the unbounded medium of its shell is part of the transition frequency $\om_0$.
Close to a planar surface of a medium of permittivity $\veps$, with the quasi-static reflection coefficient ${\cal R}=(\veps-\veps_d)/(\veps+\veps_d)$, Eq.~\eqref{eq:shift} yields in the case of an ED the ratio $\delta\om/\Gm_{\rm tot}\to-\Re{\cal R}/(2\Im{\cal R})$ of Ref.~\cite{Chance1975} [cf.\ Eqs.~(4.1), (4.8) and (4.9) of Ref.~\cite{Chance1978}].
Unlike the total decay rate, the frequency shift is dominated by the reactive near field.
It is therefore large even next to a lossless interface, where $\Gm_{\rm tot}$ converges after a few multipoles but $\delta\om$ nevertheless requires the full high-order tail (Sec.~\ref{sc:appshell}).

\subsection{Local density of states and spectral density}
\label{sc:ldos}
Up to a constant factor, the total decay rate~\eqref{eq:total} of an ED (MD) is the electric (magnetic) LDOS projected onto the direction of the dipole, and its orientation average $(\Gm^\perp+2\Gm^\parallel)/3$ is the partial LDOS~\cite{Novotny2012}.
For an emitter of fixed transition moment interacting with a spectrally structured environment, the relevant quantity is the spectral density
\begin{equation}
J(\om)=\frac{\Gm_{\rm tot}(\om)}{2\pi}\ ,
\label{eq:J}
\end{equation}
which, together with its Hilbert partner $\delta\om(\om)$, determines the Wigner--Weisskopf dynamics of the excited state beyond the Markov approximation and decides whether the emitter is strongly coupled to the modes of the particle~\cite{Dung2000,Delga2014}.
For an ED of fixed moment the free-space rate scales as $\om^3\eta_h\mu_h$, so that $J(\om)$ follows from $\Gm_{\rm tot}/\Gm_{\rm rad;0}$ at every frequency.
Close to a metal, $J(\om)$ contains the broad pseudomode formed by the high-order multipoles~\cite{Delga2014}, and it is this part that requires the normalization.

\subsection{Quantum yield and brightness}
\label{sc:qy}
For an emitter of intrinsic quantum yield $q_0$, whose intrinsic nonradiative rate is not changed by the particle, the apparent quantum yield is~\cite[Eq.~(2)]{Bharadwaj2007}
\begin{equation}
q=\frac{\Gm_{\rm rad}/\Gm_{\rm rad;0}}{\Gm_{\rm tot}/\Gm_{\rm rad;0}+(1-q_0)/q_0}\ \cdot
\label{eq:qy}
\end{equation}
The fluorescence enhancement of a weakly excited emitter is the product of $q/q_0$ and of the excitation enhancement $|\hat\vp\cdot\vE_{\rm exc}|^2/|\hat\vp\cdot\vE_0|^2$.
The latter follows from the near field of an incident plane wave at the excitation wavelength~\cite{Rasskazov20OSAC}.
Its multipole series converges after a number of terms of the order of the size parameter $k_hr_N$, which is a few tens for the particles considered here, so that it needs no normalization.
The quantum yield, on the other hand, depends on $\Gm_{\rm tot}$ through the denominator of Eq.~\eqref{eq:qy}, which close to a metal requires thousands of multipoles for convergence.
For emitters oriented at random which keep their orientation during their excited-state lifetime, Eq.~\eqref{eq:qy} is averaged over the directions of $\hat\vp$ (Sec.~\ref{sc:shellavg}).
Their fluorescence enhancement is the average of $|\hat\vp\cdot\vE_{\rm exc}|^2\,q$ over the directions of $\hat\vp$, divided by the same average without the particle.

\subsection{Emitters distributed throughout a shell}
\label{sc:shellavg}
In many experiments the emitters are distributed throughout a shell, e.g.\ dye molecules in a silica spacer~\cite{Noginov2009}, or lanthanide ions in an upconversion shell.
For emitters distributed uniformly between the radii $r_{\min}$ and $r_{\max}$ of such a shell and oriented at random, the rates are averaged over the orientations, and, with the volume weight $r^2{\rm d}r$, over the positions, the radial integral being evaluated by Gauss--Legendre quadrature on nodes graded logarithmically towards an absorbing boundary.
The quantum yield is averaged in the same way, i.e.\ Eq.~\eqref{eq:qy} is evaluated for each position and orientation first and averaged afterwards.

A dipole at the angle $\vartheta$ to the radial direction has the rates $\Gm^\perp\cos^2\vartheta+\Gm^\parallel\sin^2\vartheta$. The orientation average of a rate is $(\Gm^\perp+2\Gm^\parallel)/3$.
The quantum yield is a ratio of two such rates, and its orientation average is therefore an integral over $\cos\vartheta$, which is evaluated by Gauss--Legendre quadrature as well.
This is the yield of an ensemble of emitters, each of which keeps its position and orientation during its excited-state lifetime.
The ratio of the averaged rates would describe instead a single emitter that visits all positions and orientations within its lifetime.
Next to an absorbing layer the nonradiative rate diverges as $d^{-3}$ with decreasing distance $d$ from the layer~\cite{Chance1978,Gersten1981}, so that its average diverges as $d_{\min}^{-2}$ if the integration is extended to the interface.
A cutoff $d_{\min}$, of the order of the size of the emitter, is therefore required, and we apply it at both boundaries of the shell, since an emitter cannot approach either boundary closer than its own size. The average is then dominated by the emitters within a few nanometres of the metal, which are precisely the emitters that require the normalization.

\subsection{Two-point quantities}
\label{sc:twopointobs}
Two emitters interact through the field that one of them produces at the position of the other.
According to Eq.~\eqref{eq:dyadicfield}, a dipole $\vp_1$ at $\vvr_1$ produces at $\vvr_2$ the field $\vE(\vvr_2)=4\pi k_0^2\mu(\vvr_1)\,\GF(\vvr_2,\vvr_1)\cdot\vp_1$, where $\GF(\vvr_2,\vvr_1)$ is the Green's dyadic of Sec.~\ref{sc:green} with the source point $\vvr_1$, and $\mu(\vvr_1)$ is the permeability at $\vvr_1$.
The dyadic itself follows from the partial Green's functions \eqref{eq:g2} by means of Eq.~\eqref{eq:dyadicg}.
For two emitters in the same lossless shell, of the wavenumber $k$, the coherent dipole--dipole coupling and the cross-damping, in units of the free-space rate, are
\begin{equation}
\frac{V_{12}}{\hbar\Gm_{\rm rad;0}}=-\frac{3\pi}{k}\,\Re\big[\hat\vp_2^{*}\cdot\GF(\vvr_2,\vvr_1)\cdot\hat\vp_1\big]\ ,\qquad
\frac{\Gm_{12}}{\Gm_{\rm rad;0}}=\frac{6\pi}{k}\,\Im\big[\hat\vp_2^{*}\cdot\GF(\vvr_2,\vvr_1)\cdot\hat\vp_1\big]\ .
\label{eq:coupling}
\end{equation}
For $\vvr_2\to\vvr_1$ and $\hat\vp_2=\hat\vp_1$ they reduce to the frequency shift (after the subtraction of the free-space part in the case of $V_{12}$~\cite{Dung2002,Gonzalez-Tudela2015}) and the total decay rate of Secs.~\ref{sc:shiftobs} and \ref{sc:decr}, respectively.
In weakly dispersive media, the rate of the F\"orster resonance energy transfer (FRET) from a donor at $\vvr_1$ to an acceptor at $\vvr_2$ is proportional to $|\hat\vp_2\cdot\GF(\vvr_2,\vvr_1)\cdot\hat\vp_1|^2$ times the spectral overlap of the two emitters~\cite{Wubs2016}.
The FRET enhancement relative to its value in the unbounded medium is
\begin{equation}
\frac{\Gm_{\rm ET}}{\Gm_{\rm ET;0}}=\frac{|\hat\vp_2\cdot\GF(\vvr_2,\vvr_1)\,\cdot\hat\vp_1|^2}{|\hat\vp_2\cdot\GG(\vvr_2,\vvr_1)\,\cdot\hat\vp_1|^2}\ ,
\label{eq:fret}
\end{equation}
where $\GG$ is the free-space dyadic of the donor's medium.
Close to a metal surface, the scattered part of $\GF$ is obtained as multipole series whose terms decay as $[r_n^2/(r_<r_>)]^\ell$ or $[r_<r_>/r_{n+1}^2]^\ell$ for points in the $(n+1)$th shell, or as $(r_</r_>)^\ell$ for the points on the two opposite sides of a shell interface.
The series therefore require the normalization whenever both points are within a few nanometres of the shell interface.

\subsection{Dispersion forces}
\label{sc:casimir}
An atom or a molecule in its ground state at $\vvr_d$ in a lossless nonmagnetic shell experiences the Casimir--Polder potential~\cite{Buhmann2007}
\begin{equation}
U(\vvr_d)=-\frac{\hbar}{3\pi c^3}\int_0^\infty{\rm d}\xi\;\xi^3\,\eta_d(i\xi)\,\alpha(i\xi)\left[{\cal J}^\perp(i\xi)+2{\cal J}^\parallel(i\xi)\right],
\label{eq:CP}
\end{equation}
where $\alpha$ is the atom isotropic polarizability, in units of volume, and ${\cal J}^\perp$ and ${\cal J}^\parallel$ are the scattered parts of the sums of Eq.~\eqref{eq:total} (so that $\Gm_{\rm tot}^\perp/\Gm_{\rm rad;0}=1+\Re{\cal J}^\perp$ at real frequency), all evaluated at imaginary $\om=i\xi$.
Note that in a magnetic emitter shell, the integrand would be simply multiplied by $\mu_d(i\xi)$.

At imaginary frequency every term of the multipole sums that make up ${\cal J}^\perp$ and ${\cal J}^\parallel$, and hence the integrand of Eq.~\eqref{eq:CP}, is real.
For an atom at a distance $d$ from an interface of radius $r_n$, the integral is dominated by multipoles of the order of $r_n/d$ and, for a metal shell, by frequencies of the order of its plasma frequency.
$U$ thus inherits the slow convergence of the total decay rate.
In addition, the regular and the outgoing solutions that enter the integrand grow and decay as $e^{\pm\xi\eta_nr/c}$, respectively (Sec.~\ref{sc:green}).
These exponential factors have to be separated analytically in the same manner as the factors that grow or decay with $\ell$ (Sec.~\ref{sc:stable}).
For $d$ small compared to both the radius of the sphere and the wavelength of the dominant transitions (e.g.\ for $d$ within a few nanometres of the surface), $U$ approaches, as expected, the non-retarded potential $-C_3/d^3$ of a planar surface~\cite{Buhmann2007}.

\subsection{A remark on far-field quantities}
\label{sc:farfield}
The radiation pattern, directivity, polarization, and helicity of the emitted light follow from the same radiated amplitudes ${\cal F}_{p\ell}$ as the radiative rate, combined with the angular functions of Eq.~\eqref{eq:Ymoe}.
Since ${\cal F}_{p\ell}$ carries the free-space factor $(k_hr_d)^{\ell+1}/(2\ell+1)!!$ (Sec.~\ref{sc:normrates}), these series converge with $13$ valid digits for the examples of this paper when truncated at the cutoff $\ell_{\rm cutoff}$ that is greater by at most $14$ than $k_hr_d$ or $k_hr_N$, whichever is relevant, irrespective of how close the emitter is to an interface.
Far-field quantities therefore do not need normalization.
Their convergence is not discussed further, except for the helicity of chiral emitters in Sec.~\ref{sc:chiral}.
There the normalization is needed only for the total decay rates that are displayed alongside the helicity-resolved radiative rates, and not for the helicity itself.

\section{Numerical limitations}
\label{sc:limits}
\begin{figure}[htbp]
\centering
\includegraphics[width=\linewidth]{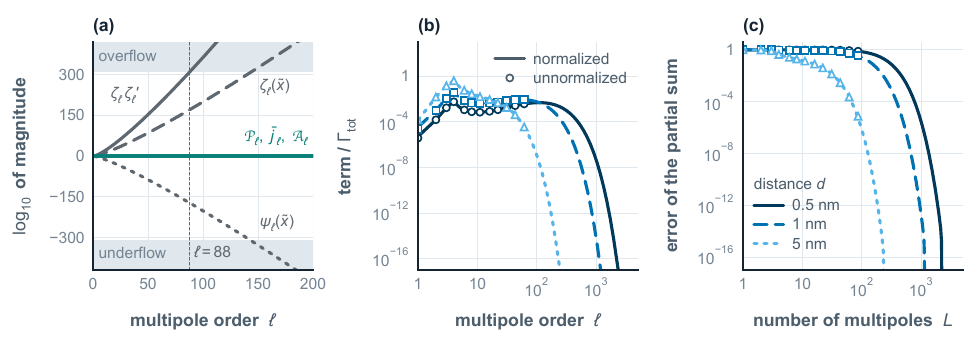}
\caption{Overflow and normalization for a SiO$_2$@Au nanoshell (radii $50/55$~nm) in water at $614$~nm, with gold from the analytic model of Refs.~\cite{Etchegoin2006,Etchegoin2007} ($\eta_{\rm Au}=0.20+3.18i$). (a) Riccati--Bessel functions just outside the gold, $\tilde x_N=k_hr_N$, and the element $\zeta_\ell(x_N)\zeta_\ell'(\tilde x_N)$ of the transfer matrix of the outer interface, $x_N=k_{\rm Au}r_N$ (shaded: beyond the double-precision range), and the functions of Eq.~\eqref{eq:aux} at $\tilde x_N$ divided by their large-order limits, $|{\cal P}_\ell|(2\ell+1)/\tilde x_N$, $|\bar j_\ell|$ and $|{\cal A}_\ell|\tilde x_N/(\ell+1)$. (b) Terms of the total-rate series of a radial ED $0.5$ (solid), $1$ (dashed) and $5$~nm (dotted) outside the gold, relative to $\Gm_{\rm tot}$, from Sec.~\ref{sc:stable} (lines) and from the unnormalized formulas (circles, squares and triangles: differences of successive partial sums, shown down to $10^{-14}$; the last two terms before the first non-finite one vanish, as the scattering coefficient underflows). (c) Relative error of the partial sums with $L$ multipoles. After Figs.~1 and 4 of Ref.~\cite{Majic2020}.}
\label{fig:norm}
\end{figure}

The limitations of the original transfer-matrix code were discussed in Ref.~\cite[Sec.~12.3]{Moroz2005}.
For $\ell\gg|x|$, $\psi_\ell(x)\sim x^{\ell+1}/(2\ell+1)!!$ and $\zeta_\ell(x)\sim -i(2\ell-1)!!/x^\ell$ under- and overflow, respectively, and every element of $T^\pm_{p\ell}$ is a product of two such functions [Fig.~\ref{fig:norm}(a)].
For the nanoshell of Fig.~\ref{fig:norm}, the element $\zeta_\ell(x_N)\zeta_\ell'(\tilde x_N)$ overflows already at $\ell=88$.
In contrast, the terms of the series for the total decay rate of an emitter $0.5$~nm outside the nanoshell remain larger than $10^{-16}$ times the sum of the series for all orders up to $\ell\approx2200$, and those for emitters $1$ and $5$~nm away up to $\ell\approx1100$ and $230$, respectively [Fig.~\ref{fig:norm}(b)].
In what follows, a term that is no longer a finite floating-point number, i.e.\ an overflow to $\pm\infty$ or an undefined result such as $0\cdot\infty$, is called non-finite.
Summed over the orders before the first non-finite term, the unnormalized series are therefore wrong by $78\,\%$ at $0.5$~nm and by $36\,\%$ at $1$~nm [Fig.~\ref{fig:norm}(c)].
Even at the distance of $5$~nm their error, $8\times10^{-6}$, is far above the rounding level.

Two further mechanisms appear in multilayers.
The first one is the overflow of composite products.
In ${\cal T}$ and ${\cal M}$ the factors of consecutive interfaces combine into $(r_n/r_{n+1})^{\pm\ell}$, because the wavenumber factors cancel between them.
Normalizing the Bessel functions at each interface, as in Ref.~\cite{Majic2020}, does not remove these factors (\ref{app:norm}), since they are the ratios of the regular and singular solutions across a shell~\cite[Eq.~(18)]{Yuan2023}.
They overflow once $\ell\gtrsim 308/\log_{10}(r_{n+1}/r_n)$, e.g.\ at $\ell\approx700$ for the silica shell of the matryoshka of Sec.~\ref{sc:accuracy}, which extends from $13$ to $36$~nm, whereas an emitter $1$~nm from a metal requires $10^3$--$10^4$ multipoles for convergence.
In exact arithmetic the factors $(r_n/r_{n+1})^{\pm\ell}$ cancel in physical quantities such as ${\cal F}_{p\ell}$, which are ratios of the elements of ${\cal T}$ and ${\cal M}$.
In floating-point arithmetic, however, these elements overflow before the ratios can be formed, and the cancellation has to be carried out analytically, as is done in Sec.~\ref{sc:stable}.

The second mechanism is the loss of valid digits for complex arguments.
In an absorbing shell $|j_\ell(x)|\sim|y_\ell(x)|\sim e^{|\Im x|}/|x|$, whereas $|h_\ell(x)|\sim e^{-|\Im x|}/|x|$ for $\ell\lesssim|x|$.
Consequently, $h_\ell=j_\ell+iy_\ell$ cannot be formed from $j_\ell$ and $y_\ell$ without losing $2|\Im x|/\ln 10$ valid digits, i.e.\ all of them for $|\Im x|\gtrsim 18$.
A silver sphere of radius $1~\mu$m at $633$~nm has, for instance, $\Im x\approx40$.
The forward recurrence of the normalized $\bar y_\ell=-x^{\ell+1}y_\ell/(2\ell-1)!!$ of Ref.~\cite{Majic2020} loses the same number of valid digits for complex arguments~\cite[Appendix~B]{Majic2020} (see also \ref{app:ttrr}).

Replacing the Riccati--Bessel functions by their logarithmic derivatives~\cite{Mackowski1990,Wu1991,Yang2003},
\begin{equation}
{\cal A}_\ell(x) :=\fr{\psi_\ell'(x)}{\psi_\ell(x)}\ , \qquad
{\cal B}_\ell(x) :=\fr{\zeta_\ell'(x)}{\zeta_\ell(x)}\ ,
\label{lgder}
\end{equation}
removes the overflow for a single interface and the loss of valid digits for complex arguments, but the shell factors $(r_n/r_{n+1})^{\pm\ell}$ remain.
The formulation below removes both.

\section{Numerically stable formulation in six steps}
\label{sc:stable}
The guiding idea is that of Majic and Le Ru~\cite{Majic2020}: the part of each quantity that grows or decays with the multipole order $\ell$ is separated analytically, and only the remainder, which is of order unity, is left to the computer.
For a homogeneous sphere it suffices to normalize the spherical Bessel functions.
As shown in Sec.~\ref{sc:limits}, this is no longer true for a multilayered sphere, because the transfer-matrix products contain, for every shell, the ratios of the values that the regular and the irregular solutions \eqref{eq:reg}--\eqref{eq:out} take at the outer and inner shell boundaries, and for $\ell\gg|k_n|r_n$ these ratios grow as $(r_n/r_{n-1})^{\ell+1}$ for the regular and decay as $(r_n/r_{n-1})^{-\ell}$ for the irregular solution.
In what follows, a numerically stable formulation is achieved by combining six different steps, each of which removes a distinct source of overflow or of lost digits.
\begin{enumerate}

\item The Riccati--Bessel functions are replaced by the normalized spherical Bessel function $\bar j_\ell$, the logarithmic derivative ${\cal A}_\ell$ and a suitably recast product  ${\cal P}_\ell=\psi_\ell\,\zeta_\ell$, all of a single argument, none of which can over- or underflow (Sec.~\ref{sc:aux}).
Each of them is generated by a recurrence in its stable direction.
Neither $\zeta_\ell$ nor $h_\ell=j_\ell+iy_\ell$ is ever formed, so that no digits are lost for complex arguments.
The Wronskian then yields the real part of ${\cal P}_\ell$ as a ratio of positive quantities, rather than as the small real part of a nearly imaginary number.
Close to a real zero of $\psi_{\ell-1}$, the consecutive ratios that build $\bar j_\ell$ are taken as the same floating-point values that the recurrence for ${\cal A}_\ell$ has produced, rounding errors included; if the two were rounded independently, the product of consecutive ratios would become indeterminate there (Sec.~\ref{sc:aux} and \ref{app:ttrr}).

\item The regular and the outgoing solutions in each shell are represented by \textit{dressed} reflection coefficients, which do not grow with $\ell$ (Sec.~\ref{sc:ratios}).

\item Within each shell, the dressed reflection coefficients are carried across the shell, from its inner to its outer boundary, or to the emitter inside it, by an intrashell ``propagator''.
Since the medium within a given shell remains unchanged, the wavenumber is fixed, the change of radius contributes an explicit geometric factor $(r_</r_>)^{2\ell+\mathcal{O}(1)}$, and the rest is of order unity.

\item The dressed coefficients are carried across an interface by the matching conditions \eqref{eq:match}, written in terms of the logarithmic derivatives of the fields on the two sides of the interface.
At high orders, the logarithmic derivatives on both sides of the interface are large, whereas the interface maps contain only their weighted differences across the interface [the mismatches of Eq.~\eqref{eq:mism}].
If such a mismatch were evaluated by a subtraction, the result would be a small difference of two large numbers, which is a well-known cause of the loss of valid digits.
The large parts are therefore subtracted analytically.
They combine into a term proportional to the difference of the material constants of the two media, which is evaluated directly from these constants, and only the small remainders are subtracted numerically.
Without this precaution the transverse-electric terms at a nonmagnetic interface, which govern a magnetic dipole near a metal, would lose their leading digits at high order.

\item The decay rates of Sec.~\ref{sc:decr} are rewritten in terms of ${\cal P}_\ell$, $\bar j_\ell$, ${\cal A}_\ell$ and the dressed reflection coefficients in such a way that nothing is subtracted (Sec.~\ref{sc:normrates}).
The free-space part is summed analytically, and in the amplitude ${\cal F}_{p\ell}$ of the wave radiated into the host, which determines the radiative rate [Eq.~\eqref{eq:F}], the wavenumber factors of consecutive interfaces cancel pairwise, or \textit{telescope}, so that only the free-space factor $(k_hr_d)^{\ell+1}/(2\ell+1)!!$ is retained.
At each interface, this amplitude is matched in whichever of two equivalent forms avoids the zeros of the outgoing field.
A general source enters through real functionals, which keep the small real parts of the nearly imaginary terms close to a lossless interface.
For the same reason, the dressed reflection coefficients and ${\cal P}_\ell$ are carried as ordinary complex numbers rather than as complex logarithms, the phase of a logarithm carrying an absolute rounding error.

\item The multipole series is truncated by a test of its remainder rather than of its last term (Sec.~\ref{sc:trunc}).
Close to an interface the terms decay geometrically, as $(r_</r_>)^{2\ell}$, with a ratio $r_</r_>$ so close to unity that thousands of consecutive terms are of comparable size; a test of the last term alone would then stop the summation long before this tail has been summed.

\end{enumerate}
\noindent
The result is shown to reduce to that of Ref.~\cite{Majic2020} in the limiting case of a homogeneous sphere (Sec.~\ref{sc:homog}).

\subsection{Normalized spherical Bessel functions and the auxiliary function}
\label{sc:aux}
Following Refs.~\cite{OBrien1980,Majic2020}, we introduce the normalized spherical Bessel functions
\begin{equation}
    \bar j_\ell(x) = \dfrac{(2\ell + 1)!!}{x^\ell} j_\ell(x) \ ,\qquad
    \bar h_\ell(x) = \dfrac{ix^{\ell+1}}{(2\ell-1)!!}h_\ell(x) \ ,\qquad
    \bar j_{\ell\to\infty} \sim \bar h_{\ell\to\infty}  \sim 1\ ,
\label{eq:jhbar}
\end{equation}
in terms of which
\begin{equation}
\psi_\ell(x)=\frac{x^{\ell+1}}{(2\ell+1)!!}\,\bar j_\ell(x)\ ,\qquad
\zeta_\ell(x)=\frac{-i\,(2\ell-1)!!}{x^{\ell}}\,\bar h_\ell(x)\ .
\label{eq:psizetabar}
\end{equation}
Rather than working with these functions directly, it proves advantageous to use, for every argument $z$ that occurs in the problem (i.e.\ for the inner and outer size parameters $x_n$ and $\tilde x_n$ at every shell interface, and for the argument $x_d$ of the emitter), the ratio ${\cal A}_\ell(z)$ of Eq.~\eqref{lgder},
the normalized $\bar j_\ell(z)$, and a suitably recast product  ${\cal P}_\ell=\psi_\ell\,\zeta_\ell$,
\begin{equation}
{\cal A}_\ell(z)=\frac{\psi_\ell'(z)}{\psi_\ell(z)}\ ,\quad
\bar j_\ell(z)\ ,\quad {\cal P}_\ell(z)=\psi_\ell(z)\,\zeta_\ell(z)=-\frac{i\,z}{2\ell+1}\,\bar j_\ell(z)\,\bar h_\ell(z)\ .
\label{eq:aux}
\end{equation}
The second form of ${\cal P}_\ell$ shows that the product $\psi_\ell\zeta_\ell$ is \textit{already normalized}, ${\cal P}_\ell(z)\to -iz/(2\ell+1)$ for $\ell\to\infty$, so that neither $\zeta_\ell$ nor $\bar h_\ell$ has ever to be computed.
In contrast to the normalized transfer matrices of \ref{app:norm}, which require the normalized derivatives \eqref{eq:psihat}--\eqref{eq:zetahat} as well, nothing else is needed.
Indeed, the point of crucial importance is that the functions of Eq.~\eqref{eq:aux} enable one to determine also the ratio ${\cal B}_\ell(z)$ of Eq.~\eqref{lgder} as
\begin{equation}
{\cal B}_\ell(z)={\cal A}_\ell(z)+\frac{i}{{\cal P}_\ell(z)},
\label{eq:Bform}
\end{equation}
which follows on substituting  for $i$
according to the Wronskian $\psi_\ell\zeta_\ell'-\psi_\ell'\zeta_\ell=i$.
Neither the use of the product ${\cal P}_\ell$ in a recurrence nor the relation \eqref{eq:Bform} is new: Mackowski et al.~\cite{Mackowski1990} introduced both to obtain ${\cal B}_\ell$ by an upward recurrence.
The relation \eqref{eq:Bform} has been used since for the same purpose in the multilayer algorithms of Refs.~\cite{Yang2003,Pena2009,Ladutenko2017}.
However in those works ${\cal P}_\ell$ serves exclusively as an intermediate step on the way to ${\cal B}_\ell$, whereas here it replaces $\zeta_\ell$ altogether.
As noted previously by Majic and Le Ru~\cite{Majic2020}, the prefactors of the normalized functions in Eq.~\eqref{eq:jhbar}, the double factorials, and the powers of the argument cancel in the product of a regular and an irregular function of the same order.
When the two functions are taken at one and the same argument $z$, as in ${\cal P}_\ell(z)=\psi_\ell(z)\,\zeta_\ell(z)$, only the factor $z/(2\ell+1)$ survives, which is what keeps ${\cal P}_\ell$ of order unity at every order.

All three functions of Eq.~\eqref{eq:aux} follow from stable recurrences.
The logarithmic derivative ${\cal A}_\ell$ is obtained from the familiar downward recurrence
\begin{equation}
{\cal A}_{\ell-1}=\frac{\ell}{z}-\frac{1}{s_\ell}\ ,\qquad s_\ell :=\frac{\psi_{\ell-1}}{\psi_\ell}={\cal A}_\ell+\frac{\ell}{z}\ ,
\label{eq:Arec}
\end{equation}
starting from ${\cal A}=0$ at $\ell_{\rm top}=L+|z|+20$, $L$ being the highest order required~\cite{Lentz1976,Wiscombe1980}.
The logarithmic derivative of $\zeta_\ell$, which has no zeros for $\Im z\ge0$, is obtained from the upward recurrence ${\cal B}_\ell=1/(\ell/z-{\cal B}_{\ell-1})-\ell/z$, ${\cal B}_0=i$, which follows from $\zeta_\ell/\zeta_{\ell-1}=\ell/z-{\cal B}_{\ell-1}$. The Wronskian then yields
\begin{equation}
{\cal P}_\ell=\frac{i}{{\cal B}_\ell-{\cal A}_\ell}
\label{eq:Pw}
\end{equation}
order by order.
Unlike $\zeta_\ell$ itself, ${\cal P}_\ell$ is of order unity at every order [Fig.~\ref{fig:norm}(a)]: it neither overflows for $\ell\gg|z|$ nor underflows together with $e^{iz}$ for large $\Im z$, and $\zeta_\ell$ is never formed.
No loss of valid digits occurs in Eq.~\eqref{eq:Pw}.
For $\ell\gg|z|$, the respective logarithmic derivatives in Eq.~\eqref{eq:Pw}
behave as ${\cal A}_\ell\simeq(\ell+1)/z$ and ${\cal B}_\ell\simeq-\ell/z$, i.e.\ they are of comparable magnitude but of opposite sign.
Their difference, ${\cal B}_\ell-{\cal A}_\ell\simeq-(2\ell+1)/z$, is thus formed without any loss of valid digits.

The upward recurrence for ${\cal B}_\ell$ is stable unless the medium is strongly amplifying (\ref{app:ttrr}).
In the latter case, i.e.\ for $\Im z\le-1$, ${\cal P}_\ell$ is not obtained from Eq.~\eqref{eq:Pw} but from the product recurrence of Mackowski et al.~\cite{Mackowski1990}, also used by Yang~\cite{Yang2003} and by Pe\~na and Pal~\cite{Pena2009},
\begin{equation}
{\cal P}_\ell={\cal P}_{\ell-1}\,\frac{\psi_\ell}{\psi_{\ell-1}}\,\frac{\zeta_\ell}{\zeta_{\ell-1}}=\frac{{\cal P}_{\ell-1}}{s_\ell}\left(\frac{1}{s_\ell}-\frac{i}{{\cal P}_{\ell-1}}\right),\qquad {\cal P}_0=\frac{1-e^{2iz}}{2}\ ,
\label{eq:Prec}
\end{equation}
with $s_\ell$ of Eq.~\eqref{eq:Arec}. ${\cal B}_\ell$ then follows from Eq.~\eqref{eq:Bform}.
Contrary to Refs.~\cite{Mackowski1990,Yang2003,Pena2009}, the ratio $\psi_\ell/\psi_{\ell-1}$ is taken here as $1/s_\ell$ rather than $\ell/z-{\cal A}_{\ell-1}$.
The two expressions are identical in exact arithmetic, by Eq.~\eqref{eq:Arec}, but a crucial difference is that they behave differently in floating point.
In $s_\ell={\cal A}_\ell+\ell/z\simeq(2\ell+1)/z$ the two terms have the same sign and simply add up.
Regarding $\ell/z-{\cal A}_{\ell-1}$, the result is obtained as a small difference of two large numbers for $\ell\gg |z|$, which is a well-known cause of the loss of valid digits.
In detail, with ${\cal A}_{\ell-1}\simeq\ell/z-z/(2\ell+1)$ one has $\ell/z-{\cal A}_{\ell-1}\simeq z/(2\ell+1)$, and the result inherits the absolute rounding error of the two large terms, $\ell/z$ and ${\cal A}_{\ell-1}$, so that its relative error is larger than that of ${\cal A}_{\ell-1}$ by a factor of about $2\ell^2/|z|^2$.
At $\ell=2000$ this factor is $8\times10^4$ for $z=10$ and $2\times10^7$ for $|z|=0.6$.

Finally, $\bar j_\ell$ is obtained from its consecutive ratios,
\begin{equation}
\frac{\bar j_\ell(z)}{\bar j_{\ell-1}(z)}=\frac{2\ell+1}{z\,s_\ell}\ ,\qquad \bar j_0(z)=\frac{\sin z}{z}\ ,
\label{eq:jbarrec}
\end{equation}
which is equivalent to the downward recurrence of Appendix~A of Ref.~\cite{Majic2020}.
It is essential that the $s_\ell$ in Eq.~\eqref{eq:jbarrec} are the same floating-point values that the recurrence \eqref{eq:Arec} produced, rounding errors included, rather than values recomputed from ${\cal A}_\ell$.
Likewise, $\psi_0=s_1\psi_1$ has to be used in $\bar j_0$ close to a zero of $\sin z$. Otherwise, as explained in \ref{app:ttrr}, a product of consecutive ratios becomes indeterminate at a real zero of $\psi_{\ell-1}$.

For $\ell\gtrsim|z|$, both ${\cal P}_\ell$ and $\bar j_\ell$ are of order unity, and ${\cal A}_\ell\simeq(\ell+1)/z$ grows only linearly.
For $\ell<|z|$, on the other hand, $|\bar j_\ell|\approx(2\ell+1)!!\,e^{|\Im z|}/|z|^{\ell+1}$.
For real $z$ this falls to about $e^{-|z|/2}$ near $\ell\approx|z|/2$~\cite{Majic2020}, whereas for complex $z$ it grows as $e^{|\Im z|}$.
Consequently, $\bar j_\ell$ would under- or overflow for $|z|\gtrsim1400$ or $|\Im z|\gtrsim700$.
Hence $\bar j_\ell$'s are never formed directly.  Instead $\ln\bar j_\ell$ are generated by finite sums resulting from Eq.~\eqref{eq:jbarrec},
\bg
\ln\bar j_\ell=\ln\bar j_0+\sum_{\ell'=1}^{\ell}\ln\left[\fr{2\ell'+1}{z\,s_{\ell'}}\right].
\label{eq:jlnrec}
\eg
All the ratios below are formed from these logarithms.

At purely imaginary frequency, $\om=i\xi$, the arguments $z=k_nr=i\xi\eta_n(i\xi)r/c$ of Sec.~\ref{sc:green} are imaginary, and the recurrences above apply unchanged.
For $z=iy$ with real $y>0$ the functions $\psi_\ell$ and $\zeta_\ell$ grow and decay as $e^{\pm y}$, whereas ${\cal A}_\ell$ and ${\cal B}_\ell$ are imaginary, and ${\cal P}_\ell$ and $\bar j_\ell$ are real (\ref{app:imag}).
Each term of the series below is then real, and nothing overflows even for $y\sim10^4$.

\subsection{Dressed reflection coefficients and the intrashell propagator}
\label{sc:ratios}
In the $n$th shell we write the regular solution \eqref{eq:reg} as $u^{\rm reg}=A_n[\psi_\ell(k_nr)+R_n\zeta_\ell(k_nr)]$ and the outgoing solution \eqref{eq:out} as $u^{\rm out}=B_n[\zeta_\ell(k_nr)+S_n\psi_\ell(k_nr)]$.
Here $R_n$ is the reflection coefficient of the structure inside the shell, which turns the incoming part of the regular wave into the outgoing wave $R_n\zeta_\ell$, and $S_n$ is that of the structure outside the shell, which reflects the outgoing wave back into the regular wave $S_n\psi_\ell$.
In the host, $R_{N+1}=\mathbb{T}_{p\ell}$ is the T-matrix \eqref{dcrat}, so that $1+2R_{N+1}$ is the S-matrix of scattering theory.
Working with $R_n$ and $S_n$ alone is not advisable, because at large $\ell$ the former underflows and the latter overflows.
Apart from a factor of order unity, $R_n$ decays as $\tilde x_{n-1}^{\,2\ell+1}/[(2\ell+1)!!\,(2\ell-1)!!]$, whereas $S_n$ grows as the reciprocal of the same expression at $x_n$.
The above underflow and overflow issues are overcome by multiplying each of $R_n$ and $S_n$ by a suitable ratio of the Riccati--Bessel functions at the radius $r$,
\begin{equation}
\rho_n(r)=R_n\,\frac{\zeta_\ell(k_nr)}{\psi_\ell(k_nr)}\ ,\qquad
\sigma_n(r)=S_n\,\frac{\psi_\ell(k_nr)}{\zeta_\ell(k_nr)}\ ,\qquad
\rho_n(r)\,\sigma_n(r)=R_nS_n\ ,
\label{eq:rhosigma}
\end{equation}
the subscripts $p$ and $\ell$ being suppressed.
We call $\rho_n(r)$ and $\sigma_n(r)$ the \textit{dressed} reflection coefficients, since $R_n$ and $S_n$ are dressed by the ratios of the reflected to the incident wave at the radius $r$.
Thus $\rho_n(r)$ is the ratio of the reflected wave $R_n\zeta_\ell$ to the incident wave $\psi_\ell$ of the regular solution at $r$, and $\sigma_n(r)$ is the corresponding ratio for the irregular solution.
Unlike $R_n$ and $S_n$, the dressed coefficients do not grow with $\ell$.
Indeed, $|\rho_n(r)|$ measures the contribution of the inner structure to the field at $r$ relative to that of the regular wave and decays as $(r_{n-1}/r)^{2\ell+1}$ for $\ell\to\infty$, and $\sigma_n$ behaves likewise; at the shell boundaries themselves, $\rho_n(r_{n-1})$ and $\sigma_n(r_n)$ tend to the quasi-static reflection coefficients of the two interfaces, which are differences over sums of the permittivities (TM) or of the permeabilities (TE) of the adjacent media and hence of order unity.
(Near a real zero of $\psi_\ell(k_nr)$ in a lossless shell $\rho_n$ becomes large; the interface maps derived below tolerate this, see \ref{app:ttrr}.)

Importantly, the dressed coefficients \eqref{eq:rhosigma} at two separate points $r_<\,<r_>$ of the same shell can be related.
Indeed, Eq.~\eqref{eq:rhosigma}, with $\zeta_\ell/\psi_\ell$ recast as ${\cal P}_\ell/\psi_\ell^2$, and Eq.~\eqref{eq:psizetabar} give
\begin{equation}
\rho_n(r_>)=\rho_n(r_<)\,{\cal C}_n(r_<,r_>)\ ,\qquad
\sigma_n(r_<)=\sigma_n(r_>)\,{\cal C}_n(r_<,r_>)\ ,
\label{eq:prop}
\end{equation}
with the intrashell ``propagator''
\begin{equation}
{\cal C}_n(r_<,r_>)=\frac{[\zeta_\ell/\psi_\ell](k_nr_>)}{[\zeta_\ell/\psi_\ell](k_nr_<)}
=\left(\frac{r_<}{r_>}\right)^{2\ell+2}\left[\frac{\bar j_\ell(k_nr_<)}{\bar j_\ell(k_nr_>)}\right]^2\frac{{\cal P}_\ell(k_nr_>)}{{\cal P}_\ell(k_nr_<)}\ \cdot
\label{eq:G}
\end{equation}
This makes the geometric factor $(r_</r_>)^{2\ell+2}\le1$ explicit, the rest is of order unity, and $|{\cal C}_n|\simeq(r_</r_>)^{2\ell+1}$ for $\ell\gg|k_n|r_>$; since $\bar j_\ell$ is carried as the logarithm \eqref{eq:jlnrec}, the geometric factor and the squared ratio of $\bar j_\ell$ are exponentiated together, and the ratio of the ${\cal P}_\ell$, which are of order unity, multiplies the result.
Obviously, ${\cal C}_n$ can only underflow, which is harmless: an underflow merely means that the inner (outer) structure is invisible in double precision.
Note also that the \textit{same} ``propagator'' carries $\rho$ outwards and $\sigma$ inwards.

Consider next the $n$th interface.
Let $\rho=\rho_n(r_n)$ and $\sigma=\sigma_n(r_n)$ be the dressed coefficients on its inner side (argument $x_n$) and $\tilde\rho=\rho_{n+1}(r_n)$, $\tilde\sigma=\sigma_{n+1}(r_n)$ those on its outer side (argument $\tilde x_n$), and let ${\cal A}={\cal A}_\ell(x_n)$, $\tilde{\cal A}={\cal A}_\ell(\tilde x_n)$, and similarly for ${\cal B}$.
Then the regular solution has the logarithmic derivative $({\cal A}+\rho{\cal B})/(1+\rho)$, and the outgoing solution $(\sigma{\cal A}+{\cal B})/(1+\sigma)$.
According to the matching conditions \eqref{eq:match}, the logarithmic derivatives on the two opposite sides of the interface differ by the factor $\mathfrak{f}_{p,n}=c^{\rm v}_{p,n}/c^{\rm d}_{p,n}$, i.e.\ $\mathfrak{f}_{E,n}=\tilde\mu_n/\tilde\eta_n$ and $\mathfrak{f}_{M,n}=\tilde\eta_n/\tilde\mu_n$, which yields the interface maps
\begin{align}
\text{outwards:}\quad & \tilde\Lambda=\mathfrak{f}_{p,n}\,\frac{{\cal A}+\rho\,{\cal B}}{1+\rho}\ ,\qquad
\tilde\rho=\frac{\tilde\Lambda-\tilde{\cal A}}{\tilde{\cal B}-\tilde\Lambda}\ ,
\label{eq:mapout}\\
\text{inwards:}\quad & \Lambda=\frac{\tilde\sigma\,\tilde{\cal A}+\tilde{\cal B}}{\mathfrak{f}_{p,n}\,(1+\tilde\sigma)}\ ,\qquad
\sigma=\frac{\Lambda-{\cal B}}{{\cal A}-\Lambda}\ \cdot
\label{eq:mapin}
\end{align}
Here $\tilde\Lambda$ and $\Lambda$ denote the logarithmic derivatives on the outer and inner sides of the interface, respectively.
Only logarithmic derivatives at a single argument enter, and nothing can over- or underflow.

A closer look at the maps \eqref{eq:mapout}--\eqref{eq:mapin} reveals, however, a cancellation that must be avoided.
For $\ell\gg|x|$, the logarithmic derivatives ${\cal A}\simeq(\ell+1)/x$ and ${\cal B}\simeq-\ell/x$ are large on both sides of the interface, and the mismatches
\begin{equation}
\mathfrak{m}_1=\mathfrak{f}{\cal A}-\tilde{\cal A}\ ,\qquad
\mathfrak{m}_2=\mathfrak{f}{\cal B}-\tilde{\cal B}\ ,
\label{eq:mism}
\end{equation}
contained in the maps are differences of two large numbers.
Their leading parts combine into $(\ell+1)(\mathfrak{g}_{p,n}-1)/\tilde x_n$ and $-\ell(\mathfrak{g}_{p,n}-1)/\tilde x_n$, respectively, where $\mathfrak{g}_{E,n}=\veps_{n+1}/\veps_n$ and $\mathfrak{g}_{M,n}=\mu_{n+1}/\mu_n$.
At a nonmagnetic interface $\mathfrak{g}_{M,n}=1$ exactly, so that for the TE terms the leading parts cancel completely, and the mismatch is only of the order of $\tilde x_n/\ell$.
A numerical subtraction would then yield a small difference of two large numbers, and the mismatch would lose about $2\log_{10}(\ell/|\tilde x_n|)$ of its valid digits.
The maps are therefore evaluated in the form
\begin{equation}
\begin{gathered}
\tilde\rho=\frac{\mathfrak{m}_1+\rho\,(\mathfrak{f}{\cal B}-\tilde{\cal A})}{(\tilde{\cal B}-\mathfrak{f}{\cal A})-\rho\,\mathfrak{m}_2}\ ,\qquad
\sigma=\frac{-\mathfrak{m}_2+\tilde\sigma\,(\tilde{\cal A}-\mathfrak{f}{\cal B})}{(\mathfrak{f}{\cal A}-\tilde{\cal B})+\tilde\sigma\,\mathfrak{m}_1}\ ,\\
\mathfrak{m}_1=\mathfrak{f}{\cal A}-\tilde{\cal A}=\frac{(\ell+1)(\mathfrak{g}-1)}{\tilde x_n}-(\mathfrak{f}\Omega-\tilde\Omega)\ ,\\
\mathfrak{m}_2=\mathfrak{f}{\cal B}-\tilde{\cal B}=(\mathfrak{f}\,\Xi-\tilde\Xi)-\frac{\ell\,(\mathfrak{g}-1)}{\tilde x_n}\ ,
\end{gathered}
\label{eq:mismatch}
\end{equation}
where $\mathfrak{f}=\mathfrak{f}_{p,n}$, $\mathfrak{g}=\mathfrak{g}_{p,n}$, and $\Omega=\psi_{\ell+1}/\psi_\ell=1/[{\cal A}_{\ell+1}+(\ell+1)/z]$ and $\Xi=\zeta_{\ell-1}/\zeta_\ell=1/(\ell/z-{\cal B}_{\ell-1})$ are small ratios at $z=x_n$ (with tildes, at $z=\tilde x_n$).
The difference $\mathfrak{g}-1$ is evaluated directly from the material constants, e.g.\ $\mathfrak{g}_{M,n}-1=(\mu_{n+1}-\mu_n)/\mu_n$, so that the leading parts of the mismatches are subtracted analytically and only the small ratios $\Omega$ and $\Xi$ are subtracted numerically.
For later use we note that the maps $\tilde\rho(\rho)$ and $\sigma(\tilde\sigma)$ of Eq.~\eqref{eq:mismatch} are M\"obius transformations of $\rho$ and of $\tilde\sigma$, respectively. A M\"obius transformation is a bijective holomorphic map of the Riemann sphere onto itself, so that, for instance, a divergent $\rho$ is mapped onto a finite $\tilde\rho$ (\ref{app:ttrr}).

The complete algorithm can now be stated.
\begin{enumerate}

\item For each $\ell$ and polarization $p$, i.e.\ in each channel, the dressed coefficient $\rho$ is first swept outwards, starting from $\rho_1(r_1)=0$, which expresses the regularity at the origin.
For a perfectly conducting core (Sec.~\ref{sc:bc}), the recurrence starts instead at the core surface with $\rho_2(r_1)=-1$ for the TE and $\rho_2(r_1)=-{\cal A}_\ell(\tilde x_1)/{\cal B}_\ell(\tilde x_1)$ for the TM terms.
These two starting values, each of which is of order unity, are the limits of $\tilde\rho$ in Eq.~\eqref{eq:mapout} for $\tilde\Lambda\to\infty$, i.e.\ for $u_2(\tilde x_1)=0$, and for $\tilde\Lambda\to0$, i.e.\ for $u_2'(\tilde x_1)=0$, respectively.
This case is not implemented in the version of PyStratify used here.

\item At each interface $n=1,\dots,N$, the outer-side coefficient $\tilde\rho$ follows from Eq.~\eqref{eq:mismatch} and, for $n<N$, is carried by the intrashell propagator to the next interface, $\rho_{n+1}(r_{n+1})=\tilde\rho\,{\cal C}_{n+1}(r_n,r_{n+1})$.

\item The coefficient $\sigma$ is then swept inwards, starting from $\sigma_{N+1}\equiv0$, which expresses the absence of an incoming wave.

\item At each interface $n=N,\dots,1$, the inner-side coefficient $\sigma$ follows from Eq.~\eqref{eq:mismatch} and, for $n>1$, is carried by the intrashell propagator to the previous interface, $\sigma_{n}(r_{n-1})=\sigma\,{\cal C}_{n}(r_{n-1},r_{n})$.

\item Eventually, both coefficients are carried to the emitter at the radius $r_d$ in shell $n_d$ (argument $x_d$), $\rho=\rho_{n_d}(r_{n_d-1})\,{\cal C}_{n_d}(r_{n_d-1},r_d)$ and $\sigma=\sigma_{n_d}(r_{n_d})\,{\cal C}_{n_d}(r_d,r_{n_d})$, with $\rho=0$ for $n_d=1$ and $\sigma=0$ for $n_d=N+1$, and the combination ${\cal W}=1-\rho\sigma$ is formed.

\end{enumerate}
Analogous quantities appear in the recursive algorithms of Refs.~\cite{Wu1997a,Yang2003} for the scattering by a multilayered sphere.
In those algorithms, the quantity carried outwards from the core, from one interface to the next, is the logarithmic derivative of the regular solution, which is the counterpart of $\tilde\Lambda$ of Eq.~\eqref{eq:mapout}.
Within a shell, it is carried from the inner to the outer boundary by means of ratios of Riccati--Bessel functions taken at these two boundaries, which are the counterparts of the intrashell  propagator ${\cal C}_n$ of Eq.~\eqref{eq:G}.

The distinguishing feature of our approach is to
recursively move $\rho$ and $\sigma$ throughout the multilayered sphere. The latter makes the geometric factors explicit, which is precisely what allows one to treat emitters inside the sphere and to arrive at the normalized decay rates below.

Interface responses (Sec.~\ref{sc:responses}) enter the maps through Eq.~\eqref{eq:matchresp}.
The logarithmic derivative on the outer side becomes $\tilde\Lambda=\mathfrak{f}\,(\Lambda-t_{\rm d})/(1+t_{\rm v}\Lambda)$, and the map $\tilde\rho(\rho)$ of Eq.~\eqref{eq:mismatch} acquires additive terms,
\begin{equation}
\tilde\rho=\frac{\mathfrak{m}_1-\mathfrak{f}t_{\rm d}-t_{\rm v}\tilde{\cal A}{\cal A}+\rho\,(\mathfrak{f}{\cal B}-\tilde{\cal A}-\mathfrak{f}t_{\rm d}-t_{\rm v}\tilde{\cal A}{\cal B})}{\tilde{\cal B}-\mathfrak{f}{\cal A}+\mathfrak{f}t_{\rm d}+t_{\rm v}\tilde{\cal B}{\cal A}-\rho\,(\mathfrak{m}_2-\mathfrak{f}t_{\rm d}-t_{\rm v}\tilde{\cal B}{\cal B})}\ ,
\label{eq:mapresp}
\end{equation}
and likewise the inward map, while the cancellation-free mismatches $\mathfrak{m}_1$ and $\mathfrak{m}_2$ are kept.
The power absorbed by the response is the jump of the radial Poynting flux across the interface.
Since the matching without response conserves this flux exactly, the jump is written with the response terms $t_{\rm v}$, $t_{\rm d}$ and $\tau-1$ alone, so that the absorbed power is not obtained as the difference of two nearly equal fluxes (\ref{app:sheets}).

\subsubsection{Chiral shells}
\label{sc:chishell}
In a structure with chiral shells the two channels of every shell are coupled, and $\rho$ and $\sigma$ become $2\times2$ matrices per multipole order, $\rho=\Upsilon R\,\Psi^{-1}$ and $\sigma=\Psi S\,\Upsilon^{-1}$, where $\Psi$ and $\Upsilon$ are diagonal with the elements $\psi_\ell(k_\pm r)$ and $\zeta_\ell(k_\pm r)$.
Within a chiral shell, each element of $\rho$ is carried by the factor $\zeta_\ell(kr_>)/\zeta_\ell(kr_<)$ of the channel of its row times the factor $\psi_\ell(kr_<)/\psi_\ell(kr_>)$ of the channel of its column, $k$ being $k_+$ or $k_-$.
This is again the geometric factor $(r_</r_>)^{2\ell+2}$ times ratios of ${\cal P}_\ell$ and $\bar j_\ell$ at the two wavenumbers.
The transition across an interface is then described by the $2\times2$ matrix maps
\begin{equation}
\begin{gathered}
\tilde\rho=\tilde\Theta^{-1}({\sf M}_{11}+{\sf M}_{12}\rho)({\sf M}_{21}+{\sf M}_{22}\rho)^{-1}\tilde\Theta\ ,\\
\sigma=(\check\sigma {\sf M}_{11}-{\sf M}_{21})^{-1}({\sf M}_{22}-\check\sigma {\sf M}_{12})\ ,\qquad \check\sigma=\tilde\Theta\tilde\sigma\tilde\Theta^{-1}\ ,
\end{gathered}
\label{eq:mapmatrix}
\end{equation}
with the diagonal matrix $\tilde\Theta=\tilde{\cal B}-\tilde{\cal A}$ and the $2\times2$ coefficients ${\sf M}_{11}={\sf K}_{\rm d}{\cal A}-\tilde{\cal A}{\sf K}_{\rm v}$, ${\sf M}_{12}={\sf K}_{\rm d}{\cal B}-\tilde{\cal A}{\sf K}_{\rm v}$, ${\sf M}_{21}=\tilde{\cal B}{\sf K}_{\rm v}-{\sf K}_{\rm d}{\cal A}$ and ${\sf M}_{22}=\tilde{\cal B}{\sf K}_{\rm v}-{\sf K}_{\rm d}{\cal B}$.
Here ${\sf K}_{\rm v,d}=\tilde{\sf X}{\sf C}_{\rm v,d}{\sf X}^{-1}$ with ${\sf X}={\rm diag}(x_+,x_-)$, and ${\cal A}$ and ${\cal B}$ are diagonal.
For $\kappa=0$ in \eqref{eq:chish}, the matrix maps \eqref{eq:mapmatrix} reduce, as expected, to the scalar maps \eqref{eq:mismatch} of the two polarizations.
One point requires attention.
In the helicity basis, the TE mismatch is the difference of two terms proportional to $(\ell+1)/x$, which loses about $\epsilon(\ell/x)^2$ of the small TE parts at high order.
The maps \eqref{eq:mapmatrix} are therefore evaluated in the (TM, TE) basis, with the leading parts of ${\sf M}_{11}$ and ${\sf M}_{22}$ written as $(\ell+1){\cal E}{\sf X}^{-1}$ and $\ell\,{\cal E}{\sf X}^{-1}$ through a contrast matrix, defined as ${\cal E}=\tilde{\sf X}{\sf C}_{\rm d}{\sf X}^{-1}-{\sf C}_{\rm v}$.
The latter is obtained in closed form from the material differences. Its TE element vanishes exactly between achiral nonmagnetic media (\ref{app:chiral}).
The emitter is placed in an achiral shell, where both channels share one wavenumber, and $\rho$ and $\sigma$  are there taken to the (TM, TE) basis.

\subsection{Normalized decay rates}
\label{sc:normrates}

\subsubsection{The total decay rate and frequency shift}
\label{sc:rate}
First consider the total decay rate.
With $u^{\rm reg}\propto\psi_\ell(x)[1+\rho]$, $u^{\rm out}\propto\zeta_\ell(x)[1+\sigma]$ and $W\propto 1-\rho\sigma$, Eq.~\eqref{eq:total} becomes, in the shell normalization,
\begin{equation}
\begin{split}
\dfrac{\Gm^{\perp}_{\rm tot}}{\Gm_{\rm rad;0}}
& = 1+\dfrac{3}{2 x_d^4} \sum_{\ell=1}^{\infty}\ell(\ell+1)(2\ell+1)\, \Re\left[{\cal P}_\ell(x_d)\,{\cal S}_{p\ell}\right] \ , \\
\dfrac{\Gm^{\parallel}_{\rm tot}}{\Gm_{\rm rad;0}}
& = 1+\dfrac{3}{4 x_d^2} \sum_{\ell=1}^{\infty}(2\ell+1)\, \Re\left[{\cal P}_\ell(x_d)\left({\cal S}_{\bar p\ell}+{\cal S}^{\rm d}_{p\ell}\right)\right] \ ,
\end{split}
\label{eq:totalnorm}
\end{equation}
where
\begin{equation}
{\cal S}=\frac{\rho+\sigma+2\rho\sigma}{1-\rho\sigma}\ ,\qquad
{\cal S}^{\rm d}=\frac{\rho\,{\cal B}^2+\sigma\,{\cal A}^2+2\rho\sigma\,{\cal A}{\cal B}}{1-\rho\sigma}\ ,
\label{eq:S}
\end{equation}
with ${\cal A}$ and ${\cal B}$ at $x_d$, and with $\rho$ and $\sigma$ of polarization $p$ (or $\bar p$) evaluated at the emitter position.
The ``$1$'' in Eq.~\eqref{eq:totalnorm} is the free-space part, which is summed analytically.
Computed term by term, it would be the series of Eq.~\eqref{eq:total} with $u^{\rm reg}u^{\rm out}/W=\psi_\ell\zeta_\ell$, whose $\ell$th term contains $\Re\,{\cal P}_\ell(x_d)=\psi_\ell^2(x_d)$.
The series converges only after $\ell\gtrsim x_d$ terms. For $x_d\ll 1$ each of its terms is the small real part of a nearly imaginary number: $\Re\,{\cal P}_\ell=\psi_\ell^2$ is smaller than $|\Im\,{\cal P}_\ell|\simeq x_d/(2\ell+1)$ by a factor of about $x_d^{2\ell+1}/[(2\ell+1)!!\,(2\ell-1)!!]$, as illustrated in Sec.~\ref{sc:nanoshell}.
Each of the remaining terms is the product of ${\cal P}_\ell(x_d)={\cal O}(1)$, and of $\rho$ and $\sigma$, which carry the geometric factor $(r_</r_>)^{2\ell+1}$ of the nearest interface explicitly.
Equations~\eqref{eq:totalnorm} are the multilayer analogue of Eqs.~(35) and (37) of Ref.~\cite{Majic2020}, as demonstrated for Eq.~(35) of Ref.~\cite{Majic2020} in Sec.~\ref{sc:homog} below.

It is worthwhile to notice that for real arguments Eq.~\eqref{eq:Pw} yields $\Re\,{\cal P}_\ell=\psi_\ell^2=\Im\,{\cal B}_\ell/|{\cal B}_\ell-{\cal A}_\ell|^2$ as the ratio of positive quantities, and not as the small real part of a nearly imaginary number. The small imaginary part $\Im\,{\cal B}_\ell=\Im\,{\cal B}_{\ell-1}/|\ell/z-{\cal B}_{\ell-1}|^2$ is carried multiplicatively by its recurrence.
As a result, the nearly imaginary terms of Eq.~\eqref{eq:totalnorm} close to a lossless interface, which describe the reactive near field, keep their small real parts.
This is what the two lossless structures of Sec.~\ref{sc:accuracy} test: there, the same recursion carried as complex logarithms loses up to seven valid digits of $\Gm_{\rm tot}$, whereas the present formulation keeps $14$ valid digits with more than $2\times10^4$ terms.

The frequency shift \eqref{eq:shift} follows from the imaginary parts of the same terms,
\begin{equation}
\begin{split}
\frac{\delta\om^{\perp}}{\Gm_{\rm rad;0}} &= \frac{3}{4 x_d^4} \sum_{\ell=1}^{\infty}\ell(\ell+1)(2\ell+1)\, \Im\left[{\cal P}_\ell\,{\cal S}_{p\ell}\right] ,\\
\frac{\delta\om^{\parallel}}{\Gm_{\rm rad;0}} &= \frac{3}{8 x_d^2} \sum_{\ell=1}^{\infty}(2\ell+1)\, \Im\left[{\cal P}_\ell\left({\cal S}_{\bar p\ell}+{\cal S}^{\rm d}_{p\ell}\right)\right] .
\end{split}
\label{eq:shiftnorm}
\end{equation}
Close to a lossless interface, the high-order terms are nearly imaginary.
Their imaginary parts make up the frequency shift, whereas their small real parts yield the decay rate. They both keep all their valid digits for the reasons just outlined.

\subsubsection{The radiative rate}
\label{sc:rrate}
The radiative rate can be determined from the power that the dipole radiates to spatial infinity~\cite{Ruppin1982,Chew1987,Chew1988}.
As shown in Secs.~\ref{sc:bc} and \ref{sc:decr}, this power is determined by the coefficients $D_{p\ell m}$ of the physical solution in the host, and hence by the radiated amplitude ${\cal F}_{p\ell}$ of Eq.~\eqref{eq:F}.
In the notation of Sec.~\ref{sc:ratios}, with the outgoing solution normalized to $B_{N+1}=1$ in the host as in Eq.~\eqref{eq:regout}, the quantity $W_{p\ell}$ of Eq.~\eqref{eq:W} is $W_{p\ell}=A_{n_d}B_{n_d}{\cal W}$.
In addition to $\rho$ and $\sigma$, the radiative rate thus requires the amplitude $B_{n_d}$ of the outgoing solution in the emitter shell, which follows from the matching conditions \eqref{eq:match} at the interfaces $n=n_d,\dots,N$.

In ${\cal F}_{p\ell}=u^{\rm reg}/(B_{n_d}A_{n_d}{\cal W})$ the wavenumber factors $(k_{n+1}/k_n)^{\ell+1}$ of consecutive interfaces cancel pairwise, or telescope, into $(k_h/k_d)^{\ell+1}$, which combines with the factor $(k_dr_d)^{\ell+1}$ of $\psi_\ell(x_d)$ into the free-space factor, leaving
\begin{equation}
\begin{split}
{\cal F}_{p\ell}(x_d)&=\frac{(k_hr_d)^{\ell+1}}{(2\ell+1)!!}\;\frac{\bar j_\ell(x_d)\,(1+\rho)}{1-\rho\sigma}\;\prod_{n=n_d}^{N}{\cal K}_{p\ell,n}\ ,
\\
{\cal F}'_{p\ell}(x_d)&=\frac{(k_hr_d)^{\ell+1}}{(2\ell+1)!!}\;\frac{\bar j_\ell(x_d)\,({\cal A}+\rho{\cal B})}{1-\rho\sigma}\;\prod_{n=n_d}^{N}{\cal K}_{p\ell,n}\ ,
\end{split}
\label{eq:Fnorm}
\end{equation}
where
\begin{equation}
{\cal K}_{p\ell,n}=\frac{{\cal P}_\ell(x_n)\,\bar j_\ell(\tilde x_n)}{{\cal P}_\ell(\tilde x_n)\,\bar j_\ell(x_n)}\times
\begin{cases}
\dfrac{1+\sigma}{c^{\rm v}_{p,n}(1+\tilde\sigma)} & \text{(value matching)},\\[10pt]
\dfrac{\sigma{\cal A}(x_n)+{\cal B}(x_n)}{c^{\rm d}_{p,n}[\tilde\sigma{\cal A}(\tilde x_n)+{\cal B}(\tilde x_n)]} & \text{(derivative matching)},
\end{cases}
\label{eq:C}
\end{equation}
and $\sigma$, $\tilde\sigma$ are the inner- and outer-side ratios at interface $n$.

The two forms in Eq.~\eqref{eq:C} are equivalent. In practice, the better-conditioned one is used, namely the one with the larger of $\min[|1+\sigma|/(1+|\sigma|),\,|1+\tilde\sigma|/(1+|\tilde\sigma|)]$ and $\min[|\sigma{\cal A}+{\cal B}|/(|\sigma{\cal A}|+|{\cal B}|),\,|\tilde\sigma\tilde{\cal A}+\tilde{\cal B}|/(|\tilde\sigma\tilde{\cal A}|+|\tilde{\cal B}|)]$, which avoids the zeros of the outgoing field and its derivative.
For $\ell\to\infty$, the outer-side $\tilde\sigma$ vanishes as $(r_n/r_{n+1})^{2\ell+1}$, whereas the inner-side $\sigma$ tends to the quasi-static reflection coefficient $(\mathfrak{f}_{p,n}-\tilde\eta_n)/(\mathfrak{f}_{p,n}+\tilde\eta_n)$, and both forms of Eq.~\eqref{eq:C} give ${\cal K}_{p\ell,n}\to2\tilde\eta_n\mathfrak{f}_{p,n}/[c^{\rm v}_{p,n}(\mathfrak{f}_{p,n}+\tilde\eta_n)]$, i.e.\ $2\mu_{n+1}/(\mu_n+\mu_{n+1})$ for the TE terms, which is $1$ at a nonmagnetic interface, and $(\tilde\eta_n/\tilde\mu_n)\,2\veps_{n+1}/(\veps_n+\veps_{n+1})$ for the TM terms; without the sphere ${\cal F}_{p\ell}=(kr_d)^{\ell+1}\bar j_\ell(kr_d)/(2\ell+1)!!=\psi_\ell(kr_d)$, as it should.
The only explicit factor that remains, $(k_hr_d)^{\ell+1}/(2\ell+1)!!$, is the free-space radiation amplitude.
Its logarithm, $(\ell+1)\ln(k_hr_d)-\ln(2\ell+1)!!$ with $\ln(2\ell+1)!!=\ln(2\ell+1)!-\ell\ln2-\ln\ell!$, is added to the logarithms \eqref{eq:jlnrec} of the $\bar j_\ell$ factors, and only the sum is exponentiated into the final number.

For an emitter in the host, this factor decays for $\ell\gtrsim k_hr_d$, so that the radiative series converges after about $k_hr_d$ terms, irrespective of how close the emitter is to the sphere~\cite{Majic2020}.
For an emitter inside the sphere, the $\bar j_\ell$ factors partly compensate this factor, and the series extends to $\ell$ of the order of the smaller of $k_dr_d$ and $k_hr_N$, which is again independent of the distance from the interfaces.
For $n_d=N+1$ the product in Eq.~\eqref{eq:Fnorm} is empty, and ${\cal F}_{p\ell}=[x_d^{\ell+1}/(2\ell+1)!!]\,\bar j_\ell(x_d)(1+\rho)=\psi_\ell(x_d)+\mathbb{T}_{p\ell}\zeta_\ell(x_d)$.

\subsubsection{The nonradiative rate}
\label{sc:nrrate}
The nonradiative rate follows from the energy balance \eqref{eq:balance}, $\Gm_{\rm nrad}=\Gm_{\rm tot}-\Gm_{\rm rad}$. Both rates on the right-hand side are now computed stably.
Its relative error, which is of the order of $\epsilon\,\Gm_{\rm rad}/\Gm_{\rm nrad}$, is negligible close to metals, where $\Gm_{\rm nrad}$ exceeds $\Gm_{\rm rad}$ by the respective factors of about $10$ (MD) to $10^4$ (ED) at $1$~nm and of $10^2$ to $10^7$ at $0.1$~nm from a gold surface (Sec.~\ref{sc:nanoshell}).
Although the multipole series of $\Gm_{\rm tot}$ and $\Gm_{\rm rad}$ converge slowly there, this is nevertheless the most economical route.

If the nonradiative rate is to be resolved into the contributions of the individual lossy shells, or if $\Gm_{\rm nrad}\ll\Gm_{\rm rad}$, Eqs.~\eqref{eq:decay} have to be evaluated directly.
The coefficients $({\cal X},{\cal Y})_{p\ell;a}$ then follow from outward and inward sweeps of the same form as those of Sec.~\ref{sc:ratios}, with the better-conditioned of the two forms of Eq.~\eqref{eq:C} at each interface; in PyStratify these sweeps belong to the logarithmic route described at the end of this subsection. The integrals \eqref{eq:Iabs} have the closed form given by Lommel's integration formulas (cf.\ Appendix~C of Ref.~\cite{Rasskazov19JOSAA}),
\begin{equation}
\int |\Phi_\nu(k r)|^2 r^2{\rm d}r=\left[\frac{r^2\,\Im\big(k^*\Phi_{\nu-1}^*(kr)\,\Phi_\nu(kr)\big)}{\Im(k^2)}\right],\qquad \Phi_\nu={\cal X} j_\nu+{\cal Y} h_\nu\ ,
\label{eq:lommel}
\end{equation}
with volume integrals ${\cal I}_{M\ell}=\int|\Phi_\ell|^2r^2{\rm d}r$ and ${\cal I}_{E\ell}=\int[(\ell+1)|\Phi_{\ell-1}|^2+\ell|\Phi_{\ell+1}|^2]r^2{\rm d}r/(2\ell+1)$ taken over the shell.

For $\ell\gg|k|r$, the boundary term in Eq.~\eqref{eq:lommel} is the small imaginary part of a nearly real number, which costs about $\log_{10}[\ell^2/\Im(k^2r^2)]$ valid digits.
This loss is avoided by splitting $|\Phi_\nu|^2$ into its $jj$, $hh$ and $jh$ parts and by carrying $\Im(k^*j_\nu/j_{\nu-1})$ and $\Im(k\,h_{\nu-1}/h_\nu)$ by their downward and upward three-term recurrences, respectively, which add only positive terms at high order.

For weakly lossy shells ($|\Im k|<10^{-3}|k|$, where $\Im k^2\to0$), and whenever the boundary terms cancel by more than five digits, Gauss--Legendre quadrature is used instead.
In PyStratify these steps are implemented with all quantities carried as complex logarithms.
These logarithms grow as $\ell\ln(\ell/x)$, and their rounding matters whenever $10^3$--$10^4$ multipoles are summed near an absorbing layer.
The latter limits the loss integrals to $10$--$11$ valid digits at $0.1$ and $0.05$~nm (Sec.~\ref{sc:limitations}), whereas $\Gm_{\rm tot}$ and $\Gm_{\rm rad}$ are not affected.

\subsubsection{Additional emitters}
\label{sc:source}
Sources other than radial or tangential dipoles are treated in the same way.
For an emitter with electric and magnetic dipole moments of arbitrary orientations and relative phase, or with electric and magnetic quadrupole moments (\ref{app:quad}), each family of vector multipoles enters through a value coefficient $b_{\rm v}$ and a derivative coefficient $b_{\rm d}$ per polarization.
They are combined in the ratio form $b_{\rm v}u_\ell-b_{\rm d}u_{\ell+1}$, so that the leading small-argument parts of the quadrupole couplings cancel analytically.
The reflected power is a bilinear form $\sum_{ij}M_{ij}b_ib_j^*$ in these coefficients, whose kernel $M_{ij}$ is symmetric by reciprocity. Consequently, only the real parts of the products $b_ib_j^*$ contribute.
With the real and imaginary parts of $b_{\rm v}$ and $b_{\rm d}$ taken separately, each source splits into two \textit{real} functionals, and each of them contributes ${\cal P}_\ell(\rho({\cal B}^{\rm b})^2+\sigma({\cal A}^{\rm b})^2+2\rho\sigma{\cal A}^{\rm b}{\cal B}^{\rm b})/(1-\rho\sigma)$, with ${\cal A}^{\rm b}=b_{\rm v}-b_{\rm d}\Omega$ and ${\cal B}^{\rm b}=b_{\rm v}-b_{\rm d}\zeta_{\ell+1}/\zeta_\ell$.
Real weights keep the small real parts of these forms at full precision.
The latter would not be possible to achieve with complex combination of the two polarizations.

With chiral shells, the TM and TE parts of each functional are collected into two-component vectors ${\cal A}^{\rm b}$ and ${\cal B}^{\rm b}$ over the two polarizations, $\rho$ and $\sigma$ are the $2\times2$ matrices of Sec.~\ref{sc:ratios}, symmetric by reciprocity, and the quadratic form of the preceding paragraph becomes
\begin{equation}
\begin{split}
{\cal P}_\ell\Big[&({\cal A}^{\rm b})^{\rm T}\sigma{\cal A}^{\rm b}+({\cal B}^{\rm b})^{\rm T}\rho{\cal B}^{\rm b}+({\cal B}^{\rm b})^{\rm T}\rho\sigma{\cal A}^{\rm b}\\
&+\big(({\cal A}^{\rm b})^{\rm T}+({\cal B}^{\rm b})^{\rm T}\rho\big)\,\sigma\rho\,(1-\sigma\rho)^{-1}({\cal B}^{\rm b}+\sigma{\cal A}^{\rm b})\Big],
\end{split}
\label{eq:Smatrix}
\end{equation}
which reduces to the scalar form for $\kappa=0$ in \eqref{eq:chish}.
The free-space part of the dyadic does not enter Eq.~\eqref{eq:Smatrix}, so that the scattered contribution is obtained without subtracting the free-space term from the total.
The radiated amplitudes follow from the outgoing amplitudes scaled by $\zeta_\ell$ at every interface, whose transfers across an interface are of order unity, so that no factors $(k_+/k_-)^\ell$ appear.

\subsection{The normalized two-point dyadic}
\label{sc:twopoint}
For two separate points in the same lossless shell, at the radii $r_<\le r_>$, and radial functionals ${\cal U}$ at $r_<$ and ${\cal V}$ at $r_>$, which act on the radial function and its derivative, the scattered part of Eq.~\eqref{eq:g2x} becomes
\begin{equation}
\begin{split}
\frac{\psi_\ell(x_<)\zeta_\ell(x_>)}{1-RS}\,\Big[&\sigma_>{\cal U}({\cal A}_<){\cal V}({\cal A}_>)+\rho_<\sigma_>{\cal U}({\cal B}_<){\cal V}({\cal A}_>)\\
&+\rho_<{\cal U}({\cal B}_<){\cal V}({\cal B}_>)+R S\,{\cal U}({\cal A}_<){\cal V}({\cal B}_>)\Big]\ .
\end{split}
\label{eq:g2norm}
\end{equation}
Here the subscripts $<$ and $>$ refer to the two points, ${\cal U}({\cal A})$ denotes the functional applied to $\psi_\ell$ and divided by $\psi_\ell$ (and similarly for ${\cal B}$ and $\zeta_\ell$), and $RS=\rho_<\sigma_<=\rho_>\sigma_>$.
The product
\begin{equation}
\psi_\ell(x_<)\zeta_\ell(x_>)={\cal P}_\ell(x_>)\left(\frac{r_<}{r_>}\right)^{\ell+1}\frac{\bar j_\ell(x_<)}{\bar j_\ell(x_>)}
\label{eq:psizeta12}
\end{equation}
is the geometric factor of the free propagation times quantities of order unity, and for $r_<=r_>$ Eq.~\eqref{eq:g2norm} reduces to the forms \eqref{eq:S}.
For points in different shells, $r_<$ in shell $n_<$ and $r_>$ in shell $n_>\,>n_<$, the whole field at $r_>$ of a source at $r_<$ is
\begin{equation}
\begin{split}
&{\cal P}_\ell(x_>)\left(\frac{r_<}{r_>}\right)^{\ell+1}\frac{\bar j_\ell(x_<)}{\bar j_\ell(x_>)}\prod_{n=n_<}^{n_>-1}{\cal K}_{p\ell,n}\\
&\times\frac{\big[{\cal U}({\cal A}_<)+\rho_<{\cal U}({\cal B}_<)\big]\big[{\cal V}({\cal B}_>)+\sigma_>{\cal V}({\cal A}_>)\big]}{1-R S}\ ,
\end{split}
\label{eq:g2cross}
\end{equation}
with ${\cal K}_{p\ell,n}$ of Eq.~\eqref{eq:C} and $RS$ at $r_<$, the wavenumber factors telescoping as in Eq.~\eqref{eq:Fnorm}.
The opposite case, a source at $r_>$, follows from the reciprocity relation \eqref{eq:recip}.
The dyadic is assembled in a frame with $\vvr_1$ on the polar axis and $\vvr_2$ in a meridian plane, where only the families $m=0,\pm 1$ of the vector multipoles contribute [cf.\ Eq.~\eqref{eq:dyadicmsum}]. The free-space part is added in closed form when both points are in the same shell.
The terms of these series decay geometrically, but they also oscillate with $\ell$ through the angular functions.
Their remainder is therefore estimated from an envelope, in which the angular functions are replaced by their bounds, $1$ for $P_\ell$ and $\ell(\ell+1)/2$ for the angular functions of the tangential components, which is exact on the axis and overestimates the remainder elsewhere.

According to Eq.~\eqref{eq:dyadicmsum}, the dyadic depends on the radii of the two points through the partial Green's functions and their derivatives, and on the two directions only through the Legendre polynomials $P_\ell(\cos\Theta)$ and their derivatives.
For field points at one radius, the partial Green's functions are therefore computed once, and the Legendre polynomials of all the field points follow from a single recurrence in $\ell$.
PyStratify's \texttt{green\_\allowbreak dyadic} accepts an array of field points and treats the field points at one radius in this way.
For the $40$ arc separations of the two radial emitters considered in Sec.~\ref{sc:apptransfer}, the dyadic then takes $1.1$ times as long as for a single separation.
This is more than $30$ times less than when the separations are computed one by one, and the two results agree to $2\times10^{-14}$.

\subsection{Reduction to a homogeneous sphere}
\label{sc:homog}
For a homogeneous sphere of radius $r_1$ ($N=1$), and an emitter in the host at $r_d$, one has $\sigma=0$ and $\rho=\tilde\rho_1\,{\cal C}_2(r_1,r_d)$, where $\tilde\rho_1=\rho_2(r_1)=\mathbb{T}_{p\ell}\zeta_\ell(\tilde x_1)/\psi_\ell(\tilde x_1)$.
With the normalized susceptibility $\bar\Delta_\ell$ of Majic and Le Ru, $\mathbb{T}_{E\ell}=i(2\ell+1)x^{2\ell+1}\bar\Delta_\ell/(2\ell+1)!!^2$ with $x=\tilde x_1=k_hr_1$~\cite[Eq.~(18)]{Majic2020}, one finds
\begin{equation}
\begin{gathered}
\tilde\rho_1=\bar\Delta_\ell\,\frac{\bar h_\ell(x)}{\bar j_\ell(x)}\ ,\\
{\cal P}_\ell(x_d)\,\rho={\mathbb T}_{E\ell}\,\zeta_\ell^2(x_d)=-\frac{i\,x_d}{2\ell+1}\left(\frac{r_1}{r_d}\right)^{2\ell+1}\bar\Delta_\ell\,\bar h_\ell^2(x_d)\ ,
\end{gathered}
\end{equation}
with $x_d=k_hr_d$, and the first of Eqs.~\eqref{eq:totalnorm} becomes $1+\frac{3}{2x_d^3}\sum_\ell\ell(\ell+1)(r_1/r_d)^{2\ell+1}\Im[\bar\Delta_\ell\bar h_\ell^2(x_d)]$, which is Eq.~(35) of Ref.~\cite{Majic2020}.
(Their Eq.~(35) follows exactly from their Eq.~(34), although their intermediate Eq.~(29) for the scattered field contains a misprint; see \ref{app:majic}.)
Thus the outer-side ratio $\tilde\rho_n=\rho_{n+1}(r_n)$ plays the role of $\bar\Delta_\ell$ at every interface, and ${\cal C}_n$ supplies the factors $(r_{n-1}/r_n)^{2\ell+1}$ between consecutive interfaces.
For lossless spheres, Ref.~\cite{Majic2020} notes that $\Re\{\Delta_\ell h_\ell^2(x_d)\}$ is severely inaccurate in all their implementations; in the present formulation the corresponding real parts keep their full precision (Sec.~\ref{sc:valid}).

\subsection{Truncation}
\label{sc:trunc}
For $\ell\to\infty$ the terms of Eqs.~\eqref{eq:totalnorm} decay as ${\cal Q}^\ell$ times a power of $\ell$, where ${\cal Q}=\max_n(r_</r_>)^2$ over the interfaces, and $r_<$ and $r_>$ are the smaller and the larger of $r_n$ and $r_d$.
PyStratify's \texttt{decay\_\allowbreak rates} therefore starts from
\bg
L=1.25\ln[\epsilon_{\rm tol}(1-{\cal Q})]/\ln{\cal Q}+16,
\lb{eq:L}
\eg
i.e.\ from $1.25$ times the order at which a geometric series of ratio ${\cal Q}$ leaves a tail equal to the tolerance $\epsilon_{\rm tol}$, plus $16$ orders (and from at least $32$ orders and the near-field truncation of Ref.~\cite{Allardice2014}).
It then doubles $L$ until the remainder, estimated as the last term times ${\cal Q}_L/(1-{\cal Q}_L)$ with ${\cal Q}_L$ the largest ratio of consecutive terms among the last four, is below $\epsilon_{\rm tol}$ times the sum. The test is applied to the moduli of the complex terms of Eqs.~\eqref{eq:totalnorm} and \eqref{eq:shiftnorm}, so that the rate and the frequency shift converge together, and \texttt{normalized\_\allowbreak decay\_\allowbreak rates} applies it to the electric and the magnetic dipole series alike unless $L$ is given.
Note that stopping when the last term alone is small would underestimate the remainder by the factor $1/(1-{\cal Q})$, which amounts to $36$ at $1$~nm from a sphere of radius $70$~nm.

For an MD near a nonmagnetic metal, the TE terms are smaller than the TM terms by a factor of the order of $|x_n/\ell|^2$ at high order, because the quasi-static TE reflection $(\mu_{\rm in}-\mu_{\rm out})/(\mu_{\rm in}+\mu_{\rm out})$ vanishes, and somewhat fewer orders suffice (Sec.~\ref{sc:nanoshell}).
Thin metal shells, on the other hand, support coupled film plasmons, whose contribution peaks at $\ell$ of the order of the ratio of the radius to the shell thickness, rather than at small $\ell$.
A truncation based on the geometry alone must therefore be backed by the remainder test.

Near a lossless interface the terms of the complex series decay with the same ratio ${\cal Q}$, but their real parts become negligible compared with the total decay rate after a few orders, whereas their imaginary parts are not negligible compared with the frequency shift.
As a result, Eq.~\eqref{eq:shiftnorm} may require $10^4$ multipoles where Eq.~\eqref{eq:totalnorm} needs ten (Sec.~\ref{sc:appshell}).

\section{Numerical validation}
\label{sc:valid}
\subsection{Comparison with extended-precision references}
\label{sc:accuracy}
\begin{figure}[htbp]
\centering
\includegraphics[width=\linewidth]{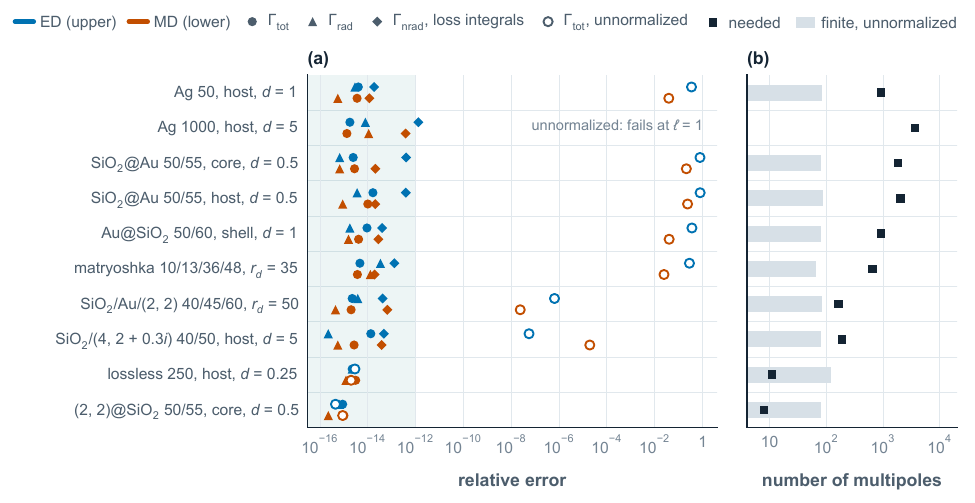}
\caption{Accuracy for ten structures and both dipole types; Table~\ref{tab:s1} lists the values. (a) Maximum relative error over both orientations of the shell-normalized decay rates against extended-precision transfer matrices with the same number of multipoles (ED in the upper, MD in the lower row of each structure): $\Gm_{\rm tot}$ and $\Gm_{\rm rad}$ from Sec.~\ref{sc:stable} (PyStratify's \texttt{normalized\_\allowbreak decay\_\allowbreak rates}), $\Gm_{\rm nrad}$ from the loss integrals of Eqs.~\eqref{eq:decay}, \eqref{eq:Pi} and \eqref{eq:lommel} (PyStratify's \texttt{decay\_\allowbreak rates}; absorbing structures only), and $\Gm_{\rm tot}$ from the unnormalized Eq.~\eqref{eq:total} in double precision, summed over the orders before the first non-finite term (open circles); shaded: below $10^{-12}$. (b) Multipoles needed for $13$ valid digits of $\Gm_{\rm tot}$, i.e.\ the smallest $L$ whose partial sum is within a relative deviation of $10^{-13}$ of the converged one (worst of both dipoles and orientations), and the orders at which the unnormalized terms are finite (bars; none for the $1~\mu$m silver sphere). Radii, emitter radius $r_d$ and distance $d$ from the nearest interface in nm; matryoshka~\cite{Meng2017,Rasskazov20OSAC}: SiO$_2$/Au/SiO$_2$/Au; magnetic shells given as $(\veps,\mu)$; lossless sphere: $\eta=3.87$. Wavelength $633$~nm for Ag ($\eta=0.093+4i$) and the lossless sphere, in air; $690$~nm for the matryoshka and $614$~nm otherwise, with gold from Refs.~\cite{Etchegoin2006,Etchegoin2007} ($\eta=0.14+3.95i$ and $0.20+3.18i$); SiO$_2$: $1.45$; the host of all the structures at $614$ and $690$~nm is water ($1.33$).}
\label{fig:accuracy}
\end{figure}

In order to assess the accuracy of the formulation of Sec.~\ref{sc:stable}, its double-precision implementation in PyStratify (function \texttt{normalized\_\allowbreak decay\_\allowbreak rates}) has been compared with the $2\times2$ transfer matrices of Eqs.~\eqref{eq:bacmtm}--\eqref{eq:W} evaluated in extended precision with mpmath (\texttt{pystratify.\allowbreak references.\allowbreak layered\_\allowbreak decay\_\allowbreak rates}).
In these references the Riccati--Bessel functions are obtained from exact top values and the stable recurrences.
Ten structures and both dipole types have been considered.
The results are summarized in Fig.~\ref{fig:accuracy}, and the values are listed in Table~\ref{tab:s1} of \ref{app:tables}.
Gold is described throughout by the analytic model of Etchegoin \textit{et al.}~\cite{Etchegoin2006,Etchegoin2007}, and silver by $\eta=0.093+4i$ at $633$~nm, as in Ref.~\cite{Majic2020}.
The working precision of the references, $60$--$280$ decimal digits, is dictated by the cancellation $(r_{n+1}/r_n)^{2\ell}$ across the shells; every reference has been evaluated a second time with $60$ more digits, the two evaluations agree to $15$ valid digits, and the latter are the values used.
Both computations sum the same number $L$ of orders, chosen by the truncation of Sec.~\ref{sc:trunc} with $\epsilon_{\rm tol}=10^{-13}$, and doubling $L$ changes neither $\Gm_{\rm tot}$ nor $\Gm_{\rm rad}$ in double precision.

The nonradiative rate obtained from the volume integrals of Sec.~\ref{sc:decr} (PyStratify's \texttt{decay\_\allowbreak rates}) provides an independent route, which tests the normalization factors \eqref{eq:dcynorm} and the loss weights \eqref{eq:Pi}, including the purely magnetic loss of the $(\veps,\mu)=(4,2+0.3i)$ shell.
For the two lossless structures, this role is taken over by the identity $\Gm_{\rm tot}=\Gm_{\rm rad}$, which holds there to $14$ valid digits and tests ${\cal N}^{\rm shell}_{\rm rad}$ for the emitter inside the $(\veps,\mu)=(2,2)$ core.
For a comparison, the unnormalized formulas of Sec.~\ref{sc:decr} in double precision (\texttt{pystratify.\allowbreak references.\allowbreak classical\_\allowbreak decay\_\allowbreak rates}), summed over the orders before the first non-finite term, are shown as well.
The script that produces Fig.~\ref{fig:accuracy} and Table~\ref{tab:s1} is part of the code archive (see Data availability).
Parts of PyStratify and of these scripts were written with the help of an AI coding assistant (see the declaration of generative AI), and every result has been verified against the independent references described here and by the test suite of the package.

The total decay rates of the normalized formulation have $13$ or more valid digits in every case, the largest relative deviation from the references being $1.6\times10^{-14}$ [Fig.~\ref{fig:accuracy}(a)], with as many as $L=22\,620$ multipoles. The radiative rates and $\Gm_{\rm nrad}=\Gm_{\rm tot}-\Gm_{\rm rad}$ have $13$ valid digits as well, their largest relative errors being $3.4\times10^{-14}$ and $4.5\times10^{-14}$, respectively.
On one core of an Apple M3, a single emitter position and dipole type takes a few milliseconds for $L\le4345$ and a few tens of milliseconds for $L=22\,620$ (medians of five calls on an otherwise idle machine).
Last but not least, $\Gm_{\rm nrad}$ from Eqs.~\eqref{eq:decay} agrees with $\Gm_{\rm tot}-\Gm_{\rm rad}$ to $11$ valid digits, which confirms the factors of Eq.~\eqref{eq:dcynorm} for both dipole types and the magnetic-loss term of Eq.~\eqref{eq:Pi}.

The unnormalized expressions, on the other hand, break down after $65$--$86$ multipoles, whereas $650$--$2000$ multipoles are needed within $1$~nm of a metal [Fig.~\ref{fig:accuracy}(b)].
This leaves errors of $2$--$79\,\%$ in the total decay rate.
For the silver sphere of radius $1~\mu$m they fail already at $\ell=1$, because $h_\ell=j_\ell+iy_\ell$ cancels at the internal argument ($\Im x\approx40$).
Their radiative rates nevertheless remain accurate (to $13$ valid digits, not shown), since the radiative series converges before the overflow sets in.
For the two lossless structures (bottom rows of Fig.~\ref{fig:accuracy}) the slowly converging part of the total decay rate is purely reactive, and $\Gm_{\rm tot}=\Gm_{\rm rad}$.
Then $8$--$11$ multipoles suffice and even the unnormalized sums are accurate, whereas the truncation of Sec.~\ref{sc:trunc}, which tests the moduli of the complex terms and hence also their reactive part, sums $2121$ and $22\,620$ orders.
The normalized formulation keeps $14$ valid digits even with $22\,620$ terms.
In contrast, when the same recursion is carried as complex logarithms (the logarithmic route of PyStratify's \texttt{decay\_\allowbreak rates}), only $7$--$11$ valid digits of $\Gm_{\rm tot}$ survive.
The reason is that the phase of a logarithm carries an absolute rounding error, which is then amplified in the small real parts of the reactive terms, the nearly imaginary terms of Eq.~\eqref{eq:totalnorm} discussed in Sec.~\ref{sc:rate}.

The quantities of Secs.~\ref{sc:shiftobs}--\ref{sc:casimir} and the interface responses of Sec.~\ref{sc:responses} have been validated in the same manner, and the results are listed in Table~\ref{tab:new} of \ref{app:tables}.
The frequency shift agrees with extended-precision sums to $13$ valid digits $1$~nm from the gold of the nanoshell.
Next to the lossless sphere, $0.25$~nm away, where $24\,060$ multipoles are summed, $13$ valid digits are retained as well.
The two-point radial Green's function, for points in one shell and on the two opposite sides of the gold shell, agrees per order with extended-precision transfer matrices to $13$ valid digits.
For sheets and $d$-parameter interfaces, the references impose the boundary conditions \eqref{eq:gstc} and \eqref{eq:feibelman} directly on the fields of Eq.~\eqref{fvmultip}, independently of the maps of Sec.~\ref{sc:ratios}, and the agreement is $14$ valid digits.
The total decay rate of a radial dipole near a gold sphere with $d$-parameters reproduces the mesoscopic Mie theory of Gon\c{c}alves \textit{et al.}~\cite[Eqs.~(4a), (13a)]{Goncalves2020NC} to $14$ valid digits.
The $2\times2$ reflection matrices of structures with chiral shells agree with $80$-digit $4\times4$ transfer matrices to $13$ valid digits, and they are symmetric to $14$ valid digits, as reciprocity requires.
The sums at imaginary frequency, finally, agree with extended-precision references to $13$ valid digits.
In addition, the total decay rate equals the radiative rate plus the absorption in the layers and at the interfaces to $13$ valid digits next to a graphene sheet and to $14$ valid digits outside a gold shell with a chiral core, the absorption being computed independently (Sec.~\ref{sc:normrates}).

\subsection{Extreme distances, real zeros, and limitations}
\label{sc:limitations}
Two further tests probe the formulation where it is most likely to fail, and their results are listed in Table~\ref{tab:s2} of \ref{app:tables}.
Consider first emitters even closer to a metal than in Fig.~\ref{fig:accuracy}.
For a gold sphere of radius $5$~nm with the emitter $0.05$~nm away, the total decay rates have $13$ valid digits for the ED and $14$ for the MD.
For an emitter in the core of a SiO$_2$@Au particle with radii $10/12$~nm, $0.1$~nm from the gold, both have $13$ valid digits (Table~\ref{tab:s2}).
Such distances are, in any case, beyond the validity of local classical electrodynamics, which nonlocal and quantum surface effects modify already at nanometre and sub-nanometre distances from a metal surface~\cite{Christensen2014,Tserkezis2016,Goncalves2020NC,Kupresak2022NA,Babaze2022,Eriksen2024}.
Consider next arguments at real zeros of the Riccati--Bessel functions.
Such arguments occur for values of the radius, the wavelength and the refractive index given with at most three significant digits, i.e.\ for values that a user is likely to enter.
An emitter at $r_d=200$~nm in water (refractive index $1.33$) at $532$~nm, for instance, has $k_hr_d=\pi$ exactly, a zero of $\psi_0$.
For such emitters, and for interfaces whose argument is a zero of $\psi_0$ or $\psi_1$, the rates agree with the references to $13$ valid digits, owing to the precautions of Sec.~\ref{sc:aux} explained in \ref{app:ttrr}.
Some limitations remain, and they are stated here explicitly.
First, when $\Gm_{\rm nrad}\ll\Gm_{\rm rad}$, the difference $\Gm_{\rm tot}-\Gm_{\rm rad}$ loses about $\log_{10}(\Gm_{\rm rad}/\Gm_{\rm nrad})$ valid digits, and Eqs.~\eqref{eq:decay} should be used instead.
Second, the loss integrals of Eqs.~\eqref{eq:decay} are evaluated in PyStratify from the amplitudes of the logarithmic recursion, whose logarithms grow as $\ell\ln(\ell/x)$.
Their rounding limits the absorption, and hence the energy balance~\eqref{eq:balance} used as a test, to about $13$ valid digits at $1$~nm from gold, where $10^3$ multipoles are summed, and to $11$ valid digits for the $1~\mu$m silver sphere of Table~\ref{tab:s1}, with $4345$ multipoles.
At $0.1$ and $0.05$~nm from the gold of the nanoshell, with up to $2.5\times10^4$ multipoles, the accuracy drops to $10$--$11$ valid digits.
The total and radiative rates and the frequency shift are not affected, and close to a metal $\Gm_{\rm nrad}=\Gm_{\rm tot}-\Gm_{\rm rad}$ remains accurate.
Third, for absorbing chiral shells the absorption is still obtained by quadrature, which costs ${\cal O}(L^2)$ operations and becomes slow below about $0.5$~nm.
It yields $11$ valid digits at $1$~nm (Table~\ref{tab:new}).
Fourth, a few quantities are ill-conditioned.
A quantity that is the sum of terms cancelling by a factor $C$ loses about $\log_{10}C$ valid digits; the tangential MD shift in the silica core of the nanoshell, which passes through zero close to $614$~nm, is an example, although with the present gold model it is not affected at $1$~nm from the gold (Table~\ref{tab:new}).
Deep inside a subwavelength core of a lossless shell, finally, the outgoing solution is nearly a standing wave, and the radiative part of the low-order terms is a small difference.
This limits the accuracy to $13$ valid digits for dipoles and to $12$ for quadrupoles.

\section{Applications}
\label{sc:apps}
The formulation is now applied to the observables of Sec.~\ref{sc:decr}.
Each example has been chosen such that the quantity shown requires many more multipoles than the unnormalized expressions can provide, and in each case the number of multipoles is stated.

\subsection{Emitters near a gold nanoshell}
\label{sc:nanoshell}
\begin{figure}[htbp]
\centering
\includegraphics[width=\linewidth]{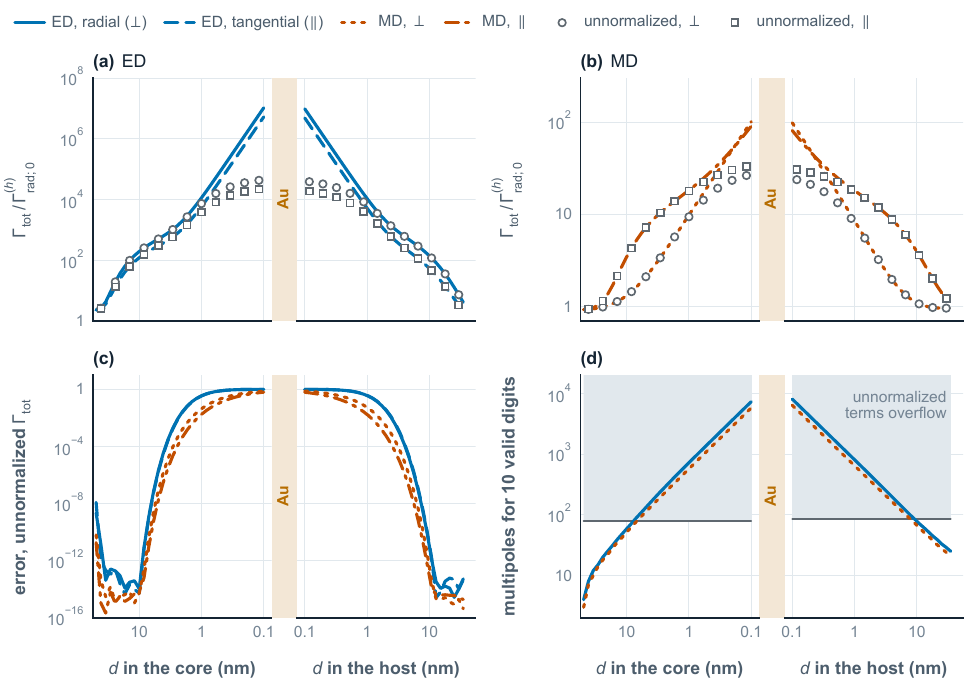}
\caption{ED and MD emitters inside and outside the SiO$_2$@Au nanoshell of Fig.~\ref{fig:norm} vs the distance $d$ from the gold, in the core (left half of each panel, $d$ growing to the left) and in the host (right half); the gold shell (Au) is not to scale. (a),(b) Total decay rates normalized to the free-space rate in the host, radial ($\perp$; solid for the ED, dotted for the MD) and tangential ($\parallel$; dashed, dash-dotted) orientations, from Sec.~\ref{sc:stable} (lines) and from the unnormalized expressions summed up to their overflow (symbols). (c) Relative error of the unnormalized total decay rates. (d) Number of multipoles needed for ten valid digits of $\Gm_{\rm tot}$ (worst orientation), and the order up to which the unnormalized terms are finite (line; shaded above). Computed with PyStratify; the script is part of the code archive.}
\label{fig:rates}
\end{figure}

Figure~\ref{fig:rates} displays the total decay rates of ED and MD emitters inside and outside the SiO$_2$@Au nanoshell of Fig.~\ref{fig:norm}.
Within $0.1$~nm of the gold, $\Gm_{\rm tot}$ requires up to $8000$ multipoles for ten valid digits, two orders of magnitude beyond the order at which the unnormalized products overflow [Fig.~\ref{fig:rates}(d)].
As soon as the required order exceeds the latter, which happens $7$--$9$~nm from the gold, the unnormalized rates fail [Fig.~\ref{fig:rates}(c)].
The MD is quenched far less than the ED [Figs.~\ref{fig:rates}(a),(b)].
At $0.1$~nm from the gold, on the core side, $\Gm_{\rm tot}\approx100$ and $90$ for the radial and the tangential MD, against $1.0\times10^7$ for the radial ED.
Between $1$ and $0.1$~nm the ED rates grow by a factor of about $10^3$, as $d^{-3}$, but the MD rates only by a factor of $4$--$12$.
As explained in Ref.~\cite{Chigrin2016}, the electric field of an MD, which drives the losses in a nonmagnetic metal, falls off as the inverse square rather than the inverse cube of the distance.
Deep inside the core the unnormalized total decay rate loses digits too [Fig.~\ref{fig:rates}(c)], because there the free-space part is the small real part of $\psi_\ell\zeta_\ell$, which Eq.~\eqref{eq:totalnorm} sums analytically.

\begin{figure}[htbp]
\centering
\includegraphics[width=\linewidth]{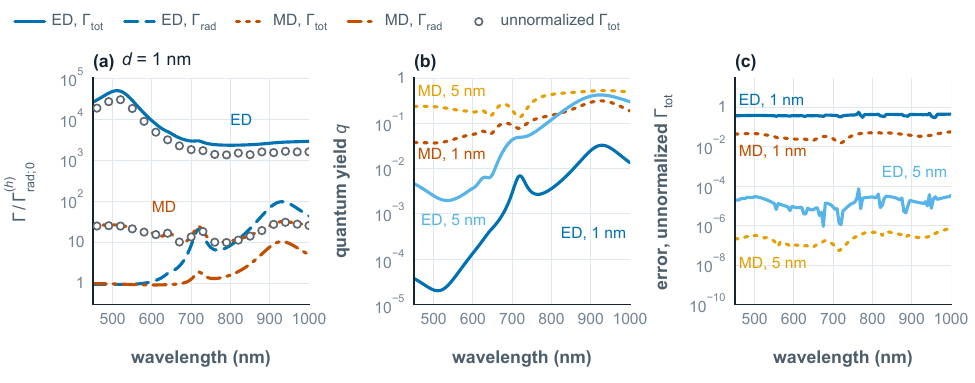}
\caption{Spectra of ED and MD emitters $1$ and $5$~nm outside the SiO$_2$@Au nanoshell of Figs.~\ref{fig:norm} and \ref{fig:rates} (gold: Refs.~\cite{Etchegoin2006,Etchegoin2007}), averaged over orientations, $(\Gm^\perp+2\Gm^\parallel)/3$, and normalized to the free-space rate in the host. (a) Total (solid for the ED, dotted for the MD) and radiative (dashed, dash-dotted) decay rates $1$~nm from the gold, from Sec.~\ref{sc:stable} (lines) and from the unnormalized expressions summed up to their overflow (symbols, $\Gm_{\rm tot}$). (b) Quantum yield [Eq.~\eqref{eq:qy} with $q_0=1$, averaged over the directions of the dipole] (ED solid, MD dotted; lighter shades: $5$~nm from the gold). (c) Relative error of the unnormalized total decay rates. $L$ from the truncation of Sec.~\ref{sc:trunc} with $\epsilon_{\rm tol}=10^{-13}$ at every wavelength. Computed with PyStratify; the script is part of the code archive.}
\label{fig:spectra}
\end{figure}

Figure~\ref{fig:spectra} shows decay-rate spectra for the same nanoshell, much as Fig.~5 of Ref.~\cite{Majic2020} does for a silver sphere.
One nanometre outside the gold the ED is quenched at every wavelength.
Its total decay rate peaks near $510$~nm, where the interband absorption of gold is strongest, and its quantum yield (Sec.~\ref{sc:qy}) stays below $4\,\%$.
The MD, in contrast, maintains a quantum yield of $4$--$31\,\%$.
The radiative rates of both dipoles peak at the dipolar ($\ell=1$, $930$~nm) and quadrupolar ($\ell=2$, $720$~nm) plasmons of the shell, and at $5$~nm from the gold the quantum yields reach $42\,\%$ (ED) and $53\,\%$ (MD).
The unnormalized total decay rates, finally, are wrong by $29$--$55\,\%$ (ED) and $2$--$6\,\%$ (MD) at every wavelength $1$~nm from the gold, and by up to $7\times10^{-5}$ at $5$~nm [Fig.~\ref{fig:spectra}(c)].

\begin{figure}[htbp]
\centering
\includegraphics[width=\linewidth]{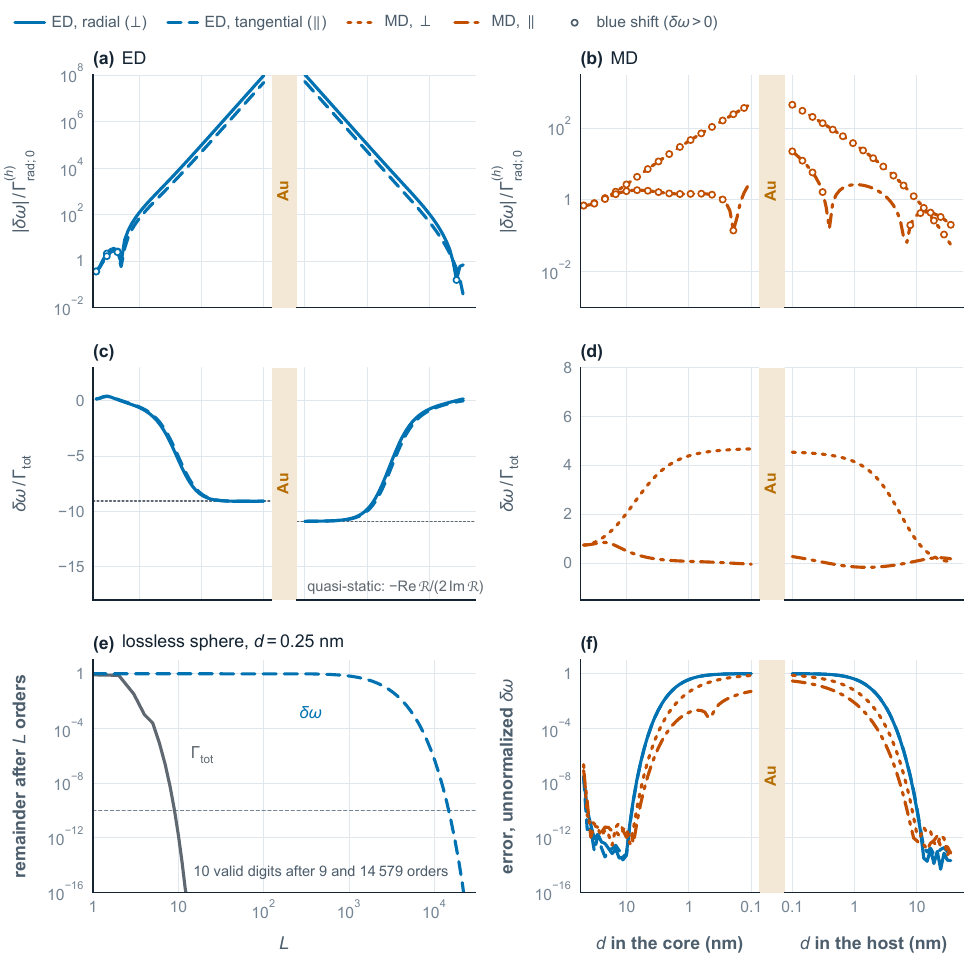}
\caption{Frequency shift of ED and MD emitters around the SiO$_2$@Au nanoshell of Figs.~\ref{fig:norm} and \ref{fig:rates} (core: left halves, $d$ growing to the left; host: right halves). (a),(b) $|\delta\om|$ over the free-space rate in the host for the radial (solid for the ED, dotted for the MD) and tangential (dashed, dash-dotted) orientations; hollow markers: blue shifts. (c),(d) Frequency shift over the total decay rate; thin dotted: the quasi-static limit $-\Re{\cal R}/(2\Im{\cal R})$, ${\cal R}=(\veps-\veps_h)/(\veps+\veps_h)$, on either side. (e) A radial ED $0.25$~nm from the lossless sphere of Table~\ref{tab:s1} ($\eta=3.87$, radius $250$~nm, $633$~nm, air): remainder of the partial sums of the total decay rate (solid) and of the frequency shift (dashed) after $L$ multipoles. (f) Relative error of the frequency shift from the unnormalized expressions for the nanoshell of (a)--(d), summed up to their first non-finite term. Computed with PyStratify; the script is part of the code archive.}
\label{fig:shift}
\end{figure}

The frequency shift of the same emitters, Eq.~\eqref{eq:shiftnorm}, is shown in Fig.~\ref{fig:shift}.
At $0.1$~nm from the gold, in the water, the frequency shift of the radial ED is $-1.1\times10^8$ times the free-space rate, i.e.\ a red shift. Its magnitude is eleven times the total decay rate of the same emitter, $|\delta\om|\approx11\,\Gm_{\rm tot}$, so that the emission line is shifted by eleven of its own widths.
This ratio is the quasi-static value $-\Re{\cal R}/(2\Im{\cal R})\approx -11$ of the planar gold surface [Fig.~\ref{fig:shift}(c)], and it confirms the normalization of Eq.~\eqref{eq:shiftnorm} independently of the references.
The MD, in contrast, experiences a blue shift of $4.5\times10^2$, the magnitude of which is only about four and a half times its total decay rate.
The clearest demonstration of the need for the normalization is, however, an emitter next to a \textit{lossless} interface [Fig.~\ref{fig:shift}(e)].
For the lossless sphere of Table~\ref{tab:s1}, $0.25$~nm away, the total decay rate converges to ten valid digits after nine multipoles, because the slowly converging part of the series is purely reactive.
The frequency shift, being made of the reactive part, requires $14\,579$ multipoles. For the nanoshell, the unnormalized shift fails below about $10$~nm [Fig.~\ref{fig:shift}(f)].
\label{sc:appshell}

\begin{figure}[htbp]
\centering
\includegraphics[width=\linewidth]{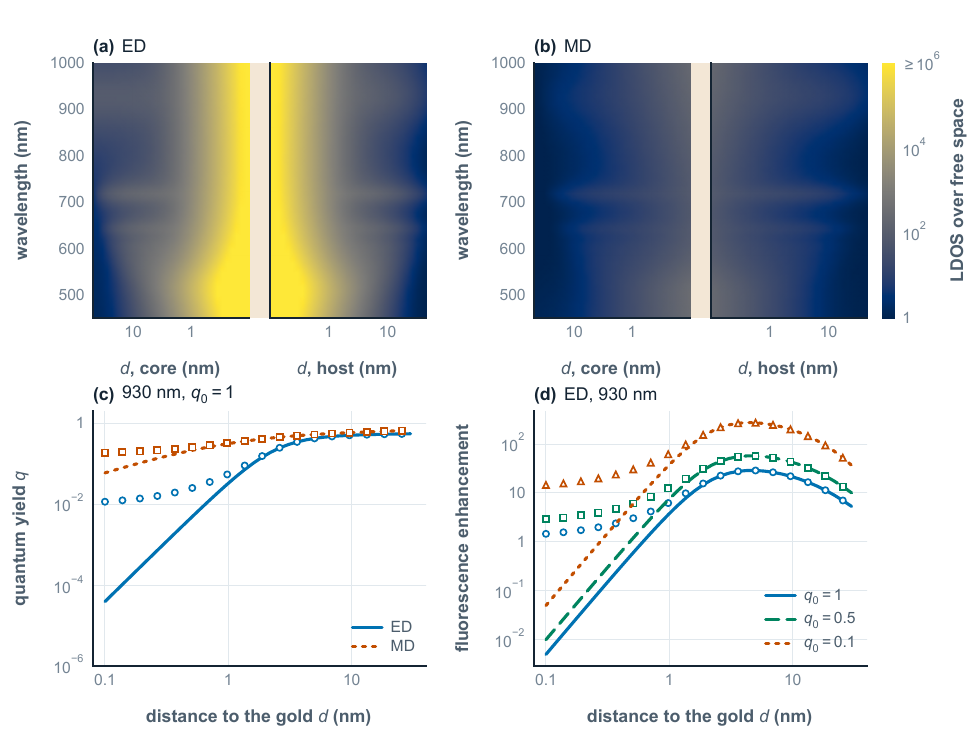}
\caption{(a),(b) Partial electric and magnetic LDOS, $(\Gm^\perp_{\rm tot}+2\Gm^\parallel_{\rm tot})/3$ over the free-space rate in the host, around the SiO$_2$@Au nanoshell of Figs.~\ref{fig:norm} and \ref{fig:rates} vs the wavelength and the distance $d$ from the gold, in the core (left halves) and in the host (right halves); common colour scale, saturated above $10^6$. (c) Quantum yield [Eq.~\eqref{eq:qy} with $q_0=1$, averaged over the directions of the dipole] of randomly oriented ED and MD emitters in the host at the dipolar plasmon ($930$~nm), from Sec.~\ref{sc:stable} (lines: ED solid, MD dotted) and from the unnormalized expressions summed up to their overflow (hollow circles and squares). (d) Fluorescence enhancement of randomly oriented EDs (Sec.~\ref{sc:qy}), with excitation and emission at $930$~nm, for intrinsic yields $q_0=1$ (solid), $0.5$ (dashed) and $0.1$ (dotted); hollow markers as in (c). Computed with PyStratify; the script is part of the code archive.}
\label{fig:ldos}
\end{figure}

Figure~\ref{fig:ldos} maps the partial electric and magnetic LDOS around the nanoshell vs the wavelength and the distance from the gold.
The electric LDOS reaches $5\times10^7$ times its free-space value $0.1$~nm from the gold at $510$~nm, where the high-order multipoles of the shell form the pseudomode of the interband absorption.
The magnetic LDOS, by contrast, stays below $4\times10^2$ everywhere.
The quadrupolar and the octupolar plasmons of the nanoshell ($\ell=2$ at $720$~nm and $\ell=3$ at $640$~nm) appear as horizontal bands, visible down to the smallest distances for the MD, whereas the dipolar plasmon ($930$~nm) shows only beyond about a nanometre.
The consequences for the brightness of an emitter follow from Eq.~\eqref{eq:qy} [Figs.~\ref{fig:ldos}(c),(d)].
At the dipolar plasmon ($930$~nm) the quantum yield of a randomly oriented ED with $q_0=1$ falls from $0.42$ at $5$~nm to $0.033$ at $1$~nm, and to $4\times10^{-5}$ at $0.1$~nm from the gold.
That of an MD, in contrast, is still $0.31$ at $1$~nm and $0.06$ at $0.1$~nm.
The unnormalized expressions overestimate the yield of the ED by more than two orders of magnitude at $0.1$~nm, because their total decay rate stops at $\ell=84$.
The fluorescence enhancement, the product of $q/q_0$ and of the excitation enhancement averaged over the orientations (Sec.~\ref{sc:qy}), peaks at $4$--$5$~nm from the gold.
It reaches $29$ for $q_0=1$ and $270$ for $q_0=0.1$, so that, as is well known, poor emitters exhibit the largest fluorescence enhancement~\cite{Bharadwaj2007}.
It is worthwhile to notice that the excitation enhancement, obtained from the plane-wave near field averaged over the sphere of radius $r$, equals the orientation-averaged radiative rate of the ED at the same wavelength to $14$ valid digits, as required by reciprocity.
The two quantities are computed by unrelated parts of PyStratify, so that this identity is a further check of both.
By the same reciprocity, the excitation enhancement of a dipole of a given orientation, averaged over the sphere of radius $r$, is the radiative rate of that dipole over its free-space rate.
It is this rate that enters the orientation average of Fig.~\ref{fig:ldos}(d).

\subsection{Europium emitters on silicon nanospheres}
\label{sc:sugimoto}
\begin{figure}[htbp]
\centering
\includegraphics[width=\linewidth]{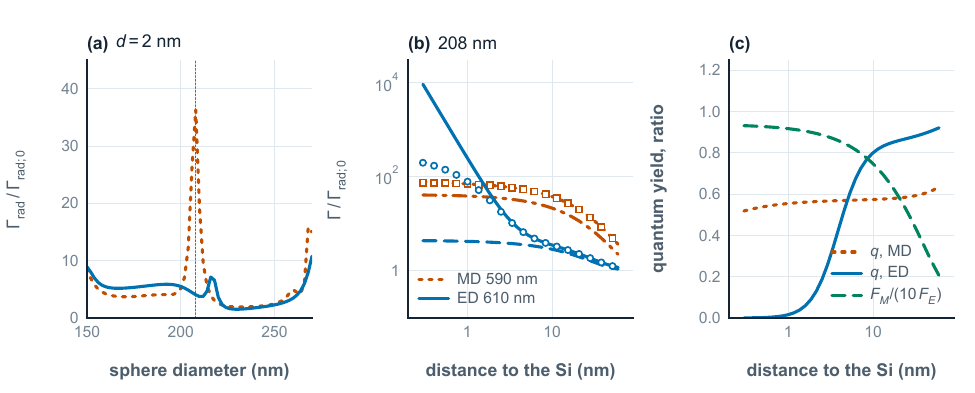}
\caption{Eu$^{3+}$ emitters near a silicon nanosphere in air (silicon from Ref.~\cite{Green2008}); MD line at $590$~nm, ED line at $610$~nm, randomly oriented emitters, rates over the free-space rate in air. (a) Radiative enhancement (MD dotted, ED solid) vs the sphere diameter, $2$~nm from the surface; thin dotted: $208$~nm. (b) Total (ED solid, MD dotted) and radiative (ED dashed, MD dash-dotted) rates vs the distance from a $208$-nm sphere; hollow markers: total decay rates from the unnormalized expressions summed up to their overflow. (c) Quantum yields [Eq.~\eqref{eq:qy} with $q_0=1$, averaged over the directions of the dipole] of both lines and the ratio $F_M/F_E$ of their radiative enhancements, divided by $10$ (dashed). Computed with PyStratify; the script is part of the code archive.}
\label{fig:sugimoto}
\end{figure}

The magnetic-dipole line of Eu$^{3+}$ at $590$~nm ($^5$D$_0\to{}^7$F$_1$) can be enhanced by the magnetic-quadrupole resonance of a silicon nanosphere, as demonstrated by Sugimoto and Fujii~\cite{Sugimoto2021} for europium complexes on spheres of about $200$~nm diameter.
Figure~\ref{fig:sugimoto} shows the corresponding rates for a silicon sphere in air, with the optical constants of Green~\cite{Green2008}, $\eta=3.963+0.021i$ at $590$~nm and $3.918+0.018i$ at the ED line at $610$~nm ($^5$D$_0\to{}^7$F$_2$).
At $2$~nm from the surface the radiative enhancement of the MD line peaks sharply at a diameter of $208$~nm, with a value of $36$, whereas the ED line is enhanced only fourfold [Fig.~\ref{fig:sugimoto}(a)].
Sugimoto and Fujii measured $23$ and $5$, respectively, for complexes in a layer of finite thickness.
Close to the sphere the weak absorption of silicon quenches the ED line [Fig.~\ref{fig:sugimoto}(b)].
At $0.3$~nm its total decay rate is $9.2\times10^3$, against a radiative rate of $4.4$, whereas the MD line keeps a quantum yield of $0.52$ [Fig.~\ref{fig:sugimoto}(c)].
The unnormalized expressions stop at $\ell\approx100$ and underestimate the total decay rate of the ED line by a factor of $46$ there.
The radiative enhancements, on the other hand, converge after a few multipoles at any distance.
Their ratio $F_M/F_E$, by which the branching ratio of the two lines changes, stays close to $9$ within $2$~nm of the sphere and falls to $2.1$ at $60$~nm.
The lifetime and the quantum yield of the $^5$D$_0$ level, which follow from the total decay rates of the competing lines, thus require the normalization, whereas the branching ratio does not.
The same holds for the dissymmetry of a chiral europium complex, which is a radiative quantity.
For the complex of Ref.~\cite{Lunkley2008}, with $g_0=1.38$, i.e.\ $\beta\approx2.5$ in Eq.~\eqref{eq:bound}, the bound \eqref{eq:bound} is largest, $|g|\to2$, for $F_M/F_E=1/\beta^2\approx0.16$.
At the magnetic-quadrupole resonance, where $F_M/F_E\approx5.2$ for this transition at $590$~nm, it falls to $|g|\le0.68$, so that for this strongly magnetic emitter a structure that enhances the ED line, such as the Kerker condition of a silicon sphere~\cite{Negoro2023}, is preferable.

\subsection{Magnetic-dipole and chiral emitters}
\label{sc:chiral}
The magnetic-dipole rates obtained above are indispensable whenever the emitting transition has a magnetic-dipole component.
For a lanthanide ion, ED and MD transitions from one and the same level compete~\cite{Karaveli2011,Dodson2012}.
The branching ratio of the corresponding lines and the lifetime of the level then follow from $\Gm^{E}$ and $\Gm^{M}$ at the respective transition wavelengths, which close to a metal differ by orders of magnitude (Figs.~\ref{fig:rates} and \ref{fig:spectra}).
A less obvious, but equally important, case is that of a \textit{chiral} emitter, whose transition carries both an electric moment $\vp$ and a parallel magnetic moment $\vm$~\cite{Riehl1986,Zinna2015}.
In what follows, $\vm$ is the dual moment of Sec.~\ref{sc:decr}, and we put $\tilde\vm=(\eta_h/\mu_h)\vm$, so that $\vp$ and $\tilde\vm$ of equal magnitude radiate the same power in the unbounded host.
All rates are normalized to the radiative rate of the same source in the unbounded host, i.e.\ with the factors ${\cal N}^{\rm host}$ of Eq.~\eqref{eq:dcynorm}.
The light emitted by a chiral emitter is partially circularly polarized, which is quantified by the luminescence dissymmetry factor
\begin{equation}
g=2\,\frac{\Gm_{\rm rad}^{+}-\Gm_{\rm rad}^{-}}{\Gm_{\rm rad}^{+}+\Gm_{\rm rad}^{-}}\ ,
\label{eq:g}
\end{equation}
where $\Gm_{\rm rad}^{\pm}$ are the rates of emission into the two helicities.
In the unbounded host it takes the familiar value $g_0=4\,\Im(\vp\cdot\tilde\vm^*)/(|\vp|^2+|\tilde\vm|^2)$~\cite{Riehl1986,Zinna2015}, whose magnitude is largest, $|g_0|=2$, for $|\tilde\vm|=|\vp|$ and moments in quadrature.
Chiral organic chromophores have typically $|g_0|\sim10^{-3}$--$10^{-2}$~\cite{Arrico2021}, whereas MD-allowed lanthanide transitions come close to the maximum, with $|g_0|=1.38$ for the $^5$D$_0\to{}^7$F$_1$ line of a europium complex~\cite{Lunkley2008}.

Consider a chiral emitter whose moments $\vp$ and $\vm$ point along a common real direction, either radial or tangential.
A reflection in a plane that contains both this direction and the radial one maps the multilayered sphere and $\vp$ onto themselves, reverses the axial vector $\vm$, and interchanges the two helicities.
Consequently, all interference terms between $\vp$ and $\vm$ cancel in the total, radiative and nonradiative rates, and
\begin{equation}
\Gm=\frac{|\vp|^2\,\Gm^{E}+|\tilde\vm|^2\,\Gm^{M}}{|\vp|^2+|\tilde\vm|^2}\ ,
\label{eq:chiralsum}
\end{equation}
where $\Gm^{E}$ and $\Gm^{M}$ are the host-normalized rates of Secs.~\ref{sc:decr} and \ref{sc:stable} for the same orientation.
The decay of a chiral emitter near a multilayer of achiral materials is thus completely determined by its ED and MD rates, and it is the same for both enantiomers.
A discrimination of enantiomers by their decay rates requires chiral shells~\cite{Guzatov2012a,Guzatov2017}.
The helicity of the emitted light, on the other hand, is entirely due to interference.
Let $\mathbf{f}_{\rm e}$ and $\mathbf{f}_{\rm m}$ denote the far-field amplitudes radiated by the two moments in the presence of the sphere, so that $\|\mathbf{f}_{\rm e}\|^2\propto|\vp|^2F_E$ and $\|\mathbf{f}_{\rm m}\|^2\propto|\tilde\vm|^2F_M$, with $F_E=\Gm^E_{\rm rad}$ and $F_M=\Gm^M_{\rm rad}$ the host-normalized radiative rates, and let $\hat H=\hat\Pi_+-\hat\Pi_-$ be the helicity operator, $\hat\Pi_\pm$ being the projectors onto the two helicities~\cite{Fernandez-Corbaton2013}.
The same reflection shows that $\langle \mathbf{f}_{\rm e},\hat H\mathbf{f}_{\rm e}\rangle=\langle \mathbf{f}_{\rm m},\hat H\mathbf{f}_{\rm m}\rangle=0$, so that $\Gm^+_{\rm rad}-\Gm^-_{\rm rad}\propto2\,\Re\langle \mathbf{f}_{\rm e},\hat H\mathbf{f}_{\rm m}\rangle$.
Since $\hat H$ is unitary, the Cauchy--Schwarz inequality yields $|\Gm^+_{\rm rad}-\Gm^-_{\rm rad}|\le2\|\mathbf{f}_{\rm e}\|\,\|\mathbf{f}_{\rm m}\|$, whence
\begin{equation}
|g|\le\frac{4\sqrt{|\vp|^2F_E\;|\tilde\vm|^2F_M}}{|\vp|^2F_E+|\tilde\vm|^2F_M}\ .
\label{eq:gbound}
\end{equation}
Without the sphere the duality symmetry maps the far field of the MD onto that of the ED rotated in helicity space, $\mathbf{f}_{\rm m}\propto\hat H\mathbf{f}_{\rm e}$, and the equality holds for moments in quadrature, $\tilde\vm=\pm i\beta\vp$ with real $\beta>0$, for which $|g_0|=4\beta/(1+\beta^2)$.
For such an emitter Eq.~\eqref{eq:gbound} becomes
\begin{equation}
\left|\frac{g}{g_0}\right|\le\frac{\sqrt{F_EF_M}\,(1+\beta^2)}{F_E+\beta^2F_M}\ ,
\label{eq:bound}
\end{equation}
and, by the Cauchy--Schwarz inequality for the sum over orientations, the same bound holds for randomly oriented emitters with orientation-averaged $F_E$ and $F_M$.
Related limits on the enhancement of chiral signals in absorption, expressed through the local electric and magnetic fields, have been discussed in Refs.~\cite{Choi2012,Bliokh2014,Hanifeh2020}.
Equation~\eqref{eq:bound} is the corresponding statement for emission, expressed through the decay rates of Secs.~\ref{sc:decr} and \ref{sc:stable}.

Two conclusions follow immediately:
\begin{enumerate}

\item For a weakly magnetic emitter, $\beta\ll1$, the right-hand side of Eq.~\eqref{eq:bound} reduces to $\sqrt{F_M/F_E}$.
A structure that enhances the ED emission more than the MD emission, as plasmonic particles do, can therefore only dilute the dissymmetry, and an enhancement of $|g|$ requires $F_M>F_E$.

\item For $\beta=1$ the right-hand side equals $2\sqrt{F_EF_M}/(F_E+F_M)\le1$, so that the dissymmetry of a maximally chiral emitter can at best be preserved, and only where $F_E=F_M$.
This is the case for a \textit{dual} multilayer, with $\veps_n=\mu_n$ in every shell and in the host, for which the TE and TM problems coincide and the helicity of the radiation is conserved~\cite{Fernandez-Corbaton2013,Zambrana-Puyalto2013}.

\end{enumerate}
An effectively dual response is obtained from high-index nanospheres at their Kerker conditions, as demonstrated with suspensions of silicon nanospheres that preserve the helicity of light~\cite{Negoro2023}.
For a sphere with $(\veps,\mu)=(2,2)$ and $(3,3)$ shells of radii $40$ and $50$~nm in air, PyStratify returns identical ED and MD rates and $g=g_0$ to $14$ valid digits, for emitters inside and outside alike, which is also a stringent check of the treatment of magnetic shells in Secs.~\ref{sc:decr} and \ref{sc:stable}.
By reciprocity, similar considerations govern the circular dichroism of chiral molecules near achiral nanostructures, whose enhancement likewise calls for a magnetic as well as an electric near field~\cite{Tang2010,Garcia-Etxarri2013,Ho2017,Both2022}.
\begin{figure}[htbp]
\centering
\includegraphics[width=\linewidth]{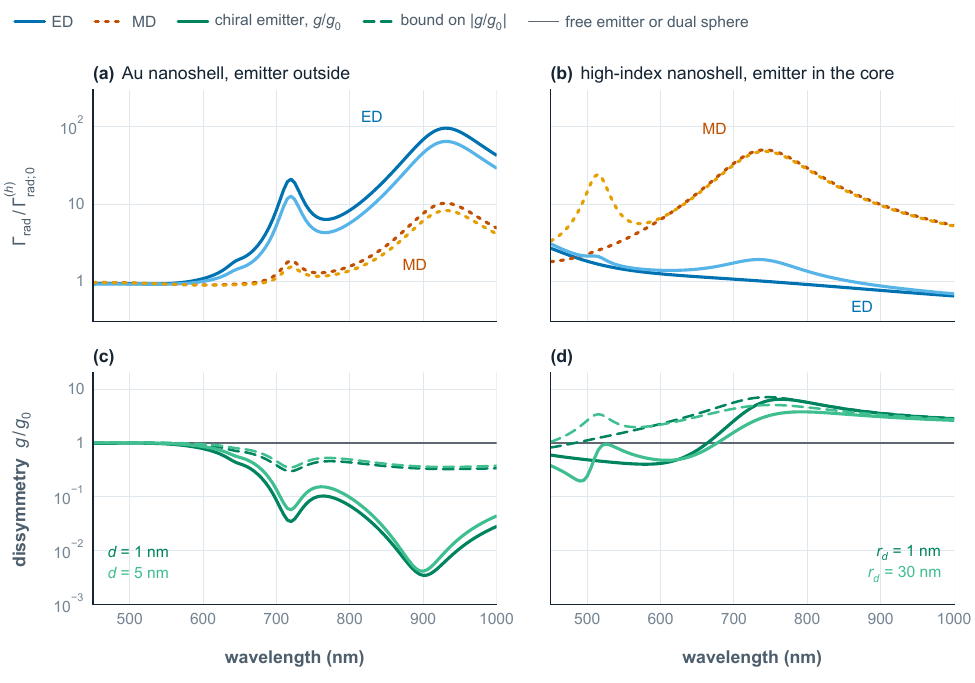}
\caption{Randomly oriented chiral emitters with a weak magnetic moment, $\tilde\vm=0.01\,i\vp$ ($g_0=-0.04$), (a),(c) $1$ and $5$~nm outside the SiO$_2$@Au nanoshell of Fig.~\ref{fig:norm}, and (b),(d) at $r_d=1$ and $30$~nm in the SiO$_2$ core (radius $40$~nm) of a lossless high-index shell ($\eta=3.5$, outer radius $100$~nm); water host. Darker lines: $d=1$~nm and $r_d=1$~nm; lighter lines: $d=5$~nm and $r_d=30$~nm. (a),(b) Orientation-averaged radiative rates of the ED (solid) and MD (dotted), respectively, normalized to the free-space rate in the host, from Sec.~\ref{sc:stable}. (c),(d) Luminescence dissymmetry $g$ of the chiral emitter relative to its free value $g_0$, from the helicity-resolved radiative rates (solid), and the bound \eqref{eq:bound} obtained from the ED and MD rates of (a),(b) (dashed). Computed with PyStratify; the script is part of the code archive.}
\label{fig:chiral}
\end{figure}

Figure~\ref{fig:chiral} illustrates Eq.~\eqref{eq:bound} for randomly oriented chiral emitters with a weak magnetic moment, $\tilde\vm=0.01\,i\vp$, which corresponds to $g_0=-0.04$ in the sign convention of PyStratify.
The ED and MD rates have been computed with \texttt{normalized\_\allowbreak decay\_\allowbreak rates}, and the helicity-resolved rates with the logarithmic route of PyStratify's \texttt{emission\_\allowbreak rates}, which works in a helicity basis and shares no code with the former.
For every point of Fig.~\ref{fig:chiral} the total and radiative rates of the latter agree with Eq.~\eqref{eq:chiralsum} to $5\times10^{-13}$, and the bound \eqref{eq:bound} is satisfied.
Near the gold [Figs.~\ref{fig:chiral}(a),(c)], $F_E$ exceeds $F_M$ by an order of magnitude at the plasmons of the shell, and the bound falls to about $0.3$.
The actual dissymmetry is diluted far more.
Near the dipolar plasmon both moments radiate mainly through the same TM dipole of the shell, the emitted light loses its helicity almost completely, and $g/g_0$ drops to $3.5\times10^{-3}$ and $4.1\times10^{-3}$ at $900$~nm, $1$ and $5$~nm away from the gold.
The situation is reversed inside a silica core of radius $40$~nm surrounded by a lossless shell of refractive index $3.5$, a common model of silicon in the red and near infrared, with an outer radius of $100$~nm [Figs.~\ref{fig:chiral}(b),(d)].
The magnetic dipole resonance of the shell enhances the MD emission from the centre $50$-fold at $740$~nm, while $F_E\approx1$, much as in the hollow silicon resonators proposed for MD emitters~\cite{Feng2016a,Li2017e,Yang2019c}.
The dissymmetry then grows $6.4$-fold at $765$~nm, close to the bound of $6.8$, and still $3.8$-fold at $r_d=30$~nm.
Near the centre only the dipole terms ($\ell=1$) radiate, and $g/g_0$ equals the bound times the cosine of the phase difference between the radiated TE and TM dipole amplitudes.
This phase difference is small on the red side of the resonance, where the bound is nearly attained, but approaches $\pi/2$ on its blue side, where $g/g_0$ falls below unity although $F_M>F_E$.
The MD rates thus determine how much dissymmetry a structure can deliver at most, whereas the helicity-resolved rates decide how much of it is actually realized.
In this respect, the multilayered sphere extends the homogeneous silicon spheres of Ref.~\cite{Zambrana-Puyalto2016}, and the plasmonic nanocavities of Ref.~\cite{Liang2026}, which raise the dissymmetry of europium complexes tenfold by enhancing their magnetic transitions, illustrate the same principle.
Calculations for circularly polarized emitters likewise show that a silicon nanosphere largely preserves the ellipticity of the emission, whereas a gold nanosphere degrades it~\cite{KarimiHabil2026}.
To our knowledge, the circularly polarized emission of chiral emitters near achiral multilayered spheres has not been addressed before.

\begin{figure}[htbp]
\centering
\includegraphics[width=3.4in]{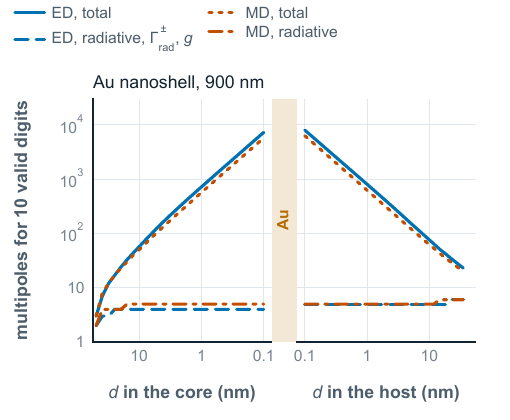}
\caption{Multipoles needed for a relative accuracy of $10^{-10}$ in the orientation-averaged total (solid for the ED, dotted for the MD) and radiative (dashed, dash-dotted) rates of ED and MD emitters around the SiO$_2$@Au nanoshell of Fig.~\ref{fig:chiral} near its dipolar plasmon ($900$~nm, where $g/g_0$ is smallest), vs the distance $d$ from the gold in the core and in the host. The radiative rates are built from the same amplitudes as the helicity-resolved rates, and hence as the dissymmetry $g$. Computed with PyStratify; the script is part of the code archive.}
\label{fig:convergence}
\end{figure}

Figure~\ref{fig:convergence} explains why the dissymmetry needs no normalization whereas the rates do.
For the nanoshell of Fig.~\ref{fig:chiral} near its dipolar plasmon ($900$~nm, where $g/g_0$ is smallest), the total decay rates of the ED and the MD require up to about $8000$ multipoles $0.1$~nm from the gold.
The radiative rates, whose terms are built from the same amplitudes as the helicity-resolved rates $\Gm^\pm_{\rm rad}$, require only two to six at any distance.
The total and nonradiative rates of a chiral emitter inherit the slow convergence of the ED and MD total decay rates through Eq.~\eqref{eq:chiralsum}.
The dissymmetry $g$, on the other hand, is a ratio of radiative rates, whose amplitudes carry the free-space radiation factor of Eq.~\eqref{eq:Fnorm}.
It converges after a few terms more than $k_hr_d$, and any stable Mie code yields it.
The brightness of the circularly polarized emission, $q\,\Gm^\pm_{\rm rad}$, does however require the stable total decay rate through $q$.

\subsection{Uniformly distributed emitters across a shell, and the absorption of each shell}
\label{sc:appavg}
\begin{figure}[htbp]
\centering
\includegraphics[width=\linewidth]{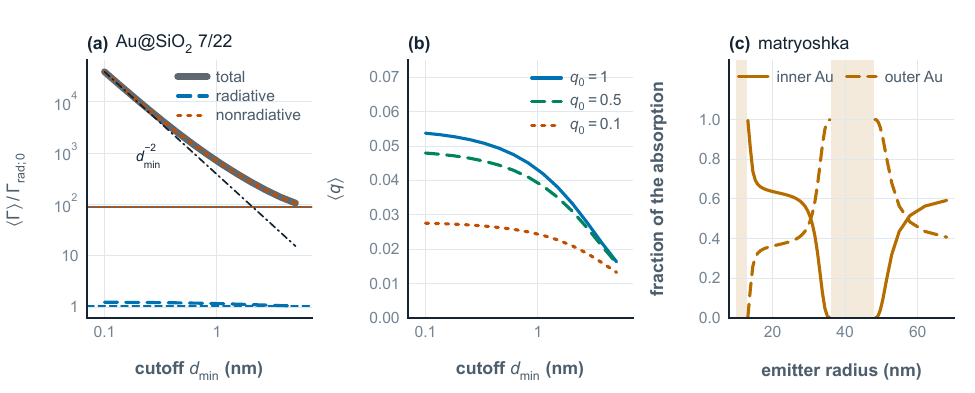}
\caption{(a) Volume- and orientation-averaged total (wide solid), radiative (dashed) and nonradiative (dotted) rates of emitters distributed uniformly across the silica shell of Au@SiO$_2$ (core radius $7$~nm, shell radius $22$~nm) in water at $525$~nm, over the free-space radiative rate in water, as a function of the cutoff $d_{\min}$ (which excludes the emitters within $d_{\min}$ of both boundaries of the shell); thin horizontal lines of the same patterns: the rates of an emitter in the middle of the shell; thin dash-dotted: the $d_{\min}^{-2}$ asymptote of the nonradiative rate. (b) Averaged quantum yield for the intrinsic yields $q_0=1$ (solid), $0.5$ (dashed) and $0.1$ (dotted). (c) Fraction of the power absorbed by a radial ED that goes into the inner (solid) and the outer (dashed) gold shell of the matryoshka of Table~\ref{tab:s1} ($690$~nm), vs the radial position $r$ of the emitter; shaded: the gold shells. Computed with PyStratify; the script is part of the code archive.}
\label{fig:shellavg}
\end{figure}

Consider an example of a Au@SiO$_2$ nanoshell in water, with
the core radius of $7$~nm and the shell radius of $22$~nm.
The example is motivated by the spaser geometry of Noginov \textit{et al.}~\cite{Noginov2009}.
Figure~\ref{fig:shellavg}(a) shows the averaged decay rates of dye molecules distributed uniformly in the silica shell at $525$~nm as a function of the cutoff $d_{\min}$ of Sec.~\ref{sc:shellavg}, which excludes the emitters in the shell in a distance within $d_{\min}$ of the gold and of the water.
When $d_{\min}$ is reduced from $1$ to $0.1$~nm, the averaged nonradiative rate grows by a factor of $55$ and approaches its asymptote $d_{\min}^{-2}$.
The averaged total decay rate follows the nonradiative one closely, since the averaged radiative rate stays between $1.05$ and $1.25$.
Even in the middle of the shell, $7.5$~nm from the gold, an emitter is still strongly quenched: its total decay rate is $89$ and its quantum yield $0.012$ (thin horizontal lines).
The emitters with the highest yield are those close to the water, and the averaged yield, $0.054$ for $q_0=1$, is set by them [Fig.~\ref{fig:shellavg}(b)]. Since increasing cutoff excludes these emitters, the averaged yield decreases with increasing $d_{\min}$.
For $q_0=0.1$ the averaged yield is $0.028$: an emitter of low intrinsic yield is quenched by a smaller factor, because its own nonradiative decay already competes with the radiative one.

Figure~\ref{fig:shellavg}(c) resolves the absorption of the matryoshka of Table~\ref{tab:s1}, a particle with two gold shells separated by silica shell, in each of the two gold shells, respectively [Eqs.~\eqref{eq:decay}].
Within $0.2$~nm of either gold shell, $99.6$--$100\,\%$ of the total absorbed power is absorbed by the gold shell closest to the emitter.
For an emitter in the middle of the silica shell between the two gold shells, the inner gold shell absorbs about $60\,\%$ of the total absorbed power.
At $20$~nm outside the particle, the inner gold shell still absorbs $59\,\%$, because the field reaches it through the resonance of the particle at $690$~nm.

\subsection{F\"orster resonance energy transfer and dipole--dipole coupling}
\label{sc:apptransfer}
\begin{figure}[htbp]
\centering
\includegraphics[width=\linewidth]{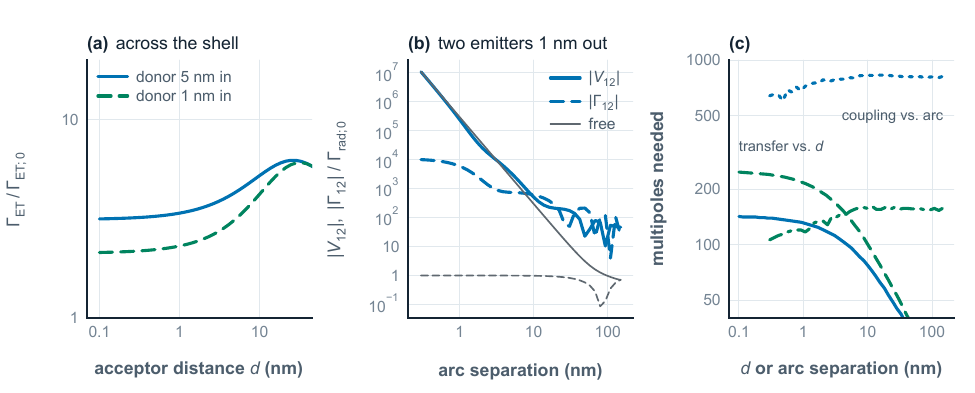}
\caption{Energy transfer and coupling near the SiO$_2$@Au nanoshell of Fig.~\ref{fig:rates} at $614$~nm. (a) Transfer from a radial donor in the core, $5$ (solid) and $1$~nm (dashed) from the gold, to a radial acceptor in the host as a function of the acceptor distance $d$ from the gold shell, relative to the unbounded silica, Eq.~\eqref{eq:fret}. (b) Coherent coupling $|V_{12}|$ (solid) and cross-damping $|\Gm_{12}|$ (dashed), Eq.~\eqref{eq:coupling}, of two radial dipoles $1$~nm outside the nanoshell, vs their arc separation; thin grey solid and dashed: $|V_{12}|$ and $|\Gm_{12}|$ of the same dipoles in unbounded water. (c) Multipoles required for ten valid digits of the dyadic element: solid and dashed, for the transfer of (a) vs $d$; dotted and dash-dotted, for the coupling of two radial dipoles $1$ and $5$~nm outside the nanoshell vs their arc separation. Computed with PyStratify; the script is part of the code archive.}
\label{fig:transfer}
\end{figure}

FRET is the nonradiative transfer of excitation from a donor to an acceptor through their dipole--dipole coupling. This coupling is mediated by the Green's dyadic, so that in the presence of a  SiO$_2$@Au nanoshell the transfer rate \eqref{eq:fret} contains both the direct transfer and the transfer through the plasmons of the particle.
Consider first a donor in the silica core of the SiO$_2$@Au nanoshell of Fig.~\ref{fig:rates} and an acceptor in the water outside the nanoshell arranged in the same radial direction as the donor [Fig.~\ref{fig:transfer}(a)].

For a donor $5$~nm from the gold shell and an acceptor on the
opposite side of the gold shell at a distance of $0.1$~nm from it, the transfer through the gold shell is enhanced by a factor of $3.2$
relative to unbounded silica.
For a donor $1$~nm from the gold the factor is $2.1$.
The enhancement grows with the acceptor distance $d$ as long as the direct transfer, which falls off as the inverse sixth power of the donor--acceptor separation, decays faster than the transfer through the plasmons of the shell.
The enhancement reaches a maximum of $6.2$ at $d\approx25$~nm for the donor $5$~nm from the gold, and of $6.1$ at $d\approx33$~nm for the donor $1$~nm from the gold.
Beyond the distance of the maximum, the high-order multipoles of the shell, which dominate the mediated transfer at short distances, have faded, and the enhancement decreases slowly towards the value set by the dipolar response of the particle.
The extension of the range of F\"orster resonance transfer by plasmonic structures, of interest for immunoassays and for biological rulers, has been pursued for two decades, from the transfer across silver films mediated by surface plasmon polaritons~\cite{Andrew2004,Bouchet2016} to the transfer near metal nanoparticles, for which the plasmon-coupled resonance energy transfer theory of Hsu, Ding and Schatz~\cite{Hsu2017,Ding2017JCP,Ding2018JPCC}, formulated in the same Green's-dyadic language as Eq.~\eqref{eq:fret}, predicts transfer over hundreds of nanometres comparable to those over tens of nanometres in free space, whereas single-molecule experiments with small particles report no change of the transfer rate~\cite{Bohlen2019}.
The enhancement factors reported here are evaluated at the single wavelength of $614$~nm and are therefore only a snapshot: the transfer rate itself is the integral of the dyadic coupling over the donor emission and the acceptor absorption bands, which the generalized spectral overlap of Ref.~\cite{Hsu2017} makes explicit, and the plasmon resonance of the shell weights that integral.

Consider next two radial emitters $1$~nm outside the gold [Fig.~\ref{fig:transfer}(b)].
At an arc separation of $42$~nm their coherent coupling is $19\times$ and their cross-damping $310\times$ larger than it would be in an infinite homogeneous aqueous medium.
This long-range coupling is mediated by the plasmons of the shell, in the manner of the plasmon-coupled transfer of Refs.~\cite{Hsu2017,Ding2017JCP}.
Between $600$ and $830$ multipoles are needed for ten valid digits of the coupling, and up to $250$ for the transfer through the shell [Fig.~\ref{fig:transfer}(c)].

\subsection{Spectral density and decay beyond the Markov approximation}
\label{sc:appstrong}
\begin{figure}[htbp]
\centering
\includegraphics[width=\linewidth]{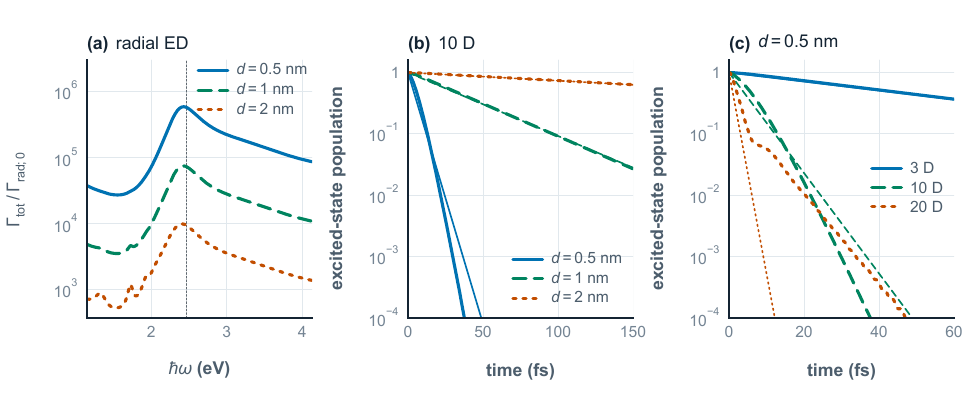}
\caption{Spectral density and dynamics of a radial ED outside the SiO$_2$@Au nanoshell of Fig.~\ref{fig:rates}. (a) $\Gm_{\rm tot}/\Gm_{{\rm rad};0}$ vs the photon energy at $0.5$ (solid), $1$ (dashed) and $2$~nm (dotted) from the gold; thin dotted: the transition energy $\hbar\om_0=2.47$~eV of (b),(c). (b) Excited-state population from the Wigner--Weisskopf equation for a transition dipole of $10$~D at the three distances (same patterns); thin lines of the same pattern: the Markovian decay $\exp[-\Gm_{\rm tot}(\om_0)t]$. (c) The same at $0.5$~nm for $3$ (solid), $10$ (dashed) and $20$~D (dotted). Computed with PyStratify; the script is part of the code archive.}
\label{fig:strong}
\end{figure}

Consider a radial ED in the water outside the SiO$_2$@Au nanoshell of Fig.~\ref{fig:rates}, at $0.5$, $1$ and $2$~nm from the gold surface.
At these distances the spectral density \eqref{eq:J} is dominated by the pseudomode of the plasmons of the order $\ell\gtrsim r_N/d$, i.e.\ of the order $10$--$10^2$, whose frequencies accumulate near the surface-plasmon energy of the gold--water interface [Fig.~\ref{fig:strong}(a)].
The spectral density peaks at $2.47$~eV, where $\Gm_{\rm tot}/\Gm_{{\rm rad};0}$ reaches $5.7\times10^5$ at $0.5$~nm, $7.2\times10^4$ at $1$~nm and $9.3\times10^3$ at $2$~nm.
For a transition dipole of $10$~D ($1$~D $=3.336\times10^{-30}$~C\,m) tuned to this peak, the Markovian rate $\Gm_{\rm tot}(\om_0)$ corresponds to an energy of $0.12$~eV at $0.5$~nm, about half the half-width of the pseudomode.
The Wigner--Weisskopf equation, solved with the kernel obtained from $J(\om)$ between $1.15$ and $4.13$~eV, shows where the Markov approximation fails [Figs.~\ref{fig:strong}(b),(c)].
At $2$~nm, and at $1$~nm for $10$~D, the population decays exponentially at the Markovian rate.
At $0.5$~nm the decay is exponential for the $3$~D emitter and no longer exponential for the $10$ and $20$~D emitters.
The population of the $10$~D emitter stays above the Markovian decay for the first $15$~fs and falls below the Markovian decay afterwards.
The population of the $20$~D emitter drops to $0.12$ within $5$~fs and then decays about four times more slowly than the Markovian rate of $0.5$~eV would imply.
This population reaches $10^{-2}$ after $20$~fs, the Markovian decay after $6$~fs.
The population of the $20$~D emitter shows no Rabi oscillations.
The coupling does not split the level of the emitter but shifts the level by $0.24$~eV below $\hbar\om_0$, to the low-energy side of the pseudomode, where $J(\om)$ is smaller.
The decay of the $20$~D emitter depends on the upper end of the band, because at $0.5$~nm $J(\om)$ does not fall off above the pseudomode: between $2.85$ and $4.13$~eV, $J(\om)$ stays near $0.70$ of its maximum.
With the band ending at $3.05$~eV instead, the population of the $20$~D emitter reaches $10^{-2}$ after $17$~fs and beats with the end of the band. With the band ending at $4.13$~eV, a weak beat is left where the population has fallen below $3\times10^{-4}$.
Since such a non-exponential decay requires sub-nanometre distances in general, $J(\om)$ must be summed over $10^3$--$10^4$ multipoles at each frequency.

\subsection{Sheets, Feibelman $d$-parameters, and chiral shells}
\label{sc:appinterfaces}
\begin{figure}[htbp]
\centering
\includegraphics[width=\linewidth]{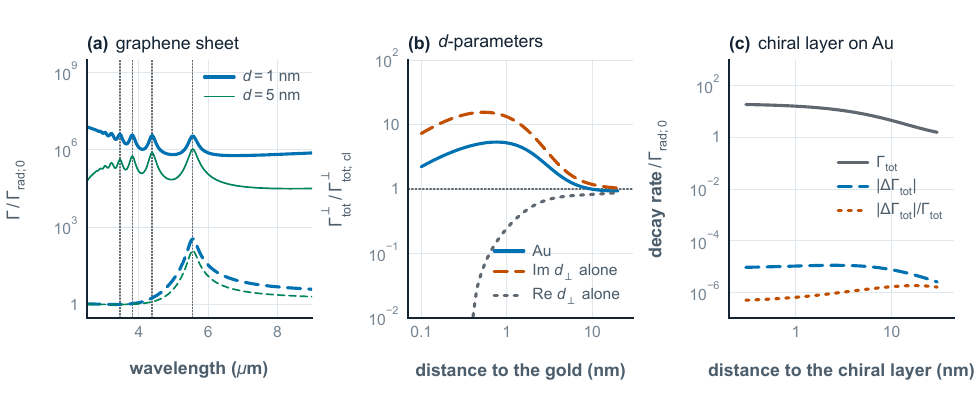}
\caption{Interface responses. (a) Total (solid) and radiative (dashed) rates of a randomly oriented ED $1$ (thick) and $5$~nm (thin lines) from a graphene-coated sphere (radius $20$~nm, $\eta=1.5$, $E_F=0.4$~eV, $\hbar\gamma=6.6$~meV, $300$~K) in air, over the free-space rate; thin dotted: quasi-static plasmons. (b) Total decay rate of a radial ED outside the SiO$_2$@Au nanoshell of Fig.~\ref{fig:rates} with the Feibelman parameters of gold, $d_\perp=-0.4+0.3i$~nm and $d_\parallel=0$~\cite{Yang2019Nature}, on both gold surfaces, relative to the classical rate; dashed and dotted: $\Im d_\perp$ and $\Re d_\perp$ alone (the latter gives a negative rate below about $0.35$~nm). (c) Chiral emitter ($\tilde\vm=0.01\,i\vp$, random orientation) outside a gold core of radius $30$~nm coated with a chiral layer up to $40$~nm ($\eta=1.6$, $\kappa=10^{-3}$) in water at $614$~nm: total decay rate (solid), the difference $\Delta\Gm_{\rm tot}$ between the enantiomers (dashed), and their ratio (dotted). Computed with PyStratify; the script is part of the code archive.}
\label{fig:interfaces}
\end{figure}

Figure~\ref{fig:interfaces} illustrates the three interface responses of Sec.~\ref{sc:responses}.
A silica sphere of radius $20$~nm coated with graphene ($E_F=0.4$~eV, relaxation time $0.1$~ps) supports plasmons in the mid-infrared [Fig.~\ref{fig:interfaces}(a)].
Surface plasmons $5.55$, $4.38$, $3.81$ and $3.45~\mu$m for $\ell=1$--$4$, respectively, coincide with the quasi-static condition $\veps_1\ell+\veps_2(\ell+1)+i\sigma_s\ell(\ell+1)/(k_0r_1)=0$~\cite{Christensen2015}.
An emitter $1$~nm from the graphene surface decays over the whole range shown. $6\times10^5$--$8\times10^6$ times faster than in air.
Only a small part of this decay is transferred into the four resolved plasmons.
The rate is dominated by the multipoles of order $\ell\gtrsim r_1/d\approx20$, whose sheet plasmons are at shorter wavelengths and which are absorbed by the sheet off the resonances. Converged sum requires $340$ multipoles.

At distance below $\sim 2$~nm of the nanoshell of Fig.~\ref{fig:rates},
the Feibelman $d$-parameters of gold change the decay rate dramatically [Fig.~\ref{fig:interfaces}(b)].
We take $d_\perp=-0.4+0.3i$~nm on both gold surfaces.
The above value of $d_\perp$ is close to the value measured in the red end of the spectrum for interfaces between gold and alumina~\cite{Yang2019Nature}. Here and in the following  $d_\parallel$ is neglected.
The total decay rate of a radial ED increases at $0.8$~nm from the gold surface up to $5.3\times$.
The real and imaginary parts of $d_\perp$ act in opposite directions, as the dashed and dotted curves in Fig.~\ref{fig:interfaces}(b) show.
The imaginary part describes the surface-enhanced Landau damping, which alone increases the decay rate up to $15\times$.
The negative real part, i.e.\ the spill-in of the induced charge characteristic of gold, moves the surface plasmon of large wavenumber away from the emission frequency and reduces the decay rate.
Note in passing that the real part alone makes the total decay rate negative within $\approx 0.35$~nm of the gold surface.

The boundary conditions \eqref{eq:feibelman} are of first order in $k_\parallel d_\perp$, where $k_\parallel\simeq\ell/r_n$ is the wavenumber along the surface.
They lose their validity for the multipoles with $k_\parallel\gtrsim1/|d_\perp|$, i.e.\ for $\ell\gtrsim r_n/|d_\perp|\approx100$ here, where for a real $d_\perp$ the linearized response is not even passive~\cite{Goncalves2020NC}.
This is why the real part alone yields a negative rate within $0.35$~nm of the gold.
Both the real and the imaginary part of $d_\perp$ act on the multipoles $\ell\gtrsim r_n/d$, and their effect fades beyond a few nanometres.
What remains at larger distances is a reduction of the rate by $6.5\,\%$ at $20$~nm.
The latter comes from the low-order plasmons of the thin gold shell, which feel the surface response of both of its surfaces.

Finally, a chiral layer ($\kappa=10^{-3}$, $\eta=1.6$) on the gold core surface makes the decay of a chiral emitter depend on its handedness [Fig.~\ref{fig:interfaces}(c)].
The difference of the total decay rates of the two enantiomers, $1.1\times10^{-5}$ in units of the free-space rate, passes through a flat maximum a few nanometres from the chiral layer, whereas the total decay rate keeps growing as the gold is approached.

\subsection{Casimir--Polder potential}
\label{sc:appcasimir}
\begin{figure}[htbp]
\centering
\includegraphics[width=3.4in]{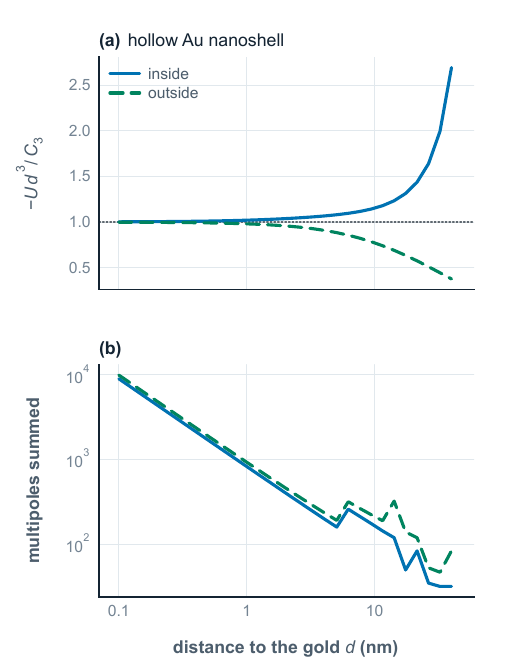}
\caption{Casimir--Polder potential of a ground-state atom ($\alpha_0=0.05$~nm$^3$, resonance at $785$~nm) inside and outside a hollow gold nanoshell (radii $50/55$~nm, Drude gold) in vacuum. (a) $-Ud^3/C_3$ inside (solid) and outside (dashed) vs the distance $d$ from the gold, with $C_3$ the non-retarded coefficient of a gold half-space. (b) Largest number of multipoles summed over the imaginary frequencies. Computed with PyStratify; the script is part of the code archive.}
\label{fig:casimir}
\end{figure}

Figure~\ref{fig:casimir} shows the Casimir--Polder potential \eqref{eq:CP} of a ground-state atom inside and outside a hollow gold nanoshell in vacuum, with a cavity radius of $50$~nm and an outer radius of $55$~nm.
Gold is described by the Drude model ($\hbar\om_{\rm pl}=9$~eV, $\hbar\gamma=66$~meV) and the atom by a single oscillator ($\alpha_0=0.05$~nm$^3$, resonance at $785$~nm).
At $0.1$~nm from the gold, the Casimir--Polder potential approaches the non-retarded limit $-C_3/d^3$ of a gold half-space, with $C_3=7.9\times10^{-3}$~eV\,nm$^3$ within $0.2\,\%$, its magnitude approaching $C_3/d^3$ from above (below) inside
(outside) the cavity, as the curvature of the surfaces requires.
At $40$~nm from the gold, i.e.\ at $r_a=10$~nm, the cavity enhances the potential $2.7$ times of the non-retarded planar value $C_3/d^3$, whereas outside the cavity retardation and curvature reduce it down to $0.38$ times of the non-retarded planar value.
Close to the gold the integrand of Eq.~\eqref{eq:CP} requires about $10^4$ multipoles, at every imaginary frequency where it contributes.

\section{Summary and conclusions}
\label{sc:conclusions}
Numerically stable series have been derived for the total, radiative and nonradiative decay rates of electric and magnetic dipoles located inside or outside a multilayered sphere with absorbing and magnetic shells.
In the spirit of Majic and Le Ru~\cite{Majic2020}, every term has been written as an explicit factor that can only underflow times quantities that can neither over- nor underflow.
The explicit factor is the geometric factor for the total decay rate and the free-space radiation amplitude for the radiative rate, and the remaining quantities are products of ${\cal A}_\ell$, ${\cal P}_\ell=\psi_\ell\zeta_\ell$, ratios of $\bar j_\ell$ and the reflection ratios $\rho$ and $\sigma$.
For a homogeneous sphere the formulation reduces to that of Ref.~\cite{Majic2020}.
Together with the corrected normalization factors, the magnetic-loss term and the independent total decay rate, it yields total and radiative decay rates in double precision with $13$ valid digits, as verified against extended-precision references, and nonradiative rates of the same accuracy, with up to $22\,620$ multipoles, for emitters down to $0.05$~nm from metal surfaces.
The same accuracy holds for emitters and interfaces whose arguments are real zeros of the Riccati--Bessel functions, where a product of consecutive ratios is an indeterminate form unless its rounding errors are made to cancel.

The same normalization yields the frequency shift, which requires the high-order multipoles even next to lossless interfaces, the Green's dyadic between two points, and its values at imaginary frequency.
Two-dimensional sheets, Feibelman $d$-parameters and chiral shells enter the same interface maps through additive terms or $2\times2$ matrices, with the mismatches of the maps formed without cancellation.
These extensions have been validated against independent references to $13$ or more valid digits, and to at least $11$ where the quantity is ill-conditioned or obtained by quadrature, among them the mesoscopic Mie theory of Gon\c{c}alves \textit{et al.}~\cite{Goncalves2020NC} and $80$-digit transfer matrices for chiral shells.
They have revealed several features of the near field that require thousands of multipoles.
Among them are the quantum yield and brightness of emitters within a few nanometres of gold, and the decay beyond the Markov approximation of an emitter $0.5$~nm from a gold nanoshell.
Others are the long-range coupling of two emitters through the plasmons of the shell, and the fivefold increase of the decay rate that the surface response of gold produces at sub-nanometre distances.
The discrimination of enantiomers by a chiral shell, by contrast, is carried by the low multipoles.
The absorption of the individual shells, finally, has $10$--$11$ valid digits at $0.1$~nm from a metal in the present implementation, whereas the total and radiative rates and the frequency shift keep their full precision.

The magnetic-dipole rates have been shown to be indispensable not only for lanthanide emitters, whose MD transitions are quenched much less than ED ones near metals, but also for chiral emitters.
Near a multilayer of achiral materials, the decay rates of a chiral emitter are weighted sums of its ED and MD rates, and the dissymmetry of its circularly polarized emission is bounded in terms of the ratio of its MD and ED radiative rates.
The bound explains why plasmonic shells can only dilute the dissymmetry, and the common TM dipole of a gold nanoshell erases it almost completely near its dipolar plasmon, whereas a high-index nanoshell, whose magnetic resonance enhances the MD emission from its core, increases the dissymmetry several-fold, and why a dual multilayer preserves it exactly.

We believe that the formulation presented here, which together with the extended-precision references is part of the open-source package PyStratify~\cite{PyStratify}, will make it possible to design multilayered spherical particles for electric, magnetic and chiral emitters, and to treat the interactions of these emitters with the particles at any distance from metal surfaces relevant to classical and mesoscopic electrodynamics.

\section*{CRediT authorship contribution statement}
\textbf{\mbox{Ilia L. Rasskazov}:} Conceptualization, Data curation, Formal analysis, Investigation, Methodology, Project administration, Software, Validation, Visualization, Writing -- original draft, Writing -- review \& editing.

\textbf{\mbox{Anton Utyushev}:} Conceptualization, Investigation, Methodology, Validation, Writing -- review \& editing.

\textbf{\mbox{Alexander Moroz}:} Methodology, Supervision, Theory, Writing -- review \& editing.

\section*{Declaration of competing interest}
The authors declare that they have no known competing financial interests or personal relationships that could have appeared to influence the work reported in this paper.

\section*{Data availability}
All results were obtained with the open-source package PyStratify, version 1.0.0~\cite{PyStratify}, which also contains the extended-precision references.
The scripts that generate all figures and Tables~\ref{tab:s1}, \ref{tab:new} and \ref{tab:s2}, together with their output, are archived on Zenodo~\cite{DecaysCode}. The archive also contains this version of PyStratify and a script that recomputes every figure and table and compares the results with the archived output.

\section*{Funding}
This research did not receive any specific grant from funding agencies in the public, commercial, or not-for-profit sectors.

\section*{Declaration of generative AI and AI-assisted technologies in the manuscript preparation process}
During the preparation of this work the authors used Claude (Anthropic), through its coding assistant Claude Code, in order to organize and restructure the manuscript, to draft and edit text on the basis of the authors' derivations, results and instructions, to search the literature and verify the bibliographic data, and to check the consistency of the text with the computed results.
After using this tool, the authors reviewed and edited the content as needed and take full responsibility for the content of the published article.

\appendix
\setcounter{figure}{0}\setcounter{table}{0}
\makeatletter\@addtoreset{figure}{section}\@addtoreset{table}{section}\makeatother

\section{Normalized Riccati--Bessel functions and normalized transfer matrices}
\label{app:norm}
In this appendix we show why the normalization of the Bessel functions of each interface, which suffices for a homogeneous sphere~\cite{Majic2020}, does not suffice for a multilayer (Sec.~\ref{sc:limits}).
In terms of the normalized functions \eqref{eq:jhbar},
\begin{equation}
\begin{gathered}
    \bar\psi_\ell(x) = \dfrac{(2\ell+1)!!}{x^{\ell}}\psi_\ell(x)=x\bar j_\ell(x),\qquad
    \bar\psi^{\rm d}_\ell(x) = \dfrac{(2\ell+1)!!}{x^{\ell}} \psi'_\ell(x),\\
    \bar\zeta_\ell(x) = \dfrac{ix^{\ell+1}}{(2\ell-1)!!}\zeta_\ell(x)=x\bar h_\ell(x),\qquad
    \bar\zeta^{\rm d}_\ell(x) = \dfrac{ix^{\ell+1}}{(2\ell-1)!!} \zeta'_\ell(x),
\end{gathered}
\label{eq:psizetanorm}
\end{equation}
and the recurrence relations give
\begin{equation}
\bar\psi^{\rm d}_\ell(x) = (\ell+1)\bar j_\ell(x) - \dfrac{x^2}{2\ell+3} \bar j_{\ell+1}(x),
\label{eq:psihat}
\end{equation}
\begin{equation}
    \bar\zeta^{\rm d}_\ell(x) = (\ell+1)\bar h_\ell(x) -(2\ell+1)\bar h_{\ell+1}(x).
    \label{eq:zetahat}
\end{equation}
Substituting Eqs.~\eqref{eq:psizetanorm} into Eqs.~\eqref{eq:bacmtm} and \eqref{eq:formtm} gives, element by element ($x=x_n$, $\tilde x=\tilde x_n$),
\begin{align}
T^-_{11;M\ell} &= \frac{-1}{(2\ell+1)\tilde\eta^\ell x}\left[\tilde\eta\bar\zeta^{\rm d}_\ell(x)\bar \psi_\ell(\tilde{x})-\tilde\mu\bar \zeta_\ell(x)\bar\psi^{\rm d}_\ell(\tilde{x})\right],
\nonumber\\
T^-_{12;M\ell} &= \frac{i\,(2\ell-1)!!^2}{(x\tilde x)^{\ell+1}}\left[\tilde\eta\bar\zeta^{\rm d}_\ell(x)\bar\zeta_\ell(\tilde{x})-\tilde\mu\bar \zeta_\ell(x)\bar\zeta^{\rm d}_\ell(\tilde{x})\right],
\nonumber\\
T^-_{21;M\ell} &= \frac{-i\,(x\tilde x)^\ell}{(2\ell+1)!!^2}\left[-\tilde\eta\bar\psi^{\rm d}_\ell(x)\bar \psi_\ell(\tilde{x})+\tilde\mu\bar \psi_\ell(x)\bar\psi^{\rm d}_\ell(\tilde{x})\right],
\nonumber\\
T^-_{22;M\ell} &= \frac{-\tilde\eta^\ell}{(2\ell+1)\tilde x}\left[-\tilde\eta\bar\psi^{\rm d}_\ell(x)\bar\zeta_\ell(\tilde{x})+\tilde\mu\bar\psi_\ell(x)\bar\zeta^{\rm d}_\ell(\tilde{x})\right],
\label{eq:Tmnorm}
\end{align}
and
\begin{align}
T^+_{11;M\ell} &= \frac{-\tilde\eta^\ell}{(2\ell+1)\tilde\eta\tilde\mu\,\tilde x}\left[\tilde{\mu}\bar\zeta^{\rm d}_\ell(\tilde{x})\bar \psi_\ell(x)-\tilde{\eta}\bar \zeta_\ell(\tilde{x})\bar\psi^{\rm d}_\ell(x)\right],
\nonumber\\
T^+_{12;M\ell} &= \frac{i\,(2\ell-1)!!^2}{\tilde\eta\tilde\mu\,(x\tilde x)^{\ell+1}}\left[\tilde{\mu}\bar\zeta^{\rm d}_\ell(\tilde{x})\bar\zeta_\ell(x)-\tilde{\eta}\bar \zeta_\ell(\tilde{x})\bar\zeta^{\rm d}_\ell(x)\right],
\nonumber\\
T^+_{21;M\ell} &= \frac{-i\,(x\tilde x)^\ell}{\tilde\eta\tilde\mu\,(2\ell+1)!!^2}\left[-\tilde{\mu}\bar\psi^{\rm d}_\ell(\tilde{x})\bar \psi_\ell(x)+\tilde{\eta}\bar \psi_\ell(\tilde{x})\bar\psi^{\rm d}_\ell(x)\right],
\nonumber\\
T^+_{22;M\ell} &= \frac{-1}{(2\ell+1)\tilde\eta\tilde\mu\,\tilde\eta^\ell x}\left[-\tilde{\mu}\bar\psi^{\rm d}_\ell(\tilde{x})\bar\zeta_\ell(x)+\tilde{\eta}\bar\psi_\ell(\tilde{x})\bar\zeta^{\rm d}_\ell(x)\right],
\label{eq:Tpnorm}
\end{align}
and $T^\pm_{E\ell}$ follow by $\tilde\eta\leftrightarrow\tilde\mu$ inside the square brackets (the powers $\tilde\eta^{\pm\ell}$ stem from $\tilde x/x$ and are not exchanged).
(The factor $1/(\tilde\eta\tilde\mu)$ in $T^+_{M\ell}$ restores the divisions by $\tilde\eta$ and $\tilde\mu$ of Eq.~\eqref{eq:formtm}; both matrices agree with Eqs.~\eqref{eq:bacmtm}, \eqref{eq:formtm} to working precision, and $T^+T^-=1$.)
The prefactors are those of the factorization
\begin{equation}
T^-_{p\ell}(n)={\rm diag}\Big(\frac{(2\ell-1)!!}{x^{\ell+1}},\frac{x^\ell}{(2\ell+1)!!}\Big)\,\bar T^-_{p\ell}(n)\,{\rm diag}\Big(\frac{\tilde x^\ell}{(2\ell+1)!!},\frac{(2\ell-1)!!}{\tilde x^{\ell+1}}\Big)
\end{equation}
with $\bar T^-$ free of geometric factors (its elements grow at most linearly with $\ell$).
In a composite product the inner diagonal factors of consecutive interfaces combine into
\begin{equation}
{\rm diag}\Big(\frac{(r_n/r_{n+1})^{\ell}}{(2\ell+1)\,x_{n+1}},\,\frac{(r_{n+1}/r_n)^{\ell}}{(2\ell+1)\,\tilde x_n}\Big),
\end{equation}
whose ratio $(r_n/r_{n+1})^{2\ell}\,\tilde x_n/x_{n+1}=(r_n/r_{n+1})^{2\ell+1}$ is precisely the geometric factor that the dressed reflection coefficients of Sec.~\ref{sc:stable} carry explicitly.
The wavenumber factors, on the other hand, cancel between consecutive interfaces.
This is why the normalization of the transfer matrices alone cannot stabilize a multilayer: the factors $(r_n/r_{n+1})^{\pm\ell}$ survive in the products ${\cal T}$ and ${\cal M}$ and overflow, although they cancel in every physical quantity.

\section{Remark on Eqs.~(9) and (29) of Ref.~\cite{Majic2020}}
\label{app:majic}
For the reader who wishes to compare the present formulation with that of Majic and Le Ru in detail (Sec.~\ref{sc:homog}), we note two misprints in Ref.~\cite{Majic2020}, neither of which affects their decay rates.
In our notation (sphere radius $r_1$, emitter radius $r_d$, order $\ell$, host wavenumber $k$, $x=kr_1$ and $x_d=kr_d$), Eqs.~(3), (18) and (27) of Ref.~\cite{Majic2020} give
\begin{equation}
\begin{split}
h_\ell(kr_d)\,\Delta_\ell\,\vN_\ell(kr)&=
\fr{(2\ell-1)!!}{i(kr_d)^{\ell+1}}\,\fr{i(2\ell+1) x^{2\ell+1}}{(2\ell+1)!!^2}\,\fr{(2\ell-1)!!}{i(kr)^{\ell+1}}\,
\bar h_\ell(kr_d)\bar \Delta_\ell\bar \vN_\ell(kr)\\
&=-\fr{i}{2\ell+1}\,\fr{(kr_1)^{2\ell+1}}{(kr)^{\ell+1}(kr_d)^{\ell+1}}\,\bar h_\ell(kr_d)\bar\Delta_\ell\bar \vN_\ell(kr)\ .
\end{split}
\end{equation}
Inserted in their Eq.~(25), $\vE^\perp_{\rm sca}=(E_0/kr_d)\sum_\ell(2\ell+1)\Delta_\ell h_\ell(kr_d)\vN_\ell(kr)$, this gives
\begin{equation}
\vE^\perp_{\rm sca}=-\frac{iE_0}{k^2r_1r_d}\sum_{\ell=1}^{\infty}\left(\frac{r_1^2}{rr_d}\right)^{\ell+1}\bar\Delta_\ell\,\bar h_\ell(kr_d)\,\bar\vN_\ell(kr)\ ,
\end{equation}
whereas their Eq.~(29) has $(r_d/r)^{\ell+1}$ in place of $[r_1^2/(rr_d)]^{\ell+1}$ and lacks the factor $-i$.
The decay rates, their Eqs.~(34)--(37), are not affected, because from
\begin{equation}
\Delta_\ell h_\ell^2(x_d)=-\frac{i\,x^{2\ell+1}}{(2\ell+1)x_d^{2\ell+2}}\,\bar\Delta_\ell\bar h_\ell^2(x_d)\ ,
\end{equation}
their Eq.~(34) gives their Eq.~(35) exactly.
In addition, their Eq.~(9) should read $\bar y_1=\cos x+x\sin x$, which follows from their Eq.~(2) and is required by their Eqs.~(4) and (10).
This function enters the forward recurrence of $\bar y_\ell$ discussed in Sec.~\ref{sc:limits} and \ref{app:ttrr}.

\section{Three-term recurrence relations}
\label{app:ttrr}
This appendix collects the facts about the recurrences of Secs.~\ref{sc:limits} and \ref{sc:aux} on which the present formulation relies.
A three-term recurrence relation (TTRR) is a discrete analogue of a second-order linear differential equation and has two linearly independent solutions.
If one of them becomes negligible relative to the other as $\ell$ increases (the former is then called minimal and the latter dominant), the forward recurrence of the minimal solution is unstable: rounding errors introduce a component of the dominant one, which soon takes over~\cite{Gautschi1967}.
The forward recurrence of the dominant and the backward recurrence of the minimal solution, on the other hand, are stable.
For real arguments, $j_\ell$ is minimal and $y_\ell$ dominant above the turning point $\ell\approx|x|$.
For $\Im z>0$, the Debye asymptotics give, below the turning point, $|h^{(2)}_\ell/h^{(1)}_\ell|\approx\exp\{2\Im[\sqrt{z^2-(\ell+\frac12)^2}-(\ell+\frac12)\arccos((\ell+\frac12)/z)]\}$, which decreases with $\ell$ from $e^{2\Im z}$ at $\ell=0$ to order unity at the turning point.
Hence $h^{(1)}_\ell$, and with it $\zeta_\ell$ and the ratio $\zeta_\ell/\zeta_{\ell-1}$, dominates in the forward direction and can be recurred upwards~\cite[Eq.~(17)]{Majic2020}; in double precision we find it accurate to $10^{-14}$ for arguments up to $z=5+300i$.
By contrast, $y_\ell=[h^{(1)}_\ell-h^{(2)}_\ell]/(2i)$ is dominated by $h^{(2)}_\ell$ below the turning point and loses about $2\Im z/\ln10$ digits in forward recurrence, which is the error of $\bar y_\ell$ reported in Appendix~B of Ref.~\cite{Majic2020} (see also \ref{app:majic}).
The upward recurrence of the logarithmic derivative ${\cal B}_\ell=\zeta_\ell'/\zeta_\ell$ in Sec.~\ref{sc:aux} is stable for the same reason as that of $\zeta_\ell/\zeta_{\ell-1}$.
In amplifying media, $\Im z<0$, the roles of $h^{(1)}_\ell$ and $h^{(2)}_\ell$ are interchanged below the turning point, and the forward recurrence of ${\cal B}_\ell$ loses up to about $2|\Im z|/\ln10$ digits.
For $\Im z\le-1$ the product recurrence~\eqref{eq:Prec} is therefore used instead, which is safe there, because no real zero of $\psi_\ell$ lies closer to $z$ than $|\Im z|$.

\subsection{Ratios through real zeros}
For real arguments $j_\ell$ and $\psi_\ell$ have real zeros below the turning point, and it is worthwhile to examine what happens to the various ratios there.
The downward ratio recurrence ${\cal A}_{\ell-1}=\ell/z-1/({\cal A}_\ell+\ell/z)$, or equivalently $j_{\ell}/j_{\ell-1}=1/[(2\ell+1)/z-j_{\ell+1}/j_\ell]$~\cite{Yuan2023}, remains safe.
It is a linear fractional map of the previous ratio.
At a zero of $j_{\ell-1}$ the ratio $j_\ell/j_{\ell-1}$ passes through infinity and the next ratio through zero, and the admixture of the dominant solution, which measures the error, is not amplified across the pole: the recurrence is the continued fraction of the minimal solution~\cite{Gautschi1967}, whose convergence does not depend on the zeros.
Moreover, the ratios are needed for stability only for $\ell\gtrsim|z|$, beyond the turning point, where real zeros do not occur.
In the same way, a zero of $\psi_\ell(x_n)$ makes the dressed reflection coefficient $\rho_n=R_n\zeta_\ell/\psi_\ell$ infinite.
The map $\rho_n\to\tilde\rho$ of Eq.~\eqref{eq:mismatch} is, however, a M\"obius transformation of $\rho_n$, which takes $\rho_n=\infty$ to the finite value $-(\mathfrak{f}{\cal B}-\tilde{\cal A})/\mathfrak{m}_2$, so that a large $\rho_n$ still yields an accurate finite $\tilde\rho$.

The situation is different when a function is built up as a product of consecutive ratios.
Near a real zero $z_0$ of $\psi_{\ell-1}$ the ratio $\psi_\ell/\psi_{\ell-1}=1/s_\ell$ is the reciprocal of a small difference, $s_\ell={\cal A}_\ell+\ell/z$, with a relative error of about $\epsilon\,|z/(z-z_0)|$, and it multiplies the vanishing $\psi_{\ell-1}$: an indeterminate form $0\cdot\infty$.
If the two small numbers are rounded independently, as they are when the products start from the closed forms of $\psi_0$ and ${\cal P}_0$, the error is passed on to all higher orders; at the double-precision number closest to $\pi$, $\bar j_\ell$ is then $30\,\%$ off for every $\ell\ge1$, and an emitter at $k_hr_d=\pi$ receives a radiative rate $47\,\%$ too small.
In Eq.~\eqref{eq:jbarrec}, on the contrary, the small factor is built from the same rounded number: near the zero $s_{\ell-1}=(2\ell-1)/z-1/s_\ell\simeq-1/s_\ell$, so that $\bar j_{\ell-1}\propto s_\ell$ and, by Eq.~\eqref{eq:Pw}, ${\cal P}_{\ell-1}\simeq is_\ell$, while the start $\psi_0=s_1\psi_1$ does the same for the zeros of $\sin z$.
The rounding error of $s_\ell$ then cancels, $\bar j_{\ell-1}$ and ${\cal P}_{\ell-1}$ vanish together, and the rates stay accurate to $13$ valid digits for emitters and interfaces at real zeros (Table~\ref{tab:s2}).
Since the zeros of the spherical Bessel functions are real, only real or nearly real arguments are concerned, i.e.\ those of lossless or weakly absorbing shells and of the emitter.

\subsection{Ratio recursions of Ref.~\cite{Yuan2023}}
Yuan \textit{et al.}\ advocate the \textit{fundamental recursive formulas}
\begin{align}
\fr{j_{\ell-1}(x)}{j_\ell(x)} &= \fr{2\ell+1}{x}- \fr{j_{\ell+1}(x)}{j_\ell(x)}\ ,
\label{zh28a}\\
\fr{h^{(1)}_\ell(x)}{h^{(1)}_{\ell+1}(x)} &=
\left[\fr{2\ell+1}{x} - \fr{h^{(1)}_{\ell-1}(x)}{h^{(1)}_\ell(x)}\right]^{-1},
\label{zh28b}
\end{align}
carried out backward and forward, respectively, the forward one from $h^{(1)}_0/h^{(1)}_1$ and the backward one from a continued fraction or an asymptotic formula at large $\ell$.
Products of ratios at different arguments but the same order,
\begin{equation}
\frac{j_\ell(x)}{j_\ell(\tilde x)}=\frac{j_{\ell-1}(x)}{j_{\ell-1}(\tilde x)}\;\frac{j_\ell(x)/j_{\ell-1}(x)}{j_\ell(\tilde x)/j_{\ell-1}(\tilde x)}\ ,
\end{equation}
similarly for $h^{(1)}_\ell$, and products such as $j_\ell(x)h^{(1)}_\ell(\tilde x)$ are recursed in the same way.
Both recursions are stable in the directions indicated, Eq.~\eqref{zh28b} being the forward recurrence of the dominant $h^{(1)}_\ell$.
Equation~\eqref{eq:Pw}, in contrast, yields ${\cal P}_\ell$ directly, without ratios of Hankel functions at different arguments, and Eq.~\eqref{eq:G} needs ratios at different arguments only of $\bar j_\ell$ and ${\cal P}_\ell$, both of order unity.

\section{Free-space sums}
\label{app:freesums}
The free-space parts of the total decay rates, summed analytically in Eq.~\eqref{eq:totalnorm}, follow from the imaginary part of the free-space Green's dyadic,
\begin{equation}
\Im\,\GG(\vvr,\vvr')=\frac{k}{4\pi}\left(\I+\frac{\nabla\nabla}{k^2}\right)j_0(k|\vvr-\vvr'|)\ ,
\label{eq:imG0}
\end{equation}
which is regular and equals $(k/6\pi)\,\I$ at $\vvr'=\vvr$, since $j_0(u)=1-u^2/6+\ldots$.
Its multipole expansion is that of Eqs.~\eqref{eq:dyadicg} and \eqref{eq:g2x} with $u^{\rm reg}u^{\rm out}/W_{p\ell}$ replaced by $\Re\,\psi_\ell\zeta_\ell=\psi_\ell^2$ (for real arguments), and equating the radial and the tangential components at coinciding points gives
\begin{equation}
\sum_{\ell\ge1}\ell(\ell+1)(2\ell+1)\,\psi_\ell^2(x)=\frac{2x^4}{3}\ ,\qquad
\sum_{\ell\ge1}(2\ell+1)\left[\psi_\ell^2(x)+\psi_\ell'^2(x)\right]=\frac{4x^2}{3}\ .
\label{eq:freesums}
\end{equation}
The first sum also follows directly from the addition theorem $j_0(2x\sin\frac{\vartheta}{2})=\sum_\ell(2\ell+1)j_\ell^2(x)P_\ell(\cos\vartheta)$, where $\vartheta$ is the angle between the two points.
Differentiating once with respect to $\cos\vartheta$ at $\vartheta=0$, with $P_\ell'(1)=\ell(\ell+1)/2$, gives $\sum_\ell\ell(\ell+1)(2\ell+1)j_\ell^2=2x^2/3$.
Higher derivatives yield the corresponding sums of the quadrupole sources of \ref{app:quad}, e.g.\ $\sum_\ell\ell(\ell+1)(2\ell+1)(\psi_\ell'-2\psi_\ell/x)^2/x^4=2/15$; all of them have been checked numerically in $40$-digit arithmetic, to $10^{-39}$, for $0.05\le x\le40$.
The free-space part of the frequency shift, on the other hand, diverges, and it is subtracted in Eq.~\eqref{eq:shift}.

\section{Quadrupole sources}
\label{app:quad}
For an electric quadrupole with Jackson's traceless moment ${\sf Q}$~\cite{Jackson1999}, oriented about the radius of the emitter (the local polar axis), the vector multipoles of families $|m|=0$, $1$ and $2$ are excited, through the derivatives of their fields at the source.
In the notation of Sec.~\ref{sc:normrates}, the total decay rate of component $|m|$ over its free-space rate is
\begin{equation}
\begin{gathered}
\frac{\Gm^{Q}_{|m|}}{\Gm^{Q}_{|m|;0}}=1+\mathfrak{n}_{|m|}\sum_\ell w_{|m|}(\ell)\,\Re\Big[{\cal P}_\ell\sum_p{\cal S}^{q}_{p\ell}\Big],\\
{\cal S}^q=\frac{\rho({\cal B}^{\rm b})^2+\sigma({\cal A}^{\rm b})^2+2\rho\sigma{\cal A}^{\rm b}{\cal B}^{\rm b}}{1-\rho\sigma}\ ,
\end{gathered}
\label{eq:quad}
\end{equation}
where ${\cal B}^{\rm b}$ is ${\cal A}^{\rm b}$ with ${\cal A}$ replaced by ${\cal B}$, and ${\cal A}^{\rm b}$, $w$ and $\mathfrak{n}$ are listed in Table~\ref{tab:quad}.
The radiative rate follows from Eq.~\eqref{eq:Fnorm} with ${\cal A}+\rho{\cal B}$ replaced by ${\cal A}^{\rm b}+\rho{\cal B}^{\rm b}$, and the frequency shift from the imaginary part of the same sum.
In PyStratify the coupling functions are written in the ratio form $b_{\rm v}u_\ell-b_{\rm d}u_{\ell+1}$ of Sec.~\ref{sc:normrates}, in which the leading small-$x$ parts of ${\cal A}^{\rm b}$, e.g.\ of $2\ell(\ell+1)/x^2-1-2{\cal A}/x$, cancel analytically.
A magnetic quadrupole ${\sf Q}_m$ follows by duality: a source with both moments drives the two helicities through ${\sf Q}_\pm={\sf Q}\pm i{\sf Q}_m/Z_d$, just as a dipole drives them through $\vp\pm i\vm/Z_d$ (\ref{app:helicity}).
Orientation averages are exact; for an isotropically oriented electric quadrupole, the rate is one fifth of the rate of the family $|m|=0$ plus two fifths of each of those of $|m|=1$ and $2$.
\begin{table}[htbp]
\centering
\caption{Coupling functions of an electric quadrupole about the emitter's radius, Eq.~\eqref{eq:quad}, for the families $|m|=0$ ($Q_{zz}$), $1$ ($Q_{xz}$) and $2$ ($Q_{xx}-Q_{yy}$, $Q_{xy}$), with ${\cal A}$ at $x=x_d$.}
\label{tab:quad}
\footnotesize
\begin{tabular}{lllll}
\toprule
component & $p$ & ${\cal A}^{\rm b}$ & $w(\ell)$ & $\mathfrak{n}$ \\
\midrule
$Q_{zz}$ & $E$ & ${\cal A}-2/x$ & $\ell(\ell+1)(2\ell+1)/x^4$ & $15/2$ \\
$Q_{xz}$ & $E$ & $2\ell(\ell+1)/x^2-1-2{\cal A}/x$ & $(2\ell+1)/x^2$ & $5/4$ \\
 & $M$ & ${\cal A}-2/x$ & $(2\ell+1)/x^2$ & $5/4$ \\
$Q_{xx}{-}Q_{yy}$, $Q_{xy}$ & $E$ & ${\cal A}$ & $(2\ell+1)(\ell-1)(\ell+2)/x^4$ & $5/4$ \\
 & $M$ & $1$ & $(2\ell+1)(\ell-1)(\ell+2)/x^4$ & $5/4$ \\
\bottomrule
\end{tabular}
\end{table}

\begin{figure}[htbp]
\centering
\includegraphics[width=\linewidth]{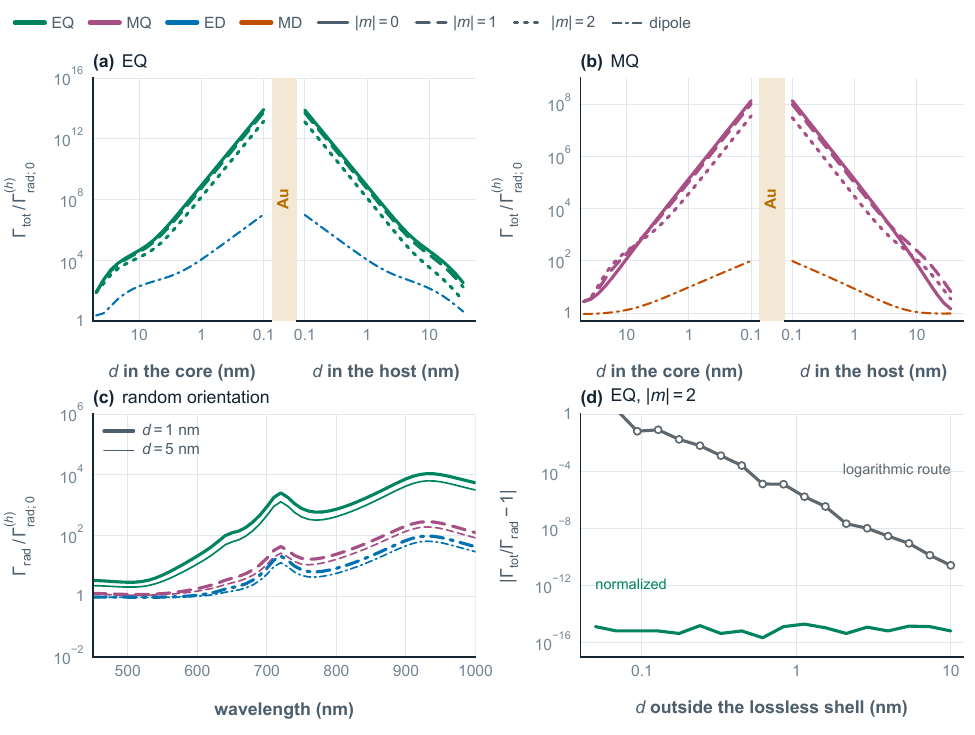}
\caption{Quadrupole emitters. (a) Total decay rate of electric quadrupoles about the emitter's radius, $|m|=0$ ($Q_{zz}$, solid), $1$ ($Q_{xz}$, dashed) and $2$ ($Q_{xx}-Q_{yy}$, dotted), vs the distance $d$ from the gold of the nanoshell of Fig.~\ref{fig:rates}, with the radial ED for reference (dash-dotted); (b) the same for magnetic quadrupoles, with the radial MD. (c) Radiative spectra of randomly oriented electric (solid) and magnetic (dashed) quadrupoles and EDs (dash-dotted) $1$ (thick) and $5$~nm (thin lines) outside the nanoshell. (d) Energy balance $|\Gm_{\rm tot}/\Gm_{\rm rad}-1|$ of the $|m|=2$ electric quadrupole outside the lossless high-index shell of Fig.~\ref{fig:chiral} ($\eta=3.5$, $40/100$~nm, $650$~nm), from Sec.~\ref{sc:stable} and from the logarithmic recursion. Rates over the free-space rate of the same source in the host. Computed with PyStratify; the script is part of the code archive.}
\label{fig:quadrupole}
\end{figure}

Figure~\ref{fig:quadrupole} shows quadrupole emitters near the nanoshell of Fig.~\ref{fig:rates}.
The total decay rate of the radial electric quadrupole grows as $d^{-5}$~\cite{Klimov2005}, to about $8\times10^{13}$ times its free-space rate at $0.1$~nm, and it requires only about $17\,\%$ more multipoles than the ED.
The magnetic quadrupole grows much less, to about $10^8$, while the MD reaches $100$.
Outside the nanoshell the radiative rate of a randomly oriented electric quadrupole is enhanced about $10^4$-fold at the dipolar plasmon, which makes the forbidden transition allowed.
The logarithmic recursion, in contrast, violates the energy balance by more than an order of magnitude at $0.05$~nm from a lossless high-index shell [Fig.~\ref{fig:quadrupole}(d)], because the quadrupole couplings amplify its absolute phase errors further.
For a randomly oriented emitter the interference of its dipole and quadrupole emission averages out, and for an emitter with parallel moments the mirror argument of Sec.~\ref{sc:chiral} removes it whenever ${\sf Q}$ is symmetric under the same reflection.

\section{Helicity conventions}
\label{app:helicity}
In an achiral shell, the fields of the two helicities are $\vF_{M\ell m}\pm\vF_{E\ell m}$, and a field with the TE and TM amplitudes ${\cal F}_M$ and ${\cal F}_E$ of a family has the helicity amplitudes $({\cal F}_M\pm{\cal F}_E)/2$.
A source with the electric moment $\vp$ and the dual magnetic moment $\vm$ drives the two helicities through $\vq_\pm=\vp\pm i\vm/Z_d$, with $Z_d=\mu_d/\eta_d$, and its free-space rate is proportional to $(|\vq_+|^2+|\vq_-|^2)/2$.
The helicity-resolved radiative rates $\Gm^\pm_{\rm rad}$ are the sums of $|{\cal F}_M\pm{\cal F}_E|^2/2$ over the families, weighted as in Eqs.~\eqref{eq:decay}, with the amplitudes in the host of Eq.~\eqref{eq:Fnorm}; their difference is the interference term $2\Re({\cal F}_M{\cal F}_E^*)$, so that no angular integration is needed.
With $\tilde\vm=(\eta_h/\mu_h)\vm$, a free emitter has $g_0=4\Im(\vp\cdot\tilde\vm^*)/(|\vp|^2+|\tilde\vm|^2)$, and PyStratify's sign convention is that of Ref.~\cite{Beutel2024}, in which $\kappa>0$ in \eqref{eq:chish} slows the helicity $+1$.

\section{Imaginary frequency}
\label{app:imag}
For $z=iy$ with $y>0$, the Riccati--Bessel functions are expressed through the modified Bessel functions $I_{\ell+1/2}(y)$ and $K_{\ell+1/2}(y)$ of half-integer order,
\begin{equation}
\begin{gathered}
\psi_\ell(iy)=i^{\ell+1}\sqrt{\pi y/2}\,I_{\ell+1/2}(y)\ ,\qquad
\zeta_\ell(iy)=-i^{1-\ell}\sqrt{2y/\pi}\,K_{\ell+1/2}(y)\ ,\\
{\cal P}_\ell(iy)=y\,I_{\ell+1/2}(y)\,K_{\ell+1/2}(y)>0\ ,
\end{gathered}
\label{eq:imag}
\end{equation}
and $\bar j_\ell(iy)=(2\ell+1)!!\,\sqrt{\pi/2y}\,I_{\ell+1/2}(y)/y^\ell>0$.
Since the derivative with respect to $z$ is $-i\,{\rm d}/{\rm d}y$, the logarithmic derivatives ${\cal A}_\ell$ and ${\cal B}_\ell$ are imaginary.
The recurrences of Sec.~\ref{sc:aux} apply unchanged: ${\cal A}_\ell$ downwards, ${\cal B}_\ell$ upwards from ${\cal B}_0=i$, and ${\cal P}_\ell=i/({\cal B}_\ell-{\cal A}_\ell)$, which is real and of order unity at every order.
For passive media $\eta_n(i\xi)$ is real and positive, so that the matching conditions \eqref{eq:match} are real, and every term of the series of Sec.~\ref{sc:normrates} is real at imaginary frequency.

\section{Sheets and $d$-parameters in the interface maps}
\label{app:sheets}
For a sheet $(\sigma_s,\chi_s)$ on interface $n$, with $Z_n=\mu_n/\eta_n$ and $\mathfrak{s}=i\chi_s\ell(\ell+1)/(k_0r_n^2)$, the coefficients of Eq.~\eqref{eq:matchresp} are
\begin{equation}
\begin{aligned}
\text{TE:}&\quad t_{\rm v}=0\ ,\quad t_{\rm d}=i\sigma_sZ_n\ ,\quad \tau=1\ ,\\
\text{TM:}&\quad t_{\rm v}=\frac{i\sigma_sZ_n}{1-\mathfrak{s}\sigma_s/4}\ ,\quad t_{\rm d}=\frac{\mathfrak{s}}{iZ_n(1-\mathfrak{s}\sigma_s/4)}\ ,\\
&\quad \tau=\frac{1-\mathfrak{s}\sigma_s/4}{1+\mathfrak{s}\sigma_s/4}\ ,\quad \tau-1=-\frac{\mathfrak{s}\sigma_s/2}{1+\mathfrak{s}\sigma_s/4}\ .
\end{aligned}
\label{eq:sheetterms}
\end{equation}
For $d$-parameters on a metal surface that is the \textit{inner} side of interface $n$, with $\veps_n$ and $\veps_{n+1}$ the permittivities on the two opposite sides,
\begin{equation}
\begin{aligned}
\text{TE:}&\quad t_{\rm v}=0\ ,\quad t_{\rm d}=Z_nk_0d_\parallel(\veps_n-\veps_{n+1})\ ,\quad \tau=1\ ,\\
\text{TM:}&\quad t_{\rm v}=Z_nk_0d_\parallel(\veps_n-\veps_{n+1})\ ,\quad t_{\rm d}=-\frac{d_\perp\ell(\ell+1)(\veps_{n+1}-\veps_n)}{\veps_{n+1}r_nx_n}\ ,\quad \tau=1\ .
\end{aligned}
\label{eq:dterms}
\end{equation}
If the metal is on the outer side, the conditions linearized from the metal side map the outer radial functions onto the inner ones, $u_n=c^{\rm v}(u_{n+1}+t_{\rm v}'u_{n+1}')$ and $u_n'=c^{\rm d}(u_{n+1}'-t_{\rm d}'u_{n+1})$, with $t_{\rm v}'=Z_{n+1}k_0d_\parallel(\veps_n-\veps_{n+1})$ and $t_{\rm d}'=-d_\perp\ell(\ell+1)(\veps_{n+1}-\veps_n)/(\veps_nr_n\tilde x_n)$ in the TM terms ($t_{\rm v}'=0$ and $t_{\rm d}'=Z_{n+1}k_0d_\parallel(\veps_n-\veps_{n+1})$ in the TE terms).
The inverse relation is again of the form \eqref{eq:matchresp}, with $\tau=1/(1+t_{\rm v}'t_{\rm d}')$, $t_{\rm v}=-\mathfrak{f}t_{\rm v}'$ and $t_{\rm d}=-t_{\rm d}'/\mathfrak{f}$.

The power absorbed at the interface is the jump of the radial Poynting flux.
Per multipole, with the flux ${\cal H}=\Re(i\,u\,u'^{*}{\cal L})/k_0$, ${\cal L}=1/(k\mu^*)$ for TE and $1/(k^*\mu)$ for TM, a shell $a$ absorbs $[{\cal H}(r_{a-1})-{\cal H}(r_a)]/k_0$, in the units of $\Pi_{p\ell;a}$ of Eq.~\eqref{eq:Pi}.
On the outer side of the interface the radial function and its derivative are those of Eq.~\eqref{eq:matchresp}, and without the response the flux is continuous, exactly.
Writing the response part of Eq.~\eqref{eq:matchresp} as $\delta v=\big([(\tau-1)u+\tau t_{\rm v}u']/c^{\rm v},\,[(\tau-1)u'-\tau t_{\rm d}u]/c^{\rm d}\big)$, with $u$ and $u'$ on the inner side, and the response-free part as $v^{(0)}=(u/c^{\rm v},u'/c^{\rm d})$, the absorbed power is
\begin{equation}
-\frac{1}{k_0^2}\,\Re\Big[i\,\tilde{\cal L}\,\big(v^{(0)}_0\delta v_1^*+\delta v_0\,v^{(0)*}_1+\delta v_0\,\delta v_1^*\big)\Big],
\label{eq:fluxjump}
\end{equation}
with $\tilde{\cal L}$ of the outer medium.
It contains the response terms only, so that no difference of nearly equal fluxes is formed, and it reduces to the averaged form $\Re\sigma_s|\langle\vE_t\rangle|^2+k_0\Im\chi_s|\langle D_r\rangle|^2$ of Ref.~\cite{Kuester2003} for a sheet.

\section{Chiral shells in the interface maps}
\label{app:chiral}
With the helicity channels of every shell, ${\sf X}={\rm diag}(x_+,x_-)$ and $\tilde{\sf X}={\rm diag}(\tilde x_+,\tilde x_-)$, the coefficients of Eq.~\eqref{eq:mapmatrix} are written as
\begin{equation}
\begin{aligned}
{\sf M}_{11}&=(\ell+1)\,{\cal E}{\sf X}^{-1}-{\sf K}_{\rm d}\Omega+\tilde\Omega\,{\sf K}_{\rm v}\ ,\qquad &
{\sf M}_{22}&=\ell\,{\cal E}{\sf X}^{-1}+\tilde\Xi\,{\sf K}_{\rm v}-{\sf K}_{\rm d}\Xi\ ,\\
{\sf M}_{12}&={\sf K}_{\rm d}{\cal B}-\tilde{\cal A}{\sf K}_{\rm v}\ ,\qquad &
{\sf M}_{21}&=\tilde{\cal B}{\sf K}_{\rm v}-{\sf K}_{\rm d}{\cal A}\ ,
\end{aligned}
\label{eq:chiralcoef}
\end{equation}
where $\Omega$ and $\Xi$ are the diagonal matrices of the small ratios of Eq.~\eqref{eq:mismatch} in the two channels, and ${\cal E}=\tilde{\sf X}{\sf C}_{\rm d}{\sf X}^{-1}-{\sf C}_{\rm v}$.
In the (TM, TE) basis, ${\cal E}$ follows in closed form from the material constants of the inner ($\eta$, $\kappa$, $\mu$) and outer ($\eta_{\rm o}$, $\kappa_{\rm o}$, $\mu_{\rm o}$) medium, with ${\cal Z}=\mu_{\rm o}\eta/(\mu\eta_{\rm o})$:
\begin{equation}
\begin{aligned}
{\cal E}_{\rm TM,TM}&=\frac{\eta(\eta_{\rm o}-{\cal Z}\eta)+{\cal Z}\kappa(\kappa-\kappa_{\rm o})}{\eta^2-\kappa^2}\,, &
{\cal E}_{\rm TE,TE}&=\frac{\eta^2(\mu_{\rm o}-\mu)/\mu+\kappa(\kappa-\kappa_{\rm o})}{\eta^2-\kappa^2}\,,\\
{\cal E}_{\rm TM,TE}&=\frac{{\cal Z}\kappa_{\rm o}\eta-\eta_{\rm o}\kappa}{\eta^2-\kappa^2}\ , &
{\cal E}_{\rm TE,TM}&=\frac{\kappa_{\rm o}\eta-{\cal Z}\eta_{\rm o}\kappa}{\eta^2-\kappa^2}\ ,
\end{aligned}
\label{eq:E}
\end{equation}
with $\eta_{\rm o}-{\cal Z}\eta=[\mu(\eta_{\rm o}-\eta)(\eta_{\rm o}+\eta)+\eta^2(\mu-\mu_{\rm o})]/(\mu\eta_{\rm o})$.
All four elements vanish identically for equal media, and ${\cal E}_{\rm TE,TE}$ vanishes exactly between achiral nonmagnetic media, as $\mathfrak{g}_{M,n}-1$ does in Eq.~\eqref{eq:mismatch}.
In the helicity basis, in contrast, ${\cal E}_{\rm TE,TE}$ would be formed as the sum of four elements of order unity, and the small TE parts of ${\sf M}_{11}$ and ${\sf M}_{22}$ would lose about $\epsilon(\ell/x)^2$ of their accuracy.
The outgoing amplitudes, scaled by $\zeta_\ell$ in each channel, are carried across an interface by $\tilde\Theta^{-1}({\sf M}_{12}+{\sf M}_{11}\sigma)$, a matrix of order unity, and across a shell by the diagonal factors of Sec.~\ref{sc:ratios}.
The radiated amplitudes are thus formed without the factors $(k_+/k_-)^\ell$ that the unscaled amplitudes contain.

\section{Validation tables}
\label{app:tables}
The decay rates of Sec.~\ref{sc:accuracy} are listed in Table~\ref{tab:s1}, the other quantities in Table~\ref{tab:new}, and the decay rates of Sec.~\ref{sc:limitations} in Table~\ref{tab:s2}.
Table~\ref{tab:s1} gives the values of Fig.~\ref{fig:accuracy}(a) and the numbers of multipoles $L$ at which both the normalized formulation and the extended-precision references converge.
Table~\ref{tab:s2} gives the errors quoted in Sec.~\ref{sc:limitations} for emitters closer to gold and for emitters and interfaces whose argument is a real zero of $\psi_\ell$.
These two tables are generated by \texttt{validation/table1.py}, and Table~\ref{tab:new} by \texttt{validation/table\_new.py}, both of which are part of the code archive.

\begin{table}[htbp]
\centering
\caption{Maximum relative error (both orientations) of the shell-normalized total, radiative and nonradiative decay rates against extended-precision transfer matrices with the same number $L$ of multipoles. Normalized: Sec.~\ref{sc:stable} (PyStratify's \texttt{normalized\_\allowbreak decay\_\allowbreak rates}), with nrad${}=\Gm_{\rm tot}-\Gm_{\rm rad}$; $^\dagger$for the lossless structures, $|\Gm_{\rm tot}-\Gm_{\rm rad}|/\Gm_{\rm tot}$ instead. Eqs.~(\ref{eq:decay}): $\Gm_{\rm nrad}$ from Eqs.~(\ref{eq:decay}), (\ref{eq:Pi}) and (\ref{eq:lommel}) (PyStratify's \texttt{decay\_\allowbreak rates}). Unnormalized: $\Gm_{\rm tot}$ from Eq.~(\ref{eq:total}) in double precision, summed over the $\ell_{\max}$ orders before the first non-finite term. Wavelength $633$~nm for Ag ($\eta=0.093+4i$) and the lossless sphere, in air; $690$~nm for the matryoshka and $614$~nm otherwise, with gold from the analytic model of Refs.~\cite{Etchegoin2006,Etchegoin2007} ($\eta=0.14+3.95i$ and $0.20+3.18i$); SiO$_2$: $1.45$; the host of all the structures at $614$ and $690$~nm is water ($1.33$). Radii, emitter radius $r_d$ and distance $d$ from the nearest interface in nm; ``--'': not applicable.}
\label{tab:s1}
\footnotesize
\setlength{\tabcolsep}{3pt}
\resizebox{\textwidth}{!}{%
\begin{tabular}{>{\raggedright\arraybackslash}p{3.1cm}lr cccc cc}
\toprule
 & & & \multicolumn{3}{c}{normalized} & Eqs.~(\ref{eq:decay}) & \multicolumn{2}{c}{unnormalized} \\
\cmidrule(lr){4-6}\cmidrule(lr){7-7}\cmidrule(lr){8-9}
structure, emitter & dipole & $L$ & tot & rad & nrad & nrad & $\ell_{\max}$ & tot \\
\midrule
Ag sphere 50, host, $d=1$ & ED & 1063 & $4.0\times10^{-15}$ & $2.9\times10^{-15}$ & $4.0\times10^{-15}$ & $1.8\times10^{-14}$ & 84 & $3.4\times10^{-1}$ \\
 & MD &  & $3.6\times10^{-15}$ & $5.6\times10^{-16}$ & $3.7\times10^{-15}$ & $1.2\times10^{-14}$ & 84 & $3.9\times10^{-2}$ \\
Ag sphere 1000, host, $d=5$ & ED & 4345 & $1.8\times10^{-15}$ & $7.9\times10^{-15}$ & $3.8\times10^{-15}$ & $1.3\times10^{-12}$ & 0 & -- \\
 & MD &  & $1.3\times10^{-15}$ & $1.1\times10^{-14}$ & $9.8\times10^{-15}$ & $3.8\times10^{-13}$ & 0 & -- \\
SiO$_2$@Au 50/\allowbreak 55, core, $d=0.5$ & ED & 2121 & $2.4\times10^{-15}$ & $6.7\times10^{-16}$ & $2.4\times10^{-15}$ & $4.0\times10^{-13}$ & 79 & $7.8\times10^{-1}$ \\
 & MD &  & $2.8\times10^{-15}$ & $6.7\times10^{-16}$ & $2.8\times10^{-15}$ & $2.1\times10^{-14}$ & 79 & $2.1\times10^{-1}$ \\
SiO$_2$@Au 50/\allowbreak 55, host, $d=0.5$ & ED & 2360 & $1.6\times10^{-14}$ & $3.6\times10^{-15}$ & $1.6\times10^{-14}$ & $3.9\times10^{-13}$ & 86 & $7.9\times10^{-1}$ \\
 & MD &  & $1.0\times10^{-14}$ & $8.9\times10^{-16}$ & $1.0\times10^{-14}$ & $2.0\times10^{-14}$ & 86 & $2.3\times10^{-1}$ \\
Au@SiO$_2$ 50/\allowbreak 60, shell, $d=1$ & ED & 1063 & $9.2\times10^{-15}$ & $1.8\times10^{-15}$ & $9.2\times10^{-15}$ & $4.0\times10^{-14}$ & 82 & $3.6\times10^{-1}$ \\
 & MD &  & $4.1\times10^{-15}$ & $1.6\times10^{-15}$ & $4.7\times10^{-15}$ & $2.8\times10^{-14}$ & 82 & $4.0\times10^{-2}$ \\
SiO$_2$/\allowbreak Au/\allowbreak SiO$_2$/\allowbreak Au 10/\allowbreak 13/\allowbreak 36/\allowbreak 48, $r_d=35$ & ED & 744 & $4.7\times10^{-15}$ & $3.4\times10^{-14}$ & $4.9\times10^{-15}$ & $1.3\times10^{-13}$ & 65 & $2.8\times10^{-1}$ \\
 & MD &  & $3.7\times10^{-15}$ & $1.3\times10^{-14}$ & $6.7\times10^{-16}$ & $1.9\times10^{-14}$ & 65 & $2.4\times10^{-2}$ \\
SiO$_2$/\allowbreak Au/\allowbreak ($\veps,\mu$)=(2,2) 40/\allowbreak 45/\allowbreak 60, $r_d=50$ & ED & 203 & $2.2\times10^{-15}$ & $3.8\times10^{-15}$ & $2.2\times10^{-15}$ & $4.2\times10^{-14}$ & 83 & $6.4\times10^{-7}$ \\
 & MD &  & $2.0\times10^{-15}$ & $4.4\times10^{-16}$ & $3.8\times10^{-15}$ & $6.5\times10^{-14}$ & 83 & $2.4\times10^{-8}$ \\
SiO$_2$/\allowbreak ($\veps,\mu$)=(4,2+0.3i) 40/\allowbreak 50, host, $d=5$ & ED & 223 & $1.3\times10^{-14}$ & $2.2\times10^{-16}$ & $4.5\times10^{-14}$ & $4.7\times10^{-14}$ & 82 & $5.5\times10^{-8}$ \\
 & MD &  & $2.7\times10^{-15}$ & $5.6\times10^{-16}$ & $2.6\times10^{-15}$ & $3.8\times10^{-14}$ & 82 & $1.9\times10^{-5}$ \\
lossless sphere ($\eta=3.87$) 250, host, $d=0.25$ & ED & 22620 & $2.2\times10^{-15}$ & $2.2\times10^{-15}$ & $2.5\times10^{-15}$$^\dagger$ & -- & 121 & $2.9\times10^{-15}$ \\
 & MD &  & $3.1\times10^{-15}$ & $1.2\times10^{-15}$ & $4.0\times10^{-15}$$^\dagger$ & -- & 121 & $2.0\times10^{-15}$ \\
($\veps,\mu$)=(2,2)@SiO$_2$ 50/\allowbreak 55, core, $d=0.5$ & ED & 2121 & $8.9\times10^{-16}$ & $6.7\times10^{-16}$ & $1.4\times10^{-15}$$^\dagger$ & -- & 81 & $4.4\times10^{-16}$ \\
 & MD &  & $1.0\times10^{-15}$ & $2.2\times10^{-16}$ & $1.3\times10^{-15}$$^\dagger$ & -- & 81 & $8.9\times10^{-16}$ \\
\bottomrule
\end{tabular}}
\end{table}

\begin{table}[htbp]
\centering
\caption{Validation of the quantities beyond the decay rates (Sec.~\ref{sc:accuracy}): largest relative error against the reference over both orientations (or per order, for the two-point radial function and the reflection matrices), with $L$ the number of multipoles. The last block lists the energy balance $|\Gm_{\rm tot}-\Gm_{\rm rad}-\Gm_{\rm abs}|/\Gm_{\rm tot}$, with the absorption computed independently (Sec.~\ref{sc:normrates}). Radii and distances in nm; $614$~nm for the gold structures.}
\label{tab:new}
\scriptsize
\setlength{\tabcolsep}{3pt}
\begin{tabular}{>{\raggedright\arraybackslash}p{2.1cm}>{\raggedright\arraybackslash}p{4.1cm}lrl>{\raggedright\arraybackslash}p{2.8cm}}
\toprule
quantity & structure, position & source & $L$ & error & reference \\
\midrule
shift $\delta\omega$ & SiO$_2$@Au 50/55, host, $d=1$ & ED & 1250 & $1.4\times10^{-14}$ & mpmath sums \\
 & SiO$_2$@Au 50/55, host, $d=1$ & MD & 1250 & $5.8\times10^{-15}$ & mpmath sums \\
 & SiO$_2$@Au 50/55, core, $d=1$ & ED & 1113 & $1.9\times10^{-15}$ & mpmath sums \\
 & SiO$_2$@Au 50/55, core, $d=1$ & MD & 1113 & $4.5\times10^{-15}$ & mpmath sums \\
 & sphere $\eta=3.87$, 250, $d=0.25$ & ED & 24060 & $6.8\times10^{-14}$ & mpmath sums \\
 & sphere $\eta=3.87$, 250, $d=0.25$ & MD & 24060 & $3.3\times10^{-15}$ & mpmath sums \\
two-point $g_{p\ell}(r_<,r_>)$ & SiO$_2$@Au, both in host, 56/60 & TM, TE & 120 & $2.0\times10^{-14}$ & mpmath, per order \\
 & SiO$_2$@Au, core 40 $\to$ host 60 & TM, TE & 120 & $2.0\times10^{-14}$ & mpmath, per order \\
 & SiO$_2$@Au, core 49 $\to$ host 56 & TM, TE & 120 & $5.2\times10^{-15}$ & mpmath, per order \\
sheets: $\Gamma_{\rm tot}$ & graphene on SiO$_2$ 50, host, $d=1$ & ED & 1135 & $7.1\times10^{-15}$ & mpmath, field conditions \\
sheets: $\delta\omega$ & graphene on SiO$_2$ 50, host, $d=1$ & ED & 1135 & $8.5\times10^{-15}$ & mpmath, field conditions \\
sheets: $\Gamma_{\rm tot}$ & two sheets on 40/50, host, $d=3$ & ED & 385 & $1.6\times10^{-15}$ & mpmath, field conditions \\
sheets: $\delta\omega$ & two sheets on 40/50, host, $d=3$ & ED & 385 & $1.8\times10^{-15}$ & mpmath, field conditions \\
$d$-param.: $\Gamma_{\rm tot}^\perp$ & Au sphere 5, $d=0.5$, $d_\perp=-0.4+0.3i$ & ED & 238 & $1.0\times10^{-15}$ & Ref.~\cite{Goncalves2020NC}, (4a), (13a) \\
 & Au sphere 5, $d=1$, $d_\perp=-0.4+0.3i$ & ED & 130 & $1.4\times10^{-15}$ & Ref.~\cite{Goncalves2020NC}, (4a), (13a) \\
 & Au sphere 5, $d=0.5$, $d_\perp=-0.4+0.3i$, $d_\parallel=-0.1+0.05i$ & ED & 238 & $7.3\times10^{-16}$ & Ref.~\cite{Goncalves2020NC}, (4a), (13a) \\
 & Au sphere 5, $d=1$, $d_\perp=-0.4+0.3i$, $d_\parallel=-0.1+0.05i$ & ED & 130 & $1.2\times10^{-15}$ & Ref.~\cite{Goncalves2020NC}, (4a), (13a) \\
$d$-param.: ${\cal S}$, ${\cal S}^{\rm d}$, mixed & SiO$_2$@Au 8/10, both surfaces, $r_d=7$ & TM, TE & 80 & $4.5\times10^{-15}$ & mpmath, field conditions \\
 & SiO$_2$@Au 8/10, both surfaces, $r_d=11$ & TM, TE & 80 & $6.6\times10^{-15}$ & mpmath, field conditions \\
chiral: $\rho$, $\sigma$ ($2\times2$) & chiral shell $\kappa=0.05$, host, $d=5$ & TM, TE & 20 & $5.8\times10^{-15}$ & 80-digit $4\times4$ \\
 & lossy chiral shell, core & TM, TE & 20 & $1.3\times10^{-14}$ & 80-digit $4\times4$ \\
 & chiral core, Au shell, between & TM, TE & 20 & $1.0\times10^{-14}$ & 80-digit $4\times4$ \\
Casimir--Polder: ${\cal J}^\perp$, ${\cal J}^\parallel$ at $i\xi$ & Drude-like sphere 50, $d=1$ & ED, MD & 300 & $2.2\times10^{-14}$ & mpmath sums at $k=i\xi\eta/c$ \\
 & two shells 40/50, $r_d=49$ & ED, MD & 300 & $2.0\times10^{-14}$ & mpmath sums at $k=i\xi\eta/c$ \\
energy balance & sheets: graphene on SiO$_2$, $d=1$ & ED & 1063 & $6.5\times10^{-14}$ & $\Gamma_{\rm rad}+\Gamma_{\rm abs}$ \\
 & $d$-param.: SiO$_2$@Au 8/10, $d=1$ & ED & 223 & $2.4\times10^{-15}$ & $\Gamma_{\rm rad}+\Gamma_{\rm abs}$ \\
 & chiral shell (lossy), host, $d=1$ & $\vp+\vm$ & 1063 & $1.6\times10^{-12}$ & $\Gamma_{\rm rad}+\Gamma_{\rm abs}$ \\
 & chiral core, Au shell, host, $d=1$ & $\vp+\vm$ & 1063 & $2.1\times10^{-15}$ & $\Gamma_{\rm rad}+\Gamma_{\rm abs}$ \\
\bottomrule
\end{tabular}
\end{table}

\begin{table}[htbp]
\centering
\caption{Maximum relative error (both orientations) of the shell-normalized total and radiative decay rates against extended-precision transfer matrices with the same number $L$ of multipoles, for emitters within $0.1$~nm of gold ($614$~nm, gold as in Table~\ref{tab:s1}, $\eta_{\rm Au}=0.20+3.18i$) and for emitters and interfaces whose (real) argument is a zero of $\psi_\ell$: $k_hr_d=\pi$ at $532$~nm, $k_2r_2=\pi$ at $700$~nm, $\psi_1(k_2r_2)=0$ at $489.4$~nm and $\psi_2(k_hr_d)=0$ ($r_d=423.5$~nm) at $614$~nm. Water host, SiO$_2$: $1.45$; radii, emitter radius $r_d$ and distance $d$ from the gold in nm. ``$0$'': equal to the reference in double precision.}
\label{tab:s2}
\footnotesize
\begin{tabular}{>{\raggedright\arraybackslash}p{6.3cm}lrcc}
\toprule
structure, emitter & dipole & $L$ & tot & rad \\
\midrule
Au sphere 5, host, $d=0.05$ & ED & 2142 & $1.8\times10^{-14}$ & $1.2\times10^{-15}$ \\
 & MD &  & $5.8\times10^{-15}$ & $2.0\times10^{-15}$ \\
SiO$_2$@Au 10/12, core, $d=0.1$ & ED & 2121 & $2.0\times10^{-14}$ & $1.3\times10^{-15}$ \\
 & MD &  & $1.1\times10^{-14}$ & $1.1\times10^{-15}$ \\
SiO$_2$ sphere 50, host, $k_hr_d=\pi$ & ED & 32 & $0$ & $1.1\times10^{-14}$ \\
 & MD &  & $0$ & $1.1\times10^{-14}$ \\
SiO$_2$/$\eta{=}3.5$ 40/100, core $r_d=30$, $k_2r_2=\pi$ & ED & 82 & $1.4\times10^{-14}$ & $7.1\times10^{-15}$ \\
 & MD &  & $4.0\times10^{-15}$ & $7.1\times10^{-15}$ \\
SiO$_2$/$\eta{=}3.5$ 40/100, host $r_d=101$, $\psi_1(k_2r_2)=0$ & ED & 2142 & $4.7\times10^{-15}$ & $6.2\times10^{-15}$ \\
 & MD &  & $4.0\times10^{-15}$ & $6.2\times10^{-15}$ \\
Au sphere 50, host, $\psi_2(k_hr_d)=0$ & ED & 32 & $0$ & $8.0\times10^{-15}$ \\
 & MD &  & $1.1\times10^{-16}$ & $8.2\times10^{-15}$ \\
\bottomrule
\end{tabular}
\end{table}

\clearpage

\section{The multipole expansion of the complete Green's dyadic}
\label{app:rrprime}
This appendix examines the multipole expansion \eqref{eq:dyadicexp} at $r=r'$ (\ref{app:rr}), the application of the Helmholtz operator of Eq.~\eqref{eq:dyadic} to this expansion (\ref{app:vHontme}), the divergence condition \eqref{eq:divergence}, and the additional term of the dyadic that is required to satisfy this condition (\ref{app:div}), the application of the Helmholtz operator to the additional term (\ref{app:delta}), the transverse and longitudinal parts of the free-space dyadic (\ref{app:tl}), and the $1/R^3$ singularity of the dyadic in this expansion (\ref{app:sing}).

\subsection{The multipole expansion at $r=r'$}
\label{app:rr}
This subsection examines the multipole expansion \eqref{eq:dyadicexp} of the Green's dyadic of Sec.~\ref{sc:green}, and its form \eqref{eq:dyadicg}, at $r=r'$.

The radial functions in Eq.~\eqref{eq:dyadicg} do not depend on $m$, so that the sums over $m$ can be performed in \eqref{eq:dyadicg} for each $\ell$. Let $\hat\ve_r$ and $\hat\ve_{r'}$ be the radial unit vectors at $\vvr$ and $\vvr'$, and $\Theta$  the angle between the directions of $\vvr$ and $\vvr'$, $\cos\Theta=\hat\ve_r\cdot\hat\ve_{r'}$.
For $0<\Theta<\pi$, the unit vector $\hat\ve_\Phi=\hat\ve_r\times\hat\ve_{r'}/\sin\Theta$ is normal to the plane of $\vvr$ and $\vvr'$.
The unit vectors $\hat\ve_\Theta=\hat\ve_\Phi\times\hat\ve_r$ and $\hat\ve_{\Theta'}=\hat\ve_\Phi\times\hat\ve_{r'}$ lie in this plane and are tangential at $\vvr$ and at $\vvr'$, respectively.
According to Eq.~\eqref{eq:Ymoe}, $\vY^{(o)}_{\ell m}=iY_{\ell m}\hat\ve_r$, $\vY^{(e)}_{\ell m}=ir\mbox{\boldmath $\nabla$}Y_{\ell m}/\sqrt{\ell(\ell+1)}$ and $\vY^{(m)}_{\ell m}=\vY^{(e)}_{\ell m}\times\hat\ve_r$.
With the addition theorem of the spherical harmonics~\cite[Eq.~(3.62)]{Jackson1999}, Eq.~\eqref{eq:dyadicg} therefore becomes
\begin{equation}
\begin{split}
\GF(\vvr,\vvr')={}&\frac{k_{n'}}{k_n}\,\frac{1}{4\pi rr'}\sum_{\ell}(2\ell+1)\bigg\{
-\frac{G_{M\ell}}{\ell(\ell+1)}\left[\frac{\dot P_\ell}{\sin\Theta}\,\hat\ve_\Theta\otimes\hat\ve_{\Theta'}+\ddot P_\ell\,\hat\ve_\Phi\otimes\hat\ve_\Phi\right]\\
&{}+\frac{1}{k_nk_{n'}}\bigg[\frac{\ell(\ell+1)}{rr'}\,G_{E\ell}\,P_\ell\,\hat\ve_r\otimes\hat\ve_{r'}\\
&{}-\frac{1}{\ell(\ell+1)}\frac{\partial^2G_{E\ell}}{\partial r\,\partial r'}\left(\ddot P_\ell\,\hat\ve_\Theta\otimes\hat\ve_{\Theta'}+\frac{\dot P_\ell}{\sin\Theta}\,\hat\ve_\Phi\otimes\hat\ve_\Phi\right)\\
&{}+\dot P_\ell\left(\frac{1}{r}\frac{\partial G_{E\ell}}{\partial r'}\,\hat\ve_r\otimes\hat\ve_{\Theta'}
-\frac{1}{r'}\frac{\partial G_{E\ell}}{\partial r}\,\hat\ve_\Theta\otimes\hat\ve_{r'}\right)\bigg]\bigg\}\ ,
\end{split}
\label{eq:dyadicmsum}
\end{equation}
where $P_\ell=P_\ell(\cos\Theta)$ is the Legendre polynomial, the overdots denote its derivatives with respect to $\Theta$, $\dot P_\ell={\rm d}P_\ell(\cos\Theta)/{\rm d}\Theta$, $\ddot P_\ell={\rm d}^2P_\ell/{\rm d}\Theta^2$. The coefficients of the five dyads in Eq.~\eqref{eq:dyadicmsum} depend on the directions of $\vvr$ and $\vvr'$ only through the angle $\Theta$, and on the radii $r$ and $r'$ through the same functions as in Eq.~\eqref{eq:dyadicg}.

$\partial^2G_{E\ell}/\partial r_<\,\partial r_>$
defined by \eqref{eq:g2} stands for the product of the first derivatives of the two solutions, $[{\rm d}u^{\rm reg}_{E\ell}(r_<)/{\rm d}r_<]\,[{\rm d}u^{\rm out}_{E\ell}(r_>)/{\rm d}r_>]/W_r(u^{\rm out}_{E\ell},u^{\rm reg}_{E\ell})$, which is continuous at $r=r'$.
On the other hand, the respective $\partial G_{E\ell}/\partial r$ and $\partial G_{E\ell}/\partial r'$ defined by \eqref{eq:g2}
enjoy a unit jump at $r=r'$ [Eq.~\eqref{gpfj}], so that the corresponding components of each multipole term of Eq.~\eqref{eq:dyadicg} are discontinuous there.
As $r$ increases through $r'$, $\partial G_{E\ell}/\partial r$ jumps by $-1$ and $\partial G_{E\ell}/\partial r'$ by $+1$.
The two jumps do not mutually cancel in Eq.~\eqref{eq:dyadicg}, because they multiply different dyads, i.e.\ $\vY^{(e)}_{\ell m}\otimes\vY^{(o)*}_{\ell m}$ and $\vY^{(o)}_{\ell m}\otimes\vY^{(e)*}_{\ell m}$, the {\em tangential-radial} and the {\em radial-tangential} components of $\GF$.
This is seen most directly in the last line of Eq.~\eqref{eq:dyadicmsum}, which is the sum over $m$ of the 3rd line of Eq.~\eqref{eq:dyadicg}.
The condition $r=r'$ is the equality of the two radii only. The directions of $\vvr$ and $\vvr'$ remain arbitrary there, so that the primed unit vectors keep their meaning at $r=r'$.
The two dyads $\hat\ve_r\otimes\hat\ve_{\Theta'}$ and $\hat\ve_\Theta\otimes\hat\ve_{r'}$ are in general  different.
As $r$ increases through $r'$, the coefficient $(1/r)\,\partial G_{E\ell}/\partial r'$ of the first dyad and the coefficient $-(1/r')\,\partial G_{E\ell}/\partial r$ of the second dyad both jump by $+1/r'$.
With the prefactor of Eq.~\eqref{eq:dyadicmsum} for $r$ in the shell $n'$, the term of order $\ell$ on the 3rd line of Eq.~\eqref{eq:dyadicg}  therefore jumps by
\begin{equation}
\frac{2\ell+1}{4\pi k_{n'}^2r'^3}\,\dot P_\ell(\cos\Theta)\left(\hat\ve_r\otimes\hat\ve_{\Theta'}+\hat\ve_\Theta\otimes\hat\ve_{r'}\right)\ .
\lb{eq:jmp}
\end{equation}
The jump vanishes only when $\dot P_\ell(\cos\Theta)=0$. For every $\ell$ this is the case at $\Theta=0$ and at $\Theta=\pi$, i.e. for either parallel or antiparallel directions of $\vvr$ and $\vvr'$. (In the special case of $\Theta\to 0$, $\dot P_\ell\to 0$, and both $-\dot P_\ell/\sin\Theta$ and $-\ddot P_\ell$ tend to $\ell(\ell+1)/2$.)
The latter is consistent with that the terms $\vY^{(e)}_{\ell m}\otimes\vY^{(o)*}_{\ell m}$ and $\vY^{(o)}_{\ell m}\otimes\vY^{(e)*}_{\ell m}$ vanish on summation over $m$ for coinciding directions of $\vvr$ and $\vvr'$ in virtue of the sum rules of the vector spherical harmonics~\cite[Eq.~(105)]{Moroz2005}.
The completeness relation and the addition theorem~\cite[Eq.~(3.62)]{Jackson1999} of the spherical harmonics give $\sum_{\ell=0}^{\infty}(2\ell+1)P_\ell(\cos\Theta)/(4\pi)=\delta(\Omega-\Omega')$, i.e. the angular delta function.
Therefore, the sum over $\ell$ of the jumps \eqref{eq:jmp} yields the derivative of this series with respect to $\Theta$,
\bg
\sum_{\ell}\fr{2\ell+1}{4\pi}\, \dot P_\ell(\cos\Theta)= \fr{\partial}{\partial\Theta}\, \delta(\Omega-\Omega')\ .
\eg
For $\Theta\ne 0$ the jumps of the terms of different orders $\ell$ thus cancel in the sum over $\ell$, although the single jumps do not vanish there. For coinciding directions, $\Theta=0$, the 3rd line of Eq.~\eqref{eq:dyadicg} vanishes, yet, paradoxically, its summation over angular momentum numbers  yields the derivative of the angular delta function at $\Theta=0$.
The discontinuity of the 3rd line of Eq.~\eqref{eq:dyadicg} in each term of order $\ell$ taken separately thus does not imply that the sum over $\ell$ is discontinuous.
The dyadic $\GF$ is continuous at $r=r'$ for any two {\em different} directions of $\vvr$ and $\vvr'$, as it has to be away from the source point.

For $r$ and $r'$ in the same shell, the reciprocity relation \eqref{eq:recip} is the symmetry $\GF(\vvr,\vvr')=\GF(\vvr',\vvr)^{\rm T}$, which equates the radial-tangential component of $\GF(\vvr,\vvr')$ with the tangential-radial component of $\GF(\vvr',\vvr)$.
As $r$ increases through $r'$, the radius of the first argument passes from below to above that of the second argument in $\GF(\vvr,\vvr')$, and from above to below in $\GF(\vvr',\vvr)$.
The jump of $\partial G_{E\ell}/\partial r'$ at $r=r'$ is therefore opposite to that of $\partial G_{E\ell}/\partial r$, as found above, and the symmetry does not require either of the two jumps to vanish.

The sums \eqref{eq:dyadicexp} taken on the two sides of $r=r'$ have the same limit there. This is because on the summation over $m$ and $\ell$, the above jumps of the multipole terms add up, in the sense of distributions, to angular derivatives of the delta function of the two directions (cf.\ the completeness relation~\cite[Eq.~(3.56)]{Jackson1999} of the spherical harmonics).
These derivatives vanish unless the directions of $\vvr$ and $\vvr'$ coincide.

The same conclusion follows without the jumps. In a homogeneous medium the sums \eqref{eq:dyadicexp} for $r<r'$ and for $r>r'$ are both equal to the closed form $\GG$ of Eq.~\eqref{eq:realG}, which is singular only at $\vvr=\vvr'$, and the scattered part of the multilayered sphere is continuous at $r=r'$ term by term (\ref{app:delta}).

\subsection{An action of the vector Helmholtz equation on the transverse multipole expansion}
\label{app:vHontme}
For the sake of ensuing discussion it is expedient to express $\I\,\delta(\vvr-\vvr')$ on the rhs of Eq.~\eqref{eq:dyadic} as an expansion of the vector spherical harmonics given by Eq. \eqref{dtexp}. $\I\,\delta(\vvr-\vvr')$ consists of the tangential TE part
proportional to $\vY^{(m)}_{\ell m}\otimes\vY^{(m)*}_{\ell m}$,
the tangential TM part proportional to $\vY^{(e)}_{\ell m}\otimes\vY^{(e)*}_{\ell m}$, and the radial part proportional to $\vY^{(o)}_{\ell m}\otimes\vY^{(o)*}_{\ell m}$.

Applied to the transverse multipole expansion \eqref{eq:dyadicg} for $r$ in the shell $n'$, the Helmholtz operator of Eq.~\eqref{eq:dyadic} yields the tangential TE and TM parts of the delta function \eqref{dtexp} and two further contributions that are singular at $r=r'$, for each $\ell$ and $m$. This can be seen as follows.

In Eq.~\eqref{eq:g2}, the Wronskian is formed from the coefficients \eqref{eq:regout} of the shell $n'$ of the source point, because this is the shell in which the Dirac delta function enters \eqref{eq:dyadic}.
Indeed, according to Eq.~\eqref{gpfj}, the derivative of $G_{p\ell}(r,r')$ with respect to $r$ jumps at $r=r'$ by $W_r(u^{\rm reg},u^{\rm out})/W_r(u^{\rm out},u^{\rm reg})=-1$, so that for $r$ in the shell $n'$
\begin{equation}
-\left[\frac{{\rm d}^2}{{\rm d}r^2}+k_{n'}^2-\frac{\ell(\ell+1)}{r^2}\right]G_{p\ell}(r,r')=\delta(r-r')\ .
\label{eq:g2delta}
\end{equation}
As a consistency check, the second derivative and $k_{n'}^2$ enter Eq.~\eqref{eq:g2delta} with the minus sign, exactly as the Laplacian and $k_n^2$ enter Eq.~\eqref{eq:dyadic}, since $\mbox{\boldmath $\nabla$}\times(\mbox{\boldmath $\nabla$}\times{})=\mbox{\boldmath $\nabla$}(\mbox{\boldmath $\nabla$}\cdot{})-\nabla^2$.

For any radial function $f(r)$,
\bg
\mbox{\boldmath $\nabla$}\times[\mbox{\boldmath $\nabla$}\times(f\,\vY^{(m)}_{\ell m})]=\left[-\fr{1}{r}\, \fr{{\rm d}^2(rf)}{{\rm d}r^2}\, {}+\fr{\ell(\ell+1)}{r^2}\,f \right] \vY^{(m)}_{\ell m}.
\lb{eq:ccTE}
\eg
In the particular case of $r$ in the shell $n'$ and $f=G_{M\ell}/(rr')$
as in the 1st line of Eq.~\eqref{eq:dyadicg}, the vector Helmholtz operator of Eq.~\eqref{eq:dyadic} therefore turns the coefficient of $\vY^{(m)}_{\ell m}\otimes\vY^{(m)*}_{\ell m}$ of the transverse multipole expansion \eqref{eq:dyadicg} into $(rr')^{-1}$ multiplied by the left-hand side of Eq.~\eqref{eq:g2delta} with $p=M$, i.e.\ into $\delta(r-r')/r'^2$, which is the coefficient of the TE part of Eq.~\eqref{dtexp}.

The TM part of the delta function on the rhs of  Eq.~\eqref{eq:dyadic} results also from the transverse multipole expansion~\eqref{eq:dyadicexp},~\eqref{eq:dyadicg}, namely from the Wronskian of $u^{\rm out}_{E\ell}$ and $u^{\rm reg}_{E\ell}$, through the unit jump of $\partial G_{E\ell}/\partial r'$ on the 3rd line of Eq.~\eqref{eq:dyadicg} and the jump of the first derivative with respect to $r$ of the product on its 2nd line.

For any radial functions $a(r)$ and $b(r)$,
\bea
\lefteqn{
\mbox{\boldmath $\nabla$}\times\left[\mbox{\boldmath $\nabla$}\times \left(a\,\vY^{(o)}_{\ell m}+b\,\vY^{(e)}_{\ell m}\right)\right]
=
}
\nn\\
&&
\fr{\sqrt{\ell(\ell+1)}}{r^2}\,[\sqrt{\ell(\ell+1)}\,a-{\rm d}(rb)/{\rm d}r]\,\vY^{(o)}_{\ell m}
\nn\\
&&
{} +\fr{1}{r}\,\fr{{\rm d}}{{\rm d}r}\,[\sqrt{\ell(\ell+1)}\,a-{\rm d}(rb)/{\rm d}r]\,\vY^{(e)}_{\ell m}\ .
\hst{0.4in}
\lb{eq:ccTM}
\eea
The same square bracket enters both lines on the rhs of Eq.~\eqref{eq:ccTM}. The Helmholtz operator of Eq.~\eqref{eq:dyadic} acts on $\vvr$ only. In each product of Eq.~\eqref{eq:dyadicg}, the second harmonic, which is taken in the direction of $\vvr'$, is therefore a constant factor.

The respective radial functions that contain $\vY^{(e)*}_{\ell m}$ on the rhs of Eq.~\eqref{eq:dyadicg} are
\bea
a_e &=& \sqrt{\ell(\ell+1)}\,(\partial G_{E\ell}/\partial r')/(k_{n'}^2r^2r'),
\nn\\
b_e &=&  (\partial^2G_{E\ell}/\partial r_<\,\partial r_>)/(k_{n'}^2rr').
\nn
\eea
The physical solutions $u^{\rm reg}_{E\ell}$ and $u^{\rm out}_{E\ell}$ satisfy Eq.~\eqref{eq:g2delta} with zero right-hand side and, according to Eq.~\eqref{eq:g2}, the derivative of $\partial^2G_{E\ell}/\partial r_<\,\partial r_>$ with respect to $r$ is $[\ell(\ell+1)/r^2-k_{n'}^2]\,\partial G_{E\ell}/\partial r'$.
The two square brackets on the rhs of Eq.~\eqref{eq:ccTM} are then equal to
\begin{equation}
\begin{split}
&\sqrt{\ell(\ell+1)}\,a_e-\frac{\partial(rb_e)}{\partial r}\\
&\qquad=\frac{1}{k_{n'}^2r'}\left[\frac{\ell(\ell+1)}{r^2}\,\frac{\partial G_{E\ell}}{\partial r'}-\frac{\partial}{\partial r}\,\frac{\partial^2G_{E\ell}}{\partial r_<\,\partial r_>}\right]\\
&\qquad=\frac{1}{k_{n'}^2r'}\left\{\frac{\ell(\ell+1)}{r^2}-\left[\frac{\ell(\ell+1)}{r^2}-k_{n'}^2\right]\right\}\frac{\partial G_{E\ell}}{\partial r'}=\frac{1}{r'}\,\frac{\partial G_{E\ell}}{\partial r'}\ \cdot
\end{split}
\label{eq:bracke}
\end{equation}
They contain no delta function, because $\partial^2 G_{E\ell}/\partial r_<\,\partial r_>$ is continuous at $r=r'$ (\ref{app:rr}).

In the coefficient of $\vY^{(o)}_{\ell m}$, the double curl \eqref{eq:ccTM} and the term $-k_{n'}^2 a_e$ of the Helmholtz operator mutually cancel,
\begin{equation}
\begin{split}
&\frac{\sqrt{\ell(\ell+1)}}{r^2}\left[\sqrt{\ell(\ell+1)}\,a_e-\frac{\partial(rb_e)}{\partial r}\right]-k_{n'}^2a_e\\
&\qquad=\frac{\sqrt{\ell(\ell+1)}}{r^2r'}\,\frac{\partial G_{E\ell}}{\partial r'}-\frac{\sqrt{\ell(\ell+1)}}{r^2r'}\,\frac{\partial G_{E\ell}}{\partial r'}=0\ .
\end{split}
\label{eq:vHeo}
\end{equation}
The term $-k_{n'}^2a_e$ thus cancels the contribution of the square bracket \eqref{eq:bracke} as a whole, i.e.\ of its part with $a_e$ and of its part with $b_e$ together.

In the coefficient of $\vY^{(e)}_{\ell m}$ on the rhs of \eqref{eq:ccTM}, the square bracket \eqref{eq:bracke} is differentiated with respect to $r$. The derivative of $\partial G_{E\ell}/\partial r'$ with respect to $r$ is $\partial^2G_{E\ell}/\partial r_<\,\partial r_>$ for $r\ne r'$ [Eq.~\eqref{eq:g2}], which cancels against the term $-k_{n'}^2b_e$.
In addition, this derivative contains $\delta(r-r')$, because $\partial G_{E\ell}/\partial r'$ jumps by $+1$ as $r$ increases through $r'$ (\ref{app:rr}), so that
\begin{equation}
\frac{\partial}{\partial r}\,\frac{\partial G_{E\ell}}{\partial r'}=\frac{\partial^2G_{E\ell}}{\partial r_<\,\partial r_>}+\delta(r-r')\ .
\label{eq:dGjump}
\end{equation}
According to Eqs.~\eqref{eq:bracke} and \eqref{eq:dGjump}, when the coefficient of $\vY^{(e)}_{\ell m}$ on the rhs of~\eqref{eq:ccTM}
is substituted in the vector Helmholtz operator, it returns
\begin{equation}
\begin{split}
&\frac{1}{r}\,\frac{\partial}{\partial r}\left[\sqrt{\ell(\ell+1)}\,a_e-\frac{\partial(rb_e)}{\partial r}\right]-k_{n'}^2b_e\\
&\qquad=\frac{1}{rr'}\left[\frac{\partial}{\partial r}\,\frac{\partial G_{E\ell}}{\partial r'}-\frac{\partial^2G_{E\ell}}{\partial r_<\,\partial r_>}\right]=\frac{\delta(r-r')}{r'^2}\ \cdot
\end{split}
\label{eq:vHee}
\end{equation}
(Note in passing that the term $-k_{n'}^2b_e$ cancels the regular part of the derivative of the square bracket \eqref{eq:bracke} as a whole, i.e.\ of its part with $a_e$ and of its part with $b_e$ together.)
The Helmholtz operator thus turns the two terms into $\delta(r-r')\,\vY^{(e)}_{\ell m}\otimes\vY^{(e)*}_{\ell m}/r'^2$, the TM part of Eq.~\eqref{dtexp}.

Corresponding radial functions that contain $\vY^{(o)*}_{\ell m}$
on the rhs of Eq.~\eqref{eq:dyadicg} are
\bea
a_o &= & \ell(\ell+1)\,G_{E\ell}/(k_{n'}^2r^2r'^2),
\nn\\
b_o &=&\sqrt{\ell(\ell+1)}\,(\partial G_{E\ell}/\partial r)/(k_{n'}^2rr'^2),
\nn
\eea
and the two square brackets on the rhs of Eq.~\eqref{eq:ccTM} are equal to
\begin{equation}
\sqrt{\ell(\ell+1)}\,a_o-\frac{\partial(rb_o)}{\partial r}=\frac{\sqrt{\ell(\ell+1)}}{k_{n'}^2r'^2}\left[\frac{\ell(\ell+1)}{r^2}\,G_{E\ell}-\frac{\partial^2G_{E\ell}}{\partial r^2}\right].
\label{eq:bracko}
\end{equation}
In the coefficient of $\vY^{(o)}_{\ell m}$, the term $-k_{n'}^2a_o$ of the Helmholtz operator completes the square bracket \eqref{eq:bracko}
to that on the left-hand side of Eq.~\eqref{eq:g2delta} with $p=E$,
\begin{equation}
\begin{split}
&\frac{\sqrt{\ell(\ell+1)}}{r^2}\left[\sqrt{\ell(\ell+1)}\,a_o-\frac{\partial(rb_o)}{\partial r}\right]-k_{n'}^2a_o\\
&\qquad=\frac{\ell(\ell+1)}{k_{n'}^2r^2r'^2}\left[-\frac{\partial^2}{\partial r^2}+\frac{\ell(\ell+1)}{r^2}-k_{n'}^2\right]G_{E\ell}=\frac{\ell(\ell+1)}{k_{n'}^2r^2r'^2}\,\delta(r-r')\ .
\end{split}
\label{eq:vHoo}
\end{equation}
The first contribution is thus the radial-radial component
\bg
\fr{\ell(\ell+1)}{k_{n'}^2 r^2 r'^2}\, \delta(r-r')\,\vY^{(o)}_{\ell m}\otimes\vY^{(o)*}_{\ell m}\ .
\lb{eq:vHfirst}
\eg

In the coefficient of $\vY^{(e)}_{\ell m}$, the term $-k_{n'}^2b_o$ completes the derivative of the square bracket \eqref{eq:bracko} in the same way,
\begin{equation}
\begin{split}
&\frac{1}{r}\,\frac{\partial}{\partial r}\left[\sqrt{\ell(\ell+1)}\,a_o-\frac{\partial(rb_o)}{\partial r}\right]-k_{n'}^2b_o\\
&\qquad=\frac{\sqrt{\ell(\ell+1)}}{k_{n'}^2rr'^2}\,\frac{\partial}{\partial r}\left\{\left[-\frac{\partial^2}{\partial r^2}+\frac{\ell(\ell+1)}{r^2}-k_{n'}^2\right]G_{E\ell}\right\}\\
&\qquad=\frac{\sqrt{\ell(\ell+1)}}{k_{n'}^2rr'^2}\,\frac{\partial\delta(r-r')}{\partial r}\ \cdot
\end{split}
\label{eq:vHoe}
\end{equation}
The second contribution is thus
\begin{equation}
\frac{\sqrt{\ell(\ell+1)}}{k_{n'}^2rr'^2}\,\frac{\partial\delta(r-r')}{\partial r}\,\vY^{(e)}_{\ell m}\otimes\vY^{(o)*}_{\ell m}\ .
\label{eq:vHsecond}
\end{equation}

The above discussion can be summarized in the following statement:
the vector Helmholtz operator of Eq.~\eqref{eq:dyadic} applied to the transverse multipole expansion \eqref{eq:dyadicg} for $r$ in the shell $n'$ returns
\begin{equation}
\begin{split}
&\frac{\delta(r-r')}{r'^2}\sum_{\ell m}\left(\vY^{(m)}_{\ell m}\otimes\vY^{(m)*}_{\ell m}+\vY^{(e)}_{\ell m}\otimes\vY^{(e)*}_{\ell m}\right)\\
&{}+\frac{\delta(r-r')}{r'^2}\, \sum_{\ell m}\frac{\ell(\ell+1)}{k_{n'}^2r^2}\, \vY^{(o)}_{\ell m}\otimes\vY^{(o)*}_{\ell m}\\
&\qquad\qquad{}+
\frac{\partial\delta(r-r')}{r'^2\partial r}\, \, \sum_{\ell m}\, \frac{\sqrt{\ell(\ell+1)}}{k_{n'}^2r}\, \vY^{(e)}_{\ell m}\otimes\vY^{(o)*}_{\ell m}\ .
\end{split}
\label{eq:vHexp}
\end{equation}
The first line of Eq.~\eqref{eq:vHexp} is the complete tangential (i.e. TE and TM) part of the expansion \eqref{dtexp} of $\I\,\delta(\vvr-\vvr')$. The sum over $\ell$ and $m$ in its second and third lines is that of the first and the second contribution [Eqs.~\eqref{eq:vHfirst} and \eqref{eq:vHsecond}], neither of which reproduces any part of $\I\,\delta(\vvr-\vvr')$ of Eq.~\eqref{dtexp}. One has to, therefore, conclude that the radial part of $\I\,\delta(\vvr-\vvr')$ on the rhs of Eq.~\eqref{eq:dyadic} does not arise from the transverse multipole expansion~\eqref{eq:dyadicexp},~\eqref{eq:dyadicg}.

Each coefficient of $\vY^{(o)}_{\ell m}\otimes\vY^{(o)*}_{\ell m}$ in parenthesis of Eq.~\eqref{dtexp} is unity, whereas the corresponding coefficient \eqref{eq:vHfirst} of the expansion \eqref{eq:dyadicg} on the 2nd line of \eqref{eq:vHexp} is $\ell(\ell+1)/(k_{n'}r)^2$.
The radial part of the multipole expansion of $\I\,\delta(\vvr-\vvr')$ in Eq.~\eqref{dtexp} also includes the term with $\ell=0$, which the transverse multipole expansion \eqref{eq:dyadicg} does not generate.
There is no transverse vector multipole \eqref{fvmultip} with $\ell=0$: the harmonics $\vY^{(m)}_{00}$ and $\vY^{(e)}_{00}$ do not exist, and a radial field $f(r)\,\vY^{(o)}_{00}$ has zero curl.

\subsection{The divergence condition and the additional term}
\label{app:div}
Each multipole of the expansion \eqref{eq:dyadicexp} is transverse, $\vnab\cdot\vF_{p\ell m}\equiv 0$.
On the other hand, the divergence of both sides of Eq.~\eqref{eq:dyadic} has been shown to result in the divergence condition~\eqref{eq:divergence} for $\vvr$ within any given shell.
The right-hand side of Eq.~\eqref{eq:divergence} will be shown here to result from the jumps of the multipole terms of the transverse multipole expansion at $r=r'$ in combination with the additional term of \eqref{eq:extraterm}.

Let $\vvr$ be in the shell $n'$, and let $\GF^<$ and $\GF^>$ denote the first and the second case of Eq.~\eqref{eq:dyadicexp}.
For $r\ne r'$, the expansion \eqref{eq:dyadicexp} is $\theta(r'-r)\,\GF^<+\theta(r-r')\,\GF^>$, where $\theta$ is the unit step function.
Because $\vnab\cdot\GF^<=\vnab\cdot\GF^>=0$ and $\nabla\theta(r-r')=\hat\ve_r\,\delta(r-r')$,
\begin{equation}
\vnab\cdot\left[\theta(r'-r)\,\GF^<+\theta(r-r')\,\GF^>\right]=\delta(r-r')\;\hat\ve_r\cdot\left(\GF^>-\GF^<\right)_{r=r'}\ .
\label{eq:divjump}
\end{equation}
The divergence of the expansion \eqref{eq:dyadicexp} is thus $\delta(r-r')$ multiplied by the jump of $\hat\ve_r\cdot\GF$ across the sphere $r=r'$.
The jump of the term of order $\ell$ is given in \ref{app:rr}. Only its dyad $\hat\ve_r\otimes\hat\ve_{\Theta'}$
in \eqref{eq:dyadicmsum}, or \eqref{eq:jmp}, contributes to Eq.~\eqref{eq:divjump}, because $\hat\ve_r\cdot\hat\ve_\Theta=0$
in virtue of $\hat\ve_\Theta=\hat\ve_\Phi\times\hat\ve_r$.

The same follows directly from Eq.~\eqref{eq:dyadicmsum}, with the divergence taken in the spherical coordinates of $\vvr$ whose polar axis is the direction of $\vvr'$.
For $r\ne r'$, each term of order $\ell$ of Eq.~\eqref{eq:dyadicmsum} is divergence-free: the part with $G_{M\ell}$ identically, and the part with $G_{E\ell}$ in virtue of the Legendre equation for $P_\ell$. The derivative with respect to $r$ enters the divergence only through $\vnab\cdot(f\,\hat\ve_r\otimes\mathbf{c})=r^{-2}\,[\partial(r^2f)/\partial r]\,\mathbf{c}$, where $f$ is a function of $\vvr$ and the vector $\mathbf{c}$ does not depend on $r$. In Eq.~\eqref{eq:dyadicmsum}, the coefficient of $\hat\ve_r\otimes\hat\ve_{r'}$ contains $G_{E\ell}$, which is continuous at $r=r'$. The coefficient of $\hat\ve_r\otimes\hat\ve_{\Theta'}$ contains $\partial G_{E\ell}/\partial r'$, which jumps by $+1$ as $r$ increases through $r'$ (\ref{app:rr}).
The derivative of $\partial G_{E\ell}/\partial r'$ with respect to $r$ therefore contains $\delta(r-r')$, and the divergence of the term of the $\ell$-th order of Eq.~\eqref{eq:dyadicmsum} is $\delta(r-r')\,(2\ell+1)\,\dot P_\ell\,\hat\ve_{\Theta'}/(4\pi k_{n'}^2r'^3)$. The latter is nothing but $\delta(r-r')$ multiplied by the scalar product of $\hat\ve_r$ with the jump \eqref{eq:jmp}, in agreement with Eq.~\eqref{eq:divjump}.

Let $\nabla'$ denote the gradient with respect to $\vvr'$, and $\delta(\Omega-\Omega')$ the angular delta function, so that $\delta(\vvr-\vvr')=r^{-2}\,\delta(r-r')\,\delta(\Omega-\Omega')$.
Since $\dot P_\ell\,\hat\ve_{\Theta'}=r'\,\nabla'P_\ell(\cos\Theta)$, the completeness relation $\sum_{\ell=0}^{\infty}(2\ell+1)P_\ell(\cos\Theta)/(4\pi)=\delta(\Omega-\Omega')$ gives
\begin{equation}
\hat\ve_r\cdot\left(\GF^>-\GF^<\right)_{r=r'}=\frac{1}{k_{n'}^2r'^2}\sum_{\ell=0}^{\infty}\frac{2\ell+1}{4\pi}\,\nabla'P_\ell(\cos\Theta)=\frac{1}{k_{n'}^2r'^2}\,\nabla'\delta(\Omega-\Omega')\ .
\label{eq:divjumpsum}
\end{equation}
The right-hand side of the divergence condition \eqref{eq:divergence}, divided by $k_{n'}^2$, is
\begin{equation}
\begin{split}
-\frac{1}{k_{n'}^2}\,\nabla\delta(\vvr-\vvr')={}&\frac{1}{k_{n'}^2}\,\nabla'\delta(\vvr-\vvr')\\
={}&\frac{1}{k_{n'}^2}\,\frac{\delta(r-r')}{r^2}\,\nabla'\delta(\Omega-\Omega')+\frac{1}{k_{n'}^2}\,\hat\ve_{r'}\,\frac{\partial\delta(r-r')}{\partial r'}\,\frac{\delta(\Omega-\Omega')}{r^2}\ \cdot
\end{split}
\label{eq:divrhs}
\end{equation}
According to Eqs.~\eqref{eq:divjump} and \eqref{eq:divjumpsum}, the first term on the right-hand side of Eq.~\eqref{eq:divrhs} is the divergence of expansion \eqref{eq:dyadicexp}.
The second term on the right-hand side of Eq.~\eqref{eq:divrhs} does not result from the expansion \eqref{eq:dyadicexp}.
Therefore,
in order to satisfy the divergence condition \eqref{eq:divergence} and to recover complete~\eqref{dtexp}
on the rhs of Eq.~\eqref{eq:dyadic} (\ref{app:delta}), the additional term of \eqref{eq:extraterm}
has to be added to the transverse multipole expansion~\eqref{eq:dyadicexp},~\eqref{eq:dyadicg} in order to obtain complete $\GF$.
The second term on the right-hand side of Eq.~\eqref{eq:divrhs} is nothing but the divergence of the additional term in \eqref{eq:extraterm}. With $\mathbf{c}=\hat\ve_r$, which does not depend on $r$ either, the above formula for $\vnab\cdot(f\,\hat\ve_r\otimes\mathbf{c})$ gives
\begin{equation}
\begin{split}
\vnab\cdot\left[-\frac{1}{k_{n'}^2}\,\hat\ve_r\otimes\hat\ve_r\,\delta(\vvr-\vvr')\right]={}&-\frac{1}{k_{n'}^2}\,\frac{1}{r^2}\frac{\partial}{\partial r}\left[r^2\,\frac{\delta(r-r')\,\delta(\Omega-\Omega')}{r^2}\right]\hat\ve_{r'}\\
={}&\frac{1}{k_{n'}^2}\,\hat\ve_{r'}\,\frac{\partial\delta(r-r')}{\partial r'}\,\frac{\delta(\Omega-\Omega')}{r^2}\ ,
\end{split}
\label{eq:divextra}
\end{equation}
where $\hat\ve_r=\hat\ve_{r'}$ on the support of $\delta(\Omega-\Omega')$, and $\partial\delta(r-r')/\partial r=-\partial\delta(r-r')/\partial r'$.
The additional term in \eqref{eq:extraterm} is the only term proportional to $\delta(\vvr-\vvr')$ that has this divergence. Indeed, the divergence of $\mathbf{A}\,\delta(\vvr-\vvr')$, where the dyadic $\mathbf{A}$ does not depend on $\vvr$, is $\nabla\delta(\vvr-\vvr')\cdot\mathbf{A}$, which vanishes only for $\mathbf{A}=0$. Two different terms proportional to $\delta(\vvr-\vvr')$ therefore cannot have the same divergence.

\subsection{An action of the vector Helmholtz equation on the additional term}
\label{app:delta}
In what follows, we demonstrate explicitly why the additional term in~\eqref{eq:extraterm} is necessary to satisfy Eq.~\eqref{eq:dyadic}.
For each $\ell$ and $m$, the additional term in~\eqref{eq:extraterm} has corresponding $a=-\delta(r-r')/(k_{n'}r')^2$ and $b=0$ in Eq.~\eqref{eq:ccTM}. The Helmholtz operator of Eq.~\eqref{eq:dyadic} therefore turns the additional term into
\begin{equation}
\begin{split}
&\frac{\delta(r-r')}{r'^2}\sum_{\ell=0}^{\infty}\sum_{m=-\ell}^{\ell}\vY^{(o)}_{\ell m}\otimes\vY^{(o)*}_{\ell m}
\\
&{}-\sum_{\ell m}\bigg[\frac{\ell(\ell+1)}{k_{n'}^2r^2r'^2}\,\delta(r-r')\,\vY^{(o)}_{\ell m}\otimes\vY^{(o)*}_{\ell m}
\\
&\qquad\qquad{}+\frac{\sqrt{\ell(\ell+1)}}{k_{n'}^2rr'^2}\,\frac{\partial\delta(r-r')}{\partial r}\,\vY^{(e)}_{\ell m}\otimes\vY^{(o)*}_{\ell m}\bigg]\ .
\end{split}
\label{eq:vHextra}
\end{equation}
The first line of Eq.~\eqref{eq:vHextra} results from the term $-k_{n'}^2$ of the Helmholtz operator. It is the radial part of $\I\,\delta(\vvr-\vvr')$ of expansion~\eqref{dtexp}, the term with $\ell=0$ included.
The remainder of Eq.~\eqref{eq:vHextra} results from the double curl \eqref{eq:ccTM}. It is the sum of the first and the second contribution [Eqs.~\eqref{eq:vHfirst} and \eqref{eq:vHsecond}] of the expansion \eqref{eq:dyadicg} with the opposite sign.
Each contribution of the expansion \eqref{eq:dyadicg} and its counterpart from the additional term in \eqref{eq:extraterm} thereby mutually cancel.
The resulting sum of Eqs.~\eqref{eq:vHexp} and \eqref{eq:vHextra} is the right-hand side of Eq.~\eqref{dtexp} without any tangential-radial component.
The above confirms that $\I\,\delta(\vvr-\vvr')$ of Eq.~\eqref{eq:dyadic} results from the application of the Helmholtz operator of Eq.~\eqref{eq:dyadic} on $\GF$ given by Eq.~\eqref{eq:extraterm}.

For $\ell=0$, in which case the double curl vanishes (\ref{app:vHontme}), Eq.~\eqref{eq:dyadic} reduces to the algebraic equation $-k_{n'}^2\,a(r)=r'^{-2}\delta(r-r')$ for the coefficient $a(r)$ of $\vY^{(o)}_{00}\otimes\vY^{(o)*}_{00}$ in $\GF$.
The part of $\GF$ with $\ell=0$ is thus the term with $\ell=0$ of the additional term of \eqref{eq:extraterm}, and vanishes for $r\ne r'$.

The longitudinal part $\GL$ of the free-space dyadic contains the same term at $r=r'$, whereas the transverse part $\GT$ contains no term proportional to $\delta(\vvr-\vvr')$ (\ref{app:sing}).

The additional term in \eqref{eq:extraterm} originates in the radial component of Eq.~\eqref{eq:dyadic}.
The radial component of the double curl of a field contains no derivative of the radial component of that field with respect to $r$ [Eqs.~\eqref{eq:ccTE},~\eqref{eq:ccTM}].
The radial component of Eq.~\eqref{eq:dyadic} is therefore an algebraic equation for the radial-radial component of $\GF$. Such an algebraic equation with a delta function can be balanced only by a delta function in the unknown itself.
The transverse multipole expansion \eqref{eq:dyadicg} supplies only the first contribution \eqref{eq:vHfirst} (\ref{app:vHontme}). The radial-radial component of the solution $\GF$ therefore contains the additional term in~\eqref{eq:extraterm}, which supplies the remainder [Eq.~\eqref{eq:vHextra}].
In a homogeneous medium the same term results from the second derivative with respect to $r$ in the closed form of the free-space dyadic, as shown below.

That $\GF$ is not fully determined at $r=r'$ by the transverse multipole expansion \eqref{eq:dyadicexp} can be seen  also as follows. In a homogeneous medium of wavenumber $k$, the solution of Eq.~\eqref{eq:dyadic} that satisfies the radiation condition is the free-space dyadic $\GG$ that is fully determined in terms of the scalar Green's function $g$ by Eq.~\eqref{eq:realG} [cf.\ Eq.~\eqref{eq:imG0} for its imaginary part].
The scalar Green's function $g$ of Eq.~\eqref{eq:realG} has the expansion~\cite[Eq.~(9.98)]{Jackson1999}
\begin{equation}
g(\vvr,\vvr')=\frac{\exp(ik|\vvr-\vvr'|)}{4\pi|\vvr-\vvr'|}=ik\sum_{\ell=0}^{\infty}\sum_{m=-\ell}^{\ell}j_\ell(kr_<)\,h^{(1)}_\ell(kr_>)\,Y_{\ell m}\,Y^*_{\ell m}\ ,
\lb{sgfex}
\end{equation}
where the first spherical harmonic is taken in the direction of $\vvr$ and the second one in the direction of $\vvr'$.
The first derivative of the radial function $ik\,j_\ell(kr_<)\,h^{(1)}_\ell(kr_>)$ with respect to $r$ jumps by $-1/r'^2$ at $r=r'$, for every $\ell$~\cite[Eqs.~(9.96) and (9.97)]{Jackson1999}, \cite[Eq.~(10.1.6)]{Abramowitz1973}.
Therefore, the second derivative of the scalar Green's function with respect to $r$ contains $-r'^{-2}\delta(r-r')\sum_{\ell m}Y_{\ell m}Y^*_{\ell m}$, which yields $-\delta(\vvr-\vvr')$ by the completeness relation of spherical harmonics~\cite[Eq.~(3.56)]{Jackson1999}.
The second derivative with respect to $r$ enters $\nabla\nabla$ in Eq.~\eqref{eq:realG} only in the component $\hat\ve_r\otimes\hat\ve_r$.
The free-space dyadic $\GG$ thus contains the additional term in~\eqref{eq:extraterm} with $k_{n'}=k$; the sum over $\ell$ including $\ell=0$, like the right-hand side of Eq.~\eqref{eq:extraterm}.
The other components of dyadics $\nabla\nabla$ contain at most the first derivative with respect to $r$, which yields no delta function.
For $r\ne r'$, the free-space dyadic $\GG$ is the transverse multipole expansion \eqref{eq:dyadicexp} with $u^{\rm reg}_{p\ell}=\psi_\ell$, $u^{\rm out}_{p\ell}=\zeta_\ell$ and $W_{p\ell}=1$.

In the multilayered sphere, for $r$ and $r'$ in the shell $n'$, Eqs.~\eqref{eq:reg}, \eqref{eq:out} and \eqref{eq:W} give
\begin{equation*}
\begin{split}
\frac{u^{\rm reg}_{p\ell}(r_<)\,u^{\rm out}_{p\ell}(r_>)}{W_{p\ell}}={}&\psi_\ell(x_<)\,\zeta_\ell(x_>)
+\frac{1}{\mathfrak{a}\mathfrak{d}-\mathfrak{b}\mathfrak{c}}\Big\{\mathfrak{a}\mathfrak{c}\,\psi_\ell(x)\psi_\ell(x')+\mathfrak{b}\mathfrak{d}\,\zeta_\ell(x)\zeta_\ell(x')\\
&{}+\mathfrak{b}\mathfrak{c}\,[\psi_\ell(x)\zeta_\ell(x')+\zeta_\ell(x)\psi_\ell(x')]\Big\}\ ,
\end{split}
\end{equation*}
where $x=k_{n'}r$, $x'=k_{n'}r'$, $x_<=k_{n'}r_<$ and $x_>=k_{n'}r_>$.
The first term on the right-hand side is the free-space part of the shell $n'$, and the second term is the scattered part (Sec.~\ref{sc:green}).
Each product of the scattered part has the same coefficient for $r<r'$ and for $r>r'$, so that the scattered part and its derivatives are continuous at $r=r'$.
The additional term of the multilayered sphere is therefore that of the free-space dyadic of the shell $n'$, as in Eq.~\eqref{eq:extraterm}.

\subsection{The transverse and longitudinal parts of the free-space dyadic}
\label{app:tl}
The free-space dyadic can be split into a transverse, $\GT$, and a longitudinal, $\GL$, part.
This subsection gives the two parts and the expansion of the longitudinal part, and shows that, for $r\ne r'$, the expansion \eqref{eq:dyadicexp} in the transverse multipoles is the complete free-space dyadic.

In a homogeneous case, the complete dyadic Green's function $\GG$ of \ref{app:delta} can be expressed as
\begin{equation}
\GG(\mathbf R)
=
\left(
\I+\frac{1}{k^2}\nabla\nabla
\right) g(\mathbf R),
\label{eq:realG}
\end{equation}
where $g(\mathbf R)$ is the outgoing-wave Green's function of the scalar Helmholtz equation,
\begin{equation}
g(\mathbf R)
=
\frac{e^{ikR}}{4\pi R},
\end{equation}
having the multipole expansion \eqref{sgfex}, where $\mathbf R=\mathbf r-\mathbf r'$, $R=|\mathbf R|$.
The {\em longitudinal} contribution is
\begin{equation}
\GL(\mathbf R)
=
\frac{1}{k^2}
\nabla\nabla
\frac{1}{4\pi R}\cdot
\label{eq:realGL}
\end{equation}
This is the contribution which yields the non-integrable $1/R^3$ singularity of $\GG$~\cite[Sec.~II]{Yaghjian1980}.
The {\em transverse} contribution follows from
\begin{equation}
\GT(\mathbf R)
=
\GG(\mathbf R)-\GL(\mathbf R)
=
\I\,\frac{e^{ikR}}{4\pi R}+\frac{1}{k^2}\nabla\nabla\,\frac{e^{ikR}-1}{4\pi R}\cdot
\label{eq:realGT}
\end{equation}
There appear to be contradictory statements in literature, such as that
\begin{itemize}

    \item The transverse part $\GT$ is determined by
    the transverse  multipole expansion~\eqref{eq:dyadicexp},~\eqref{eq:dyadicg}

    \item $\GG$ is determined as the sum  of the transverse  multipole expansion \eqref{eq:dyadicexp},~\eqref{eq:dyadicg} and $\GL$.

\end{itemize}
We show below that both statements are incorrect.

Since $\vnab\cdot\GG=\vnab\cdot\GL=-\nabla\delta(\vvr-\vvr')/k^2$ [Eqs.~\eqref{eq:divergence},~\eqref{eq:mainresult}], the transverse part $\GT=\GG-\GL$ satisfies $\vnab\cdot\GT=0$, the point $\vvr=\vvr'$ included.
For $\vvr\ne\vvr'$, the complete $\GG$ solves the source-free equation, and $\vnab\times\GL\equiv 0$, so that
\begin{equation}
\vnab\times\left(\vnab\times\GT\right)-k^2\,\GT=k^2\,\GL=\nabla\nabla\,\frac{1}{4\pi R}\neq 0\qquad(\vvr\ne\vvr')\ .
\label{eq:GTsource}
\end{equation}
The transverse  multipole expansion \eqref{eq:dyadicexp},~\eqref{eq:dyadicg} therefore cannot represent $\GT$, because each transverse multipole \eqref{fvmultip} of the wavenumber $k$ satisfies $\vnab\times\left(\vnab\times\vF \right)-k^2\,\vF= 0$.

On the other hand, denoting by $\GM$ any of the transverse  multipole expansions \eqref{eq:dyadicexp},~\eqref{eq:dyadicg}, and substituting
$\GM+\GL$ for $\GG$ into defining equation \eqref{eq:dyadic}, one obtains
\begin{equation}
-k_n^2\,\GL(\vvr,\vvr')=0,\qquad \vvr\ne \vvr'.
\label{eq:dyadicml}
\end{equation}
However, the latter contradicts that $\GL(\vvr,\vvr')\ne 0$
for $\vvr\ne \vvr'$ as apparent from \eqref{eq:realGL}.
Alternatively, let us
derive the multipole expansion of $\GL$. Define
\begin{equation}
r_< = \min(r,r'),
\qquad
r_> = \max(r,r').
\end{equation}
The Coulomb Green's function $1/(4\pi R)$, or Green's function of the Laplace equation,
$\Delta g_C=-\dt$, admits the spherical-harmonic expansion
\begin{equation}
g_C (\mathbf r,\mathbf r') := \frac{1}{4\pi|\mathbf r-\mathbf r'|}
=
\sum_{\ell=0}^{\infty}
\sum_{m=-\ell}^{\ell}
\frac{1}{2\ell+1}
\frac{r_<^\ell}{r_>^{\ell+1}}
Y_{\ell m}(\hat{\mathbf r})
Y_{\ell m}^{*}(\hat{\mathbf r}').
\label{eq:coulombexp}
\end{equation}
Substitution into Eq.~\eqref{eq:realGL} gives
\begin{equation}
\GL(\mathbf r,\mathbf r')=\frac{1}{k^2}
\sum_{\ell=0}^{\infty}
\sum_{m=-\ell}^{\ell}
\frac{\nabla_{\mathbf r}\nabla_{\mathbf r}}{2\ell+1}
\left[
\frac{r_<^\ell}{r_>^{\ell+1}}
Y_{\ell m}(\hat{\mathbf r})
\right]
Y_{\ell m}^{*}(\hat{\mathbf r}').
\label{eq:GLmultipole1}
\end{equation}
All derivatives act on the observation coordinate $\mathbf r$.

For $r<r'$,
\begin{equation}
\frac{r_<^\ell}{r_>^{\ell+1}}
=
\frac{r^\ell}{r'^{\ell+1}}.
\end{equation}

For $r>r'$,
\begin{equation}
\frac{r_<^\ell}{r_>^{\ell+1}}
=
\frac{r'^\ell}{r^{\ell+1}}.
\end{equation}

Hence,
\begin{equation}
\begin{aligned}
\GL(\mathbf r,\mathbf r')
={}&
\frac{1}{k^2}
\sum_{\ell m}\frac{1}{2\ell+1}
\\
&\times
\begin{cases}
\displaystyle
\frac{\nabla\nabla
[r^\ell Y_{\ell m}(\hat{\mathbf r})]}
{r'^{\ell+1}}
Y_{\ell m}^{*}(\hat{\mathbf r}'),
& r<r',
\\[12pt]
\displaystyle
r'^\ell
\nabla\nabla
\left[
\frac{Y_{\ell m}(\hat{\mathbf r})}
{r^{\ell+1}}
\right]
Y_{\ell m}^{*}(\hat{\mathbf r}'),
& r>r'.
\end{cases}
\end{aligned}
\label{eq:GLregions}
\end{equation}
The summation begins at $\ell=0$ in spite of that $r^0Y_{00}$ is a constant: it is $r^{-1}Y_{00}$ which is a function of $r$ for $r>r'$.
The above multipole expansion of $\GL$ shows that $\GL$ is nonzero
for $r\ne r'$. Hence when added to the transverse multipole expansion \eqref{eq:dyadicexp},~\eqref{eq:dyadicg}, $\GL$ would provide a nontrivial contribution for $r\ne r'$ on the lhs of \eqref{eq:dyadicml}. Such a sum $\GM+\GL$ would therefore contradict that $\GM$ fully determines $\GG$ in the source free region. Indeed, any physical solution in the source free region is completely determined exclusively by the transverse  multipoles. Note also that $\GL$ as expressed by \eqref{eq:GLregions} is static and depends on $k$ only through
an overall $1/k^2$ prefactor. The correct picture is thus:
\begin{itemize}

    \item the transverse  multipole expansion \eqref{eq:dyadicexp},~\eqref{eq:dyadicg} already yields a partial contribution to the divergence identity~\eqref{eq:divergence}
    (cf. previous \ref{app:div})

    \item $\GG$ is determined as the sum of the transverse multipole expansion \eqref{eq:dyadicexp},~\eqref{eq:dyadicg} and a delta-function contribution supported at $\vvr=\vvr'$~\cite[Eq.~(11)]{Prokopiou2018}.

\end{itemize}

For the sake of completeness, we summarize the proof that $\GL$ satisfies the identity
\begin{equation}
\nabla\cdot\GL
=
-\frac{1}{k^2}
\nabla_{\mathbf r}
\delta^{(3)}(\mathbf r-\mathbf r')
\label{eq:mainresult}
\end{equation}
directly from the multipole expansion \eqref{eq:GLregions} of $\GL$. Define
\begin{equation}
u_{\ell m}(\mathbf r,\mathbf r')
=
\frac{r_<^\ell}{r_>^{\ell+1}}
Y_{\ell m}(\hat{\mathbf r}).
\end{equation}
The Coulomb Green's function is
\begin{equation}
g_C
=
\sum_{\ell m}
\frac{1}{2\ell+1}
u_{\ell m}
Y_{\ell m}^{*}(\hat{\mathbf r}').
\end{equation}
Therefore,
\begin{equation}
\begin{aligned}
\nabla\cdot\GL
=
\frac{1}{k^2}
\sum_{\ell m}
\frac{1}{2\ell+1}
\nabla\nabla^2u_{\ell m}
Y_{\ell m}^{*}(\hat{\mathbf r}').
\end{aligned}
\label{eq:divmultipole}
\end{equation}
For $r<r'$,
\begin{equation}
u_{\ell m}
=
\frac{r^\ell}{r'^{\ell+1}}
Y_{\ell m}(\hat{\mathbf r}),
\end{equation}
whereas for $r>r'$,
\begin{equation}
u_{\ell m}
=
\frac{r'^\ell}{r^{\ell+1}}
Y_{\ell m}(\hat{\mathbf r}).
\end{equation}
They each satisfy the Laplace's equation,
\begin{equation}
\nabla^2\left[r^{\ell}\,Y_{\ell m}(\hat{\mathbf r})\right]=0\ ,\qquad\nabla^2\left[r^{-\ell-1}\,Y_{\ell m}(\hat{\mathbf r})\right]=0\quad(r>0).
\end{equation}
The radial derivatives at $r=r'$ are
\begin{equation}
\left.
\frac{\partial u_{\ell m}}{\partial r}
\right|_{r=r'_-}
=
\frac{\ell}{r'^2}
Y_{\ell m}(\hat{\mathbf r}),
\end{equation}
and
\begin{equation}
\left.
\frac{\partial u_{\ell m}}{\partial r}
\right|_{r=r'_+}
=
-\frac{\ell+1}{r'^2}
Y_{\ell m}(\hat{\mathbf r}).
\end{equation}
Their discontinuity is
\begin{equation}
\left[
\frac{\partial u_{\ell m}}{\partial r}
\right]_{r'_-}^{r'_+}
=
-\frac{2\ell+1}{r'^2}
Y_{\ell m}(\hat{\mathbf r}).
\label{eq:jump}
\end{equation}
Since the radial derivative is discontinuous:
\begin{equation}
\nabla^2u_{\ell m}
=
-\frac{2\ell+1}{r'^2}
\delta(r-r')
Y_{\ell m}(\hat{\mathbf r}).
\label{eq:lapmultipole}
\end{equation}
Substitution into the scalar multipole expansion gives
\begin{equation}
\begin{aligned}
\nabla^2g_C
=
-\sum_{\ell m}
\frac{\delta(r-r')}{r'^2}
Y_{\ell m}(\hat{\mathbf r})
Y_{\ell m}^{*}(\hat{\mathbf r}').
\end{aligned}
\end{equation}
We now use the spherical-harmonic completeness relation
\begin{equation}
\sum_{\ell=0}^{\infty}
\sum_{m=-\ell}^{\ell}
Y_{\ell m}(\Omega)
Y_{\ell m}^{*}(\Omega')
=
\delta(\Omega-\Omega').
\label{eq:completeness}
\end{equation}
Thus,
\begin{equation}
\nabla^2g_C
=
-\frac{\delta(r-r')}{r'^2}
\delta(\Omega-\Omega').
\end{equation}
The three-dimensional Dirac delta function in spherical
coordinates is
\begin{equation}
\delta^{(3)}(\mathbf r-\mathbf r')
=
\frac{\delta(r-r')}{r'^2}
\delta(\Omega-\Omega').
\label{eq:sphericaldelta}
\end{equation}
Consequently,
\begin{equation}
\nabla^2g_C
=
-\delta^{(3)}(\mathbf r-\mathbf r').
\end{equation}
Taking the gradient and substituting into
Eq.~\eqref{eq:divmultipole} establishes
\begin{equation}
\nabla\cdot\GL
=
-\frac{1}{k^2}
\nabla_{\mathbf r}
\delta^{(3)}(\mathbf r-\mathbf r').
\end{equation}
This completes the proof using the spherical-harmonic
multipole expansion.

\subsection{The $1/R^3$ singularity in the transverse multipole expansion}
\label{app:sing}
This subsection shows that the transverse multipole expansion $\GM$ of \ref{app:tl} contains the complete $1/R^3$ singularity of $\GG$, and that this singularity arises from the TM terms of $\GM$.

For $R\ne 0$, the derivatives in Eqs.~\eqref{eq:realGL} and \eqref{eq:realGT} give
\begin{equation}
\GL(\mathbf R)=\frac{3\,\hat{\mathbf R}\otimes\hat{\mathbf R}-\I}{4\pi k^2R^3}\ ,\qquad
\GT(\mathbf R)=\frac{\I+\hat{\mathbf R}\otimes\hat{\mathbf R}}{8\pi R}+\frac{ik}{6\pi}\,\I+{\cal O}(R)\ ,
\label{eq:singparts}
\end{equation}
where $\hat{\mathbf R}=\mathbf R/R$, the expression for $\GL$ is exact, and that for $\GT$ holds for $R\to 0$.
The $1/R^3$ singularity of $\GG=\GT+\GL$ is thus that of $\GL$, whereas $\GT$ diverges only as $1/R$.
Since $\GM$ is the complete $\GG$ for $r\ne r'$ (\ref{app:tl}), $\GM$ contains the complete $\GL$ there, and with it the $1/R^3$ singularity.
In what follows we show it explicitly.

In $\GM$, the longitudinal part $\GL$ is contained in the TM terms in the following sense.
In a homogeneous medium, $G_{p\ell}(r,r')=ik\,rr'\,j_\ell(kr_<)\,h^{(1)}_\ell(kr_>)$ (Sec.~\ref{sc:green}).
Looking at the power series expansion of the spherical Bessel functions~\cite[Eqs.~(10.1.2) and (10.1.3)]{Abramowitz1973}, the leading term of the series is
\begin{equation}
G_{p\ell}(r,r')\sim \frac{rr'}{2\ell+1}\,\frac{r_<^\ell}{r_>^{\ell+1}}
\label{eq:Gstatic}
\end{equation}
which does not depend on $k$.
With the leading term \eqref{eq:Gstatic} in place of $G_{E\ell}$, the TM terms of Eq.~\eqref{eq:dyadicg}, i.e.\ its terms with the prefactor $1/k^2$, become for $r\ne r'$, and for each $\ell$ and $m$, the corresponding term of
\begin{equation}
-\frac{1}{k^2}\sum_{\ell m}\frac{1}{2\ell+1}\,\nabla\nabla'\left[\frac{r_<^\ell}{r_>^{\ell+1}}\,Y_{\ell m}(\hat{\mathbf r})\,Y_{\ell m}^{*}(\hat{\mathbf r}')\right]
=-\frac{1}{k^2}\,\nabla\nabla'\,\frac{1}{4\pi R}=\GL(\mathbf R)\ ,
\label{eq:GLinGM}
\end{equation}
where $\nabla'$ acts on $\vvr'$. The first equality is the expansion \eqref{eq:coulombexp}, and the second one follows from $\nabla'R^{-1}=-\nabla R^{-1}$ and Eq.~\eqref{eq:realGL}.
The term with $\ell=0$ of Eq.~\eqref{eq:GLinGM} vanishes, in agreement with the absence of the multipoles \eqref{fvmultip} with $\ell=0$.
The TM terms of $\GM$ with $G_{E\ell}$ replaced by its limit \eqref{eq:Gstatic} thus sum up to $\GL$, and the $1/R^3$ singularity of $\GM$ arises from them. The TE terms of $\GM$, together with the remainder of its TM terms, sum up to $\GT$.

At $r=r'$, the first derivative of $r_<^\ell/r_>^{\ell+1}$ with respect to $r$ jumps [Eq.~\eqref{eq:jump}]. The second derivative of the expansion \eqref{eq:coulombexp} with respect to $r$ therefore contains $-\delta^{(3)}(\mathbf r-\mathbf r')$ [Eqs.~\eqref{eq:completeness} and \eqref{eq:sphericaldelta}], and it enters $\nabla\nabla$ only in the component $\hat\ve_r\otimes\hat\ve_r$.
Besides the expansion \eqref{eq:GLregions}, which holds for $r\ne r'$, the longitudinal part \eqref{eq:realGL} thus contains the term $-\hat\ve_r\otimes\hat\ve_r\,\delta^{(3)}(\mathbf r-\mathbf r')/k^2$, which is the additional term of \eqref{eq:extraterm} of the complete $\GG$ with $k_{n'}=k$ (\ref{app:delta}). The transverse part $\GT=\GG-\GL$ therefore contains no term proportional to the delta function.
The complete $\GG$, i.e.\ $\GM$ together with the additional term in \eqref{eq:extraterm}, thus contains $\GL$ in full: for $r\ne r'$ in the TM terms of $\GM$, the $1/R^3$ singularity included, and at $r=r'$ as the additional term.

\section{Nomenclature}
\label{app:nomen}
The symbols of the paper are listed here with the equation or section where they are introduced.
Symbols of the cited works that are quoted in \ref{app:majic} and \ref{app:ttrr} are translated into this notation there.
\begingroup
\small
\renewcommand{\arraystretch}{1.12}
\begin{longtable}{>{\raggedright\arraybackslash}p{2.7cm}>{\raggedright\arraybackslash}p{7.4cm}>{\raggedright\arraybackslash}p{2.3cm}}
\toprule
symbol & meaning & introduced \\
\midrule
\endfirsthead
\toprule
symbol & meaning & introduced \\
\midrule
\endhead
\bottomrule
\endfoot
\multicolumn{3}{l}{\textit{Latin letters}}\\*[2pt]
$A_{p\ell m}(n)$, $B_{p\ell m}(n)$ & coefficients of the regular and outgoing multipoles in shell $n$ & Eq.~\eqref{eq:Efld}\\
$A_n$, $B_n$ & amplitudes of the regular and outgoing radial solutions in shell $n$ & Sec.~\ref{sc:ratios}\\
$b_{\rm v}$, $b_{\rm d}$ & value and derivative coefficients of a general source & Sec.~\ref{sc:normrates}\\
$\vB$, $\vD$, $D_r$ & magnetic induction, electric displacement and its radial component & Sec.~\ref{sc:responses}\\
$c$ & speed of light in vacuum & Sec.~\ref{sec:tmatrix}\\
$c^{\rm v}_{p,n}$, $c^{\rm d}_{p,n}$ & value and derivative matching coefficients of interface $n$ & Eq.~\eqref{eq:match}\\
$C_3$ & non-retarded Casimir--Polder coefficient of a half-space & Sec.~\ref{sc:casimir}\\
$d$ & distance of the emitter from the nearest interface & Sec.~\ref{sc:shellavg}\\
$d_\perp$, $d_\parallel$ & Feibelman $d$-parameters & Eq.~\eqref{eq:feibelman}\\
$d_{\min}$ & cutoff distance of emitters distributed through a shell & Sec.~\ref{sc:shellavg}\\
$D_{p\ell m}$ & coefficient of the outgoing multipole of the physical solution outside the sphere for $r>r_d$ & Eq.~\eqref{eq:dcoeff}\\
$\vE$, $\vH$ & electric and magnetic fields; $\vE_p$, $\vH_p$ those of polarization $p$; $\vE_t$ tangential part; $\vE_0$, $\vE_{\rm exc}$ incident and exciting fields & Eqs.~\eqref{mex}, \eqref{eq:Efld}\\
$E_F$ & Fermi energy of graphene & Sec.~\ref{sc:appinterfaces}\\
$f_{p\ell}$ & radial function of a vector multipole, a linear combination of $j_\ell$ and $h_\ell$ & Eq.~\eqref{fvmultip}\\
$\mathbf{f}_{\rm e}$, $\mathbf{f}_{\rm m}$ & far-field amplitudes radiated by the electric and magnetic moments & Sec.~\ref{sc:chiral}\\
$F_E$, $F_M$ & host-normalized radiative rates of the ED and the MD & Sec.~\ref{sc:chiral}\\
$\vF_{p\ell m}$, $\tilde\vF_{p\ell m}$ & transverse vector multipoles and their curl partners & Eqs.~\eqref{fvmultip}, \eqref{fvmultipr}\\
$g$, $g_0$ & luminescence dissymmetry factor, with and without the sphere & Eq.~\eqref{eq:g}\\
$G_{p\ell}(r,r')$ & partial (radial) Green's function of a channel & Eq.~\eqref{eq:g2}\\
$h_\ell$, $h^{(2)}_\ell$, $\bar h_\ell$ & spherical Hankel functions of the first and second kinds, and the normalized form of the former & Eqs.~\eqref{eq:Efld}, \eqref{eq:jhbar}\\
$\hat H$, $\hat\Pi_\pm$ & helicity operator and projectors onto the two helicities & Sec.~\ref{sc:chiral}\\
$I_{\ell+1/2}$, $K_{\ell+1/2}$ & modified Bessel functions & Eq.~\eqref{eq:imag}\\
$j_\ell$, $y_\ell$, $\bar j_\ell$, $\bar y_\ell$ & spherical Bessel and Neumann functions and their normalized forms & Eqs.~\eqref{eq:Efld}, \eqref{eq:jhbar}\\
${\bf J}_{p\ell m}$, $\vH_{p\ell m}$ & regular and outgoing vector multipoles & Eq.~\eqref{eq:Efld}\\
$J(\om)$ & spectral density & Eq.~\eqref{eq:J}\\
$k_n$, $k_0$, $k_\pm$, $k_\parallel$ & wavenumber in shell $n$, in vacuum, of the two helicity channels, and along a surface & Secs.~\ref{sec:tmatrix}, \ref{sc:responses}, \ref{sc:appinterfaces}\\
$\vK$ & surface current & Sec.~\ref{sc:responses}\\
$L$ & number of multipole orders summed; $\ell_{\rm top}$ the start of the downward recurrence, $\ell_{\max}$ the last finite unnormalized order & Sec.~\ref{sc:aux}\\
$\ell$, $m$, $|m|$ & multipole degree and order, and the family of orders $\pm m$ & Sec.~\ref{sec:tmatrix}\\
$\vm$, $\tilde\vm$, $\vm_A$ & (dual) magnetic dipole moment, its host-scaled value, and a current-loop moment & Secs.~\ref{sc:decr}, \ref{sc:chiral}\\
$n$, $N$, $n_d$ & shell index, number of shells, shell of the emitter & Sec.~\ref{sec:tmatrix}\\
$n_a$, $n_<$, $n_>$ & shell of the lossy shell $a$, and the shells of the two points & Eq.~\eqref{eq:AB}, Sec.~\ref{sc:twopoint}\\
$n'$ & shell that contains the source point $\vvr'$ & Sec.~\ref{sc:green}\\
$\vN_\ell$ & vector spherical wave of Ref.~\cite{Majic2020} & \ref{app:majic}\\
$p$, $\bar p$ & polarization, $E$ (TM) or $M$ (TE), and the other polarization & Secs.~\ref{sec:tmatrix}, \ref{sc:decr}\\
$\vp$, $\hat\vp$ & electric dipole moment and its direction; $\vp_1$, $\vp_2$ two emitters & Secs.~\ref{sc:qy}, \ref{sc:twopointobs}\\
$\vP_t$ & tangential electric polarization & Sec.~\ref{sc:responses}\\
$P_\ell^m$, $P_\ell$ & associated Legendre functions and Legendre polynomials & Eq.~\eqref{eq:Ymoe}\\
$P_{p\ell}$, $Q_{p\ell}$ & $m$-independent coefficients of $\mathfrak{e}^{>}_{p\ell m}$ and $\mathfrak{e}^{<}_{p\ell m}$ in $D_{p\ell m}$ & Eqs.~\eqref{eq:dcoeff}, \eqref{eq:pq}\\
$q$, $q_0$ & apparent and intrinsic quantum yields & Eq.~\eqref{eq:qy}\\
$\vq_\pm$ & dipole sources of the two helicities & \ref{app:helicity}\\
$r$, $r_n$, $r_d$ & radial coordinate, outer radius of shell $n$, radius of the emitter & Sec.~\ref{sec:tmatrix}\\
$r_<$, $r_>$ & smaller and larger of two radii & Eq.~\eqref{eq:g2}\\
$r_{\min}$, $r_{\max}$ & radii bounding a shell of emitters & Sec.~\ref{sc:shellavg}\\
$\vvr$, $\vvr_1$, $\vvr_2$ & position, and the positions of two emitters & Eq.~\eqref{fvmultip}, Sec.~\ref{sc:twopointobs}\\
$\vvr'$ & source point of the Green's dyadic, at which the Dirac delta function is located & Eq.~\eqref{eq:dyadic}\\
$R_n$, $S_n$ & reflection coefficients of the regular and outgoing solutions in shell $n$ & Sec.~\ref{sc:ratios}\\
$s_\ell$ & ratio $\psi_{\ell-1}/\psi_\ell$ & Eq.~\eqref{eq:Arec}\\
$t$ & time & Sec.~\ref{sec:tmatrix}\\
$t_{\rm v}$, $t_{\rm d}$, $t'_{\rm v}$, $t'_{\rm d}$ & interface-response coefficients & Eq.~\eqref{eq:matchresp}, \ref{app:sheets}\\
$T^\pm_{p\ell}(n)$, $\bar T^\pm_{p\ell}$ & transfer matrices of interface $n$ and their normalized form & Eq.~\eqref{eq:trm}, \ref{app:norm}\\
$u$, $u^{\rm reg}$, $u^{\rm out}$ & radial functions, regular and outgoing solutions & Sec.~\ref{sec:tmatrix}, Eq.~\eqref{eq:regout}\\
$U$ & Casimir--Polder potential & Eq.~\eqref{eq:CP}\\
${\bf U}^{\rm reg}_{p\ell m}$, ${\bf U}^{\rm out}_{p\ell m}$ & vector multipoles with the radial functions $u^{\rm reg}_{p\ell}(x)/x$ and $u^{\rm out}_{p\ell}(x)/x$ & Eq.~\eqref{eq:dyadicexp}\\
$v^{(0)}$, $\delta v$ & response-free and response parts of the matched radial values & \ref{app:sheets}\\
$V_{12}$, $\Gm_{12}$ & coherent dipole--dipole coupling and cross-damping & Eq.~\eqref{eq:coupling}\\
{${\bf V}_{p\ell m}$, $v_{p\ell}$} & vector multipole which gives the core coefficient $A_{p\ell m}(1)$ of the physical solution, and its radial function & Eq.~\eqref{eq:acoeff}\\
$w_{|m|}(\ell)$ & weights of the quadrupole families & Table~\ref{tab:quad}\\
$W_{p\ell}$ & {combination $\mathfrak{a}\mathfrak{d}-\mathfrak{b}\mathfrak{c}$ of the regular and outgoing coefficients: the Wronskian $W_r(u^{\rm out},u^{\rm reg})$ divided by $-ik_n$} & Eq.~\eqref{eq:W}\\
$W_r(f,g)$ & {Wronskian of $f$ and $g$ with respect to the radial coordinate, $f\,{\rm d}g/{\rm d}r-g\,{\rm d}f/{\rm d}r$} & Sec.~\ref{sc:greent}\\
$x$, $x_n$, $\tilde x_n$, $x_d$, $x_\pm$ & size parameters: generic, inner and outer at interface $n$, at the emitter, in the helicity channels & Sec.~\ref{sec:tmatrix}\\
$\vY^{(m,o,e)}_{\ell m}$, $Y_{\ell m}$ & vector and scalar spherical harmonics & Eq.~\eqref{eq:Ymoe}\\
$z$, $z_0$, $y$ & complex argument of the functions of Eq.~\eqref{eq:aux}, a real zero, and $z=iy$ at imaginary frequency & Sec.~\ref{sc:aux}\\
$Z$, $Z_n$, $Z_d$ & impedance $\mu/\eta$ & Sec.~\ref{sc:responses}\\[4pt]
\multicolumn{3}{l}{\textit{Greek letters}}\\*[2pt]
$\alpha$, $\alpha_0$ & polarizability of an atom and its static value & Eq.~\eqref{eq:CP}, Sec.~\ref{sc:appcasimir}\\
$\beta$ & ratio $|\tilde\vm|/|\vp|$ of moments in quadrature & Sec.~\ref{sc:chiral}\\
$\gamma$ & damping rate (graphene, Drude gold) & Secs.~\ref{sc:appinterfaces}, \ref{sc:appcasimir}\\
$\Gm$ & decay rate; subscripts tot, rad, nrad, abs; $\Gm^\perp$, $\Gm^\parallel$ for the orientations; $\Gm^E$, $\Gm^M$, $\Gm^Q$ for the source; $\Gm^\pm_{\rm rad}$ per helicity; $\Gm_{{\rm rad};0}$ in the unbounded medium, $\Gm^{(d)}_{{\rm rad};0}$ and $\Gm^{(h)}_{{\rm rad};0}$ in that of the shell and of the host; $\Gm_{\rm ET}$ energy transfer & Eq.~\eqref{eq:decay}\\
$\delta\om$, $\delta(\cdot)$ & frequency shift, and the Dirac delta & Eqs.~\eqref{eq:shift}, \eqref{eq:coupling}\\
$\Delta r$, $\Delta\Gm_{\rm tot}$ & film thickness, and the difference of the total decay rates of two enantiomers & Secs.~\ref{sc:responses}, \ref{sc:appinterfaces}\\
$\Delta_\ell$, $\bar\Delta_\ell$ & susceptibility of Ref.~\cite{Majic2020} and its normalized form & Sec.~\ref{sc:homog}\\
$\veps$, $\veps_n$ & permittivity; $\veps_f$, $\veps_b$ of a film and its background, $\veps_{\rm adj}$, $\veps_{\rm met}$ of the medium adjacent to a metal and of the metal & Sec.~\ref{sec:tmatrix}\\
$\epsilon$, $\epsilon_{\rm tol}$ & machine precision and truncation tolerance & Secs.~\ref{sc:decr}, \ref{sc:trunc}\\
$\zeta_\ell$, $\bar\zeta_\ell$, $\bar\zeta^{\rm d}_\ell$ & Riccati--Hankel function, and its normalized value and normalized derivative & Sec.~\ref{sec:tmatrix}, \ref{app:norm}\\
$\eta$, $\eta_n$, $\tilde\eta_n$ & refractive index and the relative index $\eta_n/\eta_{n+1}$ & Sec.~\ref{sec:tmatrix}\\
$\vartheta$, $\varphi$ & polar and azimuthal angles & Eq.~\eqref{eq:Ymoe}\\
$\Theta$ & angle between the directions of $\vvr$ and $\vvr'$ & Eq.~\eqref{eq:dyadicmsum}\\
$\hat\ve_r$, $\hat\ve_\vartheta$, $\hat\ve_\varphi$, $\hat\vn$ & unit vectors of the spherical coordinates, and the normal of a metal surface & Eqs.~\eqref{eq:Ymoe}, \eqref{eq:feibelman}\\
$\hat\ve_\Theta$, $\hat\ve_{\Theta'}$, $\hat\ve_\Phi$ & unit vectors in the plane of $\vvr$ and $\vvr'$ and normal to it & Eq.~\eqref{eq:dyadicmsum}\\
$\tilde\Theta$ & diagonal matrix $\tilde{\cal B}-\tilde{\cal A}$ & Eq.~\eqref{eq:mapmatrix}\\
$\kappa$ & chirality (Pasteur) parameter & Sec.~\ref{sc:responses}\\
$\ld$ & vacuum wavelength & Sec.~\ref{sec:tmatrix}\\
$\Lambda$, $\tilde\Lambda$ & logarithmic derivatives on the inner and outer sides of an interface & Eq.~\eqref{eq:mapout}\\
$\mu$, $\mu_n$, $\tilde\mu_n$ & permeability and the relative permeability $\mu_n/\mu_{n+1}$; $\mu_{\rm in}$, $\mu_{\rm out}$ on the two opposite sides of an interface & Sec.~\ref{sec:tmatrix}\\
$\nu$ & order in Lommel's integrals & Eq.~\eqref{eq:lommel}\\
$\xi$ & imaginary frequency, $\om=i\xi$ & Sec.~\ref{sc:green}\\
$\Xi$, $\Omega$ & ratios $\zeta_{\ell-1}/\zeta_\ell$ and $\psi_{\ell+1}/\psi_\ell$ & Eq.~\eqref{eq:mismatch}\\
$\Pi_{p\ell;a}$ & loss weight of the lossy shell $a$ & Eq.~\eqref{eq:Pi}\\
$\rho$, $\sigma$, $\rho_n(r)$, $\sigma_n(r)$ & dressed reflection coefficients of the regular and outgoing solutions & Eq.~\eqref{eq:rhosigma}\\
$\check\sigma$ & $\tilde\Theta\tilde\sigma\tilde\Theta^{-1}$ & Eq.~\eqref{eq:mapmatrix}\\
$\sigma_s$, $\chi_s$ & surface conductivity and out-of-plane length of a sheet & Eq.~\eqref{eq:gstc}\\
$\tau$ & interface-response coefficient & Eq.~\eqref{eq:matchresp}\\
$\Upsilon$, $\Psi$ & diagonal matrices of $\zeta_\ell(k_\pm r)$ and $\psi_\ell(k_\pm r)$ & Sec.~\ref{sc:ratios}\\
$\Phi_\nu$ & combination of spherical Bessel functions in Lommel's integrals & Eq.~\eqref{eq:lommel}\\
$\psi_\ell$, $\bar\psi_\ell$, $\bar\psi^{\rm d}_\ell$ & Riccati--Bessel function, and its normalized value and normalized derivative & Sec.~\ref{sec:tmatrix}, \ref{app:norm}\\
$\om$, $\om_0$, $\om_{\rm pl}$ & angular frequency, transition frequency, plasma frequency & Secs.~\ref{sec:tmatrix}, \ref{sc:shiftobs}, \ref{sc:appcasimir}\\[4pt]
\multicolumn{3}{l}{\textit{Calligraphic letters}}\\*[2pt]
${\cal A}_\ell$, ${\cal B}_\ell$ & logarithmic derivatives of $\psi_\ell$ and $\zeta_\ell$ & Eq.~\eqref{lgder}\\
${\cal A}^{\rm b}$, ${\cal B}^{\rm b}$ & forms of ${\cal A}$ and ${\cal B}$ coupled to the source coefficients $b_{\rm v}$, $b_{\rm d}$ & Sec.~\ref{sc:normrates}\\
${\cal C}_n$ & propagator of shell $n$ & Eq.~\eqref{eq:G}\\
${\cal D}_{p\ell;a}$ & counterpart of ${\cal F}_{p\ell}$ for the power dissipated in the lossy shell $a$: its dependence on the emitter position & Eq.~\eqref{eq:D}\\
${\cal E}$ & contrast matrix of a chiral interface & Sec.~\ref{sc:ratios}, Eq.~\eqref{eq:E}\\
${\cal F}_{p\ell}$, ${\cal F}_E$, ${\cal F}_M$ & radiated amplitude, and the TM and TE amplitudes of a family & Eq.~\eqref{eq:F}, \ref{app:helicity}\\
${\cal I}_{p\ell;a}$, $\tilde{\cal I}_{\bar p\ell;a}$ & volume integrals of the field in the lossy shell $a$; with the tilde, the integral of the polarization $\bar p$ with the coefficients of $p$ & Eqs.~\eqref{eq:Iabs}, \eqref{eq:Pi}\\
${\cal H}$, ${\cal L}$ & radial Poynting flux per multipole and its material factor & \ref{app:sheets}\\
${\cal J}^\perp$, ${\cal J}^\parallel$ & scattered sums of the total decay rate at imaginary frequency & Eq.~\eqref{eq:CP}\\
${\cal K}_{p\ell,n}$ & interface factor of the radiated amplitude & Eq.~\eqref{eq:C}\\
${\cal M}_{p\ell}(n)$, ${\cal T}_{p\ell}(n)$ & ordered products of transfer matrices from the host and from the core & Eq.~\eqref{eq:ordprod}\\
${\cal N}$ & normalization factors of the decay rates & Eq.~\eqref{eq:dcynorm}\\
${\cal P}_\ell$ & product $\psi_\ell\zeta_\ell$ & Eq.~\eqref{eq:aux}\\
${\cal Q}$, ${\cal Q}_L$ & geometric ratio of the terms of the multipole series and its estimate & Sec.~\ref{sc:trunc}\\
${\cal R}$ & quasi-static reflection coefficient of a plane & Sec.~\ref{sc:shiftobs}\\
${\cal S}$, ${\cal S}^{\rm d}$, ${\cal S}^q$ & scattered forms of the total decay rate& Eqs.~\eqref{eq:S}, \eqref{eq:quad}\\
${\cal U}$, ${\cal V}$ & radial functionals at the two points & Eq.~\eqref{eq:g2norm}\\
${\cal W}$ & $1-\rho\sigma$ & Sec.~\ref{sc:ratios}\\
${\cal X}$, ${\cal Y}$ & coefficients of the field in the lossy shell $a$ & Eq.~\eqref{eq:AB}\\
${\cal Z}$ & impedance contrast of a chiral interface & Eq.~\eqref{eq:matchchiral}\\[4pt]
\multicolumn{3}{l}{\textit{Fraktur, sans-serif and blackboard letters}}\\*[2pt]
$\mathfrak{a}$, $\mathfrak{b}$, $\mathfrak{c}$, $\mathfrak{d}$ & coefficients of the regular and outgoing solutions in shell $n$ & Eq.~\eqref{eq:regout}\\
$\mathfrak{f}_{p,n}$, $\mathfrak{g}_{p,n}$ & ratio $c^{\rm v}_{p,n}/c^{\rm d}_{p,n}$, and the permittivity or permeability ratio across interface $n$ & Eq.~\eqref{eq:mismatch}\\
$\mathfrak{e}^{>}_{p\ell m}$, $\mathfrak{e}^{<}_{p\ell m}$ & expansion coefficients of the dipole field for $r>r_d$ and $r<r_d$ & Eqs.~\eqref{eq:dipoutcoef}, \eqref{eq:dipincoef}\\
$\mathfrak{m}_1$, $\mathfrak{m}_2$ & mismatches of the interface maps & Eqs.~\eqref{eq:mism}, \eqref{eq:mismatch}\\
$\mathfrak{n}_{|m|}$ & prefactor of the quadrupole family $|m|$ & Table~\ref{tab:quad}\\
$\mathfrak{s}$ & out-of-plane term $i\chi_s\ell(\ell+1)/(k_0r_n^2)$ of a sheet & \ref{app:sheets}\\
${\sf C}_{\rm v}$, ${\sf C}_{\rm d}$ & matching matrices of a chiral interface & Eq.~\eqref{eq:matchchiral}\\
${\sf K}_{\rm v}$, ${\sf K}_{\rm d}$ & the same, scaled by the size parameters & Sec.~\ref{sc:ratios}\\
${\sf M}_{11}$, ${\sf M}_{12}$, ${\sf M}_{21}$, ${\sf M}_{22}$ & coefficients of the matrix interface maps & Eq.~\eqref{eq:mapmatrix}\\
${\sf X}$ & ${\rm diag}(x_+,x_-)$ & Sec.~\ref{sc:ratios}\\
$\GF$, $\GG$, $\I$ & Green's dyadic, its free-space part, unit dyadic & Eq.~\eqref{eq:dyadic}, Sec.~\ref{sc:twopointobs}\\
${\sf Q}$, ${\sf Q}_m$, ${\sf Q}_\pm$ & electric and magnetic quadrupole moments, and their helicity combinations & \ref{app:quad}\\
$\mathbb{T}_{p\ell}$ & T-matrix of the sphere & Eq.~\eqref{dcrat}\\[4pt]
\multicolumn{3}{l}{\textit{Subscripts, superscripts and accents}}\\*[2pt]
$d$, $h$ & emitter's shell, host ($n=N+1$) & Secs.~\ref{sec:tmatrix}, \ref{sc:decr}\\
$a$ & a lossy shell & Eq.~\eqref{eq:decay}\\
v, d & value and derivative (in $c^{\rm v}$, $t_{\rm d}$, ${\sf C}_{\rm v}$, ${\cal S}^{\rm d}$, $\bar\psi^{\rm d}_\ell$) & Eq.~\eqref{eq:match}\\
$E$, $M$ & TM and TE polarization; electric and magnetic dipole & Sec.~\ref{sec:tmatrix}\\
$\perp$, $\parallel$ & radial and tangential orientation or component & Sec.~\ref{sc:decr}\\
$<$, $>$ & the point at the smaller and at the larger radius & Eq.~\eqref{eq:g2}\\
$\pm$ & helicity channel; $u_\pm$, $x_\pm$, $k_\pm$ its radial function, size parameter and wavenumber & Sec.~\ref{sc:responses}\\
o & outer medium of a chiral interface ($\eta_{\rm o}$, $\kappa_{\rm o}$, $\mu_{\rm o}$) & \ref{app:chiral}\\
tilde & outer side of an interface ($\tilde x_n$, $\tilde\rho$, $\tilde{\cal A}$); also the curl partner $\tilde\vF$ and, in the same sense, the integral $\tilde{\cal I}$ of Eq.~\eqref{eq:Pi}, the relative $\tilde\eta_n$, $\tilde\mu_n$ and the scaled $\tilde\vm$ & Sec.~\ref{sec:tmatrix}\\
bar & normalized function ($\bar j_\ell$, $\bar h_\ell$, $\bar T$, $\bar\Delta_\ell$); the other polarization $\bar p$ & Eq.~\eqref{eq:jhbar}\\
prime & derivative with respect to the argument & Sec.~\ref{sec:tmatrix}\\
dot & derivative with respect to $\Theta$ ($\dot P_\ell$, $\ddot P_\ell$) & Eq.~\eqref{eq:dyadicmsum}\\
hat & unit vector ($\hat\ve_r$, $\hat\vn$, $\hat\vp$) or operator ($\hat H$, $\hat\Pi_\pm$) & Eq.~\eqref{eq:Ymoe}\\
\end{longtable}
\endgroup

\end{document}